\PassOptionsToPackage{svgnames,dvipsnames,x11names}{xcolor}
\documentclass[11pt]{article}
\usepackage{jcapmod}
\usepackage{dsdshorthand}
\usepackage{tabularx}
\usepackage{makecell}
\usepackage{mathrsfs}
\usepackage{mathtools}
\usepackage{booktabs}
\usepackage{adjustbox}
\usepackage[english]{babel}
\usepackage{amsmath,amssymb,amsbsy,amstext, amsthm, amsfonts}
\usepackage{graphicx}
\usepackage{graphicxbox}
\usepackage{upgreek}
\usepackage{framed}
\usepackage{wrapfig}
\usepackage{multirow}
\usepackage[svgnames,dvipsnames,x11names]{xcolor}
\usepackage[utf8]{inputenc}
\usepackage{bm}
\usepackage{float}
\usepackage{geometry}
\usepackage{subcaption}
\usepackage{sidecap}
\usepackage{longtable}
\usepackage{anyfontsize}
\usepackage{overpic}
\usepackage{caption}
\usepackage{needspace}
\usepackage{cancel}
\usepackage{tikz}
\usetikzlibrary{positioning,arrows}
\usetikzlibrary{decorations.pathmorphing}
\usetikzlibrary{decorations.markings}

\usepackage[framemethod=default]{mdframed}
\newmdenv[skipabove=7pt,
skipbelow=7pt,
rightline=false,
leftline=false,
topline=false,
bottomline=false,
backgroundcolor=gray!10,
linecolor=gray,
innerleftmargin=5pt,
innerrightmargin=5pt,
innertopmargin=5pt,
innerbottommargin=5pt,
leftmargin=0cm,
rightmargin=0cm,
linewidth=4pt]{eBox}
\newmdenv[skipabove=7pt,
skipbelow=7pt,
rightline=false,
leftline=false,
topline=false,
bottomline=false,
backgroundcolor=gray!10,
linecolor=gray,
innerleftmargin=5pt,
innerrightmargin=5pt,
innertopmargin=-5pt,
innerbottommargin=5pt,
leftmargin=0cm,
rightmargin=0cm,
linewidth=4pt]{eBox2}

\definecolor{blue3}{RGB}{31, 119, 180}
\definecolor{red3}{RGB}{214, 39, 40}
\definecolor{orange3}{RGB}{255, 127, 14}
\definecolor{green3}{RGB}{44, 160, 44}
\definecolor{repBlue}{RGB}{31, 119, 180}
\definecolor{repRed}{RGB}{214, 39, 40}
\definecolor{repGreen}{RGB}{44, 160, 44}

\renewcommand{\(}{\left(}
\renewcommand{\)}{\right)}
\renewcommand{\[}{\left[}
\renewcommand{\]}{\right]}

\def\be{\begin{equation}}
\def\ee{\end{equation}}
\newcommand{\bea}{\begin{eqnarray}}
\newcommand{\eea}{\end{eqnarray}}

\def\cG{\mathcal{K}}

\usepackage{colortbl}
\definecolor{lightgreen}{cmyk}{0.2, 0, 0.2, 0.2}
\definecolor{lightgray}{cmyk}{0.1,0.2,0,0.1}
\definecolor{lightgray2}{cmyk}{0.1,0.1,0,0.1}

\makeatletter
\newlength{\apb@width}
\newcommand{\autoparbox}[2][c]{\settowidth{\apb@width}{#2}\parbox[#1]{\apb@width}{#2}}
\newcommand{\includegraphicsbox}[2][]{\autoparbox{\includegraphics[#1]{#2}}}
\makeatother


\def\beq{\begin{equation}}
\def\eeq{\end{equation}}

\def\rd{{\rm d}}
\def\ptl{\partial}
\def\Mpl{M_{\rm pl}}
\def\e{\epsilon}

\newcounter{subfig}[figure]

\newcommand{\subfigref}[1]{\hyperref[#1]{(\ref*{#1})}}
\allowdisplaybreaks[1]
\begin{document}

\newgeometry{top=2cm, bottom=2cm, left=2.8cm, right=2.8cm}

\hypersetup{pageanchor=false}
\begin{titlepage}
\setcounter{page}{1} \baselineskip=15.5pt
\thispagestyle{empty}

\begin{center}
{\fontsize{16}{18} \bf  Bootstrapping tensor non-Gaussianities \\[12pt]
from massive spinning fields during inflation}\\[15pt]
\end{center}

\vskip 20pt

\begin{center}
\noindent
{\fontsize{12}{18}\selectfont Carlos Duaso Pueyo$^{1,2}$,
Kaiyuan Fan$^3$, Xin-Chen He$^{4,5,6}$
and Dong-Gang Wang$^{3,7}$}
\end{center}

\vskip 16pt

\begin{center}
   {$^1$ \fontsize{12}{18}\it Scuola Normale Superiore, Piazza dei Cavalieri 7, 56126 Pisa, Italy
}

\vskip6pt
{$^2$ \fontsize{12}{18}\it INFN, Sezione di Pisa, Largo Bruno Pontecorvo 3, 56127 Pisa, Italy
}

  \vskip6pt
{$^3$ \fontsize{12}{18}\it Institute for Advanced Study and Department of Physics,\\ Hong Kong University of Science and Technology, Clear Water Bay, HK, China
}

  \vskip6pt
{$^4$ \fontsize{12}{18}\it Department of Astronomy, School of Physical Sciences \\ University of Science and Technology of China, Hefei 230026, China
}

  \vskip6pt
{$^5$ \fontsize{12}{16}\it CAS Key Laboratory for Research in Galaxies and Cosmology, School of Astronomy and Space Science, University of Science and Technology of China, Hefei 230026, China
}

  \vskip6pt
{$^6$ \fontsize{12}{18}\it Asia Pacific Center for Theoretical Physics, Pohang 37673, South Korea
}

  \vskip6pt
{$^7$ \fontsize{12}{18}\it Department of Applied Mathematics and Theoretical Physics,\\ University of Cambridge,
Wilberforce Road, Cambridge, CB3 0WA, UK}

\end{center}

\vspace{0.4cm}
 \begin{center}{\bf Abstract}
 \end{center}
 \noindent

Cosmological correlators carry informative fingerprints of new physics in the high energy environment of the primordial Universe.
In this paper, we present a systematic study of non-Gaussianities with primordial gravitational waves arising from the exchange of massive spinning particles during inflation, namely the scalar-scalar-tensor, scalar-tensor-tensor, and tensor-tensor-tensor bispectra.
Using the bootstrap approach, we classify the characteristic cosmological collider signals in these primordial bispectra and derive their full analytic shape functions for any kinematics.
Concretely, we consider boost-breaking interactions among the inflaton, graviton and a massive field with arbitrary spin in de Sitter, and allow the three fields to have their own sound speeds. To account for this, we derive a generalized three-point scalar seed function and examine its analytic structure.
Then, starting from this scalar seed, we use spin-raising and weight-shifting operators to compute the aforementioned tensor bispectra from spinning exchanges.
We find that the scalar-scalar-tensor and scalar-tensor-tensor bispectra can reach potentially observable sizes, with rich structures in the squeezed-limit oscillations and angular dependence that encode the mass and spin of the exchanged particle, whereas the tensor-tensor-tensor bispectrum remains suppressed.
Our results provide a classification of tensor non-Gaussianities in cosmological collider physics and identify their detectability in CMB B-mode experiments.

\noindent

\end{titlepage}
\hypersetup{pageanchor=true}

\newpage

\restoregeometry
\setcounter{tocdepth}{3}
\setcounter{page}{1}
\tableofcontents

\newpage

\section{Introduction}

Over the past decade, primordial cosmology has remarkably developed into a natural laboratory for extremely high-energy physics \cite{Meerburg:2019qqi,Achucarro:2022qrl}.
This ambitious idea has become more and more concrete with the advances in our analytic understanding of cosmological correlators.
One particular example of phenomenological interest is the cosmological collider physics \cite{Arkani-Hamed:2015bza,Chen:2009zp,Baumann:2011nk,Noumi:2012vr,Lee:2016vti}. This program aims to identify the striking signatures of a heavy particle during inflation from the primordial non-Gaussianity (PNG).
The major observational channel is the scalar bispectrum $\langle\zeta\zeta\zeta\rangle$, i.e. the three-point function of the primordial curvature perturbation $\zeta$.
The exchanged heavy particle manifests itself via the oscillatory behavior of the squeezed limit of the bispectrum, with a frequency that measures the mass of the particle, and via a characteristic angular dependence that is determined by its spin.
This implies that, in principle, we can do particle spectroscopy by precisely measuring these collider signals in the PNG.

Progress along this direction has been driven by the development of new analytic methods for computing cosmological correlators.
An important example is the cosmological bootstrap program \cite{Arkani-Hamed:2018kmz,Baumann:2019oyu,Baumann:2020dch, Arkani-Hamed:2017fdk, Benincasa:2018ssx, Sleight:2019mgd, Sleight:2019hfp, Goodhew:2020hob, Cespedes:2020xqq, Pajer:2020wxk, Jazayeri:2021fvk, Bonifacio:2021azc, Melville:2021lst, Goodhew:2021oqg,Baumann:2022jpr}, which attempts to exploit fundamental physical principles like symmetry, unitarity, and locality to determine the kinematic dependence of the correlators, that is, the shapes of PNG.
In scenarios with full de Sitter spacetime symmetry, correlators involving spinning particles can be obtained by acting with differential operators on simpler correlators of scalars. During inflation, however, the time evolution of the inflaton background spontaneously breaks de Sitter boosts, allowing for a large class of interactions that can lead to sizeable non-Gaussianities. It was recently shown that, even when boosts are strongly broken, the scalar bispectra arising from the exchange of massive spinning particles can be bootstrapped from a set of three-point functions of scalars \cite{Pimentel:2022fsc}.
This {\it boostless bootstrap} programme (see also \cite{Pajer:2020wxk,Jazayeri:2021fvk,Bonifacio:2021azc,Cabass:2021fnw,Jazayeri:2022kjy,Cabass:2022jda,Wang:2022eop,DuasoPueyo:2023kyh,Wang:2025qww,Jazayeri:2025vlv} for its implementation in other scenarios) gives us a systematic way to classify the scalar bispectrum from massive exchange processes and derive the full analytic expressions for the resulting shape functions.
Furthermore, these advances on the theory frontier lead to practical outcomes. For the first time, we can test the predictions of these new PNG shapes in the real observational data, including both Cosmic Microwave Background (CMB) \cite{Sohn:2024xzd,Suman:2025vuf,Suman:2025tpv,Philcox:2026bfa,Kumar:2026ogn,Philcox:2026njr,Cassem:2026ygh} and Large Scale Structure (LSS) surveys \cite{Cabass:2024wob,Green:2026yev}.

If we can already do particle spectroscopy with the curvature perturbations, can primordial gravitational waves give us any further information?
To answer this question, it is instructive to ask which of the $2s+1$ helicity states of a massive spin-$s$ particle are exchanged in a tree-level bispectrum with linear mixing. Invariance under spatial rotations implies that the inflaton can only mix with the longitudinal mode of the particle. A graviton, on the other hand, can mix with the two helicity states $\lambda=\pm2$ of any particle with spin $s\geq2$. Interestingly, both types of mixing can be probed in the same three-point function, $\langle\zeta\zeta\gamma\rangle$, where $\gamma$ denotes the graviton. When the graviton momentum is soft, the non-analytic part of the bispectrum probes the helicity-2 modes of the exchanged particle; when one of the scalar momenta is soft, it probes the helicity-0 mode.

Most studies of the cosmological collider, both on the theory and observation frontiers, have so far focused on scalar PNG.
Regarding tensor non-Gaussianities, previous literature has mainly focused on the predictions from single-field inflation \cite{Maldacena:2002vr,Maldacena:2011nz,Gao:2011vs,Gao:2012ib,Goon:2018fyu,Bordin:2020eui,Cabass:2021iii}. Recently, the boostless bootstrap has allowed for a systematic understanding of the $\langle \zeta\zeta\gamma \rangle$, $\langle \zeta\gamma\gamma\rangle$ and $\langle\gamma\gamma\gamma\rangle$ bispectra in setups in which only inflaton and graviton are present~\cite{Pajer:2020wxk,Cabass:2021fnw,Cabass:2022jda,Bonifacio:2022vwa}.
The scenario of the cosmological collider additionally contains various massive spinning particles, and thus the resulting tensor bispectra become significantly more complicated.
In previous studies, the couplings of massive spinning fields to gravitons have been analyzed in the effective field theory (EFT) of inflation \cite{Lee:2016vti}, and explicit results for tensor bispectra have been obtained in a number of cases \cite{Agrawal:2017awz,Baumann:2017jvh,Biagetti:2017viz,Dimastrogiovanni:2018gkl,Anninos:2019nib,Tong:2022cdz,Bhattacharya:2026spa}. For observational purposes \cite{Meerburg:2016ecv,Shiraishi:2019yux,Philcox:2024wqx}, however, we would like to have analytic control over the full momentum dependence of these correlators. In particular, when the particles propagate at different speeds, the most prominent features can appear away from the squeezed limit and new PNG shapes are expected to arise.

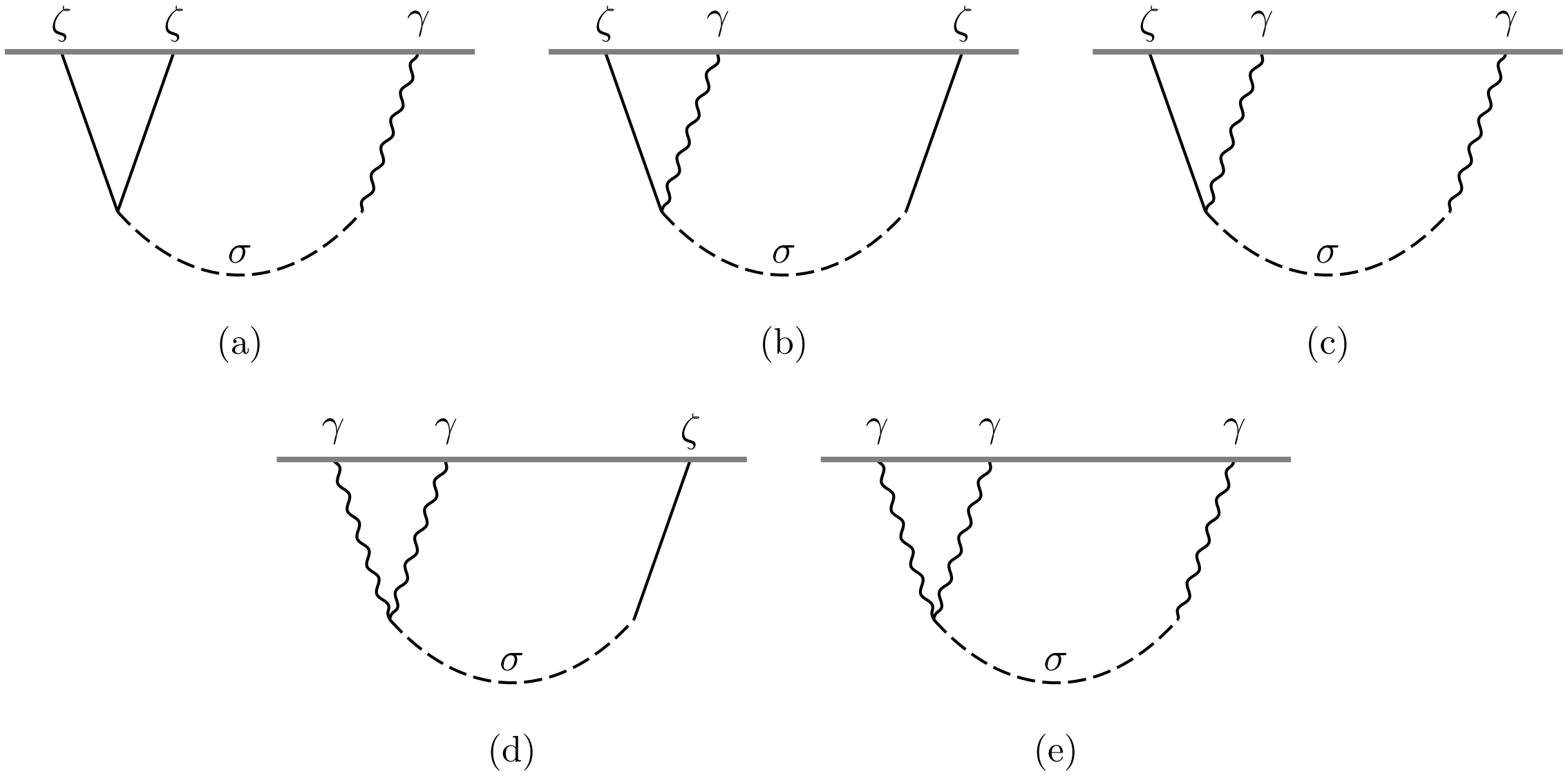
\begin{figure}[ht]
    \centering
    \begin{subfigure}[b]{0.3\textwidth}
        \centering
        \begin{tikzpicture}[scale=0.9]
            \node  at (1.9,0.3){$\gamma$};
            \node  at (-0.7,0.3){$\zeta$};
            \node  at (-1.9,0.3){$\zeta$};
            \node(int) at (0,-2.15){$\sigma$};
            \draw[decorate,decoration={snake,amplitude=1pt,segment length=8pt},black,thick] (1.3,-1.7) -- (1.9,0);
            \draw[thick] (-1.9,0) -- (-1.3,-1.7);
            \draw[thick] (-0.7,0) -- (-1.3,-1.7);
            \draw[thick, dash pattern=on 5pt off 2pt]  (-1.3,-1.7) .. controls (-0.5,-2.6) and (0.50,-2.6) .. (1.3,-1.7);
            \draw[line width=1.5pt,gray] (-2.5,0) -- (2.5,0);
        \end{tikzpicture}
        \caption{}\label{fig:zzg}
    \end{subfigure}
    \hspace{0.1cm}
    \begin{subfigure}[b]{0.3\textwidth}
        \centering
        \begin{tikzpicture}[scale=0.9]
            \node  at (1.9,0.3){$\zeta$};
            \node  at (-0.7,0.3){$\gamma$};
            \node  at (-1.9,0.3){$\zeta$};
            \node(int) at (0,-2.15){$\sigma$};
            \draw[thick] (1.3,-1.7) -- (1.9,0);
            \draw[thick] (-1.9,0) -- (-1.3,-1.7);
            \draw[decorate,decoration={snake,amplitude=1pt,segment length=8pt},black,thick] (-0.7,0) -- (-1.3,-1.7);
            \draw[thick, dash pattern=on 5pt off 2pt]  (-1.3,-1.7) .. controls (-0.5,-2.6) and (0.50,-2.6) .. (1.3,-1.7);
            \draw[line width=1.5pt,gray] (-2.5,0) -- (2.5,0);
        \end{tikzpicture}
        \caption{}\label{fig:zzg*}
    \end{subfigure}
    \hspace{0.1cm}
    \begin{subfigure}[b]{0.3\textwidth}
        \centering
        \begin{tikzpicture}[scale=0.9]
            \node  at (1.9,0.3){$\gamma$};
            \node  at (-0.7,0.3){$\gamma$};
            \node  at (-1.9,0.3){$\zeta$};
            \node(int) at (0,-2.15){$\sigma$};
            \draw[decorate,decoration={snake,amplitude=1pt,segment length=8pt},black,thick] (1.3,-1.7) -- (1.9,0);
            \draw[thick] (-1.9,0) -- (-1.3,-1.7);
            \draw[decorate,decoration={snake,amplitude=1pt,segment length=8pt},black,thick] (-0.7,0) -- (-1.3,-1.7);
            \draw[thick, dash pattern=on 5pt off 2pt]  (-1.3,-1.7) .. controls (-0.5,-2.6) and (0.50,-2.6) .. (1.3,-1.7);

            \draw[line width=1.5pt,gray] (-2.5,0) -- (2.5,0);
        \end{tikzpicture}
        \caption{}\label{fig:zgg}
    \end{subfigure}

    \begin{subfigure}[b]{0.3\textwidth}
        \centering
        \vspace{0.7em}
        \begin{tikzpicture}[scale=0.9]
            \node  at (1.9,0.3){$\zeta$};
            \node  at (-0.7,0.3){$\gamma$};
            \node  at (-1.9,0.3){$\gamma$};
            \node(int) at (0,-2.15){$\sigma$};
            \draw[thick] (1.3,-1.7) -- (1.9,0);
            \draw[decorate,decoration={snake,amplitude=1pt,segment length=8pt},black,thick] (-1.9,0) -- (-1.3,-1.7);
            \draw[decorate,decoration={snake,amplitude=1pt,segment length=8pt},black,thick] (-0.7,0) -- (-1.3,-1.7);
            \draw[thick, dash pattern=on 5pt off 2pt]  (-1.3,-1.7) .. controls (-0.5,-2.6) and (0.50,-2.6) .. (1.3,-1.7);
            \draw[line width=1.5pt,gray] (-2.5,0) -- (2.5,0);
        \end{tikzpicture}
        \caption{}\label{fig:zgg*}
    \end{subfigure}
    \hspace{0.1cm}
    \begin{subfigure}[b]{0.3\textwidth}
        \centering
        \begin{tikzpicture}[scale=0.9]
            \node  at (1.9,0.3){$\gamma$};
            \node  at (-0.7,0.3){$\gamma$};
            \node  at (-1.9,0.3){$\gamma$};
            \node(int) at (0,-2.15){$\sigma$};
            \draw[decorate,decoration={snake,amplitude=1pt,segment length=8pt},black,thick] (1.3,-1.7) -- (1.9,0);
            \draw[decorate,decoration={snake,amplitude=1pt,segment length=8pt},black,thick] (-1.9,0) -- (-1.3,-1.7);
            \draw[decorate,decoration={snake,amplitude=1pt,segment length=8pt},black,thick] (-0.7,0) -- (-1.3,-1.7);
            \draw[thick, dash pattern=on 5pt off 2pt]  (-1.3,-1.7) .. controls (-0.5,-2.6) and (0.50,-2.6) .. (1.3,-1.7);
            \draw[line width=1.5pt,gray] (-2.5,0) -- (2.5,0);
        \end{tikzpicture}
        \caption{}\label{fig:ggg}
    \end{subfigure}

    \caption{Five diagrams for the scalar-tensor bispectra arising from exchange of a massive spinning field $\sigma$ considered in our work. \ref{fig:zzg} and \ref{fig:zzg*} correspond to $\langle\zeta\zeta\gamma\rangle$, \ref{fig:zgg} and \ref{fig:zgg*} correspond to $\langle\zeta\gamma\gamma\rangle$, and \ref{fig:ggg} corresponds to $\langle\gamma\gamma\gamma\rangle$. Among them, \ref{fig:zzg}, \ref{fig:zgg}, and \ref{fig:ggg} represent helicity-2 exchange, while \ref{fig:zzg*} and \ref{fig:zgg*} represent helicity-0 exchange.}
    \label{fig:diagrams}
\end{figure}

In this paper, we extend the boostless bootstrap to the exchange of helicity-2 modes of massive spinning particles. Specifically, we compute the three primordial bispectra involving gravitons,
\be
  \langle\zeta\zeta\gamma\rangle\,,\qquad
  \langle\zeta\gamma\gamma\rangle\,,\qquad
  \langle\gamma\gamma\gamma\rangle\,.
\ee
We consider parity-even interactions and focus on the five tree-level diagrams in Figure~\ref{fig:diagrams}, in which a massive field $\sigma$ mixes linearly with one of the external fields and couples to the other two through a cubic interaction. The two mixed bispectra receive contributions from both helicity-0 and helicity-2 exchange, while only helicity-2 exchange contributes to the three-graviton bispectrum.
In this work, for simplicity we take the weak coupling assumption, which means that the leading contributions to the bispectra come from these single-exchange processes. We notice that there has been extensive research effort recently extending the computation of the scalar bispectrum to double- and triple-exchange diagrams \cite{Aoki:2024uyi,Chen:2026khu,Aoki:2026nqr}, including cases with strong mixing \cite{Huenupi:2026abj,Huenupi:2026aqc,Wang:2026lff,Pinol:2026xnl,Huenupi:2026jcv,Belrhali:2026uxn}, exotic states \cite{Pimentel:2025rds,Jiang:2025mlm,Anous:2026xer}, and also various loop diagrams \cite{Qin:2024gtr,Cespedes:2025ple,Pimentel:2026kqc,Qin:2026yuo,McCune:2026mem}. One may also apply these new analytic tools to investigate tensor non-Gaussianities beyond single exchange.

Our starting point is the mixed propagator between a massive spinning field and either an inflaton or a graviton. In general, the two vertices involve different components of the massive field.
The mixing projects these components onto one helicity, so that their mode functions are related by differential operators. We use these relations to express both mixed propagators in terms of scalar ones. As a result, all five diagrams in Figure~\ref{fig:diagrams} can be obtained from a common family of scalar seed functions by acting with weight-shifting and spin-raising operators.
The scalar seeds themselves have a simple physical interpretation. They are three-point functions of two conformally coupled scalars and a massless scalar which mixes linearly with a massive scalar. Compared with the construction in \cite{Pimentel:2022fsc}, one important generalization is that we now allow all four fields (inflaton, graviton and two helicity components of the massive spinning field) to propagate at different speeds. We find that the seeds still satisfy an ordinary differential equation in a single momentum variable.
This allows us to compute the bispectra for arbitrary momentum configurations and examine their singularity structure.

\subsection{Summary of results}

The main phenomenologically relevant results of our bootstrap analysis are summarized below. Details are presented in Section \ref{Phenomenology} and Appendix \ref{app:Bispectra}.

\begin{itemize}
    \item $\langle\zeta\zeta\gamma\rangle$.
There are two squeezed limits of this bispectrum. When the graviton is soft, the exchange of a helicity-2 mode (Figure \ref{fig:zzg}) gives rise to a characteristic angular dependence. The Legendre polynomial $P_s(\cos\theta)$ of the scalar bispectrum is replaced by the associated Legendre polynomial $P_s^2(\cos\theta)$. If the exchanged particle has odd spin, summing over the permutations suppresses the oscillatory signal in the squeezed limit. When a scalar is soft and a helicity-0 mode is exchanged (Figure \ref{fig:zzg*}), there is no such suppression of the squeezed-limit collider signals from permutations. The same spinning particle can therefore generate a leading oscillatory signal in one squeezed limit and a suppressed signal in the other.

\item $\langle\zeta\gamma\gamma\rangle$ and $\langle\gamma\gamma\gamma\rangle$. In bispectra involving more than one graviton, we can further distinguish the signals by varying the relative helicities of the external gravitons. Explicit results of the shape functions are demonstrated for the exchanges of spin-2 and spin-4 massive states. In particular, the non-analytic scalings in the squeezed limit depend on the helicity assignments in both $\langle\zeta\gamma\gamma\rangle$ and $\langle\gamma\gamma\gamma\rangle$. In certain helicity configurations, once we add up all the permutations, the analytic scaling can be more dominant, and thus the oscillatory collider signals are no longer visible in the final bispectra.
Meanwhile, we observe richer structures in the angular-dependent profiles of their shape functions.

\item  {\it Effects of sound speeds}. Three field fluctuations are included in our analysis, which in general have their own sound speed parameters: inflaton $c_s$, graviton $c_t=1$ and massive particle $c_\sigma$. As a result, the interplay of these sound speed ratios generates rich structures in the shapes of the three bispectra. Both of the two sound-speed-related shapes in the scalar bispectra, the equilateral collider \cite{Pimentel:2022fsc} and low-speed collider \cite{Jazayeri:2022kjy,Jazayeri:2023xcj}, are identified in the tensor non-Gaussianities here. The low-speed collider is observed in the helicity-2 exchange of the $\langle\zeta\zeta\gamma\rangle$, when $c_s/c_\sigma\ll H/m$. The resonance peak occurs near the configuration for which the short inflaton modes cross their sound horizon just as the long graviton mode becomes non-relativistic.
The equilateral collider arises in all three bispectra of spinning exchanges, as long as the massive particle sound speed is much smaller than the inflaton and/or graviton ones.

\item {\it Size of signals}. In the EFT of inflation framework, a single operator can couple the massive particle to both the inflaton and the graviton. Perturbativity of the interactions involving the inflaton can therefore constrain even the size of the three-graviton bispectrum. We take these relations into account in estimating the sizes of the three bispectra subject to perturbativity and radiative stability. On the one hand, we find that the collider signals in $\langle\zeta\zeta\gamma\rangle$ and the soft graviton limit of $\langle\zeta\gamma\gamma\rangle$ are potentially observable with upcoming experiments, in particular if the inflaton sound speed is small. On the other hand, $\langle\gamma\gamma\gamma\rangle$ and the soft inflaton limit of $\langle\zeta\gamma\gamma\rangle$ remain more suppressed.

\end{itemize}

\subsection{Outline and conventions}

We first review the free theory and introduce our notations in Section~\ref{sec:freeactions}. Then, we construct the interactions of the massive particles with the inflaton and the graviton in Section~\ref{sec:couplings}, using the EFT of inflation framework.
We further constrain the size of their couplings.
The bootstrap analysis is carried out based on these preparations.
In Section~\ref{sec:mixedprops}, we derive the mixed propagators from the quadratic interactions of the massive fields with both the inflaton and graviton. We consider the general case where all the three fields have their own sound speeds.
Next, in Section \ref{sec:generalizedseeds}, we introduce the most general version of the three-point scalar seed function and derive its boundary differential equation. We compute its full analytic solutions with various sound speed parameters and examine its singularity structure. In Section~\ref{sec:bispectra} we use these results to bootstrap the tensor non-Gaussianities by deriving the corresponding weight-shifting and spin-raising operators. In Section~\ref{Phenomenology}, we look into the phenomenology of the three resulting tensor bispectra with a focus on the new shapes and the sizes of the signals. We conclude in Section~\ref{sec:concl} with an outlook for future research. The appendices contain technical details of the derivations and explicit expressions for the bispectra.

\paragraph{Conventions}

Here the metric signature is mostly plus, $c=\hbar=1$, and $M_{\rm pl} = (8\pi G)^{-1/2}$ is the reduced Planck mass. A dot and a prime denote derivatives with respect to physical time $t$ and conformal time $\eta$ respectively, and the background metric in conformal coordinates is
\beq \label{eq:metric}
	ds^2= a(\eta)^2 \left( -\rd\eta^2 + \delta_{ij}\, \rd x^i\rd x^j \right) \, , \quad{\rm with}\quad a(\eta) = -\frac{1}{H\eta} \, .
\eeq
Our convention for the three-dimensional Fourier transform is
\beq
    f(\mathbf{x}) = \int \frac{\rd^3 k}{(2\pi)^3} \, f(\bk) \, e^{i\bk\cdot\mathbf{x}} \, .
\eeq
When writing $n$-point correlation functions in momentum space, we strip off the momentum-conserving delta function. We indicate that with a prime,
\begin{equation}
    \langle O_{{\bf k}_1} \cdots O_{{\bf k}_n} \rangle \equiv (2\pi)^3 \delta^{(3)} \left( {\bf k}_1 + \ldots + {\bf k}_n \right) \langle O_{{\bf k}_1} \cdots O_{{\bf k}_n} \rangle ' \, .
\end{equation}

\section{Preliminaries} \label{sec:freeactions}

In this section, we shall review the free theory for the fields of interest in the Poincare patch of de Sitter spacetime, including the inflaton fluctuations, the graviton, and massive particles of general spin. We define the bulk-to-boundary and bulk-to-bulk propagators for these fields, and introduce the notation.
Expert readers may skip this part.

\subsection{Inflaton and graviton}
\label{ssec:inflaton}

\paragraph{Inflaton}
We use the framework of the EFT of inflation to describe the action of cosmological perturbations~\cite{Cheung:2007st}. The inflaton field fluctuations correspond to the Goldstone boson $\pi$ of the time translation symmetry breaking, and its action is given by
\begin{equation} \label{eq:actionpi}
	S_{\pi} = \int \rd^4 x \sqrt{-g} \left[ - \frac{\Mpl^2\dot{H}}{c_s^2} \dot{\pi}^2 + \Mpl^2\dot{H}  \frac{(\ptl_i\pi)^2}{a^2} + \ldots \right]  \, ,
\end{equation}
where the ellipses denote higher derivative terms and self-interactions of $\pi$. The sound speed $c_s$ determines, among other quantities, the strong-coupling scale of the single-field sector of the EFT, $\Lambda_{\star}\sim c_sf_{\pi}$~\cite{Baumann:2011su}---requiring the EFT to be under control at horizon crossing, $\Lambda_{\star}>H$, implies a theoretical lower bound $c_s\gtrsim 0.01$.\footnote{In our collider setup this bound cannot be considered strict, since the presence of fields with mass near $H$ can modify the strong coupling scale. It will nevertheless be sufficient to obtain order-of-magnitude estimates of the signal sizes in Section~\ref{Phenomenology}.} The Goldstone boson can be canonically normalized by rescaling it to $\pi_c = f_{\pi}^2 \, \pi/c_s^{3/2}$, with $f_{\pi}^4\equiv 2\Mpl^2 |\dot{H}| c_s$ the symmetry-breaking scale, after which we get the quadratic action
\beq
	S_{\pi}^{(2)} = \int \rd^4 x \sqrt{-g} \left( \frac{1}{2} \, \dot{\pi}_c^2 - \frac{c_s^2}{2}\frac{(\ptl_i\pi_c)^2}{a^2} \right) \, ,
\eeq
and the corresponding equation of motion is
\beq \label{eq:eompi}
	\ddot{\pi}_c+3H\dot{\pi}_c-\frac{c_s^2}{a^2}\ptl^2\pi_c = 0 \qquad\Rightarrow\qquad \pi_c''-\frac{2}{\eta} \pi_c' + c_s^2k^2\pi_c = 0 \, ,
\eeq
where $k^i$ is the Fourier conjugate of $x^i$.

We promote both the field and its conjugate momentum $\Pi_c= \dot{\pi}_c$ to quantum operators and impose the canonical commutator
\beq \label{eq:commpi}
	[ \hat{\pi}_c (\mathbf{x},t),\hat{\Pi}_c (\mathbf{x}',t) ] = i \, \frac{\delta^{(3)} (\mathbf{x}-\mathbf{x}')}{\sqrt{-g}}  \, .
\eeq
The field is then expanded in terms of creation and annihilation operators. In Fourier space this gives
\beq
	\hat{\pi}_{c,\mathbf{k}}(t) \equiv \pi_c (c_sk,t) \, \hat{a}_{\mathbf{k}} + \pi^*_c (c_sk,t) \, \hat{a}^{\dagger}_{-\mathbf{k}} \, .
\eeq
Equation~\eqref{eq:commpi} is solved by the above expansion if the operators satisfy the canonical commutation relations
\beq
	[\hat{a}_{\mathbf{k}},\hat{a}_{\mathbf{k}'}] = 0 = [\hat{a}^{\dagger}_{\mathbf{k}},\hat{a}^{\dagger}_{\mathbf{k}'}] \, , \qquad [\hat{a}_{\mathbf{k}},\hat{a}^{\dagger}_{\mathbf{k}'}] = (2\pi)^3 \, \delta^{(3)} (\mathbf{k}-\mathbf{k}') \, ,
\eeq
and the mode functions obey
\beq \label{eq:normpi}
	i \, \big( \pi_c^* \pi'_c - (\pi_c^*)' \pi_c \big) = H^2\eta^2 \, .
\eeq
This is the first boundary condition. The general solution to \eqref{eq:eompi} is
\beq \label{eq:grsolpi}
	\pi_c (c_sk,\eta) = A(c_sk) (1-ic_sk\eta ) e^{ic_sk\eta} + B(c_sk) (1+ic_sk\eta ) e^{-ic_sk\eta} \, .
\eeq
To fix the solution we need another boundary condition, which will be given by choosing the vacuum state $|0\rangle$ of our fluctuations, defined by $\hat{a}_{\mathbf{k}} |0\rangle = 0$, to be the Bunch-Davies vacuum. This implies $A(c_sk)=0$. Then, condition~\eqref{eq:normpi} fixes $B(c_sk)$ and the mode function is, up to an unimportant phase,
\beq
	\pi_c (c_sk,\eta) = \frac{H}{\sqrt{2c_s^3k^3}} (1+ic_sk\eta ) e^{-ic_sk\eta} \, .
\eeq
The bulk-to-boundary propagator for the inflaton is then
\beq \label{eq:inflprop}
    K^{\f}_{\pm} (c_sk,\eta) = \frac{H^2}{2c_s^3k^3} (1\mp ic_sk\eta) e^{\pm ic_sk\eta} \, .
\eeq

The computation of the power spectrum is now straightforward. We have
\beq
	\langle \hat{\pi}_{c,\mathbf{k}} \hat{\pi}_{c,\mathbf{k}'} \rangle' (\eta=0) = \left| \pi_c (c_sk,0)  \right|^2 = \frac{H^2}{2c_s^3k^3} \, .
\eeq
The comoving curvature perturbation $\zeta$ is related to $\pi$ by a time diffeomorphism which at linear order implies
\begin{equation} \label{eq:pi_zeta_trans}
    \zeta=-H\pi=-Hc_s^{3/2} \pi_c/f_{\pi}^2 \, .
\end{equation}
Hence
\beq \label{eq:zetaPS}
	P_{\zeta} (k) \equiv \langle \hat{\zeta}_{\mathbf{k}} \hat{\zeta}_{\mathbf{k}'} \rangle' (\eta=0) = \frac{2\pi^2}{k^3} \Delta_{\zeta}^2 \qquad\text{with}\quad \Delta_{\zeta}^2 = \frac{1}{4\pi^2} \left(\frac{H}{f_{\pi}} \right)^4 \, .
\eeq
The amplitude of the power spectrum has been measured to be $\Delta_{\zeta}^2 \simeq 2\times 10^{-9}$~\cite{Planck:2018vyg}, which gives $f_{\pi}\simeq 60H$.

Here and in Section~\ref{sec:couplings} we follow the conventional EFT notation and use $\pi_c$ to denote the (canonically-normalized) Goldstone boson of broken time translations. In Sections~\ref{sec:mixedprops} to~\ref{sec:bispectra} we instead use $\phi$, following the bootstrap literature notation. Finally, in Section~\ref{Phenomenology} we transform to correlators of the comoving curvature perturbation $\zeta$ using~\eqref{eq:pi_zeta_trans}.

\paragraph{Conformally coupled scalar}
In the bootstrap analysis, it is useful to introduce the conformally coupled scalar $\varphi$ with $m^2=2H^2$ as external legs.
Its mode function and bulk-to-boundary propagator in de Sitter are given by
\beq
	\varphi_{\mathbf{k}} (\eta) = i \frac{H\eta}{\sqrt{2k}} e^{-ik\eta} \qquad\text{and}\qquad K^{\varphi}_{\pm} (k,\eta) = \frac{H^2\eta_0\eta}{2k} e^{\pm ik(\eta-\eta_0)} \, .
\eeq

\paragraph{Graviton} We will work with the metric perturbation $\gamma_{ij}$, given by $g_{ij} = a^2\left(e^\gamma\right)_{ij}\simeq a^2 (\delta_{ij}+\gamma_{ij})$, which is transverse and traceless: $\gamma_{ii}=0=\ptl_i\gamma^{ij}$. Its action in the EFT of Inflation is
\beq
	S_{\gamma} = \int \rd^4 x \sqrt{-g} \, \frac{\Mpl^2}{8 \, c_t^2} \left[ \dot{\gamma}_{ij}^2 - c_t^2 \frac{(\ptl_l\gamma_{ij})^2}{a^2} + \ldots \right] \, ,
\eeq
where the ellipsis denotes higher-derivative corrections and self-interaction terms. The tensor sound speed $c_t$ can be set to unity by a disformal transformation~\cite{Creminelli:2014wna}, so we work with $c_t = 1$ from now on. The equation of motion for $\gamma_{ij}$ is
\beq \label{eq:eomgr}
	\ddot{\gamma}_{ij} + 3H\dot{\gamma}_{ij} -\frac{1}{a^2} \ptl^2\gamma_{ij} = 0 \qquad\Rightarrow\qquad \gamma_{ij}''-\frac{2}{\eta} \gamma_{ij}' + k^2\gamma_{ij} = 0 \, .
\eeq

The quantized graviton field is expanded in terms of creation and annihilation operators. In Fourier space we have\footnote{We do not consider parity-violating effects so the mode function $\gamma(k,t)$ is the same for both helicities $\lambda =\pm 2$.}
\beq
	\hat{\gamma}_{ij,\mathbf{k}} (t) \equiv \sum_{\lambda=\pm 2} \left[ \e_{ij}^{\lambda} (\hat{\mathbf{k}}) \, \gamma (k,t) \, \hat{b}_{\mathbf{k},\lambda} + \big(\e_{ij}^{\lambda} (-\hat{\mathbf{k}}) \big)^* \, \gamma^* (k,t) \, \hat{b}^{\dagger}_{-\mathbf{k},\lambda} \right] \, ,
\eeq
where $\e^{\lambda}_{ij} (\hat{\mathbf{k}})$ are helicity polarization tensors that satisfy the properties~\eqref{eq:pol_tensor_properties}, and the canonical commutation relations impose
\beq
	[\hat{b}_{\mathbf{k},\lambda},\hat{b}_{\mathbf{k}',\lambda'}] = 0 = [ \hat{b}^{\dagger}_{\mathbf{k},\lambda},\hat{b}^{\dagger}_{\mathbf{k}',\lambda'}] \, , \qquad [\hat{b}_{\mathbf{k},\lambda},\hat{b}^{\dagger}_{\mathbf{k}',\lambda'}] = (2\pi)^3 \, \delta^{(3)} (\mathbf{k}-\mathbf{k}') \, \delta_{\lambda\lambda'} \, .
\eeq
The conjugate momentum to $\gamma_{ij}$ is $P_{ij} = (\Mpl^2/4) \, \dot{\gamma}_{ij}$, so the canonical commutator
\beq
	[ \hat{\gamma}_{ij} (\mathbf{x},t),\hat{P}_{ij} (\mathbf{x}',t) ] = i \, \frac{\delta^{(3)} (\mathbf{x}-\mathbf{x}')}{\sqrt{-g}}  \, ,
\eeq
requires
\beq \label{eq:normgr}
	i \, \Mpl^2 \big( \gamma^* \gamma' - (\gamma^*)' \gamma \big) = H^2\eta^2 \, .
\eeq
We see that the mode function $\gamma (k,\eta)$ satisfies the same equation of motion \eqref{eq:eomgr} and normalization condition \eqref{eq:normgr} as the Goldstone mode function $\pi_c (k,\eta)$, up to the different sound speed and a factor of $\Mpl^2$ in the normalization condition. As a consequence, the solution is simply
\beq \label{eq:gmodefct}
	\gamma (k,\eta) = \frac{\pi_c(k,\eta)}{\Mpl} = \frac{H}{\Mpl \sqrt{2k^3}} (1+ik\eta ) e^{-ik\eta} \, .
\eeq
The graviton bulk-to-boundary propagator is then
\begin{equation} \label{eq:GravKprop}
    K^\gamma_{i_1i_2j_1j_2;\pm}(\mathbf{k},\eta) = \frac{1}{\Mpl^2} \left( \sum_{\lambda} \epsilon_{i_1i_2}^{\lambda} (\hat{\mathbf{k}}) \left(\epsilon_{j_1j_2}^{\lambda} (\hat{\mathbf{k}}) \right)^* \right) K^{\f}_{\pm} (k,\eta) \, ,
\end{equation}
and the power spectrum is
\beq \label{eq:gammaPS}
	P_{\gamma} (k) \equiv \langle \hat{\gamma}_{ij,\mathbf{k}} \hat{\gamma}_{ij,\mathbf{k}'} \rangle' (\eta=0) = 8 \left| \gamma (k,0) \right|^2 = \frac{2\pi^2}{k^3} \Delta_{\gamma}^2 \qquad\text{with}\quad \Delta_{\gamma}^2 = \frac{2}{\pi^2} \left(\frac{H}{\Mpl} \right)^2 \, .
\eeq
The non-detection of primordial gravitational waves bounds the tensor-to-scalar ratio $r\equiv \Delta_{\gamma}^2/\Delta_{\zeta}^2$ to be $r\lesssim 0.03$~\cite{Tristram:2021tvh}.

\subsection{Particles during inflation} \label{sec:spectators}
\subsubsection{Massive scalar}
\label{ssec:scalaraction}

A free massive scalar field $\sigma$ in de Sitter with nontrivial sound speed $c_{\sigma}$ is described by the action
\beq \label{eq:action_mass_sc}
	S = \int \rd^4x \sqrt{-g} \left[ \frac{1}{2a^2} (\partial_{\eta} \sigma)^2 - \frac{c_{\sigma}^2}{2a^2} (\partial_i \sigma)^2 - \frac{m^2}{2} \sigma^2 \right] \, .
\eeq
The equation of motion is
\beq
	\left( \mathcal{O}_{\eta}^{(0)} + \frac{m^2}{H^2} \right) \sigma (k,\eta) = 0 \qquad \text{with} \quad \mathcal{O}_{\eta}^{(0)} \equiv \eta^2\partial_{\eta}^2 - 2\eta\partial_{\eta} + c_{\s}^2k^2\eta^2 \, ,
\eeq
with solutions
\beq
	\sigma (k,\eta)  = A(k) (-\eta)^{3/2} H^{(2)}_{i\mu} (-c_{\s}k\eta) + B(k) (-\eta)^{3/2} H^{(1)}_{i\mu} (-c_{\s}k\eta) \, .
\eeq
Imposing the Bunch-Davies initial condition implies $A(k)=0$. We then use the normalization condition
\beq
	\sqrt{-g} \, \langle \sigma (k,t) , \sigma (k,t) \rangle = 1 \qquad\Rightarrow\qquad i \, \big( \sigma^* \sigma' - (\sigma^*)' \sigma \big) = H^2\eta^2 \, .
\eeq
This implies that the solution is, up to an unimportant phase that we choose to be the same as in~\cite{Pimentel:2022fsc},
\beq \label{eq:scalarmf}
	\sigma (c_{\s}k,\eta)  = -i \frac{H\sqrt{\pi}}{2} e^{i\pi/4-\pi\mu/2} (-\eta)^{3/2} H^{(1)}_{i\mu} (-c_{\s}k\eta) \, ,
\eeq
where we have made it explicit that the mode function depends on the product $c_{\s}k$, and where
\beq
	\mu \equiv \sqrt{\frac{m^2}{H^2}-\frac{9}{4}} \, , \qquad\qquad\qquad (s=0) \, .
\eeq

\subsubsection{Particles with spin} \label{ssec:spinningaction}

Now we review the free theory of a massive bosonic spinning field in de Sitter following Appendix A of~\cite{Lee:2016vti}. Here we collect the most important results and expressions, and refer the reader to that work for further details. Besides, we relate the spinning mode functions to scalar ones, which will be key to our bootstrap strategy.

The construction of~\cite{Lee:2016vti} assumes full de Sitter invariance. It would be desirable to work with a free theory of massive spinning fields that assumes only the symmetries approximately realized during inflation---that is, rotations and scale invariance---just like we do for scalars in Eq.~\eqref{eq:action_mass_sc}. However, such a general boostless theory has only been constructed for spin 1~\cite{Cheung:2026wrz} so here we will stick to the de Sitter-invariant setup.
We will nevertheless allow for a boost-breaking sound speed $c_{\s}\neq 1$, which we implement by taking $\partial_i\to c_{\s}\partial_i$ in the spatial derivatives of the action.\footnote{One motivation to include a nontrivial $c_{\s}$ is that the absence of superluminal propagation of the normal modes of the coupled $\pi-\sigma$ system implies a bound on the size of the couplings relative to the sound speeds. As shown in Eq.~(3.39) of~\cite{Lee:2016vti}, this requires $c_{\s}$ to be subluminal for the couplings to be nonzero.}

A massive field of spin $s$ is represented by a symmetric tensor $\sigma_{\mu_1\ldots\mu_s}$ subject to the constraints
\begin{equation}
    {\sigma^{\mu}}_{\mu\mu_3\ldots\mu_s}=0 \, , \qquad\text{and}\qquad \nabla^{\mu_1}\sigma_{\mu_1\ldots\mu_s} =0 \, .
\end{equation}
In practice, we will work with the components of $\sigma_{\mu_1\ldots\mu_s}$ projected onto the spatial slices. We use a hat on $\sigma$ to denote the traceless part in its $n$ spatial indices and write
\beq
\begin{aligned}
    \hat{\sigma}_{i_1\ldots i_n \eta\ldots \eta} (\eta,{\bf x})=\int\frac{\rd^3k}{(2\pi)^3} \sum_{\lambda = -n}^n & \left[ \s^{(|\lambda|)}_{n,s} (c_{\s}k,\eta) \, \epsilon^{\lambda}_{i_1\ldots i_n}({\bf \hat{k}}) \, \hat{b}^{}_{{\bf k}, \lambda} \right. \\
    & \qquad\quad \left. + \left( \s^{(|\lambda|)}_{n,s}(c_{\s}k,\eta) \right)^* \left( \epsilon^{\lambda}_{i_1\ldots i_n}(-{\bf \hat{k}}) \right)^* \hat{b}^{\dagger}_{-{\bf k}, \lambda} \right] e^{i{\bf k}\cdot{\bf x}} \, .
\end{aligned}
\eeq
The mode functions $\sigma^{(|\lambda|)}_{n,s}$ do not depend on the sign of $\lambda$, but the polarization tensors do. Notice that the helicity-$\lambda$ creation and annihilation operators are the same across the different components $\sigma_{i_1\ldots i_n \eta\ldots \eta}$ of the field. As shown in~\cite{Cheung:2025dmc}, this implies the existence of bulk-to-bulk propagators connecting the same-helicity modes of any two components of the field and containing the two corresponding mode functions. More concretely, the $\pm\mp$ propagators are
\begin{align}
    G_{i_1\ldots i_n j_1\ldots j_m ;-+} (c_{\s},{\bf k},\eta,\eta') & \equiv \int \rd^3x \, \langle \hat{\s}_{i_1\ldots i_n\eta\ldots \eta} (\eta,{\bf x}) \hat{\s}_{j_1\ldots j_m\eta\ldots \eta} (\eta',{\bf 0}) \rangle \label{eq:general_btb_prop-+} \\
    & = \sum_{\lambda} \s^{(\lambda)}_{n,s} (c_{\s}k,\eta) \left( \s^{(\lambda)}_{m,s}(c_{\s}k,\eta') \right)^* \epsilon^{\lambda}_{i_1\ldots i_n}({\bf \hat{k}}) \left( \epsilon^{\lambda}_{j_1\ldots j_m}({\bf \hat{k}}) \right)^* \, , \nonumber \\
    G_{i_1\ldots i_n j_1\ldots j_m ;+-} (c_{\s},{\bf k},\eta,\eta') & \equiv \int \rd^3x \, \langle \hat{\s}_{j_1\ldots j_m\eta\ldots \eta} (\eta',{\bf 0}) \hat{\s}_{i_1\ldots i_n\eta\ldots \eta} (\eta,{\bf x}) \rangle \label{eq:general_btb_prop+-} \\
    & = \sum_{\lambda} \left( \s^{(\lambda)}_{n,s}(c_{\s}k,\eta) \right)^* \s^{(\lambda)}_{m,s} (c_{\s}k,\eta') \left( \epsilon^{\lambda}_{i_1\ldots i_n}(-{\bf \hat{k}}) \right)^* \epsilon^{\lambda}_{j_1\ldots j_m}(-{\bf \hat{k}}) \, , \nonumber
\end{align}
where the helicity sums run over $\lambda=-{\rm min}\{n,m\},\ldots,{\rm min}\{n,m\}$. The $\pm\pm$ propagators are
\begin{align}
    G_{i_1\ldots i_n j_1\ldots j_m ;++} (c_{\s},{\bf k},\eta,\eta') = & \,\, G_{i_1\ldots i_n j_1\ldots j_m ;-+} (c_{\s},{\bf k},\eta,\eta') \, \theta (\eta-\eta') \nn \\
    & + G_{i_1\ldots i_n j_1\ldots j_m ;+-} (c_{\s},{\bf k},\eta,\eta') \, \theta (\eta'-\eta) + \ldots \delta (\eta-\eta') \, , \label{eq:general_btb_prop++} \\
    G_{i_1\ldots i_n j_1\ldots j_m ;--} (c_{\s},{\bf k},\eta,\eta') = & \,\, G_{i_1\ldots i_n j_1\ldots j_m ;+-} (c_{\s},{\bf k},\eta,\eta') \, \theta (\eta-\eta') \nn \\
    & + G_{i_1\ldots i_n j_1\ldots j_m ;-+} (c_{\s},{\bf k},\eta,\eta') \, \theta (\eta'-\eta) + \ldots \delta (\eta-\eta') \, , \label{eq:general_btb_prop--}
\end{align}
where the terms with delta functions will not be important for us, cf. Section~\ref{sec:mixedprops}.

In the following pages we study the polarization tensors and mode functions in more detail.

\paragraph{Polarization tensors}
We first specify the form of the polarization tensors $\e^{\lambda}_{i_1\ldots i_s} (\hat{\mathbf{k}})$. We start with the top-helicity tensors $\e^{\lambda}_{i_1\ldots i_{|\lambda|}} (\hat{\mathbf{k}})$, which we define by demanding them to satisfy the following properties:
\begin{equation} \label{eq:pol_tensor_properties}
\begin{aligned}
	\e^{\lambda}_{i_1\ldots i_{|\lambda|}} (\hat{\mathbf{k}}) & = \e^{\lambda}_{(i_1\ldots i_{|\lambda|})} (\hat{\mathbf{k}}) \, , \qquad\qquad & \text{(symmetry)} \\ \e^{\lambda}_{i_1i_1\ldots i_{|\lambda|}} (\hat{\mathbf{k}}) & = 0 \, , \qquad & \text{(tracelessness)} \\
	k^{i_1} \e^{\lambda}_{i_1\ldots i_{|\lambda|}} (\hat{\mathbf{k}}) & = 0 \, , \qquad & \text{(transversality)} \\
    \e^{\lambda}_{i_1\ldots i_{|\lambda|}} (-\hat{\mathbf{k}}) & = \e^{-\lambda}_{i_1\ldots i_{|\lambda|}} (\hat{\mathbf{k}}) \, , \qquad & \text{(helicity eigenstate)} \\
    \e^{\lambda}_{i_1\ldots i_{|\lambda|}} (\hat{\mathbf{k}}) & = \big( \e^{-\lambda}_{i_1\ldots i_{|\lambda|}} (\hat{\mathbf{k}}) \big)^* \, , \qquad & \text{(reality)} \\
    \e^{\lambda}_{i_1\ldots i_{|\lambda|}} (\hat{\mathbf{k}}) \big( \e^{\lambda}_{i_1\ldots i_{|\lambda|}} (\hat{\mathbf{k}}) \big)^* & = 2^{|\lambda|} \, . \qquad & \text{(normalization)}
\end{aligned}
\end{equation}
The general tensor $\e^{\lambda}_{i_1\ldots i_s} (\hat{\mathbf{k}})$ with $|\lambda|\leq s$ is then
\beq
	\e^{\lambda}_{i_1\ldots i_s} (\hat{\mathbf{k}}) = \frac{1}{(2|\lambda|-1)!!} \sum_{n=0}^{s-|\lambda|} B_n \, \e^{\lambda}_{(i_1\ldots i_{|\lambda|}} (\hat{\mathbf{k}}) \, \hat{k}_{i_{|\lambda|+1}} \cdots \hat{k}_{i_{|\lambda|+n}} \, \delta_{i_{|\lambda|+n+1}\ldots i_s)} \, ,
\eeq
where
\begin{equation}
    \delta_{i_1\cdots i_n} \equiv
			\begin{cases}
        			\delta_{i_1i_2} \cdots \delta_{i_{n-1}i_n} & n \text{ even} \\
        			0 & n \text{ odd}
    			\end{cases} \, ,
\end{equation}
and $B_n$ are the coefficients of the $|\lambda|$-th derivative of the Legendre polynomial $P_s(x)$,\footnote{This allows us to write the contraction of $\e^{\lambda}_{i_1\ldots i_s} (\hat{\mathbf{k}})$ with an arbitrary vector $\hat{\mathbf{q}}\neq \hat{\mathbf{k}}$ as
\begin{equation} \label{eq:eps_contr_q}
    \hat{q}^{i_1} \cdots \hat{q}^{i_s} \, \e^{\lambda}_{i_1\ldots i_s} (\hat{\mathbf{k}}) = \frac{1}{(2|\lambda|-1)!!} \, {\cal E}^{\lambda} \big( \hat{\mathbf{q}} \cdot \hat{\mathbf{k}} \big) \, \hat{P}_s^{|\lambda|} \big( \hat{\mathbf{q}} \cdot \hat{\mathbf{k}} \big) \, ,
\end{equation}
where $\hat{P}_s^{|\lambda|}(x)\equiv (1-x^2)^{-|\lambda|/2}P^{|\lambda|}_s(x)$ with $P^{|\lambda|}_s$ the associated Legendre polynomial and
\begin{equation} \label{eq:def_bigEps}
    {\cal E}^{\lambda} \big( \hat{\mathbf{q}} \cdot \hat{\mathbf{k}} \big) \equiv \hat{q}^{i_1} \cdots \hat{q}^{i_{|\lambda|}} \, \e^{\lambda}_{i_1\ldots i_{|\lambda|}} (\hat{\mathbf{k}}) \, .
\end{equation}
}
\begin{equation}
    \frac{d^{|\lambda|}}{dx^{|\lambda|}} P_s(x) = \sum_{n=0}^{s-|\lambda|} B_n \, x^n \, , \qquad\quad B_n \equiv \frac{2^s}{n!(s-n-|\lambda|)!} \frac{\G \left[ \frac{1}{2}(n+|\lambda|+1+s) \right]}{\G \left[ \frac{1}{2}(n+|\lambda|+1-s) \right]} \, .
\end{equation}
This tensor is also symmetric, traceless, and transverse:
\begin{equation}
	\begin{gathered}
		\e^{\lambda}_{i_1\ldots i_s} (\hat{\mathbf{k}}) = \e^{\lambda}_{(i_1\ldots i_s)} (\hat{\mathbf{k}}) \, , \quad\qquad \e^{\lambda}_{i_1i_1\ldots i_s} (\hat{\mathbf{k}}) = 0 \, , \\[5pt]
		k^{i_1} \cdots k^{i_n} \, \e^{\lambda}_{i_1\ldots i_s} (\hat{\mathbf{k}}) = 0 \quad\text{when } n>s-|\lambda| \, .
	\end{gathered}
\end{equation}
The self-contraction of the polarization tensor is
\beq
	\e^{\lambda}_{i_1\ldots i_s} (\e^{\lambda}_{i_1\ldots i_s})^* = \frac{(2s-1)!! (s+|\lambda|)!}{2^{|\lambda|} \left[ (2|\lambda|-1)!! \right]^2 s! (s-|\lambda|)!} \, \e^{\lambda}_{i_1\ldots i_{|\lambda|}} (\e^{\lambda}_{i_1\ldots i_{|\lambda|}})^* = \frac{(2s-1)!! (s+|\lambda|)!}{\left[ (2|\lambda|-1)!! \right]^2 s! (s-|\lambda|)!} \, .
\eeq

\paragraph{Mode functions}

We now focus on the mode functions $\sigma^{(|\lambda|)}_{n,s}$ and describe how they can be conveniently related to the scalar mode function~\eqref{eq:scalarmf}. Due to the structure of the interactions, we will be interested in the cases with $n=|\lambda|$ and $n=s$, which we analyze in turn.

The mode function $\sigma^{(|\lambda|)}_{|\lambda|,s}$ is the simplest; it is given by
\beq \label{eq:eomsimpler}
	\sigma^{(|\lambda|)}_{|\lambda|,s} = -i N_{s,|\lambda|} \, \frac{H(c_{\s}k)^{-3/2}\sqrt{\pi}}{2} \left( \frac{c_{\s}k}{H} \right)^s e^{i\pi/4-\pi\mu/2} (-c_{\s}k\eta)^{3/2-|\lambda|} H^{(1)}_{i\mu} (-c_{\s}k\eta) \, ,
\eeq
where\footnote{To obtain this normalization, we evaluate the inner product in Eqs.~(A.74)--(A.75) of Ref.~\cite{Lee:2016vti} at late times, which fixes the normalization of $\sigma^{(|\lambda|)}_{s,s}$. Then, the recursion relation~\eqref{eq:recursivesigmas} relates it to $\sigma^{(|\lambda|)}_{|\lambda|,s}$ and allows us to fix $N_{s,|\lambda|}$. The normalization differs with respect to~\cite{Lee:2016vti} for the reasons explained in Footnote~\ref{ft:rec_rel}.}
\beq\label{eq:Nslambda}
	N_{s,|\lambda|} \equiv i \left( \frac{(s+|\lambda|)! (s-|\lambda|)!}{2^{2|\lambda|} s! (2s-1)!!} \frac{\Gamma (\frac{1}{2}+|\lambda|+i\mu) \Gamma (\frac{1}{2}+|\lambda|-i\mu)}{\Gamma (\frac{1}{2}+s+i\mu) \Gamma (\frac{1}{2}+s-i\mu)} \right)^{1/2} \, ,
\eeq
and satisfies
\beq \label{eq:spinningEOM}
	\left[ \mathcal{O}_{\eta}^{(\lambda)} + \frac{m^2}{H^2} - (s+|\lambda|-2)(s-|\lambda|+1) \right] \sigma^{(|\lambda|)}_{|\lambda|,s} = 0 \, ,
\eeq
with
\beq
	\mathcal{O}_{\eta}^{(\lambda)} \equiv \eta^2\partial_{\eta}^2 - 2(1-|\lambda|)\eta\partial_{\eta} + c_{\s}^2k^2\eta^2 \, .
\eeq
This mode function, in turn, is related through
\beq \label{eq:spintoscmfrel}
	\sigma^{(|\lambda|)}_{|\lambda|,s}
    = N_{s,|\lambda|} \left( \frac{c_{\s}k}{H} \right)^{s-|\lambda|} a(\eta)^{|\lambda|} \, \sigma_s(c_{\s}k,\eta) \, ,
\eeq
to $\sigma_s(c_{\s}k,\eta)$, which is the mode function~\eqref{eq:scalarmf} of a scalar field of mass parameter
\beq \label{eq:mass_param}
	\mu \equiv \sqrt{ \frac{m^2}{H^2} - \left( s-\frac{1}{2} \right)^2 } \, , \qquad\qquad\qquad (s\geq 1) \, ,
\eeq
with $m$ and $s$ the mass and spin of the spinning field $\sigma_{\mu_1\ldots\mu_s}$ at hand. The mode function $\sigma_s(c_{\s}k,\eta)$ satisfies the e.o.m.~\eqref{eq:spinningEOM} for $\lambda=0$.

The mode function $\sigma^{(|\lambda|)}_{s,s}$ is more complicated, but can be obtained from $\sigma^{(|\lambda|)}_{|\lambda|,s}$ by repeated application of the recursion relation\footnote{We impose the divergence constraint on the full tensor before taking the traceless part in the remaining spatial indices. This makes our recursion relation differ from Eq.~(A.70) of Ref.~\cite{Lee:2016vti} and, for $\lambda=0$, from Eq.~(D.15) of Ref.~\cite{Pimentel:2022fsc}. The coefficient of $\vartheta_\eta$ follows from $\hat{k}^j \e^\lambda_{j i_1\ldots i_n} = [(n+1+|\lambda|)/(n+1)]\,\e^\lambda_{i_1\ldots i_n}$. \label{ft:rec_rel}}
\beq \label{eq:recursivesigmas}
	\sigma^{(|\lambda|)}_{n+1,s} = \frac{n+1}{n+1+|\lambda|} \left[ \vartheta_{\eta} \, \sigma^{(|\lambda|)}_{n,s} -\frac{n(n-|\lambda|)}{(2n-1)(2n+1)} \, \sigma^{(|\lambda|)}_{n-1,s} \right] \qquad (|\lambda|\leq n<s) \, ,
\eeq
with
\beq \label{eq:defvartheta}
	\vartheta_{\eta} \equiv - \frac{i}{c_{\s} k} \left( \partial_{\eta}-\frac{2}{\eta} \right)  .
\eeq
More precisely we can write
\beq \label{eq:generaldiffopsmf}
	\sigma^{(|\lambda|)}_{s,s} = (-i)^{s-|\lambda|} \, U_{\eta}^{(s,|\lambda|)} \, \sigma^{(|\lambda|)}_{|\lambda|,s} \, ,
\eeq
where the operator $U_{\eta}^{(s,|\lambda|)}$ is obtained after $s-|\lambda|$ iterations of~\eqref{eq:recursivesigmas}.
In our context, we will be dealing with exchange of helicity-0 and helicity-2 modes, so we will be interested in using~\eqref{eq:generaldiffopsmf} in the $\lambda=0$ and $\lambda=\pm 2$ cases. We inspect each case separately.

\begin{itemize}
    \item
{\it Helicity-0 exchange} ---
This was the relevant case for~\cite{Pimentel:2022fsc}. For $\lambda=0$, Eq.~\eqref{eq:recursivesigmas} reduces to the recurrence for the monic Legendre polynomials, so
\beq
	 (-i)^s U_{\eta}^{(s,0)} = \frac{s!}{(2s-1)!!} P_s(\vartheta_\eta) \, .
\eeq
From the relations~\eqref{eq:spintoscmfrel} and~\eqref{eq:generaldiffopsmf} we have
\beq \label{eq:generaldiffopsmfh0}
	\sigma^{(0)}_{s,s} = (-i)^s N_{s,0} \left( \frac{c_{\s}k}{H} \right)^s U_{\eta}^{(s,0)} \, \sigma_s (c_{\s}k,\eta) \, .
\eeq
From~\eqref{eq:recursivesigmas} it is easy to see that the operator $U^{(s,0)}_{\eta}$ can be conveniently written as~\cite{Pimentel:2022fsc}
\bea \label{Usi}
       U^{(s,0)}_\eta = \sum_{m=0}^s a^{(s,0)}_m \left( i\vartheta_{\eta}\right)^m \, ,
\eea
for some real coefficients $a_m^{(s,0)}\in\mathbb{R}$ satisfying $a_s^{(s,0)}=1$ and $a_{s-l}^{(s,0)}=0$ for odd $l$.

\item
{\it Helicity-2 exchange} ---
We have in this case the relations
\beq\label{eq:sigma2ss&sigma22s}
	\sigma^{(2)}_{s,s} = -(-i)^s \, U_{\eta}^{(s,2)} \, \sigma^{(2)}_{2,s} \, , \qquad\text{with}\qquad \sigma^{(2)}_{2,s} = N_{s,2} \left( \frac{c_{\s}k}{H} \right)^{s-2} a(\eta)^2 \, \sigma_s(c_{\s}k,\eta) \, ,
\eeq
which allow us to express the mode functions $\sigma^{(2)}_{s,s}$ directly in terms of the scalar mode functions $\sigma_s(k,\eta)$. This can be achieved by commuting $a(\eta)^2$ with the differential operator. Notice that
\bea \label{commutation}
\vartheta_\eta \left(a(\eta)^2 \, \cdot\right) = a(\eta)^2 \, \tilde{\vartheta}_\eta (\cdot) \qquad\text{for}\quad \tilde{\vartheta}_{\eta} \equiv - \frac{i}{c_{\s}k} \left( \partial_{\eta}-\frac{4}{\eta} \right) \, ,
\eea
which implies that
\beq \label{eq:generaldiffopsmf2}
	\sigma^{(2)}_{s,s} = -(-i)^s N_{s,2} \left( \frac{c_{\s}k}{H} \right)^{s-2} a(\eta)^2 \, \tilde{U}_{\eta}^{(s,2)} \, \sigma_s (c_{\s}k,\eta) \, ,
\eeq
where $\tilde{U}_{\eta}^{(s,2)}$ is obtained from $U_{\eta}^{(s,2)}$ simply by substituting $\vartheta_{\eta} \, \to \, \tilde{\vartheta}_{\eta}$. Just like in the helicity-0 case, this operator can be written as
\bea \label{U}
\tilde{U}^{(s,2)}_\eta = \sum_{m=0}^{s-2} a_m^{(s,2)} \left( i\tilde{\vartheta}_\eta \right)^m \, ,
\eea
for some real coefficients $a_m^{(s,2)}\in\mathbb{R}$ satisfying $a_{s-2}^{(s,2)}=12/[(s+1)(s+2)]$ and $a_{s-2-l}^{(s,2)}=0$ for odd $l$.

\end{itemize}

\section{Interactions} \label{sec:couplings}

In this section, we derive the quadratic and cubic interactions among the inflaton, graviton, and massive spinning fields.
In particular, we follow the EFT construction of cosmological colliders in \cite{Lee:2016vti,Pimentel:2022fsc} and focus on the mixing sectors with tensor fluctuations. The technical details can be found in Appendix~\ref{app:Stuckelberg}.

\subsection{The EFT construction} \label{sec:EFTints}

We will now construct the terms in the effective action that contain couplings between the Goldstone boson, the graviton, and the massive spinning fields $\sigma^{\mu_1\cdots \mu_s}$. Following the rules of the EFT of inflation, the most general action in unitary gauge will be a function of the building blocks defined in~\eqref{eq:deltag00}-\eqref{eq:deltaR},
\begin{equation}
    \mathcal{L}_{\rm int} \left( \sigma^{\mu_1\ldots\mu_s}, \nabla_{\mu}, \delta g^{00}, \delta K_{\mu\nu}, \delta R_{\mu\nu\rho\sigma} \right) \, ,
\end{equation}
where the only uncontracted indices must be upper 0 indices. We are interested in the interactions that give rise to the tree-level exchange diagrams in Figure~\ref{fig:diagrams}, i.e. quadratic and cubic vertices with one massive field leg. Hence, we will focus on operators that are
\begin{enumerate}
    \item linear in $\sigma^{\mu_1\ldots\mu_s}$,
    \item either linear or quadratic in the perturbations $\delta g^{00}$, $\delta K_{\mu\nu}$ and $\delta R_{\mu\nu\rho\sigma}$,
    \item and leading order in derivatives.
\end{enumerate}
Then we will introduce the Goldstone boson and the graviton via the Stückelberg mechanism. For each spin $s$, we will only focus on the cubic interactions that give rise to a distinctive angular dependence. This implies that, for the cubic vertices, we will restrict our attention to operators that
\begin{enumerate}
\setcounter{enumi}{3}
    \item contain the spatial part of the massive field, $\sigma_{i_1\ldots i_s}$, since the interactions with the other components will be captured by the lower-spin cases,
    \item and more specifically its traceless part, $\hat{\sigma}_{i_1\ldots i_s}$ with $\hat{\sigma}_{i_1i_1\ldots i_s}=0$, since the background condition\footnote{In this section $\bar{g}_{\mu\nu}$ denotes the background de Sitter metric~\eqref{eq:metric} while $g_{\mu\nu}$ denotes the perturbed metric~\eqref{eq:tilded_metric}.} $\bar{g}^{\mu_1\mu_2} \sigma_{\mu_1\ldots\mu_s}=0$ relates the trace of the purely spatial component $\sigma_{i_1\ldots i_s}$ to the temporal components of the field.
\end{enumerate}
There is still one more condition to impose, since some of the cubic vertices obtained in this way do not map to vertices of the single-field EFT of inflation upon integrating out the massive field. This originates from the definition of the massive spinning fields---in Sec.~\ref{ssec:spinningaction} their quadratic action is written in terms of a fixed de Sitter background metric $\bar{g}_{\mu\nu}$ which is not covariant in the perturbed universe. Consequently, the equations of motion and constraints of $\sigma_{\mu_1\cdots\mu_s}$ are not covariant either and are thus incompatible with the spatial diffeomorphism invariance of the EFT of inflation. Directly embedding these spinning fields into the EFT of inflation therefore gives rise to the problematic terms mentioned above.\footnote{
Specifically, when deriving interaction vertices, imposing the constraints $\bar{g}^{\mu_1\mu_2}\sigma_{\mu_1\cdots\mu_s}=0$ and $\bar{\nabla}^{\mu_1}\sigma_{\mu_1\cdots\mu_s}=0$, where $\bar{\nabla}_\mu$ is compatible with $\bar{g}_{\mu\nu}$~\cite{Lee:2016vti}, gives rise to the problematic terms.
We plan to study this issue in depth in future work, so here we simply remove the problematic interactions by hand. \label{ft:problem_EFToI}} Since a full covariant treatment of the quadratic action is out of the scope of this paper, we have decided to discard such vertices and to replace them by higher-derivative, well-behaved interactions when necessary. In other words, we restrict to operators that
\begin{enumerate}
\setcounter{enumi}{5}
    \item are compatible with the single-field EFT of inflation upon integrating out the massive field.
\end{enumerate}

We present in the following the quadratic and cubic interactions of interest. More details about the Stückelberg mechanism and the derivation of the results below can be found in Appendix~\ref{app:Stuckelberg}.

\paragraph{N.B.} In this section we work with the canonically normalized graviton $\g_{ij}^c\equiv \Mpl\g_{ij} /2$ to make power counting and bound derivation more straightforward, while the rest of the text uses $\g_{ij}$. The difference will only be relevant when estimating the signal sizes in Section~\ref{Phenomenology}.

\subsubsection{Quadratic vertices} \label{sec:quad_vert}

We start by highlighting an important difference with previous literature. In~\cite{Lee:2016vti,Pimentel:2022fsc},
the incorrect assumption that the bulk-to-bulk propagator only connects identical components of the field led the authors to consider only quadratic operators involving $\sigma_{i_1\ldots i_s}$ (recall that the cubic interactions are constructed with $\sigma_{i_1\ldots i_s}$). In this work, however, we use the more general bulk-to-bulk propagators~\eqref{eq:general_btb_prop-+}-\eqref{eq:general_btb_prop--} that can connect different components. This allows us to use quadratic vertices with any field component and, in particular, to choose those with the fewest derivatives, which can potentially generate the largest signals.

The lowest-derivative linear mixing between $\pi$ and the massive spin-$s$ field $\sigma^{\mu_1\ldots\mu_s}$ is given by the operator
\beq \label{eq:w01_EFToIop}
    {\cal L}_{\rm int}^{(s)} \supset \omega_{s1}^3 \delta g^{00} \, \sigma^{0\ldots 0} \, .
\eeq
Performing the Stückelberg trick and keeping only the leading quadratic vertices we get
\beq \label{eq:couplaux}
    {\cal L}_{\rm int}^{(s)} \supset \rho_s \, \dot{\pi}_c \, \sigma_{0\ldots 0} = \frac{\rho_s}{a^{s+1}} \pi_c' \, \sigma_{\eta\ldots\eta} \qquad\quad\text{with} \quad \rho_s \equiv (-1)^{s+1} \frac{2\omega_{s1}^3 c_s^{3/2}}{f_{\pi}^2} \, .
\eeq
Meanwhile, the lowest-derivative linear mixing between $\gamma_{ij}$ and $\sigma^{\mu_1\ldots\mu_s}$ comes from
\beq
    {\cal L}_{\rm int}^{(s)} \supset \omega_{s2}^2 \, \delta K_{\mu\nu} \, \sigma^{\mu\nu 0\ldots 0} \, .
\eeq
which obviously only exists for $s\geq 2$. It yields
\beq \label{eq:couplaux2}
    {\cal L}_{\rm int}^{(s)} \supset \frac{\xi_s}{a^2} \dot{\gamma}^c_{ij} \, \sigma_{ij 0\ldots 0} = \frac{\xi_s}{a^{s+1}} (\gamma^c_{ij})' \sigma_{ij \eta\ldots\eta} \qquad\quad\text{with} \quad \xi_s \equiv (-1)^{s} \frac{\omega_{s2}^2}{\Mpl} \, .
\eeq
We see that, as anticipated, our quadratic vertices involve $\sigma_{\eta\ldots\eta}$ and $\sigma_{ij \eta\ldots\eta}$ instead of $\sigma_{i_1\ldots i_s}$.

\subsubsection{Cubic vertices}

Next we present the cubic vertices of interest in order of increasing spin. For some specific combinations of fields we find operators that are leading in derivatives with respect to those considered in~\cite{Lee:2016vti}.

\paragraph{Spin 0}
We start by constructing the couplings between a massive scalar $\sigma$ and the perturbations. To leading order in derivatives we need the operators
\begin{equation}
    {\cal L}_{\rm int}^{(0)} = \omega_{01}^3 \delta g^{00} \sigma +
    \omega_{02}^3 \left( \delta g^{00} \right)^2 \sigma + \omega_{03}^2 \delta K \sigma + \omega_{04} \delta K_{\mu\nu} \delta K^{\mu\nu} \sigma + \omega_{05} \delta R \, \sigma \, .
\end{equation}
Performing the Stückelberg trick
and keeping only the cubic vertices that are leading order in derivatives, we get
\begin{eBox}
\begin{equation} \label{eq:couplings_s0}
\mathcal L^{(0)}_{\text{int}} \supset\;
\lambda_{0}\,\dot\pi_c^{\,2}\sigma
+\frac{\tilde\rho_{0}}{a^{2}}\,(\partial_i\pi_c)^2\sigma
+\frac{\tau_{0}}{a^{2}}\,\gamma^{c}_{ij}\partial_{ij}\pi_c\,\sigma + \kappa_{0}(\dot\gamma^{c}_{ij})^{2}\sigma
+\frac{\chi_{0}}{a^{2}}(\partial_l\gamma^{c}_{ij})^{2}\sigma \, ,
\end{equation}
\end{eBox}
where
\begin{align}
    \tilde{\rho}_{0} \equiv
    -\frac{\rho_{0}c_s^{3/2}}{2f_{\pi}^{2}}, \quad \lambda_{0} \equiv \frac{(4\omega_{02}^{3}-\omega_{01}^{3})c_s^3}{f_{\pi}^{4}}, \quad \tau_{0} \equiv \frac{2\omega_{03}^{2}c_s^{3/2}}{f_{\pi}^{2} \Mpl}, \quad \kappa_{0} \equiv \frac{\omega_{04} + \omega_{05}}{\Mpl^2} , \quad \chi_{0} \equiv -\frac{\omega_{05}}{\Mpl^2} \, .
\end{align}

\paragraph{Spin 1}
We continue with the massive spin-1 field $\sigma^{\mu}$. To leading order in derivatives, the necessary operators are
\begin{equation} \label{eq:Lint1}
    {\cal L}_{\rm int}^{(1)} = \omega_{11}^3 \delta g^{00} \sigma^0 + \omega_{12}^2 \delta g^{00} \nabla_{\mu} \sigma^{\mu} + \omega_{13} \delta K_{\mu\nu} \nabla^{\mu} \sigma^{\nu} \, .
\end{equation}
Notice that $\overline{\nabla}^{\mu} \sigma_{\mu}=0$ in the background $\bar{g}_{\mu\nu}$, but it is finite when perturbations are taken into account. Introducing $\pi$ and $\gamma$, to leading order in derivatives the cubic couplings are
\begin{eBox}
\begin{equation} \label{eq:couplings_s1}
\mathcal L^{(1)}_{\text{int}} \supset\;
\frac{\tilde\rho_{1}}{a^{2}}\,\dot\pi_c\,\partial_i\pi_c\,\sigma_i
+\frac{\tau_{1}}{a^{2}}\,\partial_i\dot\pi_c\,\gamma^{c}_{ij}\sigma_j
+\frac{\kappa_{1}}{a^{2}}
\Big(
\gamma^{c}_{ij}\partial_i\dot\gamma^{c}_{jl}
-\dot\gamma^{c}_{ij}\partial_i\gamma^{c}_{jl}
\Big)\sigma_l \, ,
\end{equation}
\end{eBox}
where
\begin{align}
    \tilde{\rho}_{1} \equiv
    -\frac{\rho_{1}c_s^{3/2}}{f_{\pi}^2}, \quad \tau_{1} \equiv -\frac{4\omega_{12}^{2}c_s^{3/2}}{f_{\pi}^{2}\Mpl}, \quad \kappa_{1} \equiv \frac{\omega_{13}}{\Mpl^2} \, .
\end{align}

\paragraph{Spin 2}
For a massive spin-2 field $\sigma^{\mu\nu}$, to leading order in derivatives the relevant operators are
\begin{equation}
\begin{aligned}
    {\cal L}_{\rm int}^{(2)} = \,\, & \omega_{21}^3 \delta g^{00} \sigma^{00} + \omega_{22}^2 \delta K_{\mu\nu} \sigma^{\mu\nu} + \omega_{23}^2 \delta g^{00} \delta K_{\mu\nu} \sigma^{\mu\nu} + \omega_{24}^2 \partial_{\mu} g^{00} \sigma^{\mu 0} \\
    & + \omega_{25}^2 \delta g^{00} \nabla_{\mu} \sigma^{\mu 0} +\omega_{26} \delta K^{\mu\nu} {\delta K_{\nu}}^{\rho} \sigma_{\rho\mu} + \omega_{27} \delta R_{\mu\nu} \sigma^{\mu\nu} + \omega_{28} \delta R^{\mu 0\nu 0} \sigma_{\mu\nu} \, .
\end{aligned}
\end{equation}
After introducing $\pi$ and $\gamma$ the leading interactions are
\begin{eBox}
\begin{equation} \label{eq:couplings_s2}
\begin{aligned}
\mathcal L^{(2)}_{\text{int}} \supset\;
& \frac{H \tilde{\xi}_{2}}{a^{4}}\,\pi_c\partial_{ij}\pi_c\,\hat\sigma_{ij}
+\frac{1}{a^{4}\Lambda_{2}^2}\,\dot\pi_c\partial_{ij}\pi_c\,\hat\sigma_{ij}
 +\frac{\xi'_{2}}{a^{4}}\,\Big( \ptl_k \pi_c \ptl_k \gamma^c_{ij} - 2 \ptl_i\ptl_k\pi_c \gamma^c_{jk} \Big) \,\hat{\sigma}_{ij} \\
& +\frac{\tau_{2}}{a^{2}}\dot\pi_{c}\dot\gamma_{ij}^{c}\,\hat\sigma_{ij} + \frac{\kappa_{2}}{a^2} \dot\gamma_{ik}^{c}\dot\gamma_{kj}^{c}\,\hat\sigma_{ij} + \frac{\chi_{2}}{a^4}\Big(  \partial_i\gamma_{k l}^c
    \partial_k\gamma_{l j}^c - \partial_k\gamma_{i l}^c\,
    \partial_l\gamma_{j k}^c \Big)\hat\sigma_{ij} \, ,
\end{aligned}
\end{equation}
\end{eBox}
where
\begin{equation}
\begin{gathered}
    \tilde{\xi}_{2} \equiv \frac{\Mpl c_s^3}{f_{\pi}^4} \xi_2 \, , \qquad
    \frac{1}{\Lambda_{2}^2} \equiv -\frac{(\omega_{22}^{2}-2\omega_{23}^{2}-2\omega_{24}^{2})c_s^3}{f_{\pi}^{4}} \, , \qquad
    \xi'_{2} \equiv
    -\frac{ c_s^{3/2}}{f_{\pi}^2} \xi_2 \, , \\
    \tau_{2} \equiv -\frac{2 c_{s}^{3/2} (\omega_{23}^{2}+\omega_{25}^{2})}{\Mpl f_{\pi}^{2}} \, , \qquad
    \kappa_{2} \equiv \frac{\omega_{26} - \omega_{28}}{\Mpl^{2}} \, , \qquad
    \chi_{2} \equiv \frac{\omega_{27}}{\Mpl^{2}} \, .
\end{gathered}
\end{equation}

\paragraph{Spin 3}
For a massive spin-3 field, to leading order in derivatives the operators of interest are
\begin{equation}\label{eq:Lint3}
\begin{aligned}
    {\cal L}_{\rm int}^{(3)} & = \omega_{31}^3 \delta g^{00} \sigma^{000} + \omega_{32}^2 \delta K_{\mu\nu} \sigma^{\mu\nu 0} + \omega_{33} \delta K_{\mu\nu} \nabla_{\rho} \sigma^{\mu\nu\rho} \\
    & \quad + \omega_{34} \delta g^{00} \nabla_{\rho} \delta K_{\mu\nu} \sigma^{\mu\nu\rho} + \omega_{35} \nabla^0\delta K_{\mu\nu} \sigma^{\mu\nu 0} \, .
\end{aligned}
\end{equation}
After doing the Stückelberg trick the cubic interactions are, to leading order in derivatives,
\begin{eBox}
\begin{equation} \label{eq:couplings_s3}
\mathcal L^{(3)}_{\text{int}} \supset\;
\frac{1}{a^{6}\Lambda_{3}^{3}}\,\dot\pi_c\,\partial_{ijk}\pi_c\,\hat\sigma_{ijk} +\frac{\tilde\xi_{3}}{a^{4}}\,\dot\gamma^{c}_{ij}\partial_k\pi_c\,\hat\sigma_{ijk}
+\frac{\kappa_{3}}{a^{4}}
\Big(
\dot\gamma^{c}_{kl}\partial_l\gamma^{c}_{ij}
-\partial_l\dot\gamma^{c}_{ij}\gamma^{c}_{kl}
\Big)\hat\sigma_{ijk} \, ,
\end{equation}
\end{eBox}
where
\begin{align}
    \frac{1}{\Lambda_{3}^{3}} \equiv
\frac{(\omega_{35}+2\omega_{34})c_s^3}{f_{\pi}^{4}} \, , \qquad
\tilde{\xi}_{3} \equiv -\frac{c_s^{3/2}}{f_{\pi}^{2}} \xi_{3} \, , \qquad
\kappa_{3} \equiv -\frac{2\omega_{33}}{\Mpl^2} \, .
\end{align}

\paragraph{Spin \texorpdfstring{$\boldsymbol{\geq 4}$}{≥4}}
For a massive field $\sigma^{\mu_1\ldots\mu_s}$ of spin $s\geq 4$, the operators of interest at leading order in derivatives are
\begin{equation} \label{eq:Lint4}
\begin{aligned}
    {\cal L}_{\rm int}^{(s)} = & \,\, \omega_{s1}^3 \delta g^{00} \sigma^{0\ldots 0} + \omega_{s2}^2 \, \delta K_{\mu_1\mu_2} \, \sigma^{\mu_1\mu_2 0\ldots 0} + \omega_{s3}^{5-s} \nabla_{\mu_5\ldots\mu_s} \delta K_{\mu_3\mu_4} \delta K_{\mu_1\mu_2} \sigma^{\mu_1\ldots\mu_s} \\
    & + \omega_{s4}^{4-s} \delta g^{00}\nabla_{\mu_3\cdots\mu_s}\delta K_{\mu_1\mu_2}\sigma^{\mu_1\cdots\mu_s} + \omega_{s5}^{5-s} \nabla_{\mu_4\ldots\mu_s} \delta K_{\mu_2\mu_3} \sigma^{0\mu_2\ldots\mu_s} \\
    & + \omega_{s6}^{4-s} \delta K_{\mu_1\mu_2}\nabla_{\mu_5\ldots\mu_s}\delta R_{\mu_3}{}^{0}{}_{\mu_4}{}^{0}\,
\sigma^{\mu_1\cdots\mu_s} \, .
\end{aligned}
\end{equation}
After introducing $\pi$ and $\gamma$ the leading cubic interactions are
\begin{eBox}
\begin{align}
\mathcal L^{(s)}_{\mathrm{int}} \supset\;
&
\frac{1}{a^{2s}\Xi_s^{\,s-1}}\,
\pi_c\,
\partial_{i_1\cdots i_s}\pi_c\,
\hat\sigma_{i_1\cdots i_s}
+
\frac{1}{a^{2s}\Lambda_s^{\,s}}\,
\dot\pi_c\,
\partial_{i_1\cdots i_s}\pi_c\,
\hat\sigma_{i_1\cdots i_s}
+
\frac{\beta_s}{a^{2s-2}}\,
\dot\gamma^c_{i_1i_2}\,
\partial_{i_3\cdots i_s}\pi_c\,
\hat\sigma_{i_1\cdots i_s} \nonumber
\\[2pt]
&\quad
+
\frac{1}{a^{2s-4}\widetilde\Xi_s^{\,s-3}}\,
\dot\gamma^c_{i_1i_2}\,
\partial_{i_5\cdots i_s}\dot\gamma^c_{i_3i_4}\,
\hat\sigma_{i_1\cdots i_s}
 +
 \frac{\kappa_{s}}{a^{2s-2}}\,
\dot{\gamma}^{c}_{i_1i_2}\,
\partial_{i_5}\cdots\partial_{i_s}
\partial^{2}\gamma^{c}_{i_3i_4}\,
\widehat{\sigma}_{i_1\cdots i_s} \, . \label{eq:spin-s-cubic-general}
\end{align}
\end{eBox}
where
\begin{equation} \label{eq:spin-s-couplings-general}
\begin{gathered}
\frac{1}{\Xi_s^{\,s-1}} \equiv \frac{\omega_{s3}^{\,5-s}c_s^3}{f_\pi^4} \, , \qquad
\frac{1}{\widetilde\Xi_s^{\,s-3}} \equiv
\frac{f_\pi^4}{c_s^3\Mpl^2\Xi_s^{\,s-1}} \, , \qquad
\frac{1}{\Lambda_s^{\,s}} \equiv \frac{2\omega_{s4}^{\,4-s}c_s^3}{f_\pi^4} \, , \\[4pt]
\beta_s \equiv (-1)^s \frac{c_s^{3/2}}{f_\pi^2\Mpl} \Big[ -\omega_{s5}^{\,5-s} - \bigl(1+(-1)^s\bigr)\omega_{s3}^{\,5-s} \Big] \, , \qquad
\kappa_{s} \equiv -\frac{\omega_{s6}^{\,4-s}}{\Mpl^{2}} \, .
\end{gathered}
\end{equation}
The leading $\pi\pi\sigma$ ($\gamma\gamma\sigma$) interaction comes from the $\Xi_s$ ($\widetilde{\Xi}_s$) term when the spin $s$ is even, but from the higher-derivative $\Lambda_s$ ($\kappa_s$) term when it is odd.\footnote{To see this, notice that the operator with $\omega_{s3}$ in~\eqref{eq:Lint4} can be rewritten, upon partial integration of all derivatives, as
\beq \label{eq:omegas3opIBP}
    \nabla_{\mu_5\ldots\mu_s} \delta K_{\mu_3\mu_4} \delta K_{\mu_1\mu_2} \sigma^{\mu_1\ldots\mu_s} \qquad\rightarrow\qquad (-1)^s \delta K_{\mu_3\mu_4} \nabla_{\mu_5\ldots\mu_s} \delta K_{\mu_1\mu_2} \sigma^{\mu_1\ldots\mu_s} + \ldots \, ,
\eeq
where the ellipsis represents terms in which at least one covariant derivative acts on $\sigma^{\mu_1\ldots\mu_s}$ and which are therefore fourth order in perturbations. Using the symmetry of $\sigma^{\mu_1\ldots\mu_s}$ the relation~\eqref{eq:omegas3opIBP} implies, for odd $s$, that the operator at hand vanishes at cubic order in perturbations.

One can similarly see this in~\eqref{eq:spin-s-cubic-general}---the terms with $\Xi_s$ and $\widetilde\Xi_s$ can be integrated by parts to show that, for odd $s$, they are equivalent to terms with spatial divergences of $\sigma_{i_1\ldots i_s}$. The conservation condition relates these to terms with time indices, which we ignore because they are captured by the lower-spin cases. \label{fn:omega_s3}}

\subsection{Bounds on couplings}\label{Bounds on Mixing Coefficients}

The interactions that we just derived cannot be arbitrarily large if we want our computations to be consistent. In this subsection we study how their size is restricted by three different requirements---absence of superluminal propagation, perturbativity, and naturalness---and find the corresponding bounds. This will be important to assess the detectability of the bispectrum signals in Section~\ref{Phenomenology}.

\subsubsection*{Superluminality}

The first physical requirement that we will use is the absence of superluminal propagation. As discussed in~\cite{Lee:2016vti}, the mixing between the massive spinning field $\sigma$ and $\pi$ can lead to superluminal propagation in the coupled system, even if the free fields have luminal or subluminal speeds. Their analysis shows that this condition imposes significant bounds on the mixing coefficients $\rho_s$ only when $c_s$ or $c_{\s}$ is very close to 1, but has no constraining power otherwise. We will then assume that $c_s$ and $c_{\s}$ differ at least slightly from 1.

\subsubsection*{Perturbativity}

Consistency of our perturbative treatment requires that the interaction terms that we just constructed be small corrections to the free actions of the Goldstone boson, graviton and massive spinning fields. Demanding these interaction terms to be smaller than e.g. the kinetic terms of the free fields implies bounds on their couplings.

Here we will derive such bounds assuming $c_{\s}\simeq 1$ but generic $0<c_s\leq 1$. In general we are interested in the size of the interaction terms around horizon crossing of the external fields $\pi$ and $\gamma$, when correlation functions get their main contribution. Time derivatives of these fields will then contribute a factor of the physical frequency, which is $\omega/a \sim H$ at horizon crossing, but spatial derivatives of $\pi$ will be enhanced due to the nontrivial sound speed, $k/a = \omega/c_sa \sim H/c_s$. We will evaluate cubic terms assuming the three fields are simultaneously around horizon crossing (i.e. $-\eta \, \omega_i \sim 1$ for $i=1,2,3$); as one can see from the two-point function, canonically normalized fields have size $\sim H$ at such time. For the $\pi$-$\sigma$ linear mixings, however, momentum conservation implies that the fields cannot cross the horizon at the same time if $c_s<1$, and we will have a relative factor $\sigma \sim \sqrt{c_s} \, \pi_c$~\cite{Jazayeri:2022kjy}.

Demanding the mixing interactions in~\eqref{eq:couplaux} and~\eqref{eq:couplaux2} to be smaller than the $\dot{\pi}_c^2$ and $(\dot{\gamma}^c)^2$ kinetic terms respectively implies
\begin{equation} \label{eq:perturbativityb_lmix}
    |\rho_s| < \frac{H}{\sqrt{c_s}} \, , \qquad\quad |\xi_s| < H \, .
\end{equation}
Similarly, from the cubic interactions we get
\begin{equation}
\begin{gathered}\label{perterbativity_for_others}
    |\lambda_0| , \, |\chi_s| < \frac{1}{H} \, , \qquad |\tau_s| < \frac{c_s^{2-s}}{H} \, , \qquad |\xi_2| < \frac{f_{\pi}^4}{c_sH^2\Mpl} \, , \qquad |\beta_{s}| < c_{s}^{s-2}H^{2-s} \, ,
    \\ |\kappa_s| < \frac{1}{H} \quad\text{if } s<3 \, , \qquad |\kappa_s| < H^{2-s} \quad\text{if } s\geq 3 \, , \qquad
    |\Lambda_s| > \frac{H}{c_s} \, , \qquad |\Xi_s| > \frac{H}{c_s} c_s^{1/(1-s)} \, .
\end{gathered}
\end{equation}

\subsubsection*{Naturalness}\label{subsubsection: naturalness}

Here, we focus on limits that come from keeping the effective theory stable
under quantum corrections. In particular, we demand that loop effects
should not generate large corrections to the masses of the spinning fields;
in other words, we prefer parameter choices for which the theory remains
technically natural and does not rely on fine-tuned cancellations.

Let us start with the general form of our cubic interactions,
\begin{align}
    g\,\partial_K^{n_{s_1}}\partial_t^{n_{t_1}}O_I\,
    \partial_L^{n_{s_2}}\partial_t^{n_{t_2}}O_J\,
    \hat{\sigma}_{i_1\ldots i_s}\, ,
\end{align}
where $n_s\in\mathbb{N}_0$ denotes the number of spatial derivatives,
$n_t\in\{0,1\}$ the number of time derivatives,
$n_T\equiv n_{s_1}+n_{s_2}+n_{t_1}+n_{t_2}$ their sum, and
$n_\pi\in\{0,1,2\}$ and $n_\gamma\in\{0,1,2\}$ the number of canonically
normalized Goldstone bosons $\pi^c$ and gravitons $\gamma^c_{ij}$.
The labels $I$, $J$, $K$ and $L$ denote sets of spatial indices that are
contracted among them and with $\sigma$ in a way that depends on the specific
interaction. The coupling constant $g$ has mass dimension $[g]=1-n_T$.
At one loop, we have
\begin{align}
    \delta m^2_{\sigma_{i_1\cdots i_s}}
    &\sim g^2\int d\omega\,d^3k\;
    \frac{
        \omega^{2(n_{t_1}+n_{t_2})}
        k^{2(n_{s_1}+n_{s_2})}
    }{
        \bigl(\omega^2-c_{O_I}^2k^2\bigr)
        \bigl(\omega^2-c_{O_J}^2k^2\bigr)
    }\, ,
    \label{eq:delta_ms_loop}
\end{align}
where $c_{O_I}$ and $c_{O_J}$ are each equal to $c_s$ or $c_t=1$.
Power counting gives us the following estimate,
\begin{align}
    \delta m^2_{\sigma_{i_1\cdots i_s}}
    &\sim g^2
    c_s^{-\Theta(n_\pi-1)
    [2(n_{s_1}+n_{s_2})+3-2n_\gamma]}
    \Lambda^{2n_T}\, ,
    \label{eq:delta_ms_loop_Lambda}
\end{align}
and we choose $\Lambda\sim f_\pi c_s^{\Theta(n_\pi-1)}$ where
$\Theta(x)$ is the Heaviside step function
\begin{align}
    \Theta(x)\equiv
    \begin{cases}
        0, & \text{if }x<0\, ,\\
        1, & \text{if }x\geq0\, .
    \end{cases}
\end{align}
Then we have
\begin{align}
    \delta m^2_{\sigma_{i_1\cdots i_s}}
    \sim g^2
    c_s^{\Theta(n_\pi-1)
    [2(n_{t_1}+n_{t_2})+2n_\gamma-3]}
    f_\pi^{2n_T}\, ,
\end{align}
and we require
$\delta m^2_{\sigma_{i_1\cdots i_s}}\lesssim m_s^2\sim H^2$,
so finally we find the bound
\begin{align}
    |g|\lesssim
    \frac{H}{
        f_\pi^{n_T}
        c_s^{\frac{\Theta(n_\pi-1)
        [2(n_{t_1}+n_{t_2})+2n_\gamma-3]}{2}}
    }\, .
    \label{eq:constraint_on_g_3-n_T-n_pi}
\end{align}

Naturalness does not always give the strongest bound. In some cases the
perturbativity requirement is more strict, so when we quote final constraints
on the couplings we must keep the tighter one.
It can also happen that two different cubic interactions come from the same
EFT coupling. Then each interaction provides a bound on that single parameter.
In that situation, we again compare the bounds and use the more restrictive one.
Taking all of this into account, the bounds~\eqref{eq:perturbativityb_lmix}
and~\eqref{perterbativity_for_others} are updated to\footnote{
    The $\Xi_s$ bound below assumes $r<8(H/f_\pi)^{2/5}$, for which
    the tensor-loop term is redundant after imposing perturbativity.
}
\begin{eBox}
\begin{align}
    \begin{aligned}
        |\rho_s|&\lesssim\frac{H}{\sqrt{c_s}},\qquad
        |\xi_s|\lesssim H\quad(s\neq2),\qquad
        |\xi_2|\lesssim
        \min\!\left\{
            H,\frac{f_\pi^2}{\Mpl c_s^{3/2}}
        \right\},
        \\[4pt]
        |\lambda_0|&\lesssim
        \frac{H}{f_\pi^2\sqrt{c_s}},\qquad
        |\tau_s|\lesssim
        \frac{Hc_s^{1/2-s}}{f_\pi^2},
        \qquad
        |\chi_{0,2}|\lesssim\frac{H}{f_\pi^2},\qquad
        \\[4pt]
        |\kappa_s|&\lesssim
        \begin{cases}
            H/f_\pi^2 &\text{if } s<3,\\[2pt]
            H/f_\pi^{s-1} &\text{if } s\geq3,
        \end{cases}
        \qquad\quad
        |\beta_s|\lesssim
        \min\!\left\{
            \left(\frac{c_s}{H}\right)^{s-2},
            \frac{H}{f_\pi^{s-1}\sqrt{c_s}}
        \right\},
        \\[4pt]
        |\Lambda_s|^s&\gtrsim
        \max\!\left\{
            \frac{H^s}{c_s^s},
            \frac{f_\pi^{s+1}}{H\sqrt{c_s}}
        \right\},
        \qquad\quad
        |\Xi_s|^{s-1}\gtrsim
        \max\!\left\{
            \frac{H^{s-1}}{c_s^s},
            \frac{f_\pi^s}{Hc_s^{3/2}}
        \right\}.
    \end{aligned}
    \label{eq:couplingbounds}
\end{align}
\end{eBox}

\section{Mixed propagators} \label{sec:mixedprops}

In this section we will construct the mixed propagators between the massive spinning field $\sigma_{\mu_1\cdots\mu_s}$ and the observable scalar or tensor perturbations. We use convenient building blocks defined in Sec.~\ref{sec:mix-buildingblock} to first derive the mixed propagator between $\s$ and the inflaton in Sec.~\ref{sec:imixedprop}, and then the mixed propagator between $\s$ and the graviton in Sec.~\ref{sec:gmixedprop}.

\subsection{Building blocks} \label{sec:mix-buildingblock}

We start by introducing a set of building blocks that will allow us to simplify our expressions for the mixed propagators. Let us define the $n$-th building block as\footnote{Note that \eqref{mix-buildingblock} does not contain the extra factor $(-1)^n$ in front of the second term in the integral, which appears erroneously in Eq. (4.2) of Ref.~\cite{Pimentel:2022fsc}. This factor does not affect the differential equation~\eqref{eq:diffeq_of_mixed_p} satisfied by the building blocks, but changes their asymptotic behavior, as discussed in Appendix~\ref{app:seed_endpoints}, and hence the boundary conditions for the scalar seeds to be discussed in Sec.~\ref{sec:generalizedseeds}.}
\begin{eBox}
\bea \label{mix-buildingblock}
\begin{aligned}
\hat\cG_\pm^{(n)} (k \eta ; c_3,c_\s)
\equiv & \pm i \frac{c_3^3c_{\s}^n k^{3+n}}{H^{n+1}} \int_{-\infty}^{0} \rd\eta' a(\eta')^{3-n} \Big[ G_{\pm\pm}^{\s_s}(c_\s k,\eta, \eta') \partial_{\eta'} K^{\f}_{\pm}(c_3k, \eta')
\\
&~~~~~~~~~~~~~~~~~~~~~~~~~~~~~~~~~~~~~
- G_{\pm\mp}^{\s_s}(c_\s k,\eta, \eta') \partial_{\eta'} K^{\f}_{\mp}(c_3k, \eta')
\Big]~,
\end{aligned}
\eea
\end{eBox}
where $c_3$ is the sound speed of the field in the external leg, and $c_{\s}$ is the one for the exchanged massive spinning field. Notice that the bulk-to-bulk propagators $G_{\pm\pm}^{\s_s}$ are constructed from the auxiliary scalar mode function $\sigma_s$ introduced in \eqref{eq:spintoscmfrel},  with mass parameter~\eqref{eq:mass_param}.
The building block~\eqref{mix-buildingblock} satisfies the differential equation
\be \label{eq:diffeq_of_mixed_p}
\( {\cal O}_k + \mu^2 + \frac{9}{4} \)  \hat\cG_\pm^{(n)} (k \eta ; c_3, c_\s)  = -\frac{1}{2} c_3^2 c_{\s}^n (-k\eta)^{n+2} e^{\pm ic_3 k\eta } \, ,
\ee
where
\bea
{\cal O}_k\equiv k^2\partial_k^2 -2k\partial_k + c_\s^2 k^2 \eta^2\, .
\eea

\subsection{Inflaton mixed propagator} \label{sec:imixedprop}

In this subsection we review the mixed propagator between the inflaton $\phi$ and a massive field of general spin $\s_{\mu_1\cdots\mu_s}$, arising from the linear mixing~\eqref{eq:couplaux} of such fields. This object was discussed in depth in~\cite{Pimentel:2022fsc}, and we will present it in a slightly different manner here. Specifically, the linear mixing~\eqref{eq:couplaux}, which differs from that in~\cite{Pimentel:2022fsc}, yields a mixed propagator that can be expressed in terms of a single scalar building block rather than a linear combination of them, as we will see below.

The cubic couplings that we want to use in our diagrams involve the traceless spatial components $\hat{\sigma}_{i_1\ldots i_s}$ of the massive spinning fields. Meanwhile, the linear mixing~\eqref{eq:couplaux} involves the purely temporal components $\sigma_{\eta\ldots\eta}$ and only allows for the exchange of the helicity-0 mode of the massive field. Since the purely spatial component has a helicity-0 mode there are nonzero bulk-to-bulk propagators $G_{i_1\cdots i_s;\pm\{\pm\}}$ between both components, given by expressions~\eqref{eq:general_btb_prop-+}-\eqref{eq:general_btb_prop--} evaluated at $n=s$ and $m=0$. Ignoring the numerical factor $\rho_s$ in~\eqref{eq:couplaux}, the mixed propagator is then
\beq \label{eq:mixedprop1si}
\begin{aligned}
	\mathcal{K}_{i_1\cdots i_s;\pm} (\bk,\eta;c_s,c_{\sigma}) = \,\, \pm i \int_{-\infty}^0 \rd\eta' a(\eta')^{3-s} \Big[ & G_{i_1\cdots i_s;\pm\pm} (c_{\sigma},\bk,\eta,\eta') \, \partial_{\eta'} K^{\f}_{\pm} (c_sk,\eta') \\
	& - G_{i_1\cdots i_s;\pm\mp} (c_{\sigma},\bk,\eta,\eta') \, \partial_{\eta'} K^{\f}_{\mp} (c_sk,\eta') \Big] \, ,
\end{aligned}
\eeq
where $K^{\f}_{\pm}$ is the inflaton bulk-to-boundary propagator~\eqref{eq:inflprop}.

It will be convenient to rewrite the spinning bulk-to-bulk propagators $G_{i_1\cdots i_s;\pm\{\pm\}}$ of~\eqref{eq:mixedprop1si} in terms of scalar ones. The first step is to use properties of the polarization tensor to extract it as a common factor from the propagators. This gives
\begin{equation} \label{eq:propsh0aux}
    G_{i_1\ldots i_s ;\pm\{\pm\}} (c_{\s},{\bf k},\eta,\eta') \equiv \epsilon^{(0)}_{i_1\ldots i_s}({\bf \hat{k}}) \, G^{(0)}_{s,0;\pm\{\pm\}} (c_{\s}k,\eta,\eta') \, ,
\end{equation}
with
\begin{align}
    G^{(0)}_{s,0;-+} (k,\eta,\eta') & = \s^{(0)}_{s,s} (k,\eta) \left( \s^{(0)}_{0,s}(k,\eta') \right)^* \, , \\
    G^{(0)}_{s,0;+-} (k,\eta,\eta') & = (-1)^s \left( \s^{(0)}_{s,s} (k,\eta) \right)^* \s^{(0)}_{0,s}(k,\eta') \, , \\
    G^{(0)}_{s,0;++} (k,\eta,\eta') & = G^{(0)}_{s,0;-+} (k,\eta,\eta') \, \theta (\eta-\eta') + G^{(0)}_{s,0;+-} (k,\eta,\eta') \, \theta (\eta'-\eta) + \ldots \delta (\eta-\eta') \, , \\
    G^{(0)}_{s,0;--} (k,\eta,\eta') & = G^{(0)}_{s,0;+-} (k,\eta,\eta') \, \theta (\eta-\eta') + G^{(0)}_{s,0;-+} (k,\eta,\eta') \, \theta (\eta'-\eta) + \ldots \delta (\eta-\eta') \, .
\end{align}

For the second step, recall from Section~\ref{ssec:spinningaction} that the $\sigma^{(0)}_{s,s}(c_{\s}k,\eta)$ and $\sigma^{(0)}_{0,s}(c_{\s}k,\eta)$ mode functions appearing in $G^{(0)}_{s,0;\pm\{\pm\}}$ are related via~\eqref{eq:spintoscmfrel} and~\eqref{eq:generaldiffopsmfh0} to the mode functions of a scalar field $\sigma_s$ with mass~\eqref{eq:mass_param}. After some algebra, these relations allow us to write~\eqref{eq:propsh0aux} as
\beq \label{eq:Relpropagators2h0}
	G_{i_1\ldots i_s ;\pm\{\pm\}} (c_{\s},\bk,\eta,\eta') = \epsilon^{(0)}_{i_1\ldots i_s}({\bf \hat{k}}) \, (-i)^s \left| N_{s,0} \right|^2 \left( \frac{c_{\s}k}{H} \right)^{2s} U_{\eta}^{(s,0)} G^{\sigma_s}_{\pm\{\pm\}} (c_{\s}k,\eta,\eta') + \ldots \delta (\eta-\eta') \, ,
\eeq
where we have used that $U_{\eta}^{(s,0)}$ is real. The terms proportional to a Dirac delta only appear for $\pm\pm$ and will be ignored in the following, since they give rise to contact terms in the final bispectra that are degenerate with other contributions from inflaton and graviton interactions. Using~\eqref{eq:Relpropagators2h0}, the mixed propagator~\eqref{eq:mixedprop1si} becomes
\begin{equation}
\begin{aligned}
	& \mathcal{K}_{i_1\cdots i_s;\pm} (\bk, \eta;c_s,c_{\sigma}) = \pm i (-i)^s \epsilon^{(0)}_{i_1\ldots i_s}({\bf \hat{k}}) \left| N_{s,0} \right|^2 \left( \frac{c_{\s}k}{H} \right)^{2s} U_{\eta}^{(s,0)} \\
    & \qquad \times \int_{-\infty}^0 \rd\eta' a(\eta')^{3-s} \Big[ G^{\s_s}_{\pm\pm} (c_{\s}k,\eta,\eta') \, \partial_{\eta'} K^{\phi}_{\pm} (c_sk,\eta') - G^{\s_s}_{\pm\mp} (c_{\s}k,\eta,\eta') \, \partial_{\eta'} K^{\phi}_{\mp} (c_sk,\eta') \Big] \\
    & \quad = (-i)^s \epsilon^{(0)}_{i_1\ldots i_s}({\bf \hat{k}}) \frac{\left| N_{s,0} \right|^2(c_{\s}k)^s}{H^{s-1}(c_sk)^3} U_{\eta}^{(s,0)} \hat\cG_\pm^{(s)} (k \eta ; c_s,c_\s) \, , \label{eq:mixedprop2si}
\end{aligned}
\end{equation}
where in the last step we have used the definition of the building blocks~\eqref{mix-buildingblock}.

Finally, notice that the building blocks $\hat{\mathcal{K}}^{(n)}_{\pm}$ are functions of $k\eta$, so we can trade the $\eta$ derivatives in the operator $U_{\eta}^{(s,0)}$ for derivatives of $k$. We do this for convenience---it will allow us to pull the derivatives out of the time integral when computing the bispectra in Section~\ref{sec:bispectra}. We substitute
\bea \label{Usk}
    U^{(s,0)}_\eta \quad\rightarrow\quad U^{(s,0)}_k (\eta) \equiv \sum_{m=0}^s \frac{a_m^{(s,0)}}{(c_{\s}\eta)^m} \left( \partial_k - \frac{2}{k} \right)^m \, ,
\eea
to get
\begin{eBox}
\beq \label{eq:mixedpropsifinal}
    \mathcal{K}_{i_1\cdots i_s;\pm} (\bk,\eta;c_s,c_{\sigma}) = (-i)^s \epsilon^{(0)}_{i_1\ldots i_s}({\bf \hat{k}}) \frac{\left| N_{s,0} \right|^2(c_{\s}k)^s}{H^{s-1}(c_sk)^3} U_k^{(s,0)} (\eta) \, \hat\cG_\pm^{(s)} (k \eta ; c_s,c_\s) \, .
\eeq
\end{eBox}
This is the expression for the inflaton mixed propagator that we will use to construct the bispectra in Section~\ref{sec:bispectra}.

\subsection{Graviton mixed propagator} \label{sec:gmixedprop}

In this section we derive the mixed propagator between the graviton $\gamma_{\mu\nu}$ and the spinning massive field $\sigma_{\mu_1\ldots\mu_s}$, following analogous steps to the case of the inflaton which we just presented. We saw in~\eqref{eq:couplaux2} that the linear mixing between these fields exists only for $s\geq 2$ and involves the components with 2 spatial and $s-2$ temporal indices $\sigma_{ij\eta\ldots\eta}$. Therefore, we will now use the bulk-to-bulk propagators given by~\eqref{eq:general_btb_prop-+}-\eqref{eq:general_btb_prop--} for $n=s$ and $m=2$. Ignoring the coupling $\xi_s$, the mixed propagator is then
\begin{align}
	\mathcal{K}_{i_1\cdots i_sj_1j_2;\pm} (\bk,\eta;c_t=1,c_{\sigma}) = & \,\, \pm i \int_{-\infty}^0 \rd\eta' a(\eta')^{3-s} \Big[ G_{i_1\cdots i_sl_1l_2;\pm\pm} (c_{\sigma},\mathbf{k},\eta,\eta') \, \partial_{\eta'} K^{\gamma}_{l_1l_2j_1j_2;\pm} (
    \mathbf{k},\eta') \nn \\
	& \qquad\qquad - G_{i_1\cdots i_sl_1l_2;\pm\mp} (c_{\sigma},\mathbf{k},\eta,\eta') \, \partial_{\eta'} K^{\gamma}_{l_1l_2j_1j_2;\mp} (\mathbf{k},\eta') \Big] \, , \label{eq:mixedprop1}
\end{align}
where $K^{\g}_{l_1l_2j_1j_2;\pm}$ is the graviton bulk-to-boundary propagator~\eqref{eq:GravKprop}.

Just like we did in the inflaton case, we can extract the polarization tensors from the bulk-to-bulk propagators, writing
\beq \label{eq:propsh2aux}
    G_{i_1\ldots i_s l_1l_2;\pm\{\pm\}} (c_{\s},{\bf k},\eta,\eta') \equiv \sum_{\lambda=-2}^2  \epsilon^{\lambda}_{i_1\ldots i_s}({\bf \hat{k}}) \, \epsilon^{-\lambda}_{l_1l_2}({\bf\hat{k}}) \, G^{(|\lambda|)}_{s,2;\pm\{\pm\}} (c_{\s}k,\eta,\eta') \, ,
\eeq
with
\begin{align}
    G^{(\lambda)}_{s,2;-+} (k,\eta,\eta') & = \s^{(\lambda)}_{s,s} (k,\eta) \left( \s^{(\lambda)}_{2,s}(k,\eta') \right)^* \, , \\
    G^{(\lambda)}_{s,2;+-} (k,\eta,\eta') &
    = (-1)^{s-\lambda} \left( \s^{(\lambda)}_{s,s} (k,\eta) \right)^* \s^{(\lambda)}_{2,s}(k,\eta') \, , \\
    G^{(\lambda)}_{s,2;++} (k,\eta,\eta') &
    = G^{(\lambda)}_{s,2;-+} (k,\eta,\eta') \, \theta (\eta-\eta') + G^{(\lambda)}_{s,2;+-} (k,\eta,\eta') \, \theta (\eta'-\eta) + \ldots \delta (\eta-\eta') \, , \\
    G^{(\lambda)}_{s,2;--} (k,\eta,\eta') &
    = G^{(\lambda)}_{s,2;+-} (k,\eta,\eta') \, \theta (\eta-\eta') + G^{(\lambda)}_{s,2;-+} (k,\eta,\eta') \, \theta (\eta'-\eta) + \ldots \delta (\eta-\eta') \, .
\end{align}
We can see from~\eqref{eq:propsh2aux} and~\eqref{eq:GravKprop} that we get the polarization contraction
\beq
    \sum_{\lambda=-2}^2  \epsilon^{\lambda}_{i_1\ldots i_s}({\bf \hat{k}}) \, \epsilon^{-\lambda}_{l_1l_2}({\bf\hat{k}}) \sum_{\lambda'=\pm 2} \epsilon_{l_1l_2}^{\lambda'} ({\bf\hat{k}}) \, \epsilon_{j_1j_2}^{-\lambda'} ({\bf\hat{k}}) = 4 \sum_{\lambda=\pm 2} \epsilon^{\lambda}_{i_1\ldots i_s}({\bf \hat{k}}) \, \epsilon_{j_1j_2}^{-\lambda} ({\bf\hat{k}}) \, ,
\eeq
where we have used the properties of polarization tensors, cf. Section~\ref{sec:freeactions}, to see that the contraction vanishes for all the helicities $\lambda\neq\pm 2$ of the massive field $\sigma$. This makes sense---the graviton can only couple linearly to the $\lambda=\pm 2$ modes of $\sigma$, while in Section~\ref{sec:imixedprop} the inflaton instead selected the longitudinal mode $\lambda=0$. We can then write the mixed propagator~\eqref{eq:mixedprop1} as
\begin{align}
	& \mathcal{K}_{i_1\cdots i_sj_1j_2;\pm} (\bk,\eta;1,c_{\sigma}) = \pm i \frac{4}{\Mpl^2} \sum_{\lambda=\pm 2} \epsilon^{\lambda}_{i_1\ldots i_s}({\bf \hat{k}}) \, \epsilon_{j_1j_2}^{-\lambda} ({\bf\hat{k}})\label{eq:mixedprop2} \\
    & \quad \times \int_{-\infty}^0 \rd\eta' a(\eta')^{3-s} \Big[ G^{(2)}_{s,2;\pm\pm} (c_{\sigma}k,\eta,\eta') \, \partial_{\eta'} K^{\phi}_{\pm} (k,\eta') - G^{(2)}_{s,2;\pm\mp} (c_{\sigma}k,\eta,\eta') \, \partial_{\eta'} K^{\phi}_{\mp} (k,\eta') \Big] \, . \nonumber
\end{align}

The next step is to relate the complicated $\sigma^{(2)}_{s,s}(k,\eta)$ and $\sigma^{(2)}_{2,s}(k,\eta)$ mode functions of $G^{(2)}_{s,2;\pm\{\pm\}}$ to the mode functions of a scalar field $\sigma_s$ with mass~\eqref{eq:mass_param}. To do this we use Equations~\eqref{eq:spintoscmfrel} and~\eqref{eq:generaldiffopsmf2}, which give
\begin{equation} \label{eq:Relpropagators2}
\begin{aligned}
	G^{(2)}_{s,2 ;\pm\{\pm\}} (c_{\s}k,\eta,\eta') = & \, (-i)^{s-2} \left| N_{s,2} \right|^2 \left( \frac{c_{\s}k}{H} \right)^{2s-4} \\
    & \qquad \times a(\eta)^2 a(\eta')^2 \, \tilde{U}_{\eta}^{(s,2)} \, G^{\sigma_s}_{\pm\{\pm\}} (c_{\s}k,\eta,\eta') + \ldots \delta (\eta-\eta') \, ,
\end{aligned}
\end{equation}
where $G^{\sigma_s}_{\pm\{\mp\}}$ are the propagators of the scalar field $\sigma_s$, and we have used that the operators $\tilde{U}_{\eta}^{(s,2)}$ are real. Just like we argued in the inflaton case, the terms proportional to a Dirac delta only appear for $\pm\pm$ and are degenerate with other contact-type contributions that we are not taking into account in this work, so they can be ignored. Substituting~\eqref{eq:Relpropagators2} in the mixed propagator~\eqref{eq:mixedprop2}, it becomes
\begin{align}
	& \mathcal{K}_{i_1\cdots i_sj_1j_2;\pm} (\bk,\eta;1,c_{\sigma}) = \pm i (-i)^{s-2} \left( \sum_{\lambda=\pm 2} \epsilon^{\lambda}_{i_1\ldots i_s}({\bf \hat{k}}) \, \epsilon_{j_1j_2}^{-\lambda} ({\bf\hat{k}}) \right) \frac{4 \left| N_{s,2} \right|^2}{\Mpl^2} \left( \frac{c_{\s}k}{H} \right)^{2s-4} a(\eta)^2 \, \tilde{U}_{\eta}^{(s,2)} \nn \\
    & \qquad \times \int_{-\infty}^0 \rd\eta' a(\eta')^{5-s} \Big[ G^{\s_s}_{\pm\pm} (c_{\sigma}k,\eta,\eta') \, \partial_{\eta'} K^{\phi}_{\pm} (k,\eta') - G^{\s_s}_{\pm\mp} (c_{\sigma}k,\eta,\eta') \, \partial_{\eta'} K^{\phi}_{\mp} (k,\eta') \Big] \label{eq:mixedprops} \\
    & \quad = (-i)^{s-2} \left( \sum_{\lambda=\pm 2} \epsilon^{\lambda}_{i_1\ldots i_s}({\bf \hat{k}}) \, \epsilon_{j_1j_2}^{-\lambda} ({\bf\hat{k}}) \right) \frac{4 \left| N_{s,2} \right|^2 (c_{\s}k)^{s-2}}{\Mpl^2 \, H^{s-3} \, k^3} a(\eta)^2 \, \tilde{U}_{\eta}^{(s,2)} \, \hat{\mathcal{K}}_{\pm}^{(s-2)} (k\eta;1,c_{\s}) \, . \nonumber
\end{align}

Finally, just like in~\eqref{Usk}, we can transform the time differential operator $\tilde{U}_{\eta}^{(s,2)}$ into a momentum differential operator, i.e.
\bea \label{Us2k}
    \tilde{U}^{(s,2)}_\eta \quad\rightarrow\quad U^{(s,2)}_k (\eta) \equiv \sum_{m=0}^{s-2} \frac{a_m^{(s,2)}}{(c_{\s}\eta)^m} \left( \partial_k - \frac{4}{k} \right)^m \, ,
\eea
which finally gives
\begin{eBox}[nobreak=true]
\beq \label{eq:mixedpropfinal}
\begin{aligned}
	\mathcal{K}_{i_1\cdots i_sj_1j_2;\pm} (\bk,\eta;1,c_{\sigma}) = & \,\, (-i)^{s-2} \left( \sum_{\lambda=\pm 2} \epsilon^{\lambda}_{i_1\ldots i_s}({\bf \hat{k}}) \, \epsilon_{j_1j_2}^{-\lambda} ({\bf\hat{k}}) \right) \\
    & \qquad\quad \times \frac{4 \left| N_{s,2} \right|^2 (c_{\s}k)^{s-2}}{\Mpl^2 \, H^{s-3} \, k^3} a(\eta)^2 \, U_k^{(s,2)} (\eta) \, \hat{\mathcal{K}}_{\pm}^{(s-2)} (k\eta;1,c_{\s}) \, .
\end{aligned}
\eeq
\end{eBox}
This is the final form of the graviton mixed propagators that we will use in Section~\ref{sec:bispectra}.

\subsection{General expression}

It will be convenient for our construction to unify the inflaton and graviton mixed propagators derived above into the single general object
\begin{eBox}
\beq
\begin{aligned}\label{eq:general_mixed_prop}
	\mathcal{K}_{i_1\cdots i_s,I;\pm} (\bk,\eta; & c_3,c_{\sigma}) = \,\, (-i)^{s-|\lambda_3|} \left( \sum_{\lambda=\pm|\lambda_3|} \epsilon^{\lambda}_{i_1\ldots i_s}({\bf \hat{k}}) \, \epsilon_I^{-\lambda} ({\bf\hat{k}}) \right) \\
    & \times \frac{2^{|\lambda_3|} \left| N_{s,|\lambda_3|} \right|^2 (c_{\s}k)^{s-|\lambda_3|}}{\Mpl^{|\lambda_3|} \, H^{s-1-|\lambda_3|} \, (c_3k)^3} a(\eta)^{|\lambda_3|} \, U_k^{(s,|\lambda_3|)} (\eta) \, \hat{\mathcal{K}}_{\pm}^{(s-|\lambda_3|)} (k\eta;c_3,c_{\s}) \, .
\end{aligned}
\eeq
\end{eBox}
Here the choice $|\lambda_3|=0$ ($=2$), $c_3=c_s$ ($=1$), and $I=\{\}$ ($=\{j_1j_2\}$) corresponds to the inflaton (graviton). This general expression will be used to construct the general bispectra in Sec.~\ref{sec:bispectra}. Notice that it satisfies the reality condition for the Fourier-space bulk-to-boundary propagator of a real field, namely
\begin{equation}
    \mathcal{K}_{i_1\cdots i_s,I;\pm} (\bk,\eta; c_3,c_{\sigma}) = \bigg( \mathcal{K}_{i_1\cdots i_s,I;\mp} (-\bk,\eta; c_3,c_{\sigma}) \bigg)^* \, .
\end{equation}

\section{Generalized scalar seeds} \label{sec:generalizedseeds}

\begin{figure}[ht]
	\centering
	\begin{tikzpicture}[scale=1.3, every node/.style={scale=1.15}]
	\node  at (1.9,0.25){$\phi$};
	\node  at (-0.7,0.25){$\varphi$};
	\node  at (-1.9,0.25){$\varphi$};
	\node(int) at (0,-2.15){$\sigma$};
        \node(int) at (0.05,-2.75){$c_\sigma$};

	\draw[red,thick] (1.3,-1.7) -- (1.9,0);
	\draw[orange,thick] (-1.9,0) -- (-1.3,-1.7);
	\draw[orange,thick] (-0.7,0) -- (-1.3,-1.7);
	\draw[RoyalBlue, thick, dash pattern=on 6pt off 3pt]  (-1.3,-1.7) .. controls (-0.5,-2.6) and (0.50,-2.6) .. (1.3,-1.7);
	\node at (-1.9,-0.9){$c_1$};
	\node at (-0.7,-0.9){$c_2$};
        \node at (1.9,-0.9){$c_3$};

	\draw[line width=1.8pt,gray] (-2.7,0) -- (2.7,0);
	\end{tikzpicture}
	\caption{A schematic diagram of a general setup for the scalar seed -- the bispectrum of conformally coupled scalars with a massless scalar that linearly mixes with a massive scalar field. The sound speeds of each particle are labeled: $c_1$ and $c_2$ for the two conformally coupled scalars (not necessarily equal), $c_3$ for the massless scalar, and $c_\sigma$ for the exchanged massive scalar particle. }
	\label{fig:generalseed}
\end{figure}
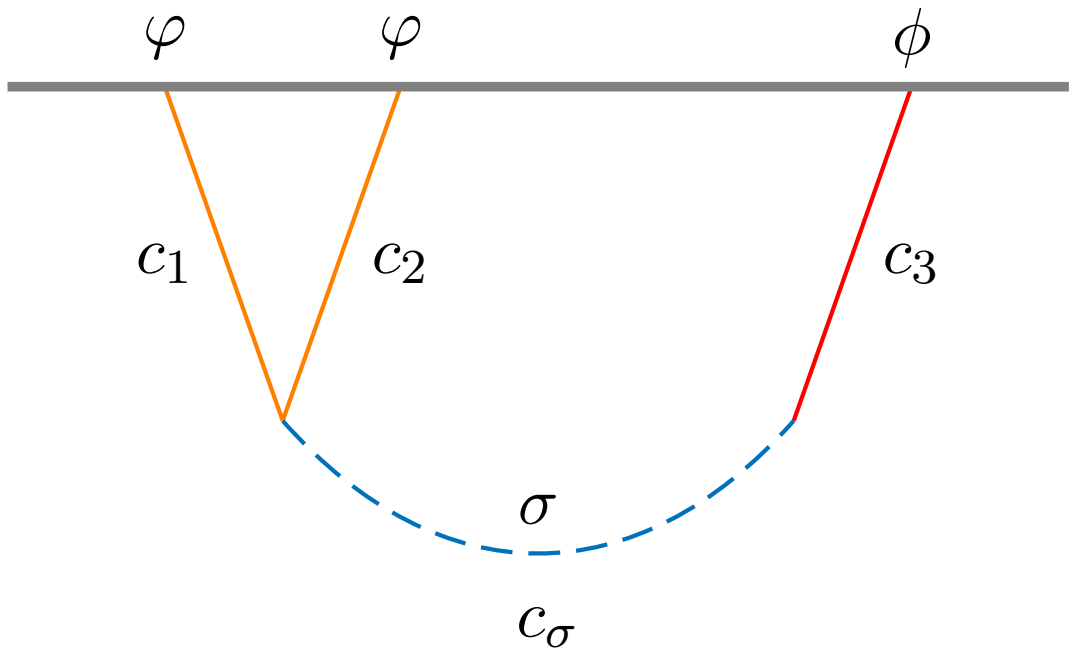

In Section~\ref{sec:mix-buildingblock} we defined a set of building blocks for the mixed propagator. In this section, we follow the same spirit and define analogous building blocks for the bispectra, which we call generalized scalar seeds. As shown schematically in Fig.\,\ref{fig:generalseed}, each external line (bulk-to-boundary propagator) carries a sound speed, $c_i$ with $i=1,2,3$, while the internal line (bulk-to-bulk propagator of the exchanged massive particle) has sound speed $c_\sigma$, with $c_i, c_\sigma \in (0,1]$.

The $n$-th generalized scalar seed is defined as
\begin{eBox}
\begin{equation} \label{eq:ggseed}
\begin{aligned}
    \mathcal{\hat I}^{(n)} (\{k_i\};\{c_i\},c_\sigma)
    &\equiv \frac{1}{c_{\s}k_3} \int_{-\infty}^{0}  \frac{d\eta}{\eta^2} \Big[\,
    e^{i(c_1 k_1+c_2 k_2)\eta} \,
    \hat\cG_+^{(n)} (k_3 \eta;c_3, c_\sigma)\\
    &~~~~~~~~~~~~~~~~~~~~
    -(-1)^n
    e^{-i(c_1 k_1+c_2 k_2)\eta} \, \hat\cG_-^{(n)} (k_3 \eta;c_3, c_\sigma)\Big]~,
\end{aligned}
\end{equation}
\end{eBox}
where $\{k_i\}$ and $\{c_i\}$ denote the triads of momenta and sound speeds respectively. The overall factor $(c_{\s}k_3)^{-1}$ ensures that $\mathcal{\hat I}^{(n)}$ is just a function of the dimensionless variable $u$ and the effective sound speed $\tilde c_s$, such that we can write\footnote{To see why this is the case, notice that the mixed propagator building blocks $\hat{\mathcal{K}}_{\pm}^{(n)}$ do, in fact, only depend on two variables: $c_{\s}k_3\eta$ and $\tilde{c}_s$. Then, a simple rescaling of the time variable $\eta$ in~\eqref{eq:ggseed} shows that $\mathcal{\hat I}^{(n)}$ just depends on $u$ and $\tilde{c}_s$.}
\bea \label{eq:tildecs_and_u}
    \mathcal{\hat I}^{(n)} (u,\tilde c_s) & \equiv \mathcal{\hat I}^{(n)} (\{k_i\};\{c_i\},c_\sigma) \, , \qquad\text{with}\qquad u\equiv \dfrac{c_\sigma k_3}{c_1 k_1+c_2 k_2} \quad\text{and}\quad \tilde{c}_s\equiv \dfrac{c_3}{c_\sigma} \, .
\eea

Applying the operator $\mathcal O_{k_3}+\mu^2+9/4$ to the building blocks in~\eqref{eq:ggseed}, we can either use~\eqref{eq:diffeq_of_mixed_p} and perform the time integral, or trade $\eta^2$ for $-\partial^2_{(c_1 k_1+c_2 k_2)}$ acting on the plane waves. Equating the two results we obtain
\bea
\label{eq:eq_for_ggseed}
\[ \Delta_{u} +\(\mu^2+ \frac{1}{4}\) \] \mathcal{\hat I}^{(n)} (u; \tilde{c}_s)
= \tilde{\alpha}_n \(\frac{u}{1+\tilde{c}_s u}\)^{n+1} ~,
\eea
where
\begin{align}
    \Delta_u & \equiv u^2(1-u^2)\partial^2_u-2u^3\partial_u \, , \\
    \tilde{\alpha}_n & \equiv (-i)^{n-1} n! \, \tilde{c}_s^2 \, .
\end{align}

For $c_1=c_2=c_3=c_s$, rescaling conformal time by $c_\sigma$ brings the seed and its equation to the form of Eqs.~(4.13)--(4.15) of Ref.~\cite{Pimentel:2022fsc}, with sound speed $c_s/c_\sigma$.\footnote{We use the mixed propagator~\eqref{mix-buildingblock}, without the extra $(-1)^n$ in the second term of Eq.~(4.2) of Ref.~\cite{Pimentel:2022fsc}. The relative sign in the seed~\eqref{eq:ggseed} is unchanged.} Here the three external sound speeds can be chosen independently. In particular, $\tilde c_s$ can take any positive value and $0<u<c_\sigma/\min\{c_1,c_2\}$ for $c_1\ne c_2$.\footnote{For $c_1=c_2$ we have $u\in(0,c_\sigma/c_1]$, with the upper limit reached at $k_3=k_{12}$.}

\begin{figure}[ht]
    \centering
    \begin{subfigure}[b]{0.3\textwidth}
        \centering
        \begin{tikzpicture}[scale=0.9]
            \node  at (1.9,0.3){$\phi$};
            \node  at (-0.7,0.3){$\varphi$};
            \node  at (-1.9,0.3){$\varphi$};
            \node(int) at (0,-2.15){$\sigma$};
            \node(int) at (0.05,-2.75){$c_\sigma$};
            \draw[thick] (1.3,-1.7) -- (1.9,0);
            \draw[thick] (-1.9,0) -- (-1.3,-1.7);
            \draw[thick] (-0.7,0) -- (-1.3,-1.7);
            \draw[thick, dash pattern=on 5pt off 2pt]  (-1.3,-1.7) .. controls (-0.5,-2.6) and (0.50,-2.6) .. (1.3,-1.7);
            \node at (-1.9,-0.9){$c_s$};
            \node at (-0.7,-0.9){$c_s$};
            \node at (1.9,-0.9){$c_t$};
            \draw[line width=1.5pt,gray] (-2.5,0) -- (2.5,0);
        \end{tikzpicture}
        \caption{}\label{fig:zzg_seed}
    \end{subfigure}
    \hspace{0.1cm}
    \begin{subfigure}[b]{0.3\textwidth}
        \centering
        \begin{tikzpicture}[scale=0.9]
            \node  at (1.9,0.3){$\phi$};
            \node  at (-0.7,0.3){$\varphi$};
            \node  at (-1.9,0.3){$\varphi$};
            \node(int) at (0,-2.15){$\sigma$};
            \node(int) at (0.05,-2.75){$c_\sigma$};
            \draw[thick] (1.3,-1.7) -- (1.9,0);
            \draw[thick] (-1.9,0) -- (-1.3,-1.7);
            \draw[thick] (-0.7,0) -- (-1.3,-1.7);
            \draw[thick, dash pattern=on 5pt off 2pt]  (-1.3,-1.7) .. controls (-0.5,-2.6) and (0.50,-2.6) .. (1.3,-1.7);
            \node at (-1.9,-0.9){$c_s$};
            \node at (-0.7,-0.9){$c_t$};
            \node at (1.9,-0.9){$c_s$};
            \draw[line width=1.5pt,gray] (-2.5,0) -- (2.5,0);
        \end{tikzpicture}
        \caption{}\label{fig:zzg_seed*}
    \end{subfigure}
    \hspace{0.1cm}
    \begin{subfigure}[b]{0.3\textwidth}
        \centering
        \begin{tikzpicture}[scale=0.9]
            \node  at (1.9,0.3){$\phi$};
            \node  at (-0.7,0.3){$\varphi$};
            \node  at (-1.9,0.3){$\varphi$};
            \node(int) at (0,-2.15){$\sigma$};
            \node(int) at (0.05,-2.75){$c_\sigma$};
            \draw[thick] (1.3,-1.7) -- (1.9,0);
            \draw[thick] (-1.9,0) -- (-1.3,-1.7);
            \draw[thick] (-0.7,0) -- (-1.3,-1.7);
            \draw[thick, dash pattern=on 5pt off 2pt]  (-1.3,-1.7) .. controls (-0.5,-2.6) and (0.50,-2.6) .. (1.3,-1.7);
            \node at (-1.9,-0.9){$c_s$};
            \node at (-0.7,-0.9){$c_t$};
            \node at (1.9,-0.9){$c_t$};
            \draw[line width=1.5pt,gray] (-2.5,0) -- (2.5,0);
        \end{tikzpicture}
        \caption{}\label{fig:zgg_seed}
    \end{subfigure}

    \begin{subfigure}[b]{0.3\textwidth}
        \centering
        \vspace{0.7em}
        \begin{tikzpicture}[scale=0.9]
            \node  at (1.9,0.3){$\phi$};
            \node  at (-0.7,0.3){$\varphi$};
            \node  at (-1.9,0.3){$\varphi$};
            \node(int) at (0,-2.15){$\sigma$};
            \node(int) at (0.05,-2.75){$c_\sigma$};
            \draw[thick] (1.3,-1.7) -- (1.9,0);
            \draw[thick] (-1.9,0) -- (-1.3,-1.7);
            \draw[thick] (-0.7,0) -- (-1.3,-1.7);
            \draw[thick, dash pattern=on 5pt off 2pt]  (-1.3,-1.7) .. controls (-0.5,-2.6) and (0.50,-2.6) .. (1.3,-1.7);
            \node at (-1.9,-0.9){$c_t$};
            \node at (-0.7,-0.9){$c_t$};
            \node at (1.9,-0.9){$c_s$};
            \draw[line width=1.5pt,gray] (-2.5,0) -- (2.5,0);
        \end{tikzpicture}
        \caption{}\label{fig:zgg_seed*}
    \end{subfigure}
    \hspace{0.1cm}
    \begin{subfigure}[b]{0.3\textwidth}
        \centering
        \begin{tikzpicture}[scale=0.9]
            \node  at (1.9,0.3){$\phi$};
            \node  at (-0.7,0.3){$\varphi$};
            \node  at (-1.9,0.3){$\varphi$};
            \node(int) at (0,-2.15){$\sigma$};
            \node(int) at (0.05,-2.75){$c_\sigma$};
            \draw[thick] (1.3,-1.7) -- (1.9,0);
            \draw[thick] (-1.9,0) -- (-1.3,-1.7);
            \draw[thick] (-0.7,0) -- (-1.3,-1.7);
            \draw[thick, dash pattern=on 5pt off 2pt]  (-1.3,-1.7) .. controls (-0.5,-2.6) and (0.50,-2.6) .. (1.3,-1.7);
            \node at (-1.9,-0.9){$c_t$};
            \node at (-0.7,-0.9){$c_t$};
            \node at (1.9,-0.9){$c_t$};
            \draw[line width=1.5pt,gray] (-2.5,0) -- (2.5,0);
        \end{tikzpicture}
        \caption{}\label{fig:ggg_seed}
    \end{subfigure}

    \caption{Scalar seeds for the five exchange diagrams: \ref{fig:zzg_seed} and~\ref{fig:zzg_seed*} correspond to $\langle\zeta\zeta\gamma\rangle$, \ref{fig:zgg_seed} and~\ref{fig:zgg_seed*} correspond to $\langle\zeta\gamma\gamma\rangle$, and~\ref{fig:ggg_seed} corresponds to $\langle\gamma\gamma\gamma\rangle$. The sound speeds for the inflaton, graviton, and massive particle, $c_s$, $c_t$, and $c_\sigma$ respectively, are indicated in the corresponding propagators.}
    \label{fig:fourseeds}
\end{figure}
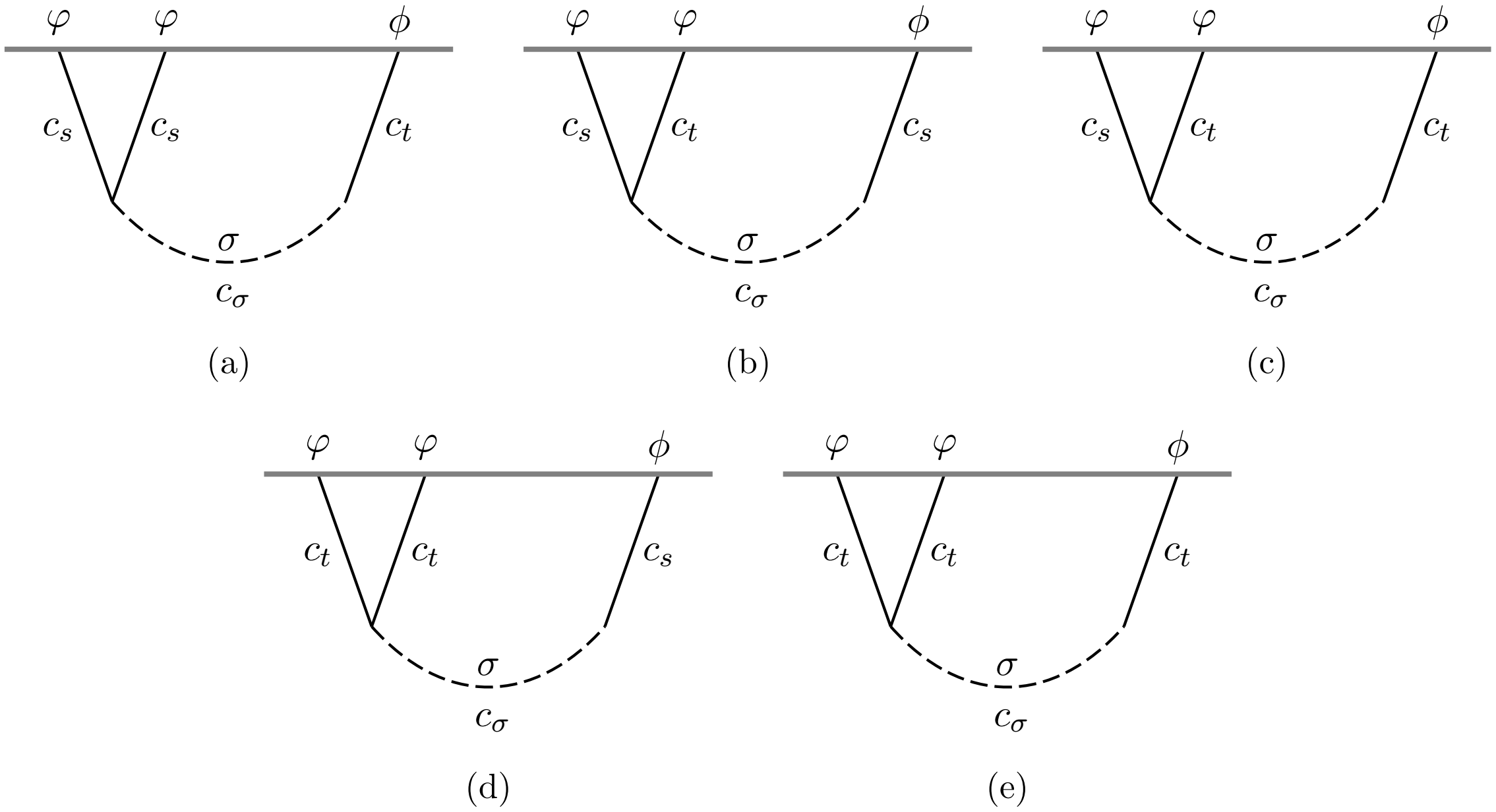

Before turning to the seeds for $\langle\zeta\zeta\gamma\rangle$, $\langle\zeta\gamma\gamma\rangle$ and $\langle\gamma\gamma\gamma\rangle$ in Fig.~\ref{fig:fourseeds}, let us discuss their common properties. The differential equation~\eqref{eq:eq_for_ggseed} has four potential singular points,
\begin{itemize}
    \item $u\to0$ or $k_3\to 0$, also known as the squeezed limit,
    \item $u\to1$ or $c_\sigma k_3=c_1k_1+c_2k_2$, which we refer to as the folded limit of the seed,
    \item $u \to -1$, where the partial energy $E_L\equiv c_1k_1+c_2k_2+c_\sigma k_3\to 0$ vanishes,
    \item $u\to -\tilde{c}_s^{-1}$, where the total energy $E_T\equiv\sum_{i=1}^3c_ik_i\to0$ vanishes.
\end{itemize}
When the two fields involved in the mixing have the same sound speed, $c_3=c_\sigma$, the partial- and total-energy singularities coincide.

\paragraph{Explicit solution}

As in \cite{Pimentel:2022fsc}, the solution for \eqref{eq:eq_for_ggseed} consists of the homogeneous part and the particular part
\bea \label{eq:solsseed}
\hat{\cal I}^{(n)}=\hat{\cal H}^{(n)}+\hat{\cal S}^{(n)}~.
\eea
We consider non-negative integer $n$ and real $\mu>0$.

\subparagraph{Homogeneous solution}
The homogeneous solution $\mathcal{\hat H}^{(n)}$ is obtained by directly solving the homogeneous part of \eqref{eq:eq_for_ggseed}, and is given by
\bea \label{homo-n}
\mathcal{\hat H}^{(n)}  = -\frac{\tilde{\alpha}_n}{2^{n+1}n!}\sum_{\pm}
C_{\pm}^{(n)} \( \frac{iu}{2\mu} \)^{\frac{1}{2}\pm i\mu} {}_{2}F_1
\[ \frac{1}{4}\pm \frac{i\mu}{2}, \frac{3}{4}\pm \frac{i\mu}{2}; 1 \pm {i\mu} ; u^2 \] \, .
\eea
This solution is responsible for the non-analytic behaviour of $\mathcal{\hat I}^{(n)}$ around $u=0$, and thus the two free coefficients can be fully fixed by imposing the boundary condition in this limit. We do so by matching the soft limit of \eqref{eq:ggseed} with the $u\to 0$ limit of $\hat{\cal H}^{(n)}$, finding
\bea\label{eq:CnBn}
C^{(n)}_\pm = (-i\mu)^{\frac{1}{2}\pm i\mu} \sqrt{\pi} \, \Xi_n(\mu, \tilde{c}_s)\times
\begin{cases}
 \left( 1 \mp \dfrac{i}{\sinh \pi\mu} \right) \dfrac{\Gamma(\frac{1}{2} \pm i\mu)}{\Gamma(1 \pm i\mu)} & \text{for even } n \\[16pt]
 \left( 1 \pm \dfrac{i}{\sinh \pi\mu} \right) \dfrac{\Gamma(\frac{1}{2} \pm i\mu)}{\Gamma(1 \pm i\mu)} & \text{for odd } n
\end{cases}~~,
\eea
where $\Xi_n$ here is defined as
\be \label{Xixin}
\Xi_n(\mu, x)  \equiv  \frac{\Gamma \(\frac{1}{2} +n -i\mu\)\Gamma \(\frac{1}{2} +n +i\mu\)}{\Gamma(n+1)} \,
{}_{2}F_1
\[ \frac{1}{2} +n -i\mu, \frac{1}{2} +n +i\mu; 1 +n ; \frac{1-x}{2} \] ~.
\ee
The matching is detailed in Appendix~\ref{app:seed_endpoints}. At fixed $\mu$, the two basis functions in~\eqref{homo-n} are independent of $n$. For a given parity of $n$ only the overall factor $\tilde\alpha_n\Xi_n(\mu,\tilde c_s)/(2^{n+1}n!)$ changes, whereas switching parity also changes the relative phase of the two branches.

\subparagraph{Particular solution around \texorpdfstring{$u=0$}{u=0}}
Expanding the source of~\eqref{eq:eq_for_ggseed} in powers of $u$ gives
\bea\label{eq:seed_source_series}
\left(\frac{u}{1+\tilde{c}_s u}\right)^{n+1}=\sum_{m=0}^{\infty}\frac{(m+n)!}{m!\, n!}(-\tilde{c}_s )^m u^{n+m+1}~.
\eea
We therefore look for a particular solution of the form
\bea \label{series-ntcs}
\mathcal{\hat S}^{(n)}(u) = \tilde{\alpha}_n \sum_{m=0}^{\infty} c_m^{(n)} u^{n+m+1}~.
\eea
Substituting this ansatz into the differential equation \eqref{eq:eq_for_ggseed}, we can find a recursive solution for the coefficients $c_m^{(n)}$, which gives
\bea \label{eq:cnm}
c_m^{(n)}= \sum_{l=0}^{\lfloor m/2\rfloor}
\frac{(-\tilde{c}_s)^{m-2l} (m+n)! /((m-2l)!n!)}{\[\(m+n+\frac{1}{2}\)^2 + \mu^2\]\[\(m+n-\frac{3}{2}\)^2 + \mu^2\]...\[\(m+n-2l+\frac{1}{2}\)^2 + \mu^2\]}~.
\eea
The expansion of the source in~\eqref{eq:seed_source_series} converges for $|u|<\tilde c_s^{-1}$. The radius of convergence of the particular solution~\eqref{series-ntcs}, however, is $R=\min\{1,\tilde c_s^{-1}\}$. Indeed, for $\tilde c_s<1$ the series solution has a logarithmic singularity at $u=1$, as we show below. This singularity cancels in the full solution. For $\tilde c_s>1$ the nearest singularity is instead at $u=-\tilde c_s^{-1}$.

\subparagraph{Solution beyond the radius of convergence}
The physical range extends beyond $R$ whenever $\max\{c_3,c_\sigma\}>\min\{c_1,c_2\}$. To cover this region, we follow Appendix~A of Ref.~\cite{Cabass:2024wob} and change variables to $z=1/u$ in~\eqref{eq:eq_for_ggseed}. We obtain
\bea\label{eq:seed_legendre}
\left[(z^2-1)\partial^2_z+2z\partial_z+\left(\mu^2+\frac{1}{4}\right)\right]\hat{\cal I}^{(n)}(z;\tilde{c}_s)=\tilde{\alpha}_n\left(\frac{1}{\tilde{c}_s+z}\right)^{n+1} \, ,
\eea
The full solution in this representation takes the form
\bea\label{eq:homo_z_n}
\hat{\cal I}^{(n)}(z)=c_{\cal P}^{(n)}{\cal P}_\nu(z)+c_{\cal Q}^{(n)}{\cal Q}_\nu(z)+\hat{\cal S}_{\rm reg}^{(n)}(z)~,
\eea
where $\mathcal P_\nu$ and $\mathcal Q_\nu$ are Legendre functions of degree $\nu=-\frac{1}{2}+i\mu$. Variation of constants gives the particular solution regular at $z=1$ and vanishing there,
\bea
\label{eq:parti_z_n}
\hat{\cal S}_{\rm reg}^{(n)}(z) &=& \tilde{\alpha}_n{\cal Q}_\nu(z)\int_1^z{\rm d}z'\,\frac{{\cal P}_\nu(z')}{(z'^2-1)(\tilde{c}_s+z')^{n+1}w(z')} \nn\\
&&\;- \tilde{\alpha}_n{\cal P}_\nu(z)\int_1^z{\rm d}z'\,\frac{{\cal Q}_\nu(z')}{(z'^2-1)(\tilde{c}_s+z')^{n+1}w(z')}\,\,,
\eea
where $w(z)=\mathcal P_\nu(z)\mathcal Q_\nu'(z)-\mathcal Q_\nu(z)\mathcal P_\nu'(z)=1/(1-z^2)$. The particular solutions~\eqref{series-ntcs} and~\eqref{eq:parti_z_n} differ by a homogeneous solution. Below we fix $c_{\cal P}^{(n)}$ and $c_{\cal Q}^{(n)}$ by matching the full scalar seed at $z=1$. The resulting expression applies for all $u>0$, including $u=R$.

\paragraph{Singularity structure} Having used the squeezed limit to fix the homogeneous solution, we now consider $u\to\pm1$ and $u\to-\tilde c_s^{-1}$.\footnote{Throughout this work, we analytically continue from positive to negative $u$ through the upper half-plane. The opposite choice only reverses the signs of the branch-dependent imaginary terms, leaving the physical region $u>0$ unaffected.} Table~\ref{tab:singularity_structure} summarizes the results.

\begin{table}[htbp]
\centering
\small
\renewcommand{\arraystretch}{1.6}

\newcolumntype{C}[1]{>{\centering\arraybackslash}m{#1}}

\renewcommand{\tabularxcolumn}[1]{m{#1}}

\begin{tabularx}{\textwidth}{@{} C{2.2cm} C{5.5cm} >{\raggedright\arraybackslash}X @{}}
\toprule
\textbf{$\boldsymbol{u}$} & \textbf{Kinematic configuration} & \centering\arraybackslash \textbf{Behavior of $\hat{\mathcal I}^{(n)}$} \tabularnewline
\midrule

$u \to 0$ & Squeezed limit $k_3 \to 0$ & Non-analytic oscillation: $\hat{\mathcal I}^{(n)} \sim u^{1/2 \pm i\mu}$. \\ \addlinespace[0.5em]

$u \to 1$ & ``Folded'' configuration $c_\sigma k_3 = c_1 k_1 + c_2 k_2$ & Regular: logarithmic divergences of the homogeneous and particular solutions cancel. \\ \addlinespace[0.5em]

$u \to -1$ & Partial-energy singularity $E_L=c_1 k_1\!+\!c_2k_2\!+\!c_\sigma k_3 \to 0$ &
$\tilde{c}_s \neq 1: \ \propto \log(1+u)$. \\ \addlinespace[0.0em]
& {\footnotesize ($E_L$ coincides with $E_T$ when $\tilde{c}_s = 1$)} & \renewcommand{\arraystretch}{1.2} $\tilde{c}_s = 1: \ \propto \left\{ \begin{array}{@{}l@{\quad}l} \log^2(1+u) & n=0 \\ (1+u)^{-n} & n \ge 1 \end{array} \right.$ \\ \addlinespace[1.5em]

$u \to -\tilde{c}_s^{-1}$ & Total-energy singularity $E_T =c_1 k_1\!+\!c_2k_2\!+\!c_3 k_3 \to 0$ &
\renewcommand{\arraystretch}{1.2} $\tilde{c}_s \neq 1: \ \propto \left\{ \begin{array}{@{}l@{\quad}l} (1+\tilde{c}_s u)\log(1+\tilde{c}_s u) & n=0 \\ \log(1+\tilde{c}_s u) & n=1 \\ (1+\tilde{c}_s u)^{-(n-1)} & n > 1 \end{array} \right.$ \\ \addlinespace[1em]
\bottomrule
\end{tabularx}

\caption{Singularity structure of $\hat{\mathcal I}^{(n)}$ for generic parameters. At the energy singularities we display only the leading non-analytic or divergent term. }
\label{tab:singularity_structure}
\end{table}

First, let us look at the homogeneous solution~\eqref{homo-n}.  As in Ref.~\cite{Pimentel:2022fsc}, we use the following behaviour of the hypergeometric functions as $u^2\to1$,
\be \label{hyperg-u1}
{}_{2}F_1
\[ \frac{1}{4}\pm \frac{i\mu}{2}, \frac{3}{4}\pm \frac{i\mu}{2}; 1 \pm {i\mu} ; u^2 \] \sim -\frac{\Gamma\(1 \pm {i\mu} \)}{\Gamma\(  \frac{1}{4}\pm \frac{i\mu}{2}\)\Gamma\(  \frac{3}{4}\pm \frac{i\mu}{2}\)} \log(1-u^2)~.
\ee
With the fixed coefficients $C^{(n)}_\pm$, the logarithmic singularity of $\mathcal{\hat H}^{(n)}$ at $u=1$ is given by
\bea \label{homo-nu1}
\mathcal{\hat H}^{(n)} \sim \frac{\tilde{\alpha}_n}{2^{n+1}n!} \, \Xi_n(\mu, \tilde{c}_s)\log(1-u)~.
\eea
For $c_1=c_2=c_\sigma$ this is the folded configuration $k_3=k_{12}$. More generally, at $u=1$ the energy of the exchanged particle equals the sum of the two external energies at the cubic vertex. The Bunch--Davies solution must be regular there~\cite{Arkani-Hamed:2018kmz}.
In the opposite limit, $u\to-1$, the homogeneous solution behaves as
\be \label{HnkT}
\mathcal{\hat H}^{(n)} \sim -\frac{\tilde\alpha_n}{2^{n+1}n!}\,\Xi_n(\mu,\tilde c_s)
\big[(-1)^n-i\cosh(\pi\mu)\big]\log(1+u)~,
\ee
which is the partial-energy singularity at $E_L=0$. For $\tilde c_s\ne1$ the homogeneous solution is regular at $E_T=0$.

Next, consider the particular solution~\eqref{series-ntcs}. As shown in Appendix~\ref{app:seed_endpoints}, its continuation to $u=1$ gives
\bea\label{eq:seed_Splus}
\mathcal{\hat S}^{(n)}
\sim -\frac{\tilde{\alpha}_n}{2^{n+1}n!} \, \Xi_n (\mu, \tilde{c}_s)
 \log(1-u)~,
\eea
which precisely cancels~\eqref{homo-nu1}. At $u=-1$ and for $\tilde c_s\ne1$, we find
\be\label{eq:seed_Sminus}
\hat{\cal S}^{(n)}\sim
\frac{(-1)^n\tilde\alpha_n}{2^{n+1}n!}\,
\Xi_n(\mu,-\tilde c_s)\log(1+u)~.
\ee
Combining this with~\eqref{HnkT}, we obtain the partial-energy singularity of the scalar seed,
\begin{equation}\label{kTpole-csigma}
\begin{aligned}
\hat{\cal I}^{(n)}\sim \frac{\tilde\alpha_n}{2^{n+1}n!}\Big\{
(-1)^n\big[\Xi_n(\mu,-\tilde c_s)-\Xi_n(\mu,\tilde c_s)\big]+i\cosh(\pi\mu)\,\Xi_n(\mu,\tilde c_s)\Big\}\log(1+u)~.
\end{aligned}
\end{equation}
The analytic continuation of the scalar seeds and the resulting expressions for the two sound speed regimes are discussed in Appendix~\ref{app:seed_endpoints}.2.

For practical purposes it is convenient to solve directly for the regular seed near $u=1$, thereby avoiding the cancellation of two large logarithms. Following Ref.~\cite{Cabass:2024wob}, we expand~\eqref{eq:eq_for_ggseed} in $x=1-u$. For general $n$ we find
\bea\label{eq:Inx}
\hat{\cal I}^{(n)}(x)=\frac{\tilde{\alpha}_n}{(1+\tilde{c}_s)^{n+1}}\sum^{\infty}_{m=0}d_m^{(n)}x^m\qquad \text{with}\quad x\equiv1-u~,
\eea
where
\bea
&&d_1^{(n)}=\frac{1}{2}\left[\beta_0^{(n)}-\left(\mu^2+\frac{1}{4}\right)d_0^{(n)}\right]~,\qquad d_2^{(n)}=\frac{1}{8}\left[\beta_1^{(n)}+\left(\frac{23}{4}-\mu^2\right)d_1^{(n)}\right]~,\nn\\
&&d_m^{(n)}=\frac{1}{2m^2}\bigg[\beta_{m-1}^{(n)}+\left(-\mu^2+m(5m-9)+\frac{15}{4}\right)d_{m-1}^{(n)}-2(m-2)(2m-3)d_{m-2}^{(n)}\nn\\
&&\qquad\qquad\qquad +(m-2)(m-3)d_{m-3}^{(n)}\bigg]\quad \text{for}\quad m\geq 3~,
\eea
with $\beta_0^{(n)}=1$ and, for $m\geq1$,
\bea
\beta_m^{(n)} = \sum_{l=0}^{\min(m,n+1)}\frac{(-1)^l(n+1)(n+m-l)!}{l!(m-l)!(n-l+1)!}\left(\frac{\tilde c_s}{1+\tilde{c}_s}\right)^{m-l}~.
\eea
To fix $d_0^{(n)}$, we match~\eqref{eq:Inx} to the sum of~\eqref{homo-n} and~\eqref{series-ntcs} in their common domain, for instance at $u_*=\tfrac12\min\{1,\tilde c_s^{-1}\}$, using the first derivative if necessary. The expansion~\eqref{eq:Inx} is regular at $u=1$ and converges for $|1-u|<1$. We can now fix the coefficients in~\eqref{eq:homo_z_n}. Since $\mathcal Q_\nu$ diverges logarithmically at $z=1$, while $\mathcal P_\nu(1)=1$ and~\eqref{eq:parti_z_n} vanishes there, we have $c_{\cal Q}^{(n)}=0$ and $c_{\cal P}^{(n)}=\tilde\alpha_n d_0^{(n)}/(1+\tilde c_s)^{n+1}$.

Let us now consider the total-energy singularity at $u=-\tilde c_s^{-1}$ for $\tilde c_s\ne1$. Since the coefficient of $\partial_u^2$ in~\eqref{eq:eq_for_ggseed} is nonzero there, the most singular terms give
\bea \label{eq:limppIn}
\frac{\partial^2\hat{\cal I}^{(n)}}{\partial u^2}\sim \frac{i^{n-1} n!}{\tilde{c}_s^{n-1}} \frac{\tilde{c}_s^{4}}{\tilde{c}_s^2-1}\left(\frac{1}{1+\tilde{c}_s u}\right)^{n+1}~.
\eea
For $n=0$, integrating twice gives
\bea\label{eq:lim-tcsI0}
\hat{\cal I}^{(0)}(u)=\hat{\cal I}^{(0)}(-\tilde c_s^{-1})
-i\frac{\tilde c_s^3}{\tilde c_s^2-1}(1+\tilde c_s u)\log(1+\tilde c_s u)
+O(1+\tilde c_s u)~.
\eea
The seed has a finite limit on each sheet at $E_T=0$, while its first derivative diverges logarithmically.
For $n=1$, we obtain
\bea\label{eq:lim-tcsI1}
\hat{\cal I}^{(1)}\sim -\frac{\tilde{c}_s^2}{\tilde{c}_s^2-1}\log(1+\tilde{c}_s u)~.
\eea
For $n>1$, integrating \eqref{eq:limppIn}, we find that
\bea\label{eq:lim-tcsIn}
\hat{\cal I}^{(n)}\sim  i^{n-1}\frac{ \,\Gamma(n-1)}{{\tilde{c}_s}^{n-3}({\tilde{c}_s}^2-1)}\left(\frac{1}{1+\tilde{c}_s u}\right)^{n-1}~.
\eea

We can also understand the origin of these two singularities directly from the time integral~\eqref{eq:ggseed}. At early times the equation of motion~\eqref{eq:diffeq_of_mixed_p} for the mixed propagator admits a homogeneous solution describing the free propagation of the massive field with frequency $c_\sigma k_3$. Linear mixing also forces the massive field to oscillate at the frequency $c_3 k_3$ of the external field. Combining these oscillations with those of the other two external legs at the cubic vertex, we find that the integrand on each time branch contains terms proportional to
\begin{equation*}
\frac{e^{\pm i(c_1k_1+c_2k_2+c_\sigma k_3)\eta}}{-\eta}
=\frac{e^{\pm iE_L\eta}}{-\eta}
\qquad\text{and}\qquad
(-\eta)^{n-2}e^{\pm i(c_1k_1+c_2k_2+c_3k_3)\eta}
=(-\eta)^{n-2}e^{\pm iE_T\eta}~.
\end{equation*}
The first term integrates to the partial-energy logarithm, while the second gives the total-energy singularities in~\eqref{eq:lim-tcsI0}--\eqref{eq:lim-tcsIn}. See Appendix~\ref{app:seed_endpoints}, in particular~\eqref{Knc3csigma1-early}, for the derivation of the early-time expansion.

Finally, for $\tilde c_s=1$ the partial- and total-energy singularities coincide. Near $u=-1$ both derivative terms in~\eqref{eq:eq_for_ggseed} contribute at leading order, giving
\be\label{eq:seed_coincident}
2\partial_u\left[(1+u)\partial_u\hat{\cal I}^{(n)}\right]
\sim\frac{(-1)^{n+1}\tilde\alpha_n}{(1+u)^{n+1}}~.
\ee
Since the homogeneous solution has at most a single logarithm, the leading singularity comes entirely from the particular solution. Integrating~\eqref{eq:seed_coincident} twice gives, for $n=0$,
\be
\mathcal{\hat S}^{(0)}(u)\sim -\frac{i}{4}\log^2(1+u)~,
\ee
and for $n\geq1$,
\be \label{InkT}
\mathcal{\hat S}^{(n)}(u)\sim \frac{\tilde{\alpha}_n}{2n^2}\frac{(-1)^{n+1}}{(1+u)^n}~,
\ee
corresponding to an $n$-th order pole in $E_T$ for the seed. For $n\geq1$, inserting the early-time limit of Eq.~(A.16) of Ref.~\cite{Pimentel:2022fsc} with $k\eta\to c_\sigma k_3\eta$ into~\eqref{eq:ggseed} gives
\be
\mathcal{\hat I}^{(n)}\sim -\frac{i}{4n}
\int_{-\infty}^0 \frac{d\eta}{c_3 k_3\eta^2} (-c_3 k_3\eta)^{n+1} \[ e^{iE_T\eta} +(-1)^n e^{-iE_T\eta} \]
= -\frac{\tilde{\alpha}_n}{2n^2} \(\frac{c_3k_3}{E_T}\)^n
~,
\ee
in agreement with~\eqref{InkT}, since $c_3k_3/E_T=u/(1+u)$.

\vspace{5pt}
Having established the general case, we now discuss the scalar seeds for $\langle\zeta\zeta\gamma\rangle$, $\langle\zeta\gamma\gamma\rangle$, and $\langle\gamma\gamma\gamma\rangle$ in the following subsections.

\subsection[Scalar seeds for \texorpdfstring{$\langle\zeta\zeta\gamma\rangle$}{ζζγ}]{Scalar seeds for \texorpdfstring{$\boldsymbol{\langle\zeta\zeta\gamma\rangle}$}{ζζγ}}

The correlation function $\langle \zeta\zeta\gamma\rangle$ receives two distinct contributions, which can be generated from the scalar seeds shown in Figs.~\ref{fig:zzg_seed} and \ref{fig:zzg_seed*}.

\subsubsection{Helicity-2 exchange}\label{sec:zzg}

First, we analyze the scalar seed for $\langle \zeta\zeta\gamma\rangle$, as shown in Fig.\,\ref{fig:zzg_seed}, where $c_1 = c_2 = c_s$ corresponds to the two inflatons, and $c_3 = c_t \equiv 1$ represents the $\gamma$-$\sigma$ linear mixing. The $n$-th generalized scalar seed~\eqref{eq:ggseed} in this case is
\bea \label{eq:scalarseed_ggz}
    \mathcal{\hat I}^{(n)} (u,\tilde{c}_s) = \frac{1}{c_{\s}k_3} \int_{-\infty}^{0}  \frac{d\eta}{\eta^2} \Big[\,
    e^{ic_sk_{12}\eta} \,
    \hat\cG_+^{(n)} (k_3 \eta; 1,c_\sigma) -(-1)^n
    e^{-ic_sk_{12}\eta} \, \hat\cG_-^{(n)} (k_3 \eta;1, c_\sigma)\Big]~.
\eea
The dimensionless variable and the effective sound speed are
\bea
u = \frac{c_\sigma k_3}{c_s k_{12}} \in (0, {c_\sigma}/{c_s}]\quad \text{and} \quad {\tilde c}_s = \frac{1}{c_\sigma} \in [1, +\infty)~,
\eea
where the upper limit of the physical region of $u$ corresponds to the folded configuration $k_{12}=k_3$.
Here $R=c_\sigma$, so for $c_s<1$ the physical range extends beyond the radius of convergence of~\eqref{series-ntcs}. One can use~\eqref{eq:homo_z_n} and~\eqref{eq:parti_z_n} in this region.

\begin{figure}[htbp]
  \centering
  \includegraphics[height=0.238\textheight]{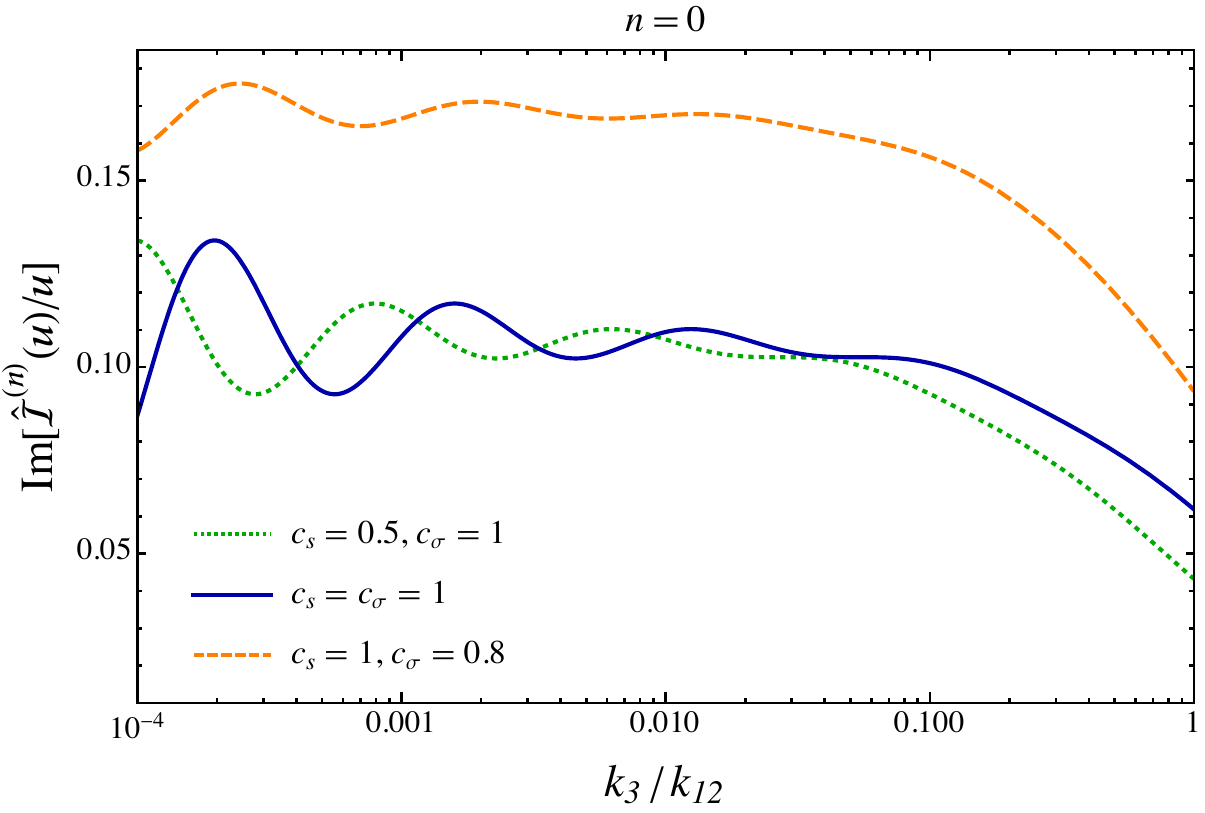}
  \hfill
  \includegraphics[height=0.238\textheight]{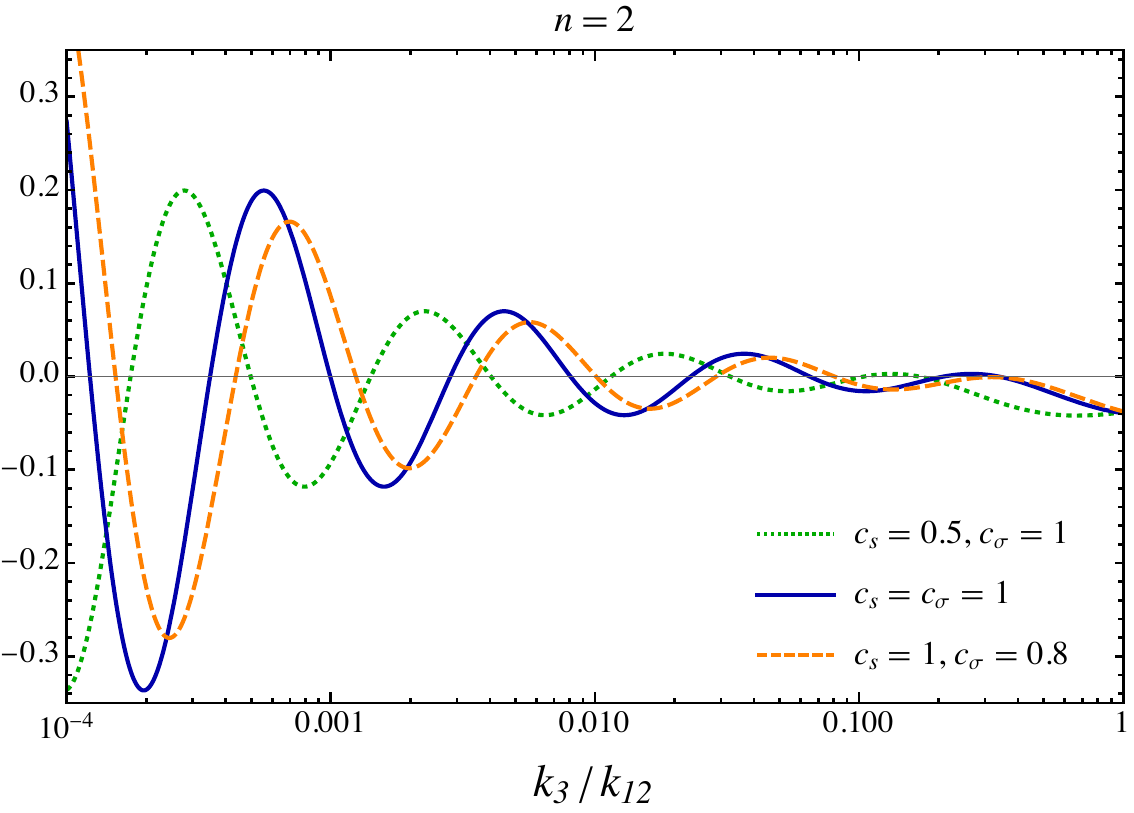}
  \caption{Analytical solutions of the scalar seeds of $\langle\zeta\zeta\gamma\rangle$ ($c_1=c_2=c_s,\;c_3=1$) for $n=0$ ({\it left}) and $n=2$ ({\it right}), with $\mu=3$ and the sound speeds shown in the legend. }
  \label{fig:scalarseeds_zzg}
\end{figure}

Fig.~\ref{fig:scalarseeds_zzg} shows the generalized scalar seeds for different values of $n$, $c_s$ and $c_\sigma$. In the squeezed limit the oscillations from $\hat{\cal H}^{(n)}$ reflect the production of massive particles. The particular solution~\eqref{series-ntcs}, which gives the analytic EFT contribution, starts at order $u^{n+1}$ and is thus increasingly suppressed as $n$ increases.

\subsubsection{Helicity-0 exchange}
In Fig.\,\ref{fig:zzg_seed*}, we consider the case with $c_1=c_3=c_s$ and $c_2=c_t\equiv1$. This is the scalar seed for the diagram generated by $\phi$-$\sigma$ linear mixing and $\phi\gamma\sigma$ cubic coupling terms. For $c_s< 1$, the dimensionless argument and the effective sound speed are given by
\bea
u = \frac{c_\sigma k_3}{c_s k_1+k_2} \in (0, {c_\sigma}/{c_s})\quad \text{and} \quad {\tilde c}_s = \frac{c_s}{c_\sigma}~,
\eea
where the upper endpoint is approached as $k_2\to0$. Unlike the helicity-2 case, $\tilde c_s$ can now take any positive value. Although $\tilde c_s u<1$ throughout the physical region, for $c_s<c_\sigma$ this region includes $u\geq1$. One can use the regular expansion~\eqref{eq:Inx} near $u=1$ and the Legendre representation~\eqref{eq:homo_z_n}--\eqref{eq:parti_z_n} beyond it.

For $c_s = 1$, we instead have
\bea\label{eq:5.36}
u = \frac{c_\sigma k_3}{k_{12}} \in (0, {c_\sigma}]\,, \qquad {\tilde c}_s = \frac{1}{c_\sigma} \in [1, +\infty)~,
\eea
where the upper limit corresponds to the folded configuration $k_{12}=k_3$. This reduces to the setup of Section~\ref{sec:zzg} with $c_s=1$.

\subsection[Scalar seeds for \texorpdfstring{$\langle\zeta\gamma\gamma\rangle$}{ζγγ} and \texorpdfstring{$\langle\gamma\gamma\gamma\rangle$}{γγγ}]{Scalar seeds for \texorpdfstring{$\boldsymbol{\langle\zeta\gamma\gamma\rangle}$}{ζγγ} and \texorpdfstring{$\boldsymbol{\langle\gamma\gamma\gamma\rangle}$}{γγγ}}
In the helicity-2 exchange channel of $\langle\zeta\gamma\gamma\rangle$, the scalar leg sits on the cubic vertex (Fig.~\ref{fig:zgg_seed}), so $c_1=c_s$ and $c_2=c_3=c_t\equiv1$. When $c_s<1$, this yields
\bea
u = \frac{c_\sigma k_3}{c_s k_1+k_2} \in (0,c_\sigma/c_s)\,,
\qquad
\tilde c_s = \frac{1}{c_\sigma} \in [1,+\infty)~,
\eea
where $u$ approaches $c_\sigma/c_s$ as $k_2\to0$. Just as in Section~\ref{sec:zzg}, the physical range of $u$ therefore extends past the radius of convergence $R=c_\sigma$.

By contrast, helicity-0 exchange places the scalar leg on the mixing vertex (Fig.~\ref{fig:zgg_seed*}). With $c_1=c_2=c_t\equiv1$ and $c_3=c_s$, the dependence on $c_s$ enters the scalar seed only through $\tilde c_s$:
\bea\label{eq:zgg*_u_tcs}
u = \frac{c_\sigma k_3}{k_{12}} \in (0,c_\sigma]\,,
\qquad
\tilde c_s = \frac{c_s}{c_\sigma} \in (0,+\infty)~.
\eea
In the folded configuration $k_{12}=k_3$, $u$ reaches its maximum $c_\sigma\leq R$; at $c_\sigma=1$, this corresponds to $u=1$, where~\eqref{eq:Inx} is used.

At $c_s=1$, both contributions to $\langle\zeta\gamma\gamma\rangle$ reduce to the same $u$ and $\tilde c_s$ as in~\eqref{eq:5.36}. The same expressions carry over directly to $\langle\gamma\gamma\gamma\rangle$ (Fig.~\ref{fig:ggg_seed}), where $c_1=c_2=c_3=c_t\equiv1$ and only helicity-2 exchange contributes.

\section{The graviton collider bispectra} \label{sec:bispectra}

Our goal now is to find differential operators which map the seed functions defined in Section~\ref{sec:generalizedseeds} to the three-point correlators with any combination of external inflatons and gravitons. Here we derive a general formula for these correlators, and in Appendix~\ref{app:Bispectra} we apply it case by case.

Consider
\begin{equation}
    \langle O_{I_1,{\bf k}_1} O_{I_2,{\bf k}_2} O_{I_3,{\bf k}_3} \rangle \, ,
\end{equation}
where $O$ is a generic symbol denoting either a massless scalar $\phi$ or a graviton $\gamma$, and $I_a$ are the spatial indices of such fields (none for $\phi$, two for $\gamma$). For convenience, we will strip off the momentum-conserving delta functions and the polarization tensors of external gravitons from correlation functions, which we will indicate with a prime:\footnote{We will have for example
\begin{equation}
    \langle  \gamma_{i_1 i_2, {\bf k}_1} \gamma_{j_1 j_2, {\bf k}_2} \phi_{{\bf k}_3} \rangle = (2\pi)^3 \delta^{(3)} \left( {\bf k}_1 + {\bf k}_2 + {\bf k}_3 \right) \sum_{\lambda_{1,2}=\pm 2} \left( \epsilon_{i_1 i_2}^{\lambda_1} \epsilon_{j_1 j_2}^{\lambda_2} \right)^* \langle \gamma_{{\bf k}_1}^{\lambda_1} \gamma_{{\bf k}_2}^{\lambda_2} \phi_{{\bf k}_3}\rangle ' \, .
\end{equation} }
\begin{equation}
    \langle O_{I_1,{\bf k}_1} O_{I_2,{\bf k}_2} O_{I_3,{\bf k}_3} \rangle = (2\pi)^3 \delta^{(3)} \left( {\bf k}_1 + {\bf k}_2 + {\bf k}_3 \right) \sum_{\lambda_{1,2,3}} \left( \epsilon_{I_1}^{\lambda_1} \epsilon_{I_2}^{\lambda_2} \epsilon_{I_3}^{\lambda_3} \right)^* \langle O_{{\bf k}_1}^{\lambda_1} O_{{\bf k}_2}^{\lambda_2} O_{{\bf k}_3}^{\lambda_3}\rangle ' \, .
\end{equation}

We take the field with label 3 to be linearly mixed with the massive spinning field $\sigma$, so $\lambda_3$ will be the exchanged helicity mode. In turn, this mode couples via a cubic vertex with the fields with labels 1 and 2. From Section~\ref{sec:couplings} we see that the general form of such a cubic coupling is
\begin{equation} \label{eq:generalcubic}
    \frac{1}{a^{s+n_{s_1}+n_{s_2}}} \partial^{n_{s_1}}_K \partial^{n_{t_1}}_t O_{I,{\bf k}_1} \partial^{n_{s_2}}_L \partial^{n_{t_2}}_t O_{J,{\bf k}_2} \hat{\sigma}_{i_1\ldots i_s} \, ,
\end{equation}
where the powers $n_s\in\mathbb{N}_0$ denote the number of spatial derivatives, $n_t\in\{0,1\}$ the number of time derivatives, and we are ignoring the coupling constants (we will recover them in Section~\ref{Phenomenology}). The labels $I$, $J$, $K$ and $L$ denote sets of spatial indices that are contracted among them and with $\sigma$ in a way that depends on the specific coupling. The three-point function coming from the cubic coupling~\eqref{eq:generalcubic} is
\begin{align}
    \langle & O_{I_1,{\bf k}_1} O_{I_2,{\bf k}_2} O_{I_3,{\bf k}_3}\rangle = (2\pi)^3 \delta^{(3)} \left( {\bf k}_1 + {\bf k}_2 + {\bf k}_3 \right) \, i (i{\bf k}_1)^{n_{s_1}}_K (i{\bf k}_2)^{n_{s_2}}_L \nonumber \\
    & \times \int_{-\infty}^0 \frac{\rd\eta}{a(\eta)^{s+n_T-4}} \Bigg[ \partial^{n_{t_1}}_{\eta} K^{\phi/\gamma}_{I,I_1;+} (c_1k_1,\eta) \, \partial^{n_{t_2}}_{\eta} K^{\phi/\gamma}_{J,I_2;+} (c_2k_2,\eta) \, \mathcal{K}_{i_1\ldots i_s,I_3;+} (\bk_3,\eta;c_3,c_{\sigma}) \label{eq:3ptf_general} \\
    & \qquad - \partial^{n_{t_1}}_{\eta} K^{\phi/\gamma}_{I,I_1;-} (c_1k_1,\eta) \, \partial^{n_{t_2}}_{\eta} K^{\phi/\gamma}_{J,I_2;-} (c_2k_2,\eta) \, \mathcal{K}_{i_1\ldots i_s,I_3;-} (\bk_3,\eta;c_3,c_{\sigma}) \Bigg] + \text{perms.} \, , \nonumber
\end{align}
where $n_T\equiv n_{s_1}+n_{s_2}+n_{t_1}+n_{t_2}$ is the total number of derivatives of the cubic vertex. The permutations should be carried out among identical external legs.

Substituting the mixed propagators~\eqref{eq:general_mixed_prop}, using also~\eqref{eq:GravKprop}, and stripping out the delta function and the external polarization tensors, we have
\begin{align}
    & \langle O_{{\bf k}_1}^{\lambda_1} O_{{\bf k}_2}^{\lambda_2} O_{{\bf k}_3}^{\lambda_3}\rangle ' = i \frac{(-ic_{\s}k_3)^{s-|\lambda_3|}}{(c_3k_3)^3} (i{\bf k}_1)^{n_{s_1}}_K (i{\bf k}_2)^{n_{s_2}}_L \epsilon_I^{\lambda_1} (\hat{\mathbf{k}}_1) \epsilon_J^{\lambda_2} (\hat{\mathbf{k}}_2) \epsilon_{i_1\ldots i_s}^{\lambda_3} (\hat{\mathbf{k}}_3) \frac{2^{|\lambda_3|} \left| N_{s,|\lambda_3|} \right|^2}{\Mpl^{2n_{\g}} H^{s-1-|\lambda_3|}} \nonumber \\
    & \times \int_{-\infty}^0 \frac{\rd\eta}{a(\eta)^{s-|\lambda_3|+n_T-4}} U_{k_3}^{(s,|\lambda_3|)} (\eta) \bigg[ \partial^{n_{t_1}}_{\eta} K^{\phi}_+ (c_1k_1,\eta) \, \partial^{n_{t_2}}_{\eta} K^{\phi}_+ (c_2k_2,\eta)  \hat{\mathcal{K}}^{(s-|\lambda_3|)}_+ (k_3\eta;c_3,c_{\sigma}) - (\text{c.c.}) \bigg] \nonumber \\
    & + \text{perms.} \, ,
\end{align}
where $n_{\g}$ is the number of external gravitons in the correlator. It will be convenient to pack the internal polarization tensors and their contracted momenta into a polarization structure defined as
\begin{equation}
    \mathcal{P}(\{\lambda_i\},\{\hat{\mathbf{k}}_i\}) \equiv (\hat{{\bf k}}_1)^{n_{s_1}}_K (\hat{{\bf k}}_2)^{n_{s_2}}_L \epsilon_I^{\lambda_1} (\hat{\mathbf{k}}_1) \epsilon_J^{\lambda_2} (\hat{\mathbf{k}}_2) \epsilon_{i_1\ldots i_s}^{\lambda_3} (\hat{\mathbf{k}}_3) \, .
\end{equation}
In addition, we can express the bulk-to-boundary propagators of fields 1 and 2 in terms of plane waves using the relation
\bea \label{eq:modefcts_planewaves}
    \partial^n_\eta K_\pm^\phi(c_a k, \eta)= \frac{H^2}{2 c_a^3 k^3}\left(\pm i c_a k\right)^n \left(1-n-k\partial_k\right) e^{\pm i c_a k \eta} \, ,
\eea
which can be understood as a ``weight shifting'' from conformally coupled to massless mode functions. We get
\begin{align}
    \langle O_{{\bf k}_1}^{\lambda_1} O_{{\bf k}_2}^{\lambda_2} & O_{{\bf k}_3}^{\lambda_3}\rangle ' = i \frac{ (-ic_{\s}k_3)^{s-|\lambda_3|} (ik_1)^{n_{s_1}} (ik_2)^{n_{s_2}} (ic_1k_1)^{n_{t_1}} (ic_2k_2)^{n_{t_2}} }{\big( c_1k_1c_2k_2c_3k_3 \big)^3} \, \mathcal{P}(\{\lambda_i\},\{\hat{\mathbf{k}}_i\}) \nonumber \\
    & \times \mathcal{A}_{s,|\lambda_3|}^{(n_{\gamma},n_T)} \, \mathcal{W}_{12}^{(n_{t_1},n_{t_2})} \int_{-\infty}^0 \rd\eta \, \eta^{s-|\lambda_3|+n_T-4} \, U_{k_3}^{(s,|\lambda_3|)} (\eta) \label{eq:gralcorraux} \\
    & \times \bigg[ e^{i (c_1k_1+c_2k_2) \eta} \, \hat{\mathcal{K}}^{(s-|\lambda_3|)}_+ (k_3\eta;c_3,c_{\sigma}) - (-1)^{n_{t_1}+n_{t_2}} \times (\text{c.c.}) \bigg] + \text{perms.} \, , \nonumber
\end{align}
where we have defined the weight-shifting operator $\mathcal{W}_{12}^{(n_{t_1},n_{t_2})}$ and the overall numerical factor $\mathcal{A}_{s,|\lambda|}^{(n_{\gamma},n_T)}$ as
\begin{align}
    \mathcal{W}_{12}^{(n_{t_1},n_{t_2})} & \equiv \left(1-n_{t_1}-k_1\partial_{k_1}\right) \left(1-n_{t_2}-k_2\partial_{k_2}\right) \, , \\[5pt]
    \mathcal{A}_{s,|\lambda|}^{(n_{\gamma},n_T)} & \equiv \frac{(-1)^{s+n_T} \, 2^{|\lambda|} \left| N_{s,|\lambda|} \right|^2 H^{n_T+1}}{4\Mpl^{2n_{\g}}} \, . \label{eq:num_fac_bisp}
\end{align}

The next step is to substitute the $U_{k_3}^{(s,|\lambda|)}$ differential operator using~\eqref{Usk} and~\eqref{Us2k}. Ultimately we want to express the correlator in terms of the generalized scalar seeds defined in Section~\ref{sec:generalizedseeds}, but our integrals contain a different power of $\eta$ compared to~\eqref{eq:ggseed}. To adjust for this, we transform the excess powers of conformal time into a momentum differential operator, namely
\begin{equation} \label{eq:etaforderivs}
    \eta^p \, e^{\pm i(c_1k_1+c_2k_2)\eta} \quad\rightarrow\quad \left( \frac{\partial_{k_1}}{\pm ic_1} \right)^p e^{\pm i(c_1k_1+c_2k_2)\eta} \, .
\end{equation}
These momentum derivatives can be pulled out of the integral and combined with those of $U_{k_3}^{(s,|\lambda|)}$. We get
\begin{align}
    \langle O_{{\bf k}_1}^{\lambda_1} & O_{{\bf k}_2}^{\lambda_2} O_{{\bf k}_3}^{\lambda_3}\rangle ' = -i \frac{ (-c_{\s}k_3)^{s-|\lambda_3|} k_1^{n_{s_1}} k_2^{n_{s_2}} (c_1k_1)^{n_{t_1}} (c_2k_2)^{n_{t_2}} }{\big( c_1k_1c_2k_2c_3k_3 \big)^3} \, \mathcal{P}(\{\lambda_i\},\{\hat{\mathbf{k}}_i\}) \nonumber \\
    & \times \mathcal{A}_{s,|\lambda_3|}^{(n_{\gamma},n_T)} \, \mathcal{W}_{12}^{(n_{t_1},n_{t_2})} \sum_{m=0}^{s-|\lambda_3|} a_m^{(s,|\lambda_3|)} \left( \frac{i}{c_{\s}} \right)^m \left( \partial_{k_3} - \frac{2+|\lambda_3|}{k_3} \right)^m \left( \frac{\partial_{k_1}}{c_1} \right)^{s-|\lambda_3|+n_T-2-m} \nonumber \\
    & \times \int_{-\infty}^0 \frac{\rd\eta}{\eta^2} \bigg[ e^{i (c_1k_1+c_2k_2) \eta} \, \hat{\mathcal{K}}^{(s-|\lambda_3|)}_+ (k_3\eta;c_3,c_{\sigma}) - (-1)^{s-|\lambda_3|} \times (\text{c.c.}) \bigg] + \text{perms.} \, ,
\end{align}
where we have used that $s+n_{s_1}+n_{s_2}$ is always even and that $a_m^{(s,|\lambda|)}=0$ unless $m$ and $s$ have the same parity. The derivatives of $k_3$ and $k_1$ collectively encode the action of $U_{k_3}^{(s,|\lambda|)}$, which relates the spinning mode functions to the scalar ones. For this reason we pack them together into a spin-raising operator defined as
\begin{equation}
    \mathcal{D}_{13}^{(s,|\lambda|,n_T)} \equiv - \sum_{m=0}^{s-|\lambda|} a_m^{(s,|\lambda|)} \left(\frac{i}{c_{\s}}\right)^m \left( \partial_{k_3} - \frac{2+|\lambda|}{k_3} \right)^m \left( \frac{\partial_{k_1}}{c_1} \right)^{s-|\lambda|+n_T-2-m} \, .
\end{equation}
We are finally ready to use~\eqref{eq:ggseed} and~\eqref{eq:tildecs_and_u} to express the time integrals in terms of generalized scalar seeds,
\begin{eBox}
\begin{equation} \label{eq:bispectrafinal}
\begin{aligned}
    \langle O_{{\bf k}_1}^{\lambda_1} O_{{\bf k}_2}^{\lambda_2} O_{{\bf k}_3}^{\lambda_3}\rangle ' = & \,\, i \frac{ (-c_{\s}k_3)^{s-|\lambda_3|} k_1^{n_{s_1}} k_2^{n_{s_2}} (c_1k_1)^{n_{t_1}} (c_2k_2)^{n_{t_2}} }{\big( c_1k_1c_2k_2c_3k_3 \big)^3} \, \mathcal{P}(\{\lambda_i\},\{\hat{\mathbf{k}}_i\}) \\
    & \times \mathcal{A}_{s,|\lambda_3|}^{(n_{\gamma},n_T)} \, \mathcal{W}_{12}^{(n_{t_1},n_{t_2})} \, \mathcal{D}_{13}^{(s,|\lambda_3|,n_T)} c_{\s}k_3 \, \hat{\mathcal{I}}^{(s-|\lambda_3|)} (u,\tilde c_s) + \text{perms.}
\end{aligned}
\end{equation}
\end{eBox}

This formula is one of the main results of this paper---it computes any scalar, tensor or mixed bispectrum from single exchange of a massive spinning field. In Appendix~\ref{app:Bispectra} we use this formula to compute all such scalar-scalar-tensor, scalar-tensor-tensor, and tensor-tensor-tensor bispectra arising from the interactions derived in Section~\ref{sec:couplings}.

\section{Phenomenology}\label{Phenomenology}

In this section we analyze the collider tensor bispectra from a phenomenological point of view. Subsections~\ref{sec:pheno_ζζγ}, \ref{sec:pheno_ζγγ}, and \ref{sec:pheno_γγγ} are devoted to $\langle\zeta\zeta\gamma\rangle$, $\langle\zeta\gamma\gamma\rangle$, and $\langle\gamma\gamma\gamma\rangle$ respectively, and the two former are in turn divided into helicity-2 and helicity-0 exchange. For each type of contribution we first give an upper bound on the size of the signals by estimating the $f_{\rm NL}$ parameters, and then we study the bispectrum shapes focusing on the cases in which the signal is potentially observable.

Regarding the signal sizes, our goal is to obtain a parametric estimate of $f_{\rm NL}$, which we define in the subsections below.
Before proceeding, let us briefly comment on how we do this in five steps. First, we restrict the analysis to $c_{\sigma}\simeq 1$ for simplicity. Second, the overall $H$ and $\Mpl$ powers coming from the propagators can be extracted from~\eqref{eq:num_fac_bisp}. Third, for the scalar-tensor bispectra we need to add the factor~\eqref{eq:pi_zeta_trans} that transforms the external scalars $\phi$ of~\eqref{eq:bispectrafinal} into the comoving curvature perturbations $\zeta$. Fourth, the bispectra~\eqref{eq:bispectrafinal} need to be multiplied by the appropriate coupling constants defined in Section~\ref{sec:couplings}, taking into account the different normalization of the graviton in that section. Fifth and last, the seed function $\hat{\mathcal{I}}^{(n)}$ in~\eqref{eq:bispectrafinal} introduces a nontrivial dependence on $c_s$---which can be conveniently read off from the in-in integral---and on $\mu$. We obtain the mass dependence by inspecting the solution in Section~\ref{sec:generalizedseeds}, and find that it is given by a factor
\begin{equation}
\begin{aligned}
    g(\mu)\equiv
    \left\{ \begin{aligned}
        \, \hat{\mathcal{S}}^{(n)} & \sim \mu^{-2} \, , \\
        \, \hat{\mathcal{H}}^{(n)} & \sim \mu^{2n-1/2} \times \begin{cases}
        e^{-\pi\mu} \qquad &\text{for } c_1+c_2>1 \, , \\
        e^{-\pi\mu/2} &\text{for } c_1+c_2 \ll 1 \, .
        \end{cases}
    \end{aligned} \right.
\end{aligned}
\end{equation}

\subsection[\texorpdfstring{$\langle\zeta\zeta\gamma\rangle$}{ζζγ}]{\texorpdfstring{$\boldsymbol{\langle\zeta\zeta\gamma\rangle}$}{ζζγ}} \label{sec:pheno_ζζγ}

First, we consider the tensor-scalar-scalar correlation function. We define the $f_{\rm NL}$ parameter as
\begin{equation}
    f_{\rm NL}^{\zeta\zeta\gamma} \equiv \left. \frac{\langle\zeta_{{\bf k}_1}^{\phantom\lambda}\zeta_{{\bf k}_2}^{\phantom\lambda}\gamma_{{\bf k}_3}^{\lambda}\rangle'}{P_\zeta^2(k)} \right|_{k_1=k_2=k_3=k} \, ,
\end{equation}
where the power spectrum $P_{\zeta}(k)$ was defined in~\eqref{eq:zetaPS} and the bispectrum is evaluated at the equilateral triangle. The helicity label $\lambda$ is omitted in $f_{\rm NL}^{\zeta\zeta\gamma}$---we are only interested in estimating this parameter, so it will not play any role. The shape function is in turn defined as
\begin{align}
    S^\lambda(k_1,k_2,k_3) \equiv ( k_1k_2k_3 )^2 \langle\zeta_{{\bf k}_1}^{\phantom\lambda}\zeta_{{\bf k}_2}^{\phantom\lambda}\gamma_{{\bf k}_3}^{\lambda}\rangle'  \, ,
\end{align}
and it encodes the characteristic angular dependence of the cubic interaction, ${\cal E}^\lambda(\hat{\bf k}_2\cdot\hat{\bf k}_3)\hat{P}_s^{|\lambda|}(\hat{\bf k}_2\cdot\hat{\bf k}_3)$. Since we are not considering parity violation, the results for $\lambda=\pm2$ are identical. We discuss the diagrams with graviton and inflaton linear mixing separately.

\subsubsection{Helicity-2 exchange}

We start with the diagrams in which $\sigma$ linearly mixes with a graviton and hence exchanges its helicity-2 mode, corresponding to Figure~\ref{fig:zzg} and computed explicitly in Appendix~\ref{subsection:zzg_h2}.

\paragraph{Size of NG}

First we estimate $f_{\rm NL}^{\zeta\zeta\gamma}$ from helicity-2 exchange and constrain its possible value using the bounds on the couplings derived in Sec.~\ref{subsubsection: naturalness}.
The diagrams at hand combine the linear mixing $\xi_s$ and a cubic vertex $\pi\pi\s$. The estimates corresponding to each of the possible cubic vertices are shown in Table~\ref{tab:fNLzzg-h2}.
As a reference, experiments like Simons Observatory and LiteBIRD have a forecasted sensitivity of $\sigma \left( f_{\rm NL}^{\zeta\zeta\gamma} \right) \sim \mathcal{O}(0.1-1)$ for local-type templates that peak around the squeezed limit~\cite{SimonsObservatory:2018koc,Duivenvoorden:2019ses,Shiraishi:2019yux}.\footnote{Dedicated forecasts for the exchange shapes studied here are not yet available. \label{ft:fNL_estimates}}
Our bounds fall below this sensitivity threshold for $c_s\simeq 1$ in all cases, but quickly loosen as the inflaton speed of sound decreases.
In fact, they yield $|f_{\rm NL}^{\zeta\zeta\gamma}|\gtrsim \mathcal{O}(0.1)$ for $c_s\lesssim 0.5$ in the $s=2$ case, and for $c_s\lesssim 0.2$ in the $s=3,4$ case. Taking the mass suppression $g(\mu)$ into account and pushing $c_s$ down to its theoretical bound, $c_s\simeq 0.01$, the coupling $\Lambda_2$ yields a potentially detectable signal for the reasonable mass range $\mu\lesssim 5$.
Our estimates are similar in size to those of~\cite{Lee:2016vti} for spin-2 exchange, but for higher spins we find that larger signals are possible thanks to the use of mixed propagators, which allows for linear mixing operators of lower dimension (cf. Section~\ref{sec:quad_vert}).

\begin{table}[t]
    \centering
    \small
    \setlength{\tabcolsep}{4pt}
    \renewcommand{\arraystretch}{2.3}

    \begin{adjustbox}{max width=\linewidth}
    \begin{tabular}{@{}ccccc@{}}
        \toprule
        Spin
        & \makecell{Cubic\\coupling}
        & $|f_{\rm NL}^{\zeta\zeta\gamma}|\sim g(\mu)\times$
        & $|f_{\rm NL}^{\zeta\zeta\gamma}|\lesssim g(\mu)\times$
        \\
        \midrule

        \multirow{2}{*}{$2$}
        & $\tilde\xi_2$
        & $\displaystyle
            \frac{1}{c_s^{1/2}}
            \left(\frac{\xi_2}{H}\right)^2
        $
        & $\displaystyle
            \frac{1}{c_s^{1/2}}
            \min\!\left\{
                1,\frac{4\times 10^{-3}}{c_s^3}
            \right\}
        $
        \\[4pt]

        & $\Lambda_2$
        & $\displaystyle
            \frac{\sqrt r}{\Delta_\zeta c_s^{7/2}}
            \frac{\xi_2}{H}
            \left(\frac{H}{\Lambda_2}\right)^2
        $
        & $\displaystyle
            \frac{10^{-3}}{c_s^3}
            \min\!\left\{
                1,\frac{0.06}{c_s^{3/2}}
            \right\}
        $
        \\[4pt]

        \makecell{Odd $s\geq3$}
        & $\Lambda_s$
        & $\displaystyle
            \frac{\sqrt r}{\Delta_\zeta c_s^{s+3/2}}
            \frac{\xi_s}{H}
            \left(\frac{H}{\Lambda_s}\right)^s
        $
        & $\displaystyle
            \min\!\left\{
                    \frac{4000}{c_s^{3/2}},
                    \frac{1}{c_s^2}
                    \left(\frac{0.02}{c_s}\right)^{s-1}
            \right\}
        $
        \\[4pt]

        \makecell{Even $s\geq4$}
        & $\Xi_s$
        & $\displaystyle
            \frac{\sqrt r}{\Delta_\zeta c_s^{s+3/2}}
            \frac{\xi_s}{H}
            \left(\frac{H}{\Xi_s}\right)^{s-1}
        $
        & $\displaystyle
            \min\!\left\{
                    \frac{4000}{c_s^{3/2}},
                    \frac{1}{c_s^2}
                    \left(\frac{0.02}{c_s}\right)^{s-2}
            \right\}
        $
        \\[4pt]

        \bottomrule
    \end{tabular}
    \end{adjustbox}

    \caption{
        Parametric estimates and upper bounds on
        $f_{\rm NL}^{\zeta\zeta\gamma}$
        for helicity-2 exchange.
        The last column uses the bounds~\eqref{eq:couplingbounds} together with $r<0.03$, leaving the $\mu$ and $c_s$ dependence explicit.
    }
    \label{tab:fNLzzg-h2}
\end{table}

\paragraph{Shape of NG}

We now consider the shape function $S^\lambda(k_1,k_2,k_3)$.
The non-analytic squeezed-limit oscillations encode the mass of the
exchanged field, while its polarization structure carries information
about spin. We use the
ordering $\langle\zeta_{{\bf k}_1}\zeta_{{\bf k}_2}\gamma_{{\bf k}_3}^{\lambda}\rangle'$,
so that $k_3\to0$ corresponds to a soft graviton.
\vskip 4pt
\noindent
{\it The squeezed limit }---
We first consider helicity-2 exchange in the squeezed limit. Taking $k_3\to 0$ in \eqref{eq:zzg_h2_s2a}, \eqref{eq:zzg_h2_s2b} and \eqref{eq:zzg_h2_s>2even} we find that for even spins the non-analytic contribution to the shape function behaves as
\begin{align}
\lim_{k_3\to0}S^\lambda(k_1,k_2,k_3)
&\sim
\left(\frac{k_3}{k_2}\right)^{1/2}
{\cal E}^\lambda(\hat{\bf k}_2\cdot\hat{\bf k}_3)
\hat{P}_s^2(\hat{\bf k}_2\cdot\hat{\bf k}_3)
\cos\left[
\mu \log\left(\frac{k_3}{k_2}\right)
+\tilde{\delta}_s
\right] \, ,
\end{align}
where ${\cal E}^{\lambda}$ and $\hat{P}_s^2$ were defined below Eq.~\eqref{eq:eps_contr_q}. For odd spins, the leading contributions from the
two permutations ($k_1\leftrightarrow k_2$) cancel.
Expanding the full expression~\eqref{eq:zzg_h2_s>2odd} to first order in
$k_3/k_2$, as detailed in Appendix~\ref{app:oddzzg}, we obtain
\begin{align}\label{eq:oddzzg_shape}
\lim_{k_3\to0}S^\lambda\sim
\left(\frac{k_3}{k_2}\right)^{3/2}
{\cal E}^\lambda
\bigg\{
\hat{R}_s
\cos\left[
\mu\log\left(\frac{k_3}{k_2}\right)
+\tilde{\delta}_s
\right]
-
\hat{Q}_s
\sin\left[
\mu\log\left(\frac{k_3}{k_2}\right)
+\tilde{\delta}_s
\right]
\bigg\},
\end{align}
where we have suppressed the common argument
$\hat{\bf k}_2\cdot\hat{\bf k}_3$ of
${\cal E}^\lambda$, $\hat{R}_s$, and $\hat{Q}_s$
for brevity. The angular functions $\hat{R}_s$ and $\hat{Q}_s$
are defined as
\begin{equation}
\begin{aligned}\label{eq:oddzzg_angles}
\hat{R}_s(x)
& \equiv
(s+2)\hat{P}_{s-1}^2(x)
-\left[
1+\frac{2s+5}{(s+5/2)^2+\mu^2}
\right]x\hat{P}_s^2(x) \, , \\
\hat{Q}_s(x)
& \equiv
\frac{2\mu}{(s+5/2)^2+\mu^2}
x\hat{P}_s^2(x) \, .
\end{aligned}
\end{equation}
In both cases, the phase is given by
$\tilde{\delta}_s=\mu\log(c_\sigma/4c_s)+\delta_s$.
For $s=2$, $\delta_s$ is given by
\begin{eqnarray}
    \delta_{2a}=\arg\left[\frac{(1+i\sinh\pi\mu)(9+2i\mu)}{{\Gamma(-i\mu)^{-1}\Gamma\left(-\frac{3}{2}-i\mu\right)}}\right]~~\text{and}~~\delta_{2b}=\arg\left[\frac{(1+i\sinh\pi\mu)(9+2i\mu)(1-2i\mu)}{{\Gamma(-i\mu)^{-1}\Gamma\left(-\frac{3}{2}-i\mu\right)}}\right] \, ,
\end{eqnarray}
where the subscripts $a$ and $b$ label the cubic interactions $\dot\phi\partial_{ij}\phi\sigma_{ij}$ and $\phi\partial_{ij}\phi\sigma_{ij}$, respectively. For $s>2$, $\delta_s$ is given by
\begin{equation}\label{eq:oddzzg_phase}
\delta_s =
\begin{cases}
\displaystyle
\arg\!\left[(1+i\sinh\pi\mu)
\frac{(2s+5+2i\mu)(2s-3-2i\mu)}
{\Gamma(-i\mu)^{-1}\Gamma\!\left(-\frac{3}{2}-i\mu\right)}
\right]
& \text{for even } s\,, \\[1.2em]
\displaystyle
\arg\!\left[(1-i\sinh\pi\mu)
\frac{5+2s+2i\mu}
{\Gamma(-i\mu)^{-1}\Gamma\!\left(-\frac{3}{2}-i\mu\right)}
\right]
& \text{for odd } s\,.
\end{cases}
\end{equation}
One may notice that, for odd-spin exchange, the oscillatory feature in the squeezed limit $k_3 \to 0$ is suppressed by an additional factor $k_3/k_2$. This suppression, already pointed out in~\cite{Lee:2016vti}, arises from a cancellation between the two permutations $({\bf k}_1 \leftrightarrow {\bf k}_2)$, which can be readily seen from the parity of the associated Legendre functions. For this reason, in the following we focus our discussion on spin-2 and -4 exchange.

\begin{figure}[htbp]
  \centering
  \includegraphics[width=1\textwidth]{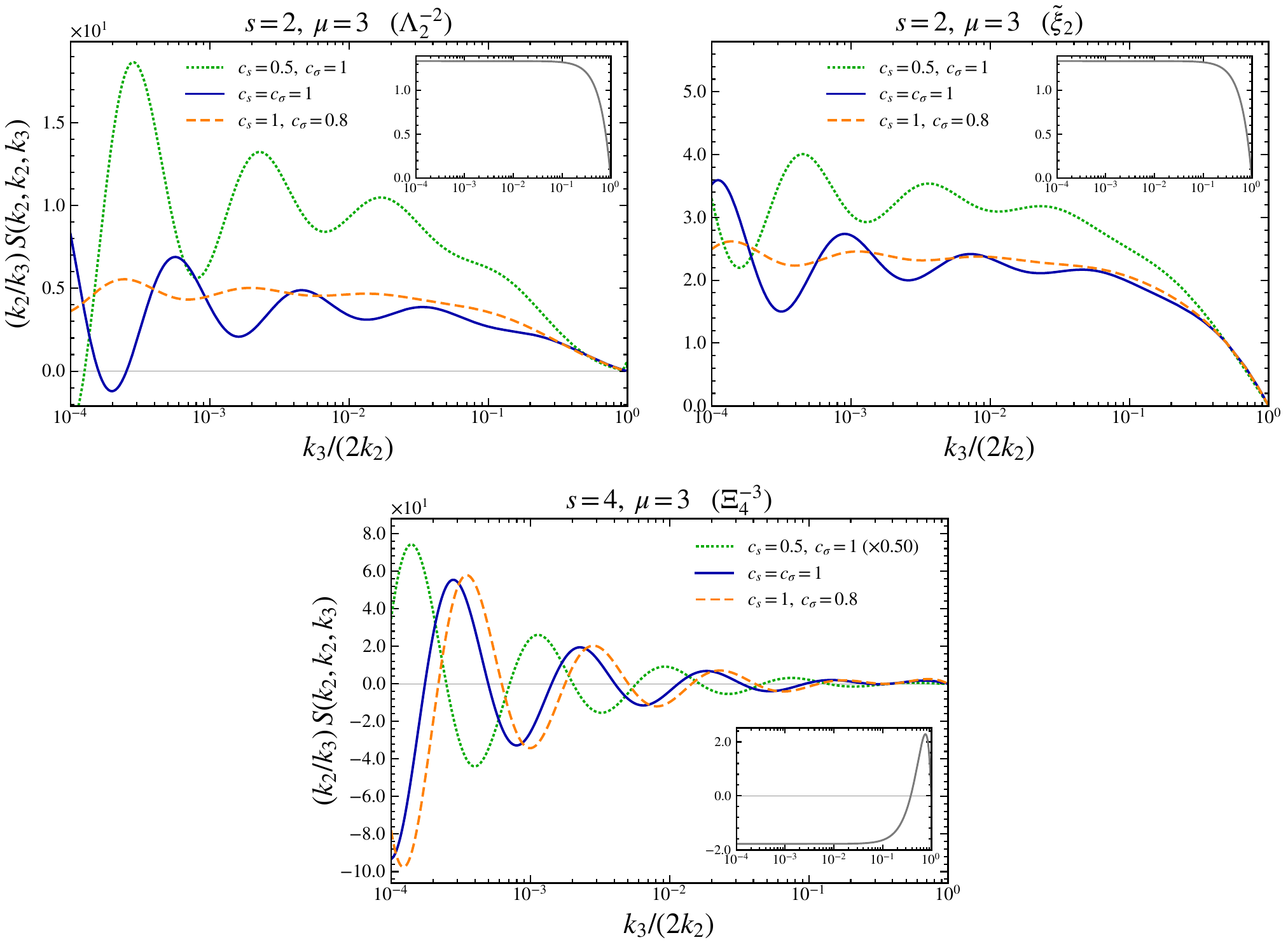}
  \caption{
  Shape functions of $\langle\zeta\zeta\gamma\rangle$ from helicity-2 exchange of spin-2 (\textit{upper left} and \textit{upper right}) and spin-4 (\textit{bottom}) fields through the cubic interactions with couplings $\Lambda_2^{-2}$, $\tilde{\xi}_2$, and $\Xi_4^{-3}$, respectively, in the isosceles configuration $k_1=k_2$, with $\mu=3$ and the sound speeds indicated in the legends. Each shape is normalized to unity in the equilateral configuration $k_1=k_2=k_3$. For display, the green dotted curve in the \textit{bottom} panel is further multiplied by $0.5$. The insets show the angular factor $\mathcal{E}^{2}(\hat{\mathbf{k}}_2\cdot\hat{\mathbf{k}}_3)\hat{P}_s^{2}(\hat{\mathbf{k}}_2\cdot\hat{\mathbf{k}}_3)$ as a function of $k_3/(2k_2)$.}
  \label{fig:sfzzg}
\end{figure}

Fig.~\ref{fig:sfzzg} shows the shape functions of $\langle\zeta\zeta\gamma\rangle$ from spin-2 and -4 exchange in the isosceles-triangle configuration, $k_1=k_2$, for several choices of the sound speeds. In both cases, one can clearly identify the non-analytic oscillations in the squeezed limit $k_3\to 0$.
In the two upper panels of Fig.~\ref{fig:sfzzg}, one can also observe a smooth background contribution on top of which the non-analytic oscillations are superimposed. This analytic part arises from integrating out the massive field, leading to an effective local $\pi\pi\gamma$ vertex. In the squeezed limit, the analytic part scales as
\begin{align}
\lim_{k_3\to0}S^\lambda(k_1,k_2,k_3)
\sim
{\cal E}^\lambda(\hat{\bf k}_2\cdot\hat{\bf k}_3)
\hat{P}_s^2(\hat{\bf k}_2\cdot\hat{\bf k}_3)
\times
\begin{cases}
\dfrac{k_3}{k_2}, & s=2,\\[8pt]
\left(\dfrac{k_3}{k_2}\right)^{s+1},
& \text{even }s\geq4.
\end{cases}
\end{align}
Thus, for spin-2 exchange, the analytic contribution to $(k_2/k_3)\times S$ approaches a constant in the squeezed limit, whereas for spin-4 exchange it is further suppressed by $(k_3/k_2)^4$ (as shown in the bottom panel), making the signal almost entirely dominated by the non-analytic part.

\vskip 4pt
\noindent
{\it Low-speed collider }--- An interesting phenomenon is the so-called low-speed collider, which arises in the scalar collider bispectrum $\langle\zeta\zeta\zeta\rangle$ when the mass of the exchanged particle is $m \ll c_{\s}H/c_s$~\cite{Jazayeri:2022kjy}. In that case, the sound-horizon exit of the short $\zeta$ mode, taking place when $c_s k_S/a(\eta_S)=H$, can occur before the time when the long mode's physical momentum of the exchanged field drops below its mass and begins to decay, i.e. $c_\sigma k_L/a(\eta_L)=m$. During the time interval $\eta_S<\eta<\eta_L$, the short mode of $\zeta$ interacts with the long mode of the massive field as if the latter was massless, leading to a relative growth of the three-point function in that interval. Furthermore, the signal peaks when the two characteristic times coincide, $\eta_S=\eta_L$, corresponding to a resonance at $k_L/k_S\sim {\cal O}(1)\,c_s m/(c_\sigma H)$.

\begin{figure}[htbp]
  \centering
\includegraphics[width=1\textwidth]{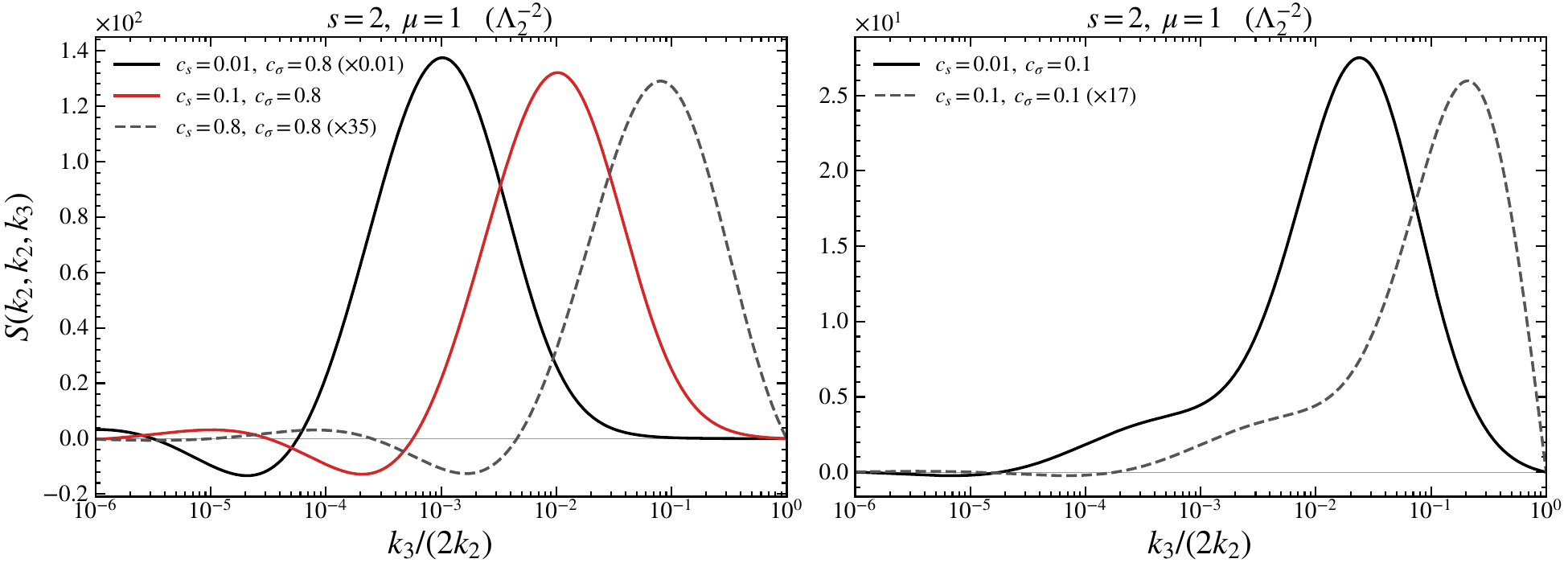}
\includegraphics[width=1\textwidth]{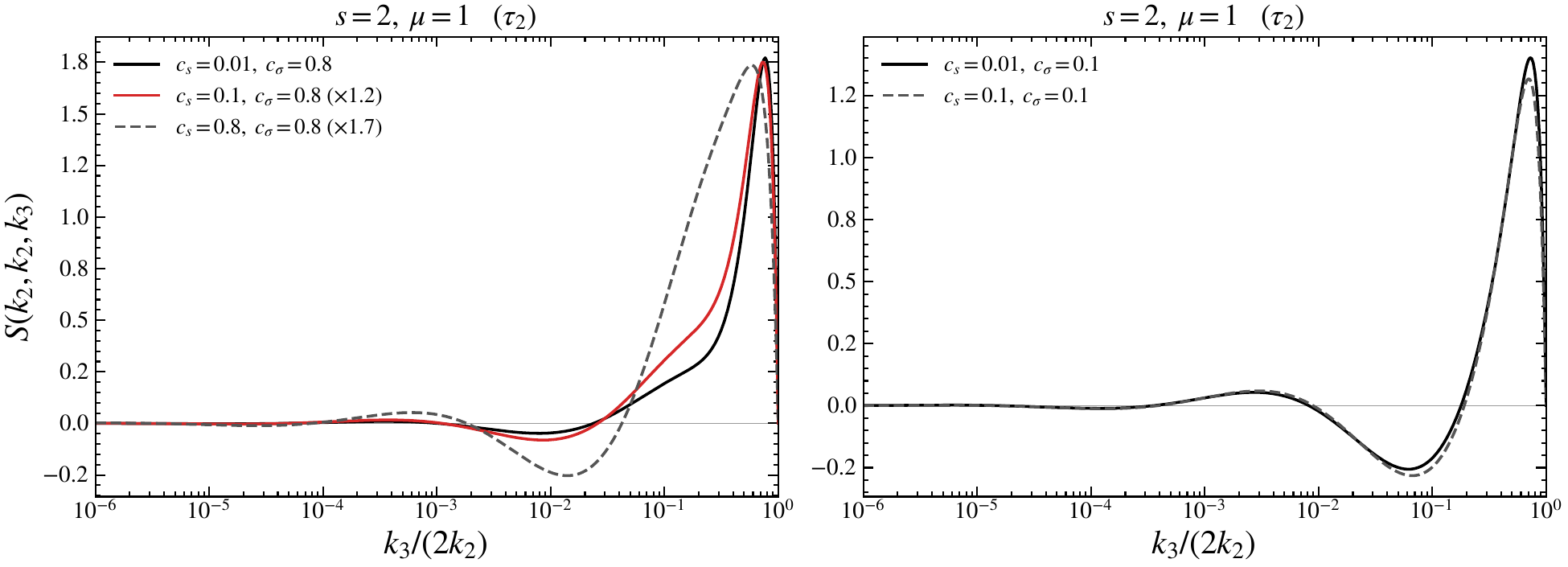}
  \caption{Shape functions of $\langle \zeta\zeta\gamma\rangle$ from helicity-2 ({\it top}) and helicity-0 ({\it bottom}) exchange of a spin-2 field in the isosceles-triangle configuration, $k_{1}=k_{2}$, with $\mu=1$, $c_\sigma=0.8$ ({\it left}) and $c_\sigma=0.1$ ({\it right}), for different values of $c_s$. The plots are normalized to unity in the equilateral configuration, $k_{1}=k_{2}=k_{3}$. Additional rescalings are applied as indicated in the legends. In the top panels, the ultra-squeezed signal and the low-speed signal can be seen in the regimes $k_{3}/k_{2}\ll c_{s}m/(c_\sigma H)$ and $k_{3}/k_{2}\sim c_{s}m/(c_\sigma H)$, respectively. In the bottom panels, the low-speed collider behavior is absent.}
  \label{fig:lowspeed}
\end{figure}

The $\langle\zeta\zeta\gamma\rangle$ collider bispectrum from helicity-2 exchange has the same cubic vertex structure as the purely scalar bispectrum $\langle\zeta\zeta\zeta\rangle$, so it should also manifest this low-speed collider behavior.
The upper panels of Figure~\ref{fig:lowspeed} confirm this: they show that when the sound-speed ratio $c_s/c_\s$ is lowered, the peak of the $\langle\zeta\zeta\gamma\rangle$ bispectrum moves according to $k_3/k_2\sim {\cal O}(1)\,c_s m/(c_\sigma H)$, while the oscillations that match the standard cosmological collider signal are pushed to the ultra-squeezed limit $k_3/k_2\ll c_s m/(c_\sigma H)$, just as expected from~\cite{Jazayeri:2022kjy}. We will see in the next subsections that this is the only bispectrum that exhibits the low-speed collider behavior.

\vskip 4pt
\noindent
{\it Angular dependence }--- Another characteristic feature of the signal from spinning particle exchange is its angular dependence. For a first glimpse, the gray curves in the sub-panels of Fig.~\ref{fig:sfzzg} illustrate the characteristic angular dependence ${\cal E}^2(\hat{\bf k}_2\cdot\hat{\bf k}_3)\hat{P}_s^2(\hat{\bf k}_2\cdot\hat{\bf k}_3)$ in the isosceles configuration, which highlights how this angular structure shapes the bispectrum.

\begin{figure}[htbp]
  \centering
  \includegraphics[width=0.8\textwidth]{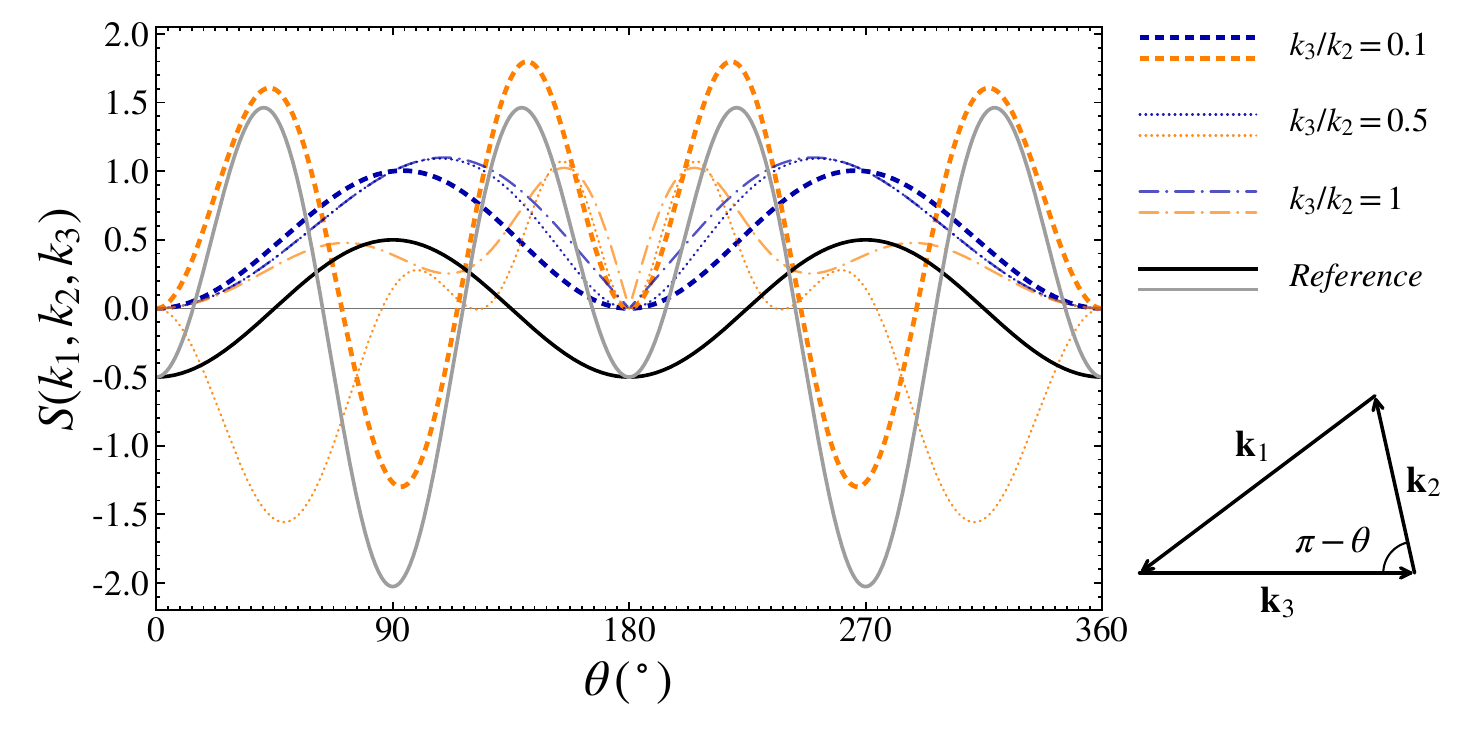}
  \caption{Shape functions of $\langle\zeta\zeta\gamma\rangle$ from helicity-2 exchange of spin-2 (\textit{blue}) and spin-4 (\textit{orange}) fields through cubic interactions with couplings $\Lambda_2^{-2}$ and $\Xi_4^{-3}$, respectively, as a function of the angle $\theta=\cos^{-1}(\hat{\mathbf{k}}_2\cdot\hat{\mathbf{k}}_3)$ at fixed $k_3/k_2$, with $\mu=3$ and $c_s=c_\sigma=1$. For comparison, the {\it blue} ({\it orange}) curves are normalized to unity at $\theta=90^\circ$ ($159^\circ$). The label \textit{Reference} denotes the polarization-tensor contraction $\mathcal{E}^{2}(\cos\theta)\hat{P}_s^{2}(\cos\theta)$ shifted by $-1/2$ for ease of comparison.
}\label{fig:angular_depend_theta}
\end{figure}

Fig.~\ref{fig:angular_depend_theta} shows the shape functions of the $\langle\zeta\zeta\gamma\rangle$ bispectrum from spin-2 (with the cubic interaction $\dot\phi\partial_{ij}\phi\sigma_{ij}$) and spin-4 exchange as a function of the angle between the long and short modes, $\theta \equiv \cos^{-1}(\hat{\bf k}_2 \cdot \hat{\bf k}_3)$, for a range of momentum configurations at fixed $k_3/k_2$. The {\it reference} curves correspond to the pure polarization-tensor contraction ${\cal E}^2(\cos\theta)\hat{P}_s^2(\cos\theta)$ (shifted downward by $1/2$ for easy comparison). As expected, the angular dependence approaches the pure associated-Legendre behavior already in the mildly squeezed regime, $k_3/k_2 \lesssim \mathcal{O}(0.1)$, thereby providing a practical probe of spin.

\begin{figure}[htbp]
  \centering
  \includegraphics[width=1\textwidth]{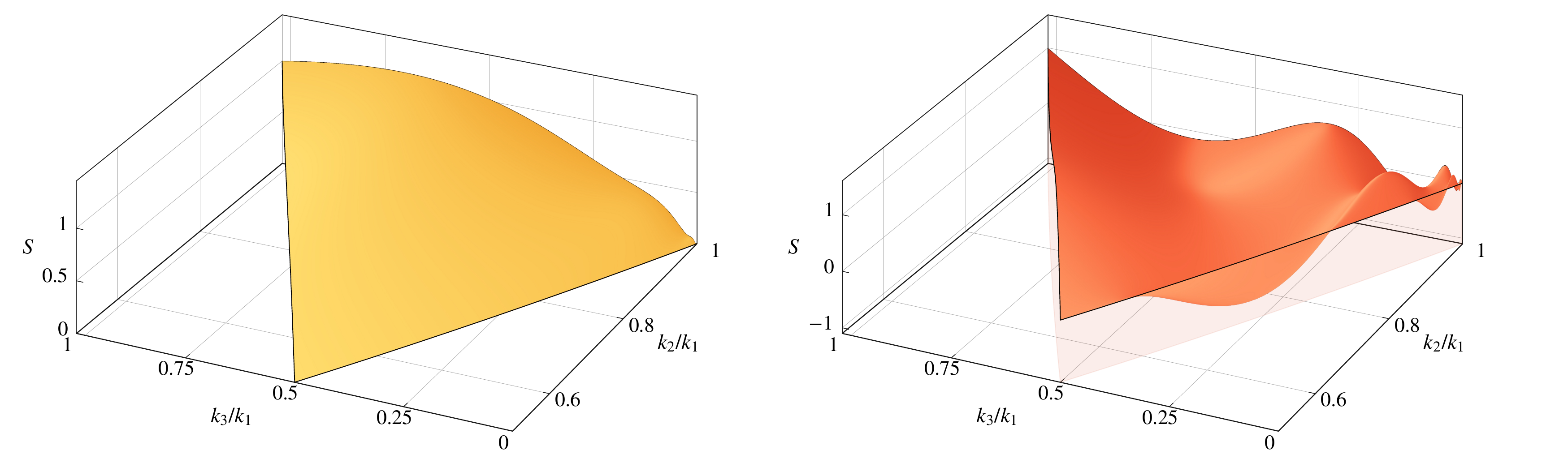}
  \caption{Angular-dependent shapes of $\langle \zeta\zeta\gamma\rangle$
from spin-2 ({\it left}) and spin-4 ({\it right}) exchange through
the cubic interactions with couplings $\Lambda_2^{-2}$ and $\Xi_4^{-3}$,
respectively, both with $\mu = 3$ and $c_s = c_\sigma = 1$. All shapes are normalized to unity at the equilateral point.}
  \label{fig:Asfzzg}
\end{figure}

In Fig.\,\ref{fig:Asfzzg}, we show the corresponding shape functions as functions of $k_2/k_1$ and $k_3/k_1$. For spin-2 exchange ({\it left}), although the shape deviates from the equilateral shape, the oscillatory feature is visible only in the deeply squeezed limit. For spin-4 exchange, the oscillatory signal is more pronounced over a wider range of momentum configurations. In both cases, the shape functions vanish in the folded limit $k_2 + k_3 = k_1$, as dictated by the angular structure.

\subsubsection{Helicity-0 exchange}

Next we consider the diagrams in which $\sigma$ linearly mixes with an inflaton and hence exchanges its helicity-0 mode, corresponding to Figure~\ref{fig:zzg*} and computed explicitly in Appendix~\ref{subsection:zzg_h0}.

\paragraph{Size of NG}

The diagrams at hand combine the scalar mixing $\rho_s$ with a $\pi\gamma\sigma$ vertex. Table~\ref{tab:fNLzzg-h0} gives the estimates for the different cubic vertices and their corresponding upper bounds.
With the only exception of $\xi_2'$, which is just around the observability threshold, all other $s\leq 3$ exchange estimates are above the experiment sensitivity for any $c_s$. Regardless of the spin, the strong sound-speed dependence of the bounds results in potentially very large signals for $c_s\sim \mathcal{O}(0.01-0.1)$, especially for $\tau_2$ and $\beta_s$. Already at $c_s\simeq 0.1$, the signals associated to the interactions $\tau_2$ and $\beta_4$ can be as large as $|f_{\rm NL}^{\zeta\zeta\gamma}|\lesssim 500 \times g(\mu)$---which makes them natural targets for a dedicated CMB forecast---while the $s=0,1,3$ bounds are around two orders of magnitude tighter. For $\beta_s$ with $s>4$, every extra unit of spin tightens the bound by a factor of 5 with respect to $\beta_4$.

\begin{table}[t]
    \centering
    \small
    \setlength{\tabcolsep}{4pt}
    \renewcommand{\arraystretch}{2.3}

    \begin{adjustbox}{max width=\linewidth}
    \begin{tabular}{@{}ccccc@{}}
        \toprule
        Spin
        & \makecell{Cubic\\coupling}
        & $|f_{\rm NL}^{\zeta\zeta\gamma}|\sim g(\mu)\times$
        & $|f_{\rm NL}^{\zeta\zeta\gamma}|\lesssim g(\mu)\times$
        \\
        \midrule

        $0-2$
        & $\tau_s$
        & $\displaystyle
            \frac{\sqrt r\,\rho_s\tau_s}
                 {\Delta_\zeta c_s^{|s-1|+1/2}}
        $
        & $\displaystyle
            \frac{0.2}{c_s^{|s-1|+s+1/2}}
        $
        \\[4pt]

        $2$
        & $\xi_2^{\prime}$
        & $\displaystyle
            \sqrt r\,\frac{\rho_2\xi_2}{H^2}
        $
        & $\displaystyle
            \frac{0.2}{c_s^{1/2}}
            \min\!\left\{
                1,\frac{0.06}{c_s^{3/2}}
            \right\}
        $
        \\[4pt]

        $3$
        & $\tilde\xi_3$
        & $\displaystyle
            \frac{\sqrt r\,\rho_3\xi_3}{c_sH^2}
        $
        & $\displaystyle
            \frac{0.2}{c_s^{3/2}}
        $
        \\[4pt]

        $s\geq4$
        & $\beta_s$
        & $\displaystyle
            \frac{\sqrt r\,\rho_s\beta_sH^{s-3}}
                 {\Delta_\zeta c_s^{s-1/2}}
        $
        & $\displaystyle
            \min\!\left\{
                    \frac{4000}{c_s^2},
                    \frac{1}{c_s^{7/2}}
                    \left(\frac{0.02}{c_s}\right)^{s-3}
            \right\}
        $
        \\[4pt]

        \bottomrule
    \end{tabular}
    \end{adjustbox}

    \caption{
        Parametric estimates and upper bounds on
        $f_{\rm NL}^{\zeta\zeta\gamma}$
        for helicity-0 exchange.
        The last column uses the bounds~\eqref{eq:couplingbounds} together with $r<0.03$, leaving the $\mu$ and $c_s$ dependence explicit.
    }
    \label{tab:fNLzzg-h0}
\end{table}

\paragraph{Shape of NG}

Here we use the ordering $\langle\gamma_{{\bf k}_1}^{\lambda}\zeta_{{\bf k}_2}\zeta_{{\bf k}_3}\rangle'$, so that $k_3\to0$ corresponds to a soft scalar. The bispectrum receives contributions from the two permutations of the scalar external legs,
\begin{align}\label{eq:gzzs2h0diagram}
\langle\gamma_{{\bf k}_1}\phi_{{\bf k}_2}\phi_{{\bf k}_3}\rangle' \, \propto\,\underbrace{\includegraphicsbox[scale=.8]{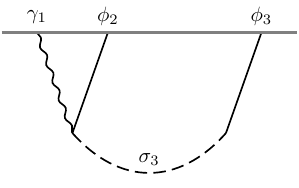}}_{I_1}+\underbrace{\includegraphicsbox[scale=.8]{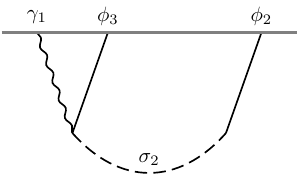}}_{I_2}
\end{align}
where the subscript in a field denotes its momentum, e.g. $\phi_n\equiv\phi_{{\bf k}_n}$, and the spacetime indices have been omitted. The non-analytic oscillation in the squeezed limit arises only when the exchanged particle carries the soft momentum, corresponding to diagram $I_1$, while $I_2$ contributes solely to the analytic part.

\vskip 4pt
\noindent
{\it The squeezed limit }---
Taking $k_3\to0$ in \eqref{eq:gzzs2h0diagram},
we find the leading contributions to $I_1$ and $I_2$,
\begin{align}\label{eq:zzg_h0_shape_squeezed}
\lim_{k_3\to0} S^{\lambda}_{I_1}
&\propto
{\cal E}^\lambda(\hat{\bf k}_1\cdot\hat{\bf k}_3)
\left(\frac{k_3}{k_2}\right)^{1/2}
\cos\left[\mu\log\left(\frac{k_3}{k_2}\right)+\tilde{\delta}_s\right]\times
\begin{cases}
\left(\dfrac{k_3}{k_2}\right)^{2-s}, & s=0,1,\\[1.2em]
\hat{P}_s^2(\hat{\bf k}_2\cdot\hat{\bf k}_3), & s\geq2,
\end{cases}
\\
\lim_{k_3\to0} S^{\lambda}_{I_2}
&\propto
{\cal E}^\lambda(\hat{\bf k}_1\cdot\hat{\bf k}_3)\times
\begin{cases}
k_3/k_2, & \tau_0,\xi'_2,\tilde{\xi}_3,\\
(k_3/k_2)^3, & \tau_1,\tau_2,\\
(k_3/k_2)^{s-3}\hat{P}_{s-2}^2(\hat{\bf k}_2\cdot\hat{\bf k}_3), & s\geq4.
\end{cases}
\end{align}
Here, $\tau_0$, $\xi'_2$, etc.\ label the corresponding
cubic interactions in Sec.~\ref{sec:couplings}, with the
subscript indicating the spin of the exchanged particle.
Note that, for a given spin $s$, the phase $\tilde{\delta}_s$
is in general different for different cubic interactions.
Note also that $I_1$ contains both analytic and non-analytic
contributions, obtained respectively from $\hat{\cal S}^{(n)}$ and $\hat{\cal H}^{(n)}$ in \eqref{eq:solsseed}.  For all spins, the former is suppressed relative to the latter in the squeezed limit, so we only show the non-analytic contribution in~\eqref{eq:zzg_h0_shape_squeezed}. Before plotting some of these squeezed-limit shapes, two comments are in order.

Firstly, comparing the scalings of $I_{1}$ and $I_2$, we see that the former dominates the bispectrum in the squeezed limit for generic angles $\cos^{-1}(\hat{\bf k}_1\cdot\hat{\bf k}_3)$, except for $s=0$.
This can be understood from the polarization structures of the cubic vertices. For $s=0$, graviton transversality implies $\epsilon_{ij}^{\lambda}(\hat{{\bf k}}_1)k_2^ik_2^j=\epsilon_{ij}^{\lambda}(\hat{\bf k}_1)k_3^ik_3^j$, so both diagrams are suppressed by two powers of the soft momentum $k_3$, while $I_{1}$ is further suppressed by a factor of $(k_3/k_2)^{3/2}$ due to the decay of the massive mode. For higher spins, the indices of the graviton polarization tensor are contracted with those of the massive field so $I_1$ is no longer suppressed by $k_3^2$.

Secondly, unlike helicity-2 exchange, helicity-0 exchange does not
suffer from the cancellation of the leading non-analytic
contributions between permutations for odd spins, since
the two hard external legs are now distinct. This makes
helicity-0 exchange particularly interesting as a probe
of massive particles with odd spin.

\begin{figure}[htbp]
  \centering
  \includegraphics[width=1\textwidth]{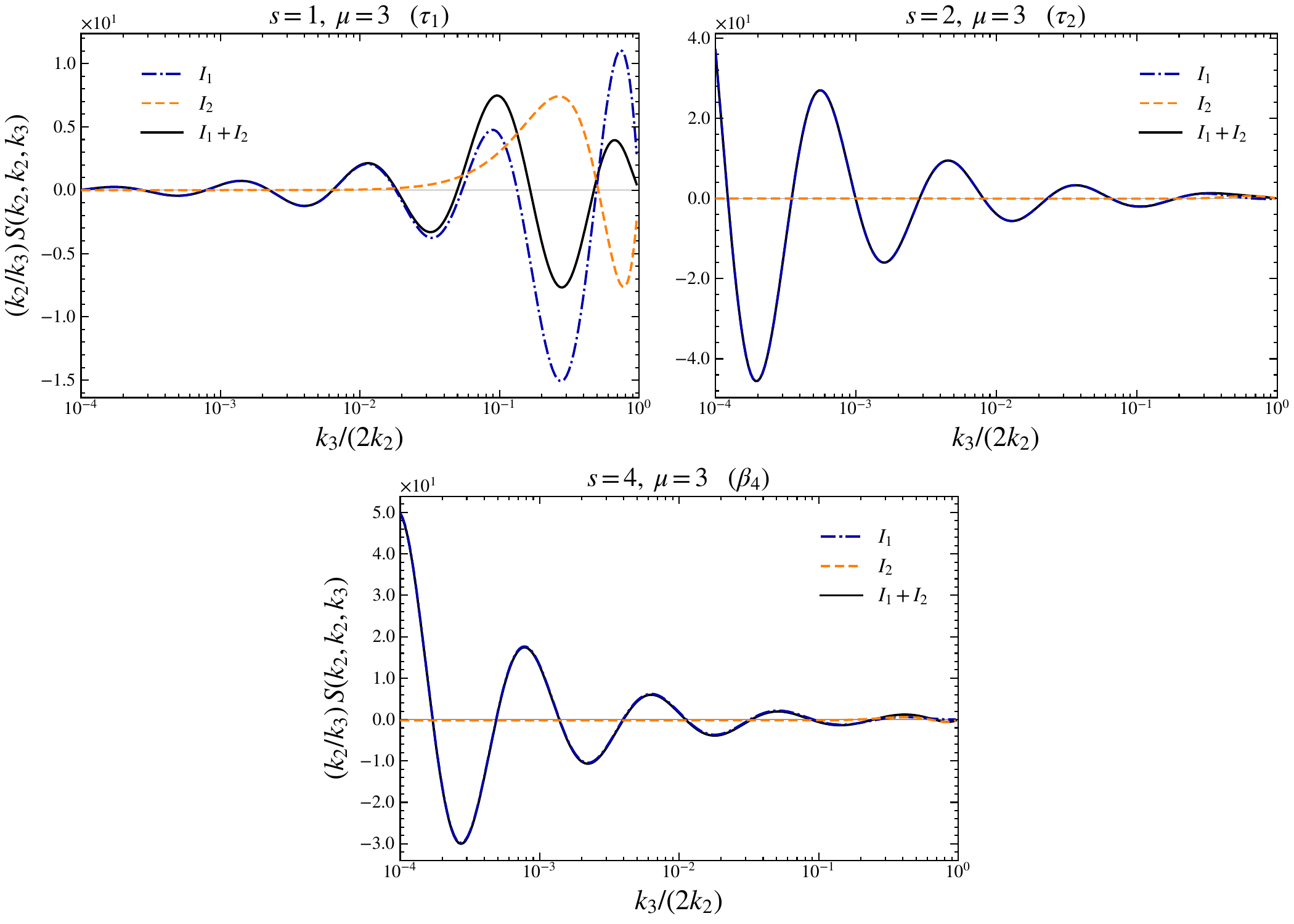}
  \caption{
    Shape functions of $\langle\zeta\zeta\gamma\rangle$
    from helicity-0 exchange of spin-1 ({\it upper left}),
    spin-2 ({\it upper right}), and spin-4 ({\it bottom})
    fields through the $\tau_1$, $\tau_2$, and $\beta_4$
    interactions, respectively, in the isosceles
    configuration $k_1=k_2$, with $\mu=3$ and
    $c_s=c_\sigma=1$.
    All contributions in each panel share the normalization
    that sets the equilateral total shape to unity.
    }
  \label{fig:spin2helicity0_I1I2}
\end{figure}

\begin{figure}[htbp]
  \centering
  \includegraphics[width=1\textwidth]{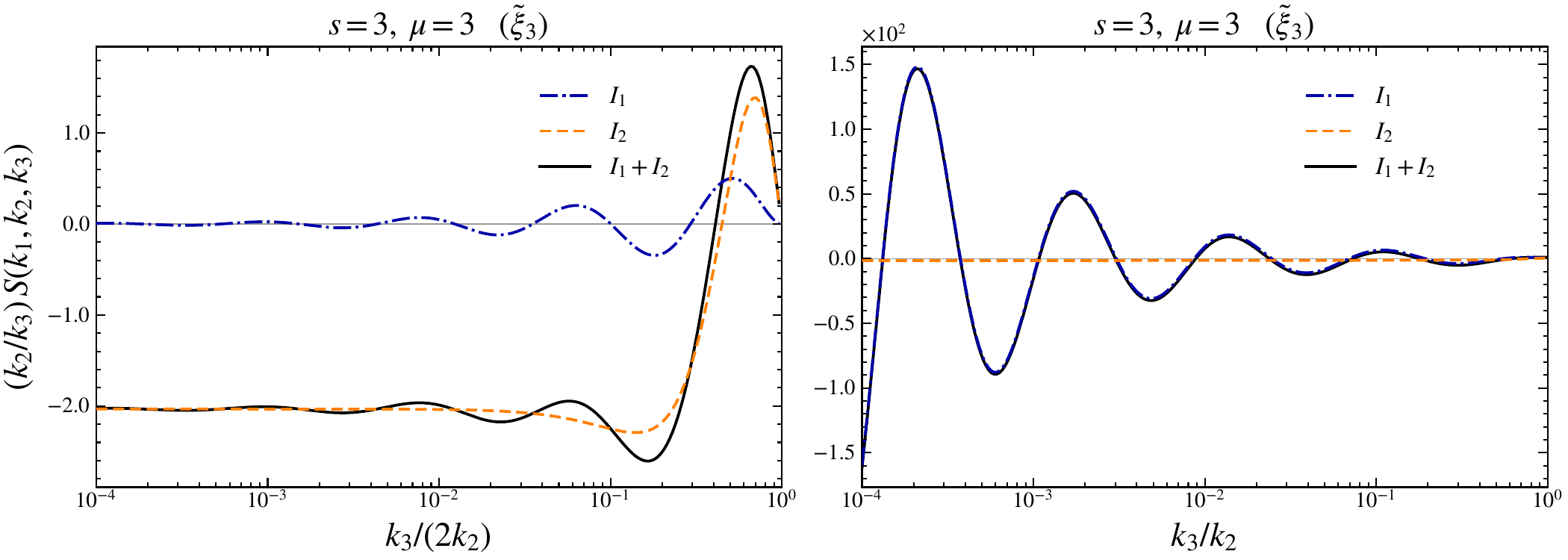}
  \caption{
Shape functions of $\langle\zeta\zeta\gamma\rangle$
from helicity-0 exchange of a spin-3 field through
the $\tilde{\xi}_3$ interaction, in the isosceles
configuration $k_1=k_2$ ({\it left}) and for a fixed
angle $\cos^{-1}(\hat{\bf k}_2\cdot\hat{\bf k}_3)=2\pi/3$
({\it right}), with $\mu=3$ and $c_s=c_\sigma=1$.
All contributions in each panel share the normalization
that sets the equilateral total shape to unity.
}
  \label{fig:spin2helicity0_I1I2_s3}
\end{figure}

Fig.~\ref{fig:spin2helicity0_I1I2} shows the total shape functions and the individual contributions from diagrams $I_1$ and $I_2$ for exchange of spins 1, 2 and 4.
In all cases, the total signal in the squeezed limit is dominated by the non-analytic oscillations~\eqref{eq:zzg_h0_shape_squeezed} from $I_1$.
In particular, although the non-analytic spin-1 signal scales with an extra power of $k_3/k_2$ compared to the spin-2 case due to its polarization structure, its oscillatory features are clearly visible even in moderately squeezed configurations.
Spin-3 exchange is shown separately in Figure~\ref{fig:spin2helicity0_I1I2_s3}. In that case, the scaling of the non-analytic oscillations is sensitive to the way we take the squeezed limit. For a generic configuration, for example a fixed angle $\cos^{-1}(\hat{\bf k}_2\cdot\hat{\bf k}_3)=2\pi/3$ (right panel), we have the same scaling as for spins 2 and 4, but for the isosceles configuration (left plot), the polarization structure $\hat{P}^2_3 (\hat{\bf k}_1\cdot\hat{\bf k}_3)$ has an extra suppression by $k_3/k_2$.

\begin{figure}[htbp]
  \centering
  \includegraphics[width=1\textwidth]{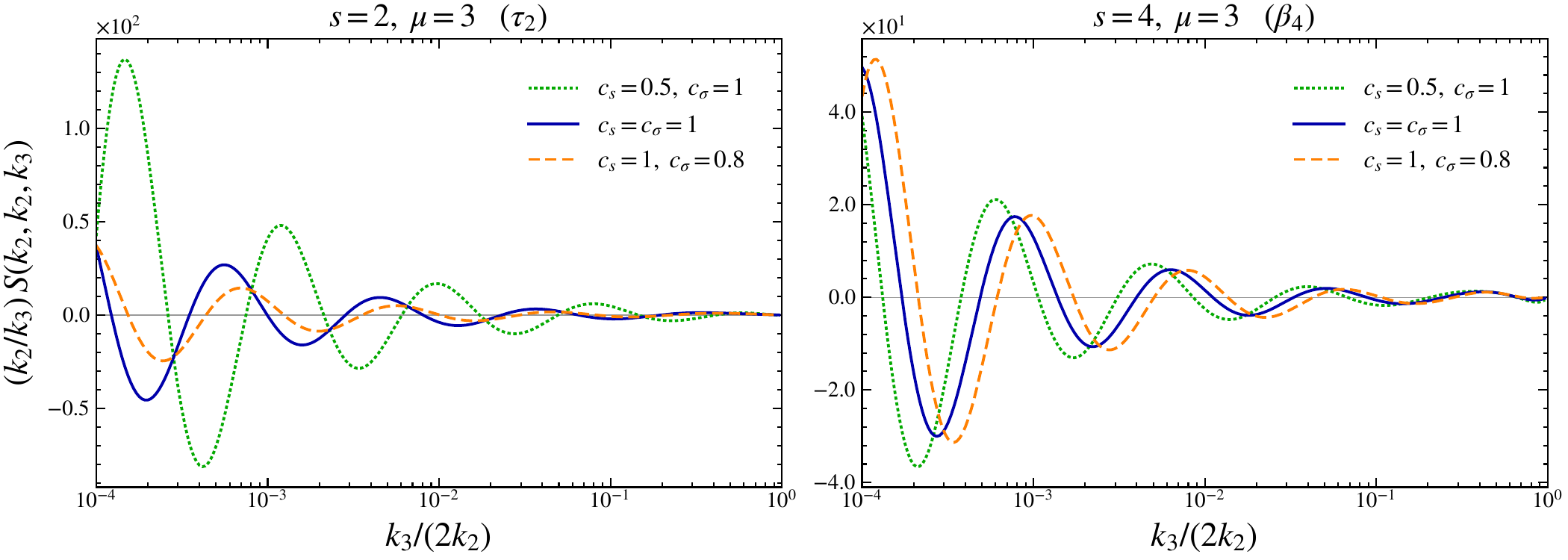}

  \caption{Shape functions of $\langle\zeta\zeta\gamma\rangle$ from helicity-0 exchange of spin-2 and spin-4 particles through $\tau_2$ (\textit{left}) and $\beta_4$ (\textit{right}), respectively, with $k_1=k_2$, $\mu=3$, and the sound speeds indicated in the legends. Each total shape is normalized to unity in the equilateral configuration.}
  \label{fig:spin2helicity0_3speeds}
\end{figure}

\vskip 4pt
\noindent
{\it Sound-speed dependence }---
Fig.\,\ref{fig:spin2helicity0_3speeds} compares the corresponding total shape functions for three choices of the sound speeds. Changing $c_s$ or $c_\sigma$ shifts the oscillation phase and changes its relative amplitude, while the logarithmic spacing in the squeezed limit remains fixed by $\mu$. The normalized amplitude varies more strongly for the $\tau_2$ interaction in the examples shown. Each curve is normalized separately at the equilateral configuration, so the relative heights describe changes in shape rather than absolute bispectrum amplitudes.

When it comes to small inflaton sound speed $c_s\ll 1$, the $\langle\zeta\zeta\gamma\rangle$ bispectrum from helicity-0 exchange should not display the low-speed collider behavior of~\cite{Jazayeri:2022kjy}. The reason is that only one of the external legs connected to the cubic vertex has speed $c_s$, while the other is a luminal graviton, and this implies that the three modes cannot cross their respective horizons simultaneously if $k_3$ is the long mode.
This is indeed displayed in the lower panels of Figure~\ref{fig:lowspeed}, which show that lowering $c_s$ does not result in a displacement of the signal peak or the collider oscillations towards smaller $k_3/k_2$ values. The same argument applies for $\langle\zeta\gamma\gamma\rangle$ from helicity-2 exchange. For helicity-0 exchange and for $\langle\gamma\gamma\gamma\rangle$ the low-speed collider behavior is not possible either, as they have no low-speed external field connecting to the vertex.

\begin{figure}[htbp]
  \centering
  \includegraphics[width=0.8\textwidth]{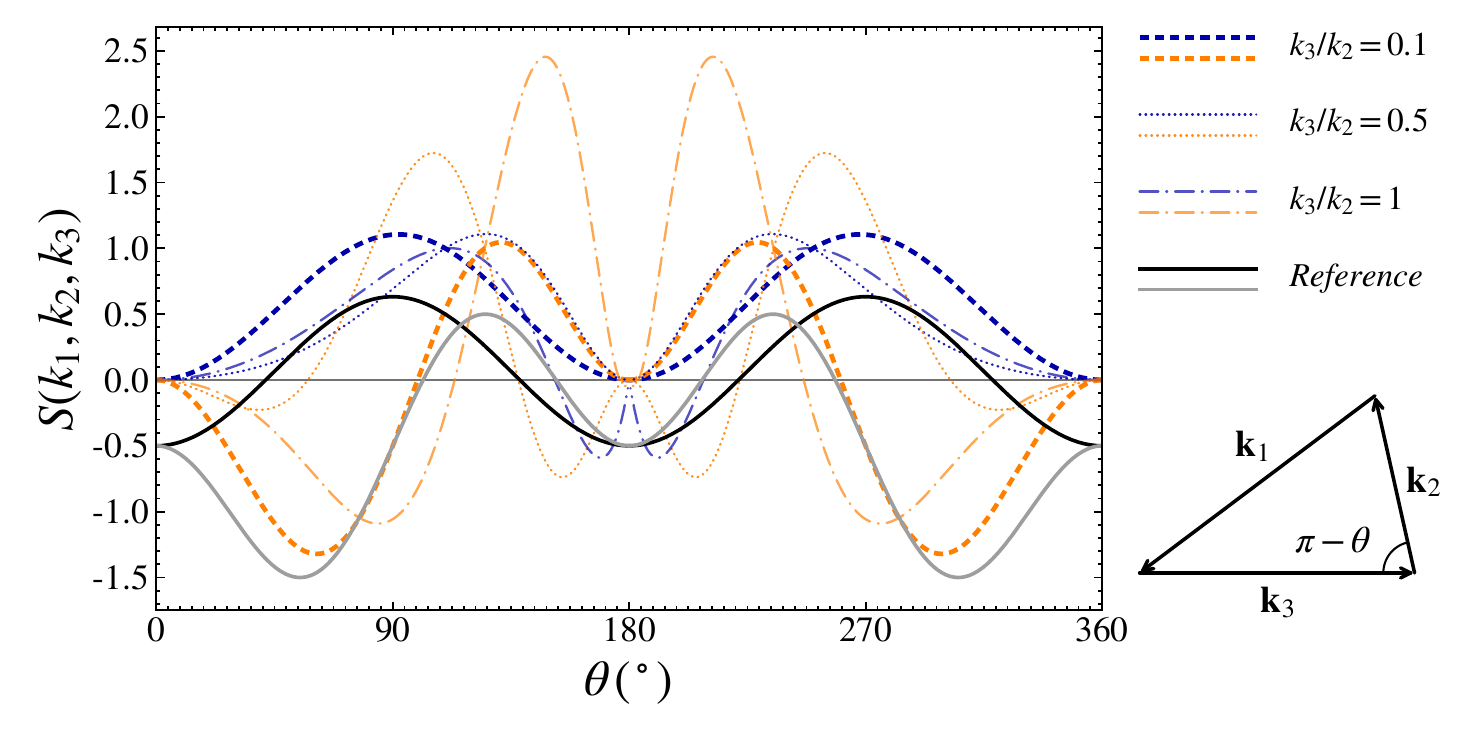}
  \caption{Shape functions of $\langle\zeta\zeta\gamma\rangle$ from
helicity-0 exchange of spin-2 (\textit{blue}) and spin-3
(\textit{orange}) fields through cubic interactions with couplings
$\tau_2$ and $\tilde{\xi}_3$, respectively, as a function of the angle
$\theta=\cos^{-1}(\hat{\mathbf{k}}_2\cdot\hat{\mathbf{k}}_3)$
at fixed $k_3/k_2$, with $\mu=3$ and $c_s=c_\sigma=1$.
The blue (orange) curves are normalized to unity at
$\theta=110^\circ$ ($125^\circ$).
The label \textit{Reference} denotes the polarization-tensor
contraction $\mathcal{E}^{2}(\cos\theta)\hat{P}_s^2(\cos\theta)$
in the squeezed limit, shifted by $-1/2$ for ease of comparison.}
\label{fig:angle_zzg_h0}
\end{figure}

\vskip 4pt
\noindent
{\it Angular dependence }---
The dependence of this bispectrum on the angle $\theta=\cos^{-1}(\hat{\mathbf{k}}_2\cdot\hat{\mathbf{k}}_3)$, which allows us to read off the spin of the exchanged particle, is shown in Figure~\ref{fig:angle_zzg_h0} for spin-2 (with cubic interaction $\tau_2$) and -3. We clearly see that the bispectrum approaches the pure polarization structure dependence (denoted by the reference lines)\footnote{Notice that, in contrast with the helicity-2 exchange case, the polarization structure appearing in~\eqref{eq:zzg_h0_shape_squeezed} for $s\geq 2$ is ${\cal E}^2(\hat{\mathbf{k}}_1\cdot\hat{\mathbf{k}}_3) \hat{P}^2_s (\hat{\mathbf{k}}_2\cdot\hat{\mathbf{k}}_3)$, which depends on two different angles. However, the reference structure shown in Fig.~\ref{fig:angle_zzg_h0} only depends on the angle $\hat{\mathbf{k}}_2\cdot\hat{\mathbf{k}}_3$. This is justified because the plot shows the reference structure in the squeezed limit, in which $\hat{\mathbf{k}}_1\cdot\hat{\mathbf{k}}_3 \to -\hat{\mathbf{k}}_2\cdot\hat{\mathbf{k}}_3$ and the dependence reduces to a single angle.} in the squeezed limit.

\subsection[\texorpdfstring{$\langle\zeta\gamma\gamma\rangle$}{ζγγ}]{\texorpdfstring{$\boldsymbol{\langle\zeta\gamma\gamma\rangle}$}{ζγγ}} \label{sec:pheno_ζγγ}

In analogy with the tensor--scalar--scalar bispectrum, we define the
equilateral amplitude of the scalar--tensor--tensor bispectrum, for
fixed external helicities, as
\begin{equation}
    f_{\rm NL}^{\zeta\gamma\gamma}
    \equiv
    \left.
    \frac{
        \langle
            \zeta_{{\bf k}_1}
            \gamma_{{\bf k}_2}^{\lambda_2}
            \gamma_{{\bf k}_3}^{\lambda_3}
        \rangle'
    }{
        P_\zeta^2(k)
    }
    \right|_{k_1=k_2=k_3=k} \, ,
    \label{eq:fNL_zgg_def}
\end{equation}
where the helicity labels on $f_{\rm NL}^{\zeta\gamma\gamma}$ are again omitted. We define the shape function separately as
\begin{equation}
    S^{\lambda_2\lambda_3}(k_1,k_2,k_3)
    \equiv
    ( k_1k_2k_3 )^2
    \langle
        \zeta_{{\bf k}_1}
        \gamma_{{\bf k}_2}^{\lambda_2}
        \gamma_{{\bf k}_3}^{\lambda_3}
    \rangle'.
    \label{eq:shape_zgg_def}
\end{equation}
For parity-conserving theories, an overall helicity flip
$(\lambda_2,\lambda_3)\to(-\lambda_2,-\lambda_3)$ leaves the
bispectrum unchanged. The same-helicity and opposite-helicity
configurations can nevertheless have different amplitudes and
angular dependence, so we consider them separately. We discuss the diagrams with graviton and inflaton linear mixing in turn.

\subsubsection{Helicity-2 exchange}

We start by studying the diagrams in which $\sigma$ linearly mixes with a graviton, i.e. in which the helicity-2 mode is exchanged, corresponding to Figure~\ref{fig:zgg} and computed explicitly in Appendix~\ref{subsection:zgg_h2}.

\paragraph{Size of NG}

We estimate $f_{\rm NL}^{\zeta\gamma\gamma}$ from helicity-2 exchange, using the interactions in Sec.~\ref{sec:couplings} and their bounds in Eq.~\eqref{eq:couplingbounds}.
The forecast of~\cite{Bartolo:2018elp} provides an observational reference: a future CMB experiment might reach $\sigma \left( f_{\rm NL}^{\zeta\gamma\gamma} \right)\sim \mathcal{O}(10)$ assuming a parity-breaking template from a Chern-Simons gravitational term.${}^{\ref{ft:fNL_estimates}}$
Our exchange diagrams combine a $\pi\gamma\sigma$ vertex with the tensor mixing $\xi_s$.
Table~\ref{tab:fNLzgg-h2} collects the $f_{\rm NL}^{\zeta\gamma\gamma}$ estimates and bounds, with very different results depending on the cubic coupling.
On the one hand, the contribution involving $\xi'_2$ is bound to be below this threshold for any reasonable value of $c_s$ and $\mu$, while $\tilde\xi_3$ only gives a comparable signal if $c_s$ is pushed to its theoretical lower bound $c_s\simeq 0.01$ and the mass is very close to $H$.
On the other hand, the strong sound-speed dependence of the bounds for $\tau_2$ and $\beta_4$ allows for signals well above the aforementioned experimental sensitivity when $c_s\lesssim 0.2$, which motivates a dedicated forecast with these shapes.

\begin{table}[t]
    \centering
    \small
    \setlength{\tabcolsep}{4pt}
    \renewcommand{\arraystretch}{2.3}

    \begin{adjustbox}{max width=\linewidth}
    \begin{tabular}{@{}ccccc@{}}
        \toprule
        Spin
        & \makecell{Cubic\\coupling}
        & $|f_{\rm NL}^{\zeta\gamma\gamma}|\sim g(\mu)\times$
        & $|f_{\rm NL}^{\zeta\gamma\gamma}|\lesssim g(\mu)\times$
        \\
        \midrule

        \multirow{2}{*}{$2$}
        & $\xi_2^{\prime}$
        & $\displaystyle
            \frac{r}{c_s^{1/2}}
            \left(\frac{\xi_2}{H}\right)^2
        $
        & $\displaystyle
            \frac{0.03}{c_s^{1/2}}
            \min\!\left\{
                1,\frac{4\times10^{-3}}{c_s^3}
            \right\}
        $
        \\[4pt]

        & $\tau_2$
        & $\displaystyle
            \frac{r\,\xi_2\tau_2}{\Delta_\zeta c_s^2}
        $
        & $\displaystyle
            \frac{0.03}{c_s^{7/2}}
            \min\!\left\{
                1,\frac{0.06}{c_s^{3/2}}
            \right\}
        $
        \\[4pt]

        $3$
        & $\tilde\xi_3$
        & $\displaystyle
            \frac{r}{c_s^{3/2}}
            \left(\frac{\xi_3}{H}\right)^2
        $
        & $\displaystyle
            \frac{0.03}{c_s^{3/2}}
        $
        \\[4pt]

        $s\geq4$
        & $\beta_s$
        & $\displaystyle
            \frac{r\,\xi_s\beta_sH^{s-3}}
                 {\Delta_\zeta c_s^s}
        $
        & $\displaystyle
            \min\!\left\{
                    \frac{700}{c_s^2},
                    \frac{0.2}{c_s^{7/2}}
                    \left(\frac{0.02}{c_s}\right)^{s-3}
            \right\}
        $
        \\[4pt]

        \bottomrule
    \end{tabular}
    \end{adjustbox}

    \caption{
        Parametric estimates and upper bounds on
        $f_{\rm NL}^{\zeta\gamma\gamma}$
        for helicity-2 exchange.
        The last column uses the bounds~\eqref{eq:couplingbounds} together with $r<0.03$, leaving the $\mu$ and $c_s$ dependence explicit.
    }
    \label{tab:fNLzgg-h2}
\end{table}

\paragraph{Shape of NG}

The bispectrum receives contributions from the two
permutations of the graviton external legs,
\begin{align}\label{eq:zggs2diagram}
\langle\phi_{{\bf k}_1}\gamma_{{\bf k}_2}\gamma_{{\bf k}_3}\rangle' \, \propto\,\underbrace{\includegraphicsbox[scale=.8]{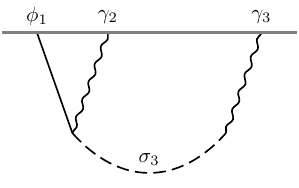}}_{I_1}+\underbrace{\includegraphicsbox[scale=.8]{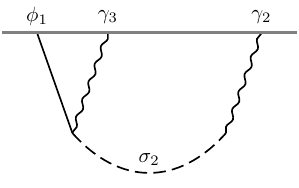}}_{I_2}
\end{align}
In the squeezed limit, only $I_1$ exhibits
non-analytic oscillations.

\vskip 4pt
\noindent
{\it The squeezed limit }---
By taking the soft limit $k_3\to 0$ of~\eqref{eq:zggs2diagram}, we find that the non-analytic part of the bispectrum for any $s\ge2$ scales as
\begin{eqnarray} \label{eq:SI1_zgg_h2}
    \lim_{k_3\to0} S^{\lambda_2\lambda_3}_{I_1} \propto \left(\frac{k_3}{k_2}\right)^{1/2}{\cal P}_s^{\lambda_2\lambda_3}(\hat{\bf k}_1,\hat{\bf k}_2,\hat{\bf k}_3)\cos\left[\mu\log\left(\frac{k_3}{k_2}\right)+\tilde{\delta}_s\right]~,
\end{eqnarray}
where the phase $\tilde{\delta}_s$ depends on $\mu$, $c_s$, and $c_\sigma$, and the polarization structure ${\cal P}_s^{\lambda_2\lambda_3}$ is
\begin{eqnarray}
{\cal P}_s^{\lambda_2\lambda_3}(\hat{\bf k}_1,\hat{\bf k}_2,\hat{\bf k}_3) \equiv
\hat{k}_1^{i_3}\cdots \hat{k}_1^{i_s}
\epsilon_{i_1 i_2}^{\lambda_2}(\hat{\bf k}_2)
\,\epsilon_{i_1\cdots i_s}^{\lambda_3}(\hat{\bf k}_3) \, .
\end{eqnarray}
Note that, although we use the same notation $\tilde{\delta}_s$ to avoid clutter, this phase is in general different from that appearing in the $\langle\zeta\zeta\gamma\rangle$ bispectrum and may also differ between exchange helicities and cubic interactions for a given spin $s$.
The same remarks apply to the
$\langle\gamma\gamma\gamma\rangle$ case.
The analytic part of $I_1$ is subleading in the squeezed limit with respect to~\eqref{eq:SI1_zgg_h2}, while the analytic contribution from $I_2$ behaves as
\begin{align}
\lim_{k_3\to0} S^{\lambda_2\lambda_3}_{I_2}
\propto {\cal P}_s^{\lambda_3\lambda_2}
(\hat{\bf k}_1,\hat{\bf k}_3,\hat{\bf k}_2) \times
\begin{cases}
\displaystyle
3\hat{\bf k}_2\cdot\hat{\bf k}_3
+\frac{\lambda_2\lambda_3}{2} \, ,
& \quad \xi'_2 \, , \\
\displaystyle
\frac{k_3}{k_2} \, ,
& \quad \tau_2,\tilde{\xi}_3,\beta_s \, .
\end{cases}
\end{align}
Note that the last two arguments of the polarization structure are interchanged in $I_2$ relative to $I_1$.
For generic angles, the polarization structures in both contributions remain finite and nonzero in the squeezed limit.
Comparing their scalings, we see that the non-analytic oscillations are subdominant with respect to the analytic contribution for the $\xi'_2$ interaction---which we have also found to be strongly bounded in size---whereas they dominate for the other cubic interactions.

\begin{figure}[htbp]
    \centering
    \includegraphics[width=1\textwidth]{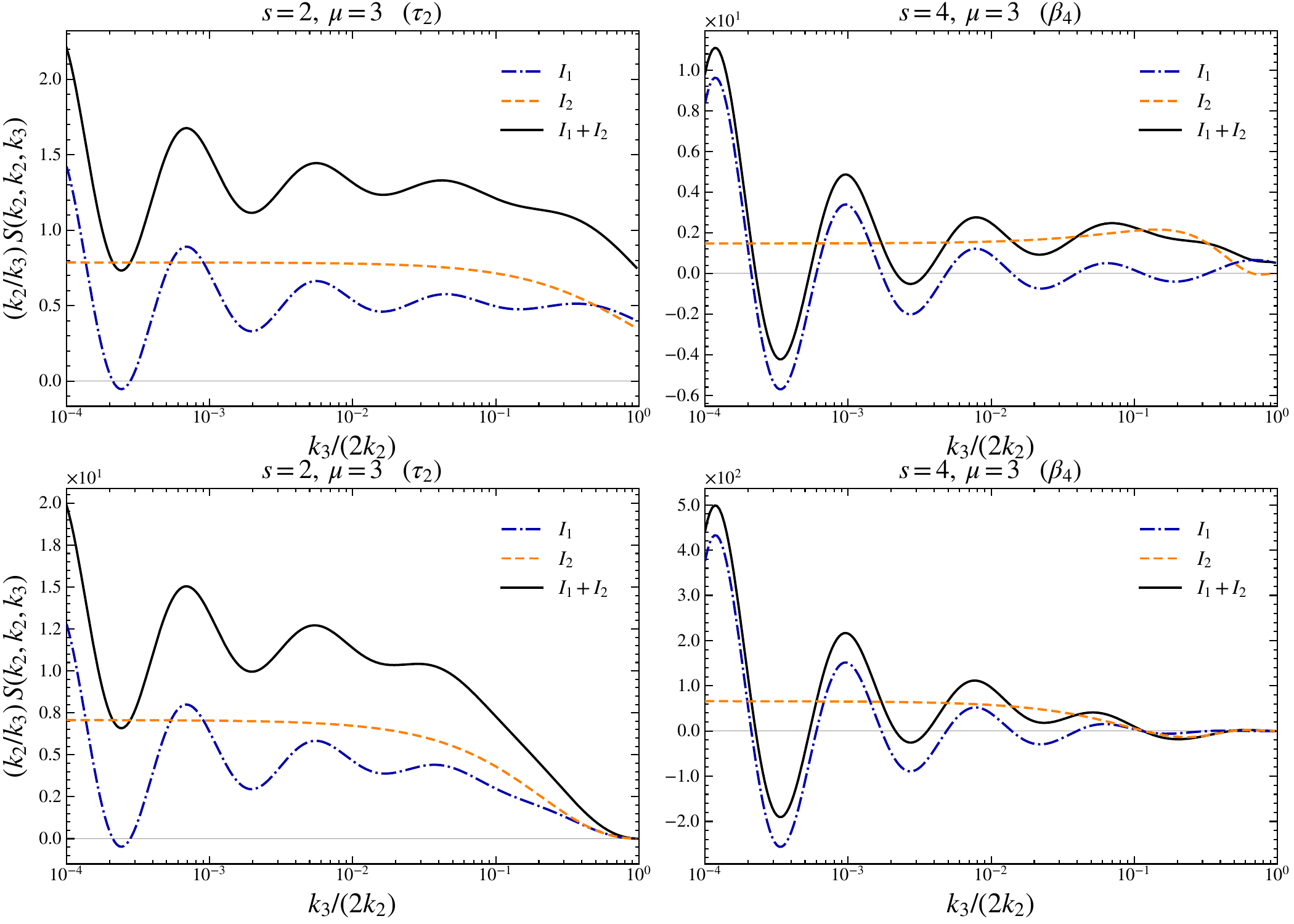}
    \caption{Shape functions of $\langle\zeta\gamma\gamma\rangle$ from helicity-2 exchange in the isosceles-triangle configuration,
    $k_1=k_2$, with $\mu=3$ and $c_s=c_\sigma=1$.
    The \textit{left} (\textit{right}) column corresponds to
    spin-2 (spin-4) exchange through the cubic interaction
    $\tau_2$ ($\beta_4$), and the \textit{upper} (\textit{lower})
    panels to $\lambda_2=\lambda_3$ ($\lambda_2=-\lambda_3$).
    In each panel, we show the individual contributions $I_1$
    and $I_2$, as well as their sum, with the total shape
    normalized to unity in the equilateral configuration. }
    \label{fig:sf_zgg_h2_tau2_beta4}
\end{figure}

Figure~\ref{fig:sf_zgg_h2_tau2_beta4} shows the squeezed limit for the two potentially largest signals, those from spin-2 (with cubic interaction $\tau_2$) and -4 exchange. The upper and lower plots show the same- and opposite-helicity configurations respectively, which do not differ qualitatively. We clearly see that the $I_2$ contribution tends to a constant as $k_3\to0$ in all cases, while the amplitude of the oscillations from $I_1$ grows as $(k_2/k_3)^{1/2}$.

\begin{figure}[htbp]
  \centering
  \includegraphics[width=1\textwidth]{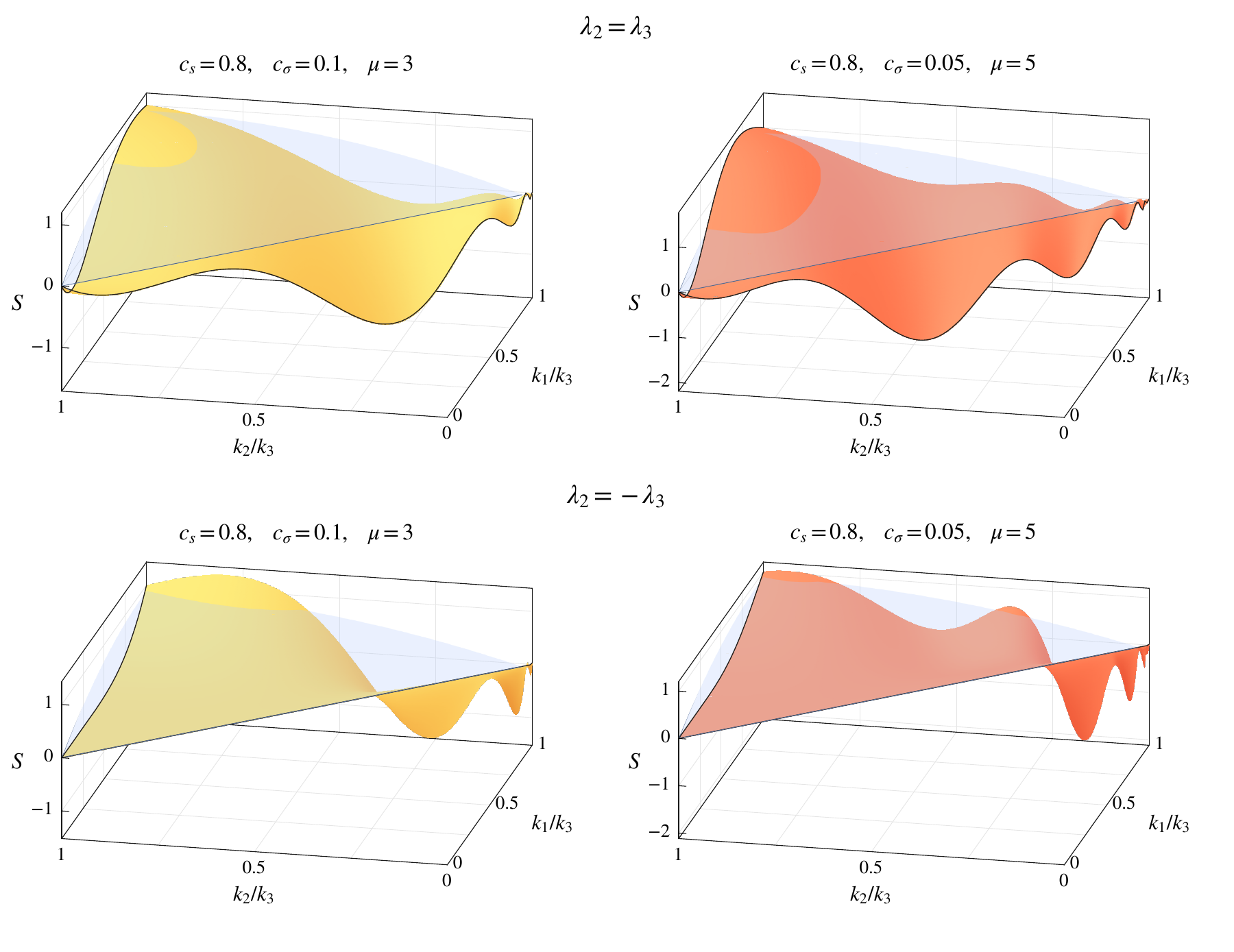}
  \caption{
Shapes of the non-analytic contribution to
$\langle\zeta\gamma\gamma\rangle$ from helicity-2 exchange of a spin-2 field with cubic coupling $\tau_2$. The upper and lower rows show
equal and opposite external graviton helicities, respectively.
The parameter values are indicated in each panel.
The translucent blue surfaces show the standard equilateral shape for comparison. All shapes are normalized to unity at the equilateral point.
}
  \label{fig:eqcollider_zgg_NA}
\end{figure}

 \vskip 4pt
\noindent
{\it Equilateral collider }---
We have explored the consequences of a small inflaton speed of sound, which gives rise to the low-speed collider behavior in $\langle\zeta\zeta\gamma\rangle$ with helicity-2 exchange. But what happens when the sound speed of the massive field is much smaller than the inflaton and the graviton ones, $c_{\s}\ll c_s,1$? In this case, the parameter $u$ is small even for equilateral kinematic configurations $k_1\simeq k_2\simeq k_3$, cf. Eq.~\eqref{eq:tildecs_and_u}, so the non-analytic collider oscillations get shifted from the squeezed limit into the equilateral configuration. This phenomenon, dubbed the equilateral collider, was first described in~\cite{Pimentel:2022fsc} for the scalar bispectrum. Figure~\ref{fig:eqcollider_zgg_NA} plots the non-analytic part of $\langle\zeta\gamma\gamma\rangle$ from helicity-2 exchange of a spin-2 field for $c_s/c_\s=8$ and $c_s/c_\s=16$, clearly displaying oscillations throughout the whole kinematic space and hence showing that the equilateral collider generalizes to tensor bispectra. Although we only explicitly show this example, we expect this behavior to appear in all the other bispectra studied in this work.

\begin{figure}[htbp]
  \centering
  \includegraphics[width=1\textwidth]{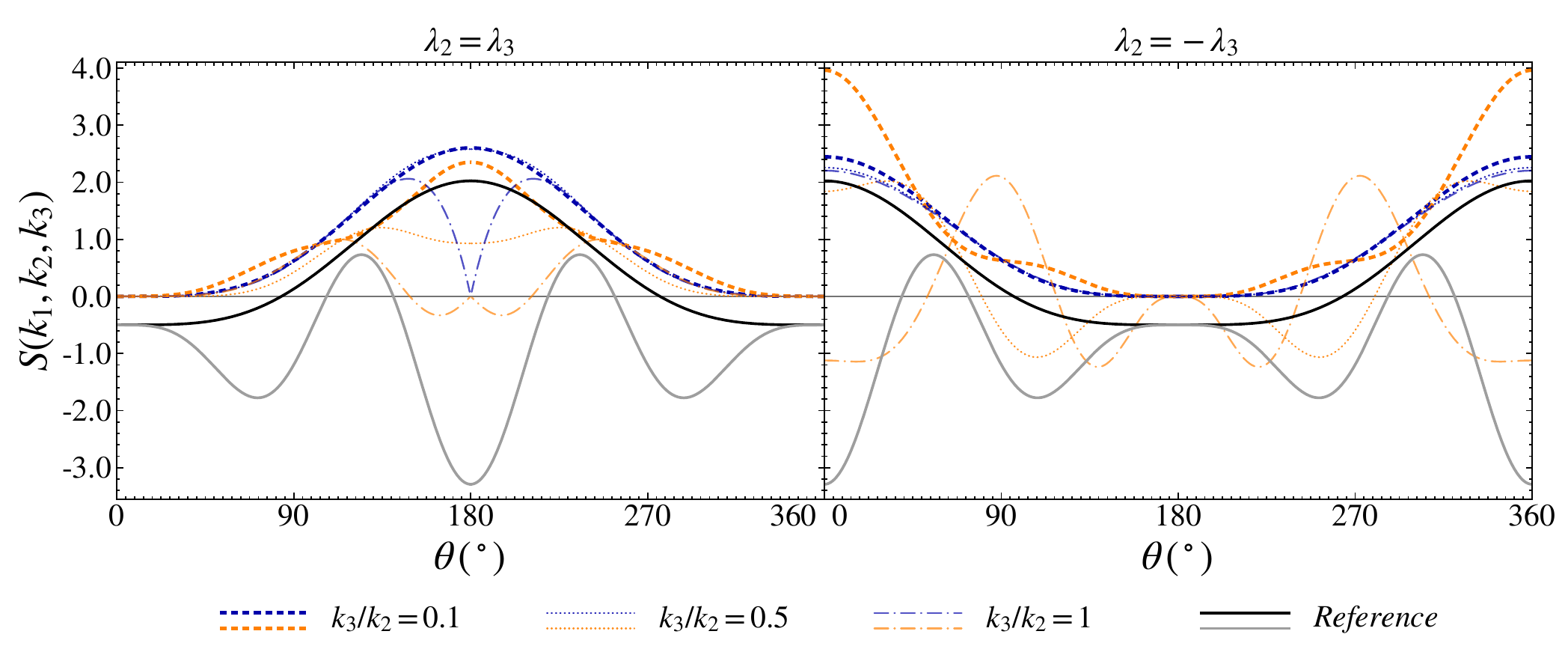}
  \caption{Shape functions of $\langle\zeta\gamma\gamma\rangle$ from
helicity-2 exchange of spin-2 (\textit{blue}) and spin-4
(\textit{orange}) fields through cubic interactions with couplings
$\tau_2$ and $\beta_4$, respectively, as a function of the angle
$\theta=\cos^{-1}(\hat{\mathbf{k}}_2\cdot\hat{\mathbf{k}}_3)$
at fixed $k_3/k_2$, with $\mu=3$ and $c_s=c_\sigma=1$.
The {\it left} ({\it right}) panel corresponds to $\lambda_2=\lambda_3$
($\lambda_2=-\lambda_3$).
The \textit{blue} (\textit{orange}) curves are normalized to unity at
$\theta=105^\circ$ ($115^\circ$) in the {\it left} panel and
$\theta=75^\circ$ ($65^\circ$) in the {\it right} panel.
The label \textit{Reference} denotes the polarization structure
${\cal P}_s^{\lambda_2\lambda_3}$ in the squeezed limit,
shifted by $-1/2$ for ease of comparison.}
\label{fig:angle_zgg_h2}
\end{figure}

\vskip 4pt
\noindent
{\it Angular dependence }---
Figure~\ref{fig:angle_zgg_h2} shows the angular dependence of the bispectrum for spin-2 (from $\tau_2$) and -4 exchange, together with the pure polarization structures ${\cal P}_s^{\lambda_2\lambda_3}$. It is interesting that the angular dependence ${\cal P}_s^{\lambda_2\lambda_3}$ as a function of the spin is notably different from the Legendre functions that we found in $\langle\zeta\zeta\gamma\rangle$. We also note that the bispectrum approaches the polarization structure dependence already in the mildly squeezed limit for $s=2$, but does it much slower for $s=4$.

\subsubsection{Helicity-0 exchange}

We now consider the diagrams in which $\sigma$ linearly mixes with an inflaton, i.e. with helicity-0 exchange, corresponding to Figure~\ref{fig:zgg*} and computed explicitly in Appendix~\ref{subsection:zgg_h0}.

\paragraph{Size of NG}

The diagrams at hand combine a $\gamma\gamma\sigma$ vertex with the scalar mixing $\rho_s$.
Table~\ref{tab:fNLzgg-h0} gives the corresponding estimates and bounds for $f_{\rm NL}^{\zeta\gamma\gamma}$.
In contrast to helicity-$2$ exchange, the displayed helicity-$0$ bounds are all below the observability threshold $\sigma \left( f_{\rm NL}^{\zeta\gamma\gamma} \right)\sim \mathcal{O}(10)$ mentioned above, with spins 0-3 potentially having the largest signals. The detection of the tensor-tensor-scalar bispectrum from helicity-0 exchange is thus challenging under the perturbativity and naturalness assumptions of Sec.~\ref{Bounds on Mixing Coefficients}. In the following we nevertheless describe the main features of the corresponding shape functions to facilitate and motivate future dedicated forecasts.

\begin{table}[htbp]
    \centering
    \small
    \setlength{\tabcolsep}{4pt}
    \renewcommand{\arraystretch}{2.3}

    \begin{adjustbox}{max width=\linewidth}
    \begin{tabular}{@{}ccccc@{}}
        \toprule
        Spin
        & \makecell{Cubic\\coupling}
        & $|f_{\rm NL}^{\zeta\gamma\gamma}|\sim g(\mu)\times$
        & $|f_{\rm NL}^{\zeta\gamma\gamma}|\lesssim g(\mu)\times$
        \\
        \midrule

        $0$--$3$
        & $\lambda$
        & $\displaystyle
            \frac{r\,c_s^{1/2}\rho_s\lambda}{\Delta_\zeta}
        $
        & $\displaystyle
            0.03
        $
        \\[4pt]

        \makecell{Even $s\geq4$}
        & $\Xi_s$
        & $\displaystyle
            \frac{r^2}{\Delta_\zeta c_s^{5/2}}
            \frac{\rho_s}{H}
            \left(\frac{H}{\Xi_s}\right)^{s-1}
        $
        & $\displaystyle
            c_s^{s-3} \min\!\left\{
                    20,
                    \frac{6\times10^{-3}}{c_s^{1/2}}
                    \left( \frac{0.02}{c_s} \right)^{s-2}
            \right\}
        $
        \\[4pt]

        Odd $s\geq 5$
        & $\kappa_s$
        & $\displaystyle
            \frac{r\,c_s^{1/2}\rho_s\kappa_sH^{s-3}}
                 {\Delta_\zeta}
        $
        & $\displaystyle
            0.03\,(0.02)^{s-3}
        $
        \\[4pt]

        \bottomrule
    \end{tabular}
    \end{adjustbox}

    \caption{Parametric estimates and upper bounds on $f_{\rm NL}^{\zeta\gamma\gamma}$
    for helicity-0 exchange. Here $\lambda\in\{\kappa_0,\chi_0,\kappa_1,\kappa_2,\chi_2,\kappa_3\}$ denotes the corresponding cubic coupling.
    The last column uses the bounds~\eqref{eq:couplingbounds} together with $r<0.03$, leaving the $\mu$ and $c_s$ dependence explicit.
    }
    \label{tab:fNLzgg-h0}
\end{table}

\paragraph{Shape of NG}

We use the
ordering $\langle\gamma_{{\bf k}_1}^{\lambda_1}
\gamma_{{\bf k}_2}^{\lambda_2}\zeta_{{\bf k}_3}\rangle'$,
so that $k_3\to0$ corresponds to a soft scalar.

\vskip 4pt
\noindent
{\it The squeezed limit }---
Taking into account both permutations of the external gravitons and assuming even-spin exchange, we find that the leading squeezed-limit behavior of the shape function is given by the non-analytic oscillations, namely
\begin{subequations}\label{eq:soft_zgg_h0}
\begin{equation}\label{eq:soft_zgg_h0_cos}
\lim_{k_3\to0} S^{\lambda_1\lambda_2}
\propto
\left(\frac{k_3}{k_2}\right)^A
\cos\left[\mu\log\left(\frac{k_3}{k_2}\right)
+\tilde{\delta}_s\right]
{\cal T}_s^{\lambda_1\lambda_2}\, .
\end{equation}
Here, treating $k_3/k_2$ and $\hat{\bf k}_1\cdot\hat{\bf k}_3$
as independent variables, we define the polarization structure
$\mathcal T_s^{\lambda_1\lambda_2}$ such that it depends only on
the latter in the squeezed limit (see Appendix~\ref{app:soft_pol}).
The angular dependence may lead to additional powers of $k_3/k_2$ in special momentum configurations, such as the isosceles configuration, for which $\hat{\bf k}_1\cdot\hat{\bf k}_3=-k_3/(2k_2)$. Table~\ref{tab:soft_zgg_h0} gives the scalings $A$ for generic angles. We see that, in the $\lambda_1=\lambda_2$ configuration, spin-2 exchange from $\chi_2$ is strongly suppressed with respect to other even-spin exchanges. In the $\lambda_1=-\lambda_2$ configuration both spin-0 and -2 exchange become strongly suppressed, but not $s\geq 4$.

For odd spins, the contributions from the $\kappa_1$ and $\kappa_3$ interactions vanish identically upon symmetrizing over the two external gravitons (see the discussion around~\eqref{eq:zgg_h0_s1} and~\eqref{eq:zgg_h0_s3}).
For odd $s\geq5$, the cancellation between the leading terms of the two permutations results in an additional
factor of $k_3/k_2$, yielding
\begin{equation}\label{eq:soft_zgg_h0_odd}
\lim_{k_3\to0} S^{\lambda_1\lambda_2}
\propto
\left(\frac{k_3}{k_2}\right)^{3/2}
\bigg\{
{\cal R}_s^{\lambda_1\lambda_2}
\cos\left[\mu\log\left(\frac{k_3}{k_2}\right)
+\tilde{\delta}_s\right]
-\frac{\mu}{2}
{\cal Q}_s^{\lambda_1\lambda_2}
\sin\left[\mu\log\left(\frac{k_3}{k_2}\right)
+\tilde{\delta}_s\right]
\bigg\}\, ,
\end{equation}
\end{subequations}
where the polarization structures $\mathcal R_s^{\lambda_1\lambda_2}$ and $\mathcal Q_s^{\lambda_1\lambda_2}$ are defined in \eqref{eq:zgg_h0_R} and~\eqref{eq:zgg_h0_Q}. The cosine and sine carry different angular factors, so the phase
of the oscillations can depend on the angle.

\begin{table}[htbp]
\centering
\setlength{\tabcolsep}{10pt}
\renewcommand{\arraystretch}{1.22}
\begin{tabular}{@{}cccc@{}}
\toprule
Spin & Cubic coupling & $\lambda_1=\lambda_2$ & $\lambda_1=-\lambda_2$ \\
\midrule
$0$ & $\kappa_0,\chi_0$ & $1/2$ & $9/2$ \\
$1$ & $\kappa_1$ & --- & --- \\
\multirow{2}{*}[-0.26em]{$2$} & $\kappa_2$ & $1/2$ & $5/2$ \\
    & $\chi_2$ & $5/2$ & $5/2$ \\
$3$ & $\kappa_3$ & --- & --- \\
Even $s\geq4$ & $\widetilde{\Xi}_s$ & $1/2$ & $1/2$ \\
Odd $s\geq5$ & $\kappa_s$ & $3/2$ & $3/2$ \\
\bottomrule
\end{tabular}
\caption{Leading power $A$ of $k_3/k_2$ in~\eqref{eq:soft_zgg_h0}
for helicity-0 exchange in $\langle\zeta\gamma\gamma\rangle$. The power depends on the helicity assignments of the external gravitons, $\lambda_1$ and $\lambda_2$.
A dash denotes an identically vanishing contribution.}
\label{tab:soft_zgg_h0}
\end{table}

\begin{figure}[htbp]
    \centering
    \includegraphics[width=1\textwidth]{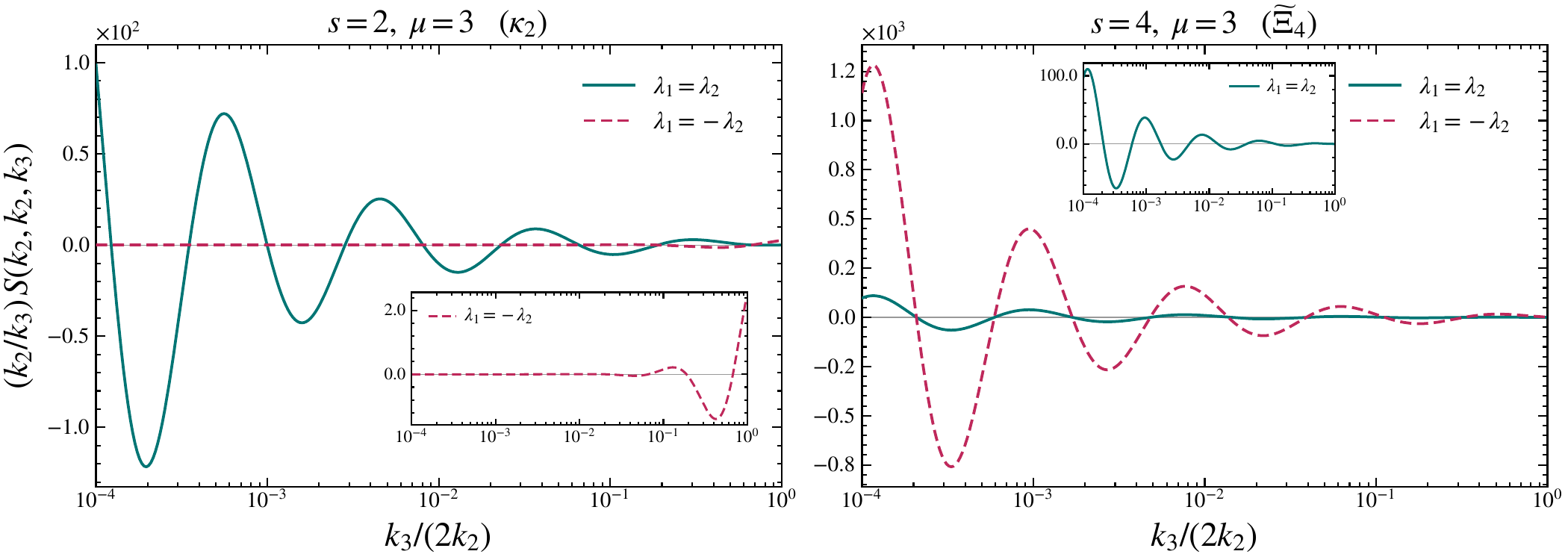}
    \caption{Shape functions of $\langle\zeta\gamma\gamma\rangle$ from helicity-0 exchange in the isosceles-triangle configuration, $k_1=k_2$, with $\mu=3$ and $c_s=c_\sigma=1$. The \textit{left} (\textit{right}) panel corresponds to spin-2 (spin-4) exchange through the cubic interaction $\kappa_2$ ($\widetilde{\Xi}_4$). The solid and dashed curves correspond to $\lambda_1=\lambda_2$ and $\lambda_1=-\lambda_2$, respectively.}
    \label{fig:sf_zgg_h0_kappa2_Xitilde4}
\end{figure}

In Fig.~\ref{fig:sf_zgg_h0_kappa2_Xitilde4}, we show the shape functions
of $\langle\zeta\gamma\gamma\rangle$ from helicity-0 exchange through
the cubic interactions $\kappa_2$ and $\widetilde{\Xi}_4$ for different
combinations of external helicities. When the scalar is soft, the two graviton momenta are nearly antiparallel. In
the case of $\kappa_2$, the graviton polarization tensors contract over a
single index in~\eqref{eq:zgg_h0_T}. For $\lambda_1=-\lambda_2$, this
contraction vanishes as $(k_3/k_2)^2$, which accounts for the small amplitude
of the dashed curve in the left panel of
Fig.~\ref{fig:sf_zgg_h0_kappa2_Xitilde4}. With $\widetilde{\Xi}_4$, all four indices instead contract with the spin-4
polarization tensor. The two curves in the right panel oscillate in phase, and
evaluating this contraction at $k_1=k_2$ as $k_3\to0$ yields an amplitude for
$\lambda_1=-\lambda_2$ $\sim 10$ times that for $\lambda_1=\lambda_2$.

\begin{figure}[htbp]
  \centering
  \includegraphics[width=1\textwidth]{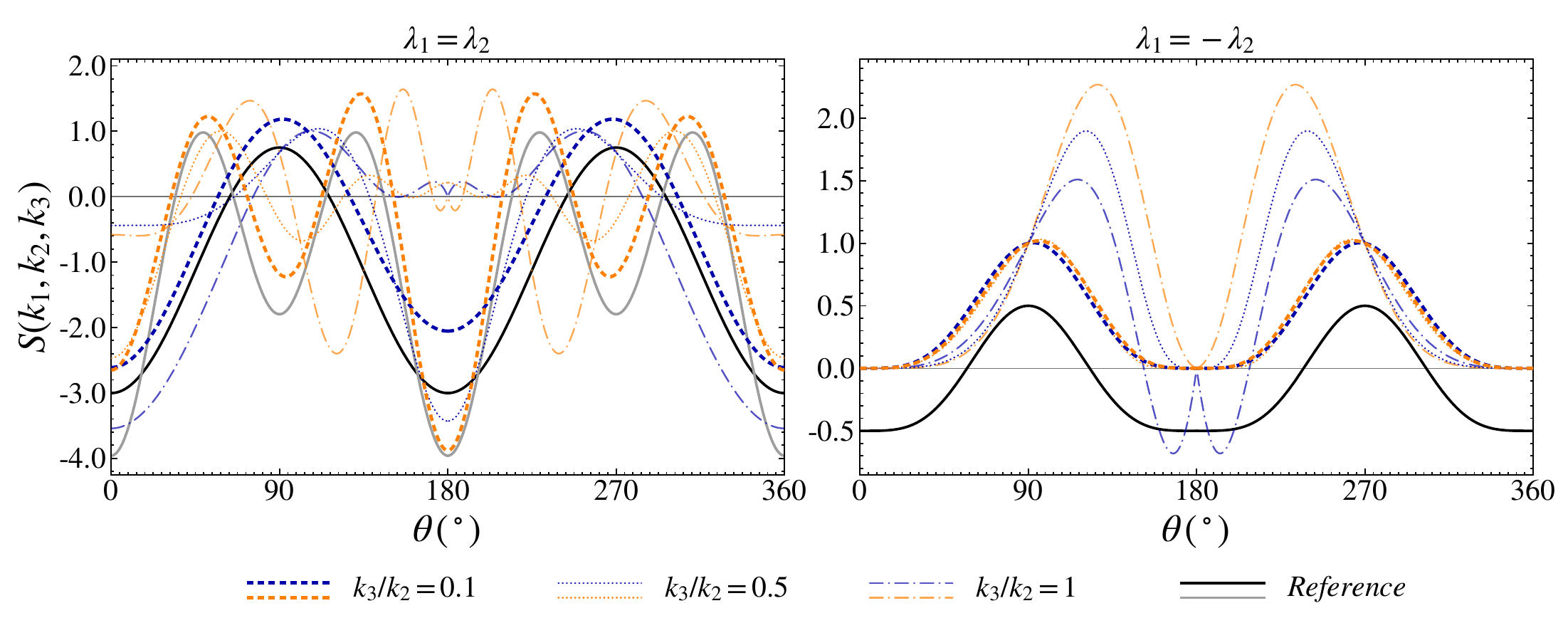}
  \caption{Shape functions of $\langle\zeta\gamma\gamma\rangle$ from
helicity-0 exchange of spin-2 (\textit{blue}) and spin-4
(\textit{orange}) fields through cubic interactions with couplings
$\kappa_2$ and $\widetilde{\Xi}_4$, respectively, as a function of
the angle $\theta=\cos^{-1}(\hat{\mathbf{k}}_2\cdot\hat{\mathbf{k}}_3)$
at fixed $k_3/k_2$, with $\mu=3$ and $c_s=c_\sigma=1$.
The \textit{left} (\textit{right}) panel corresponds to $\lambda_1=\lambda_2$
($\lambda_1=-\lambda_2$).
The \textit{blue} (\textit{orange}) curves are normalized to unity at
$\theta=105^\circ$ ($60^\circ$) in the \textit{left} panel and at
$\theta=90^\circ$ in the \textit{right} panel.
The label \textit{Reference} denotes the polarization structure
${\cal T}_s^{\lambda_1\lambda_2}$ in the squeezed limit,
shifted by $-1/2$ for ease of comparison.
The two reference curves coincide in the \textit{right} panel.}
\label{fig:angle_zgg_h0}
\end{figure}

\vskip 4pt
\noindent
{\it Angular dependence }---
Figure~\ref{fig:angle_zgg_h0} shows the angular dependence of the bispectrum for spin-2 (from the interaction $\kappa_2$) and -4 exchange, together with the corresponding pure angular function ${\cal T}_s^{\lambda_1\lambda_2}$. We see that the bispectra approach the corresponding reference profile in all cases as $k_3\to 0$. In the $\lambda_1=\lambda_2$ configuration, the polarization structure ${\cal T}_s^{\lambda_1\lambda_2}$ resembles the associated Legendre polynomials of $\langle\zeta\zeta\gamma\rangle$, while in the $\lambda_1=-\lambda_2$ configuration it shows no difference between spins. This suggests that---at least deep in the squeezed limit---the potential to read off the spin of the exchanged particle is restricted to the same-helicity bispectrum.

\subsection[\texorpdfstring{$\langle\gamma\gamma\gamma\rangle$}{γγγ}]{\texorpdfstring{$\boldsymbol{\langle\gamma\gamma\gamma\rangle}$}{γγγ}} \label{sec:pheno_γγγ}

For the tensor bispectrum, we similarly define the equilateral
amplitude at fixed external helicities by
\begin{equation}
    f_{\rm NL}^{\gamma\gamma\gamma}
    \equiv
    \left.
    \frac{
        \langle
            \gamma_{{\bf k}_1}^{\lambda_1}
            \gamma_{{\bf k}_2}^{\lambda_2}
            \gamma_{{\bf k}_3}^{\lambda_3}
        \rangle'
    }{
        P_\zeta^2(k)
    }
    \right|_{k_1=k_2=k_3=k},
    \label{eq:fNL_ggg_def}
\end{equation}
where the helicity labels on $f_{\rm NL}^{\gamma\gamma\gamma}$
are again omitted. The corresponding shape function is
\begin{equation}
    S^{\lambda_1\lambda_2\lambda_3}(k_1,k_2,k_3)
    \equiv
    ( k_1k_2k_3 )^2
    \langle
        \gamma_{{\bf k}_1}^{\lambda_1}
        \gamma_{{\bf k}_2}^{\lambda_2}
        \gamma_{{\bf k}_3}^{\lambda_3}
    \rangle'.
    \label{eq:shape_ggg_def}
\end{equation}
In this case there is only one type of diagram in which $\sigma$ linearly mixes with the graviton and its helicity-2 mode is exchanged. Up to an overall flip of the helicity signs, there are four helicity configurations, $(+++)$, $(-++)$, $(+-+)$, and $(++-)$, where the signs denote $\lambda_i=\pm2$. The last three are related by permutations.

\paragraph{Size of NG}

The single-exchange tensor bispectrum in Sec.~\ref{subsection:ggg}
probes the helicity-$2$ component of the massive field through the
graviton mixing $\xi_s$. With $c_\sigma\simeq 1$ and the coupling bounds in
Eq.~\eqref{eq:couplingbounds}, Table~\ref{tab:fNLggg-h2} shows the bounds for $f_{\rm NL}^{\gamma\gamma\gamma}$ corresponding to the interactions in Fig.~\ref{fig:ggg_h2}. Our values are below the $\sigma(f_{\rm NL}^{\gamma\gamma\gamma})\sim\mathcal O(1)$ LiteBIRD forecasts for chiral templates~\cite{Shiraishi:2019yux,LiteBIRD:2024twk}${}^{\ref{ft:fNL_estimates}}$ by around two orders of magnitude in the $s=2,3$ cases, and four orders of magnitude when $s\geq 4$. In this case, just like for $\langle\zeta\gamma\gamma\rangle$ with helicity-0 exchange, there is no strong sound-speed dependence that relaxes the bounds at low $c_s$. Under the adopted perturbativity and naturalness assumptions, the pure tensor single-exchange contributions therefore remain strongly suppressed.
Nevertheless, we examine their characteristic shape features next to facilitate and motivate future targeted forecasts.

\begin{table}[t]
    \centering
    \small
    \setlength{\tabcolsep}{4pt}
    \renewcommand{\arraystretch}{2.3}

    \begin{adjustbox}{max width=\linewidth}
    \begin{tabular}{@{}ccccc@{}}
        \toprule
        Spin
        & \makecell{Cubic\\coupling}
        & $|f_{\rm NL}^{\gamma\gamma\gamma}|\sim g(\mu)\times$
        & $|f_{\rm NL}^{\gamma\gamma\gamma}|\lesssim g(\mu)\times$
        \\
        \midrule

        $2$
        & $\lambda$
        & $\displaystyle
            \frac{r^{3/2}\xi_2\lambda}{\Delta_\zeta}
        $
        & $\displaystyle
            5\times10^{-3}
            \min\!\left\{
                1,\frac{0.06}{c_s^{3/2}}
            \right\}
        $
        \\[4pt]

        Odd $s\geq 3$
        & $\kappa_s$
        & $\displaystyle
            \frac{r^{3/2}\xi_s\kappa_sH^{s-3}}
                 {\Delta_\zeta}
        $
        & $\displaystyle
            5\times10^{-3}(0.02)^{s-3}
        $
        \\[4pt]

        \makecell{Even $s\geq4$}
        & $\Xi_s$
        & $\displaystyle
            \frac{r^{5/2}}{\Delta_\zeta c_s^3}
            \frac{\xi_s}{H}
            \left(\frac{H}{\Xi_s}\right)^{s-1}
        $
        & $\displaystyle
            \min\!\left\{
                    3\,c_s^{s-3},
                    \frac{10^{-3}}{c_s^{3/2}}
                    (0.02)^{s-2}
            \right\}
        $
        \\[4pt]

        \bottomrule
    \end{tabular}
    \end{adjustbox}

    \caption{
        Parametric estimates and upper bounds on $f_{\rm NL}^{\gamma\gamma\gamma}$
        for helicity-2 exchange. Here $\lambda\in\{\kappa_2,\chi_2\}$ denotes the corresponding cubic coupling.
        The last column uses the bounds~\eqref{eq:couplingbounds} together with $r<0.03$, leaving the $\mu$ and $c_s$ dependence explicit.
    }
    \label{tab:fNLggg-h2}
\end{table}

\paragraph{Shape of NG}

The $\langle\gamma\gamma\gamma\rangle$ bispectrum consists of 6 permutations over all three graviton external legs:
\begin{align}\label{eq:gggs2diagram}
\langle\gamma_{{\bf k}_1}^{\lambda_1}\gamma_{{\bf k}_2}^{\lambda_2}\gamma_{{\bf k}_3}^{\lambda_3}\rangle' \, \propto\,&\underbrace{\includegraphicsbox[scale=.75]{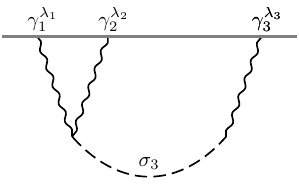}}_{I_1}+\underbrace{\includegraphicsbox[scale=.75]{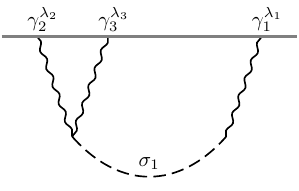}}_{I_2}+\underbrace{\includegraphicsbox[scale=.75]{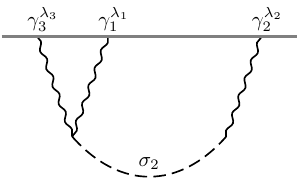}}_{I_3}\nn\\
&~~~+ 3~\text{terms}~,
\end{align}
where we have explicitly labeled the helicity of external gravitons. The remaining three diagrams, denoted by $I_4$, $I_5$,
and $I_6$, are respectively obtained from $I_1$, $I_2$, and $I_3$
by exchanging the two external legs connected to the cubic vertex.
In the squeezed limit $k_3\to0$, only $I_1$ and $I_4$ exhibit non-analytic oscillations, while the remaining four diagrams contribute solely to the analytic part.

\vskip 4pt
\noindent
{\it The squeezed limit} ---
Taking $k_3\to0$ in \eqref{eq:bispectrafinal},
we find that for $s=2,3$ and even $s\geq4$, the leading contribution to $I_1+I_4$ has the form
\begin{subequations}\label{eq:soft_ggg_14}
\begin{equation}\label{eq:soft_ggg_14_cos}
\lim_{k_3\to0} S_{I_1+I_4}^{\lambda_1\lambda_2\lambda_3}
\propto
\left(\frac{k_3}{k_2}\right)^B
\cos\left[\mu\log\left(\frac{k_3}{k_2}\right)
+\tilde{\delta}_s\right]
{\cal T}_s^{\lambda_1\lambda_2\lambda_3}\, .
\end{equation}
For even $s\geq4$, the polarization structure
${\cal T}_s^{\lambda_1\lambda_2\lambda_3}$
is obtained from ${\cal T}_s^{\lambda_1\lambda_2}$
in~\eqref{eq:zgg_h0_T} by replacing the helicity-0 polarization
tensor $\epsilon^0_{i_1\cdots i_s}(\hat{\bf k}_3)$
with $\epsilon^{\lambda_3}_{i_1\cdots i_s}(\hat{\bf k}_3)$.
The two central columns of Table~\ref{tab:soft_ggg} give $B$ for the different helicity configurations. We observe that even $s\geq 4$ exchange has the best scaling for any helicity configuration, together with $s=2$ exchange mediated by the $\kappa_2$ interaction when $\lambda_1=\lambda_2$.

For odd $s\geq5$, the leading contributions from
the two permutations cancel, as in the helicity-0
exchange of $\langle\zeta\gamma\gamma\rangle$.
Consequently, the contribution from the $\kappa_s$
interaction is suppressed by an additional factor
of $k_3/k_2$, yielding
\begin{align}\label{eq:soft_ggg_14_odd}
\lim_{k_3\to0} S_{I_1+I_4}^{\lambda_1\lambda_2\lambda_3}
&\propto
\left(\frac{k_3}{k_2}\right)^{3/2}
\nonumber\\
&\quad\times
\bigg\{
{\cal R}_s^{\lambda_1\lambda_2\lambda_3}
\cos\left[\mu\log\left(\frac{k_3}{k_2}\right)
+\tilde{\delta}_s\right]
-\frac{\mu}{2}
{\cal Q}_s^{\lambda_1\lambda_2\lambda_3}
\sin\left[\mu\log\left(\frac{k_3}{k_2}\right)
+\tilde{\delta}_s\right]
\bigg\}.
\end{align}
\end{subequations}
The polarization structures
${\cal R}_s^{\lambda_1\lambda_2\lambda_3}$ and
${\cal Q}_s^{\lambda_1\lambda_2\lambda_3}$
are obtained from those in~\eqref{eq:zgg_h0_R} and~\eqref{eq:zgg_h0_Q} by the same
replacement of the polarization tensor $\epsilon^0_{i_1\cdots i_s}(\hat{\bf k}_3)$
with $\epsilon^{\lambda_3}_{i_1\cdots i_s}(\hat{\bf k}_3)$.

\begin{table}[htbp]
\centering
\setlength{\tabcolsep}{10pt}
\renewcommand{\arraystretch}{1.22}
\begin{tabular}{@{}cccccc@{}}
\toprule
Spin & Cubic coupling & \multicolumn{2}{c}{Non-analytic} & \multicolumn{2}{c}{Analytic} \\
 & & $\lambda_1=\lambda_2$ & $\lambda_1=-\lambda_2$ & $\lambda_1=\lambda_2$ & $\lambda_1=-\lambda_2$ \\
\midrule
\multirow{2}{*}[-0.26em]{$2$} & $\kappa_2$ & $1/2$ & $5/2$ & $1$ & $3$ \\
    & $\chi_2$ & $3/2$ & $5/2$ & $0$ & $1$ \\
$3$ & $\kappa_3$ & $5/2$ & $7/2$ & $-1$ & $1$ \\
Even $s\geq4$ & $\widetilde{\Xi}_s$ & $1/2$ & $1/2$ & $1$ & $3$ \\
Odd $s\geq5$ & $\kappa_s$  & $3/2$ & $3/2$ & $1$ & $3$ \\
\bottomrule
\end{tabular}
\caption{Leading scaling power $B$ of the squeezed limit of the non-analytic (Eq.~\eqref{eq:soft_ggg_14}) and analytic (Eq.~\eqref{eq:soft_ggg_2356}) parts of the tensor bispectrum. The power depends on the helicities $\lambda_1$ and $\lambda_2$ of the hard gravitons.}
\label{tab:soft_ggg}
\end{table}

The analytic part of $I_1+I_4$ is always subleading
relative to its non-analytic part in the squeezed limit.
In contrast, the analytic contributions from the
remaining four permutations behave as
\begin{equation}\label{eq:soft_ggg_2356}
\lim_{k_3\to0} S_{I_2+I_3+I_5+I_6}^{\lambda_1\lambda_2\lambda_3}
\propto
\left(\frac{k_3}{k_2}\right)^B
{\cal W}^{\lambda_1\lambda_2\lambda_3}\, ,
\end{equation}
where $B$ is given in the two rightmost columns of Table~\ref{tab:soft_ggg} and the polarization
structure $\mathcal W^{\lambda_1\lambda_2\lambda_3}$ is defined in
Appendix~\ref{app:soft_pol}.

In Fig.~\ref{fig:sf_ggg_h2_kappa2_chi2_Xitilde4}, we show the shape functions of $\langle\gamma\gamma\gamma\rangle$
from helicity-2 exchange for different cubic interactions and combinations
of external helicities. We use the shorthand $\lambda_{123}$ for helicity combinations,
e.g., $\lambda_{123}=(+++)$ denotes $\lambda_1=\lambda_2=\lambda_3=+2$. Although oscillations are barely visible in either the upper right or the lower
left panel of Fig.~\ref{fig:sf_ggg_h2_kappa2_chi2_Xitilde4} in the squeezed
limit, the analytic piece dominates only in the upper right panel. In the
permutations $I_2$, $I_3$, $I_5$, and $I_6$, the soft graviton enters the cubic
vertex. As seen from~\eqref{eq:couplings_s2}, the spatial derivative in $\chi_2$ contributes one power of $k_3$, whereas the time
derivative in $\kappa_2$ contributes two. For $(+++)$, their combined
contribution to $(k_2/k_3)S$ grows as $k_2/k_3$ for $\chi_2$ and approaches a constant for $\kappa_2$.
Reversing the helicity of one hard graviton in the $\kappa_2$ case suppresses
both $I_1+I_4$ and $I_2+I_3+I_5+I_6$ by two powers of $k_3/k_2$. Even though
the oscillation amplitude in $(k_2/k_3)S$ drops as $(k_3/k_2)^{3/2}$, the
oscillations in the lower left panel remain the leading contribution.
In the $\widetilde{\Xi}_4$ case, both graviton polarization tensors at the
cubic vertex in $I_1+I_4$ contract directly with the spin-4 polarization
tensor. As a result, the oscillation amplitude in the lower right panel grows
as $(k_2/k_3)^{1/2}$, while the other four permutations contribute only at
order $(k_3/k_2)^2$.

\begin{figure}[htbp]
    \centering
    \includegraphics[width=0.95\textwidth]{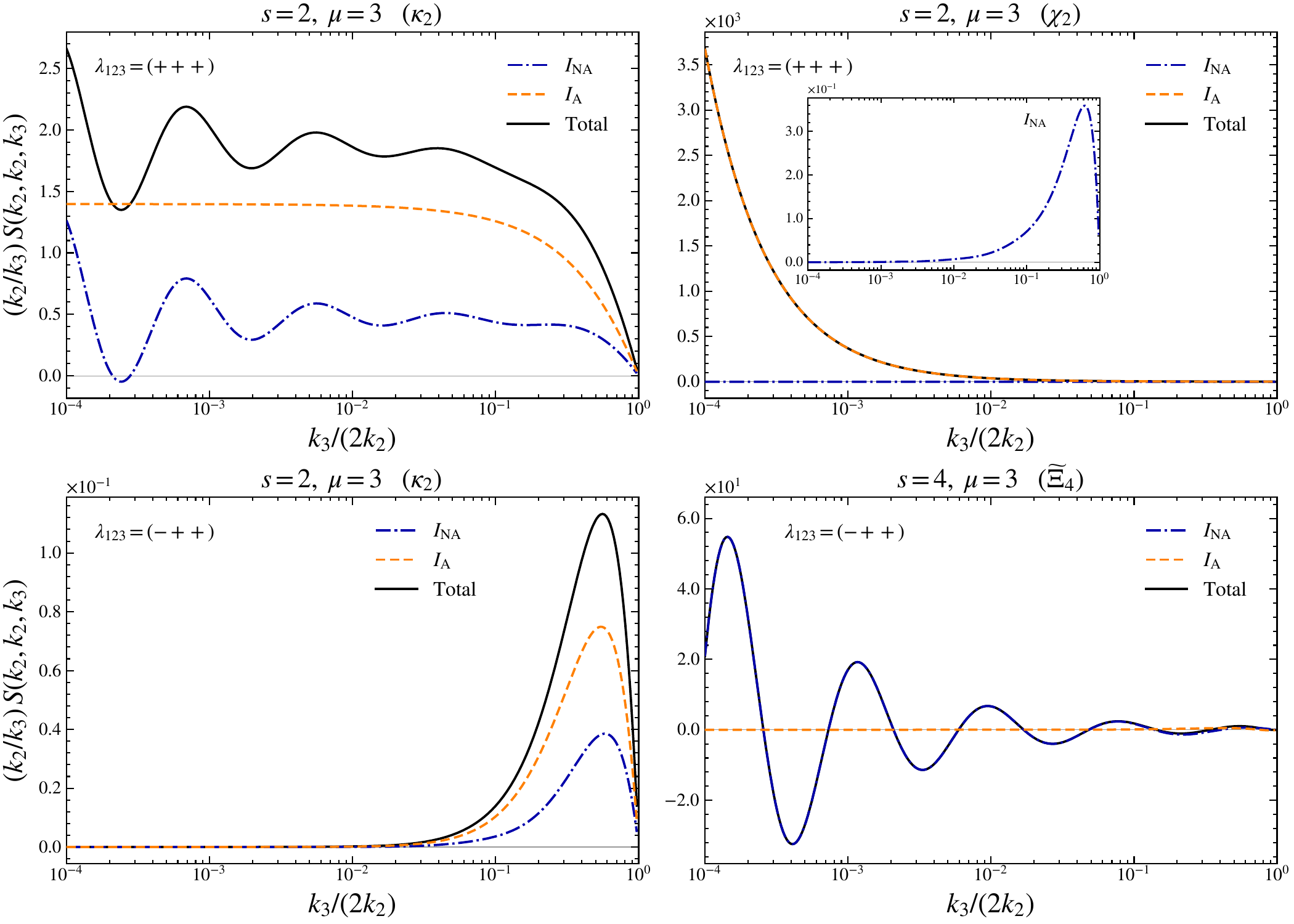}
    \caption{Shape functions of $\langle\gamma\gamma\gamma\rangle$ from helicity-2 exchange in the isosceles-triangle configuration, $k_1=k_2$, with $\mu=3$ and $c_s=c_\sigma=1$. The \textit{upper left}, \textit{upper right}, \textit{lower left}, and \textit{lower right} panels correspond to the cubic interactions $\kappa_2$, $\chi_2$, $\kappa_2$, and $\widetilde{\Xi}_4$, respectively. The helicity combinations are indicated in each panel. In each panel, we show the non-analytic contribution $I_{\mathrm{NA}}=I_1+I_4$, the analytic contribution $I_{\mathrm{A}}=I_2+I_3+I_5+I_6$, and their sum.}
    \label{fig:sf_ggg_h2_kappa2_chi2_Xitilde4}
\end{figure}

\section{Conclusions and outlook}
\label{sec:concl}

In this paper, we have extended the boostless cosmological collider bootstrap \cite{Pimentel:2022fsc} to inflationary three-point functions involving gravitons, focusing on the single exchange of a massive spinning particle during inflation. In the end, the result provides a systematic classification of tensor non-Gaussianities from spinning exchanges.
We present analytic shape functions for the three tensor bispectra---valid for any kinematics---which provide well-motivated targets in the observational search for primordial gravitational waves, in particular with CMB B-mode experiments.

At the technical level, one main contribution of this work is the  further generalization of the boostless bootstrap analysis of cosmological collider PNG.
In the previously studied case of the scalar bispectrum only the longitudinal mode of the spinning field is exchanged, which significantly simplifies the bootstrap analysis \cite{Pimentel:2022fsc}. One might therefore wonder whether this simplification would persist for tensor non-Gaussianities. In this work, we have shown that the same family of scalar seeds suffices for the exchange of the helicity-$2$ modes after a slight generalization: since the inflaton, graviton and massive particles can propagate at different speeds, we allowed for an independent sound speed for each of them in the exchange diagram. Even in this case, the scalar seeds satisfy an ordinary differential equation in a single momentum variable.
This allows us to derive the analytic solutions of the generalized seed functions.
Then, acting with weight-shifting and spin-raising operators on these solutions, we obtain analytic expressions for $\langle\zeta\zeta\gamma\rangle$, $\langle\zeta\gamma\gamma\rangle$ and $\langle\gamma\gamma\gamma\rangle$ for arbitrary momentum configurations, up to local contact terms.

For phenomenology, we have identified both large signals and new shapes of tensor non-Gaussianities. Our estimates of the signal sizes, subject to perturbativity and naturalness, suggest that the mixed bispectra $\langle\zeta\zeta\gamma\rangle$ and $\langle\zeta\gamma\gamma\rangle$ with small inflaton sound speeds are particularly promising for observational detection. The single-exchange contribution to the graviton bispectrum $\langle\gamma\gamma\gamma\rangle$ remains small under the same assumptions.
Meanwhile, there are richer collider signals in these tensor bispectra, with both squeezed-limit oscillations and angular dependence.
In general, the presence of the oscillatory collider signals in the squeezed limit depends on the helicity configurations: they are not visible in certain choices of the $\langle\zeta\gamma\gamma\rangle$ and $\langle\gamma\gamma\gamma\rangle$ bispectra, as the analytic scalings are more dominant once we include all the permutation contributions.
We also identify new shapes of tensor non-Gaussianities from nontrivial sound speed ratios.

We end with a few directions for future work.
\begin{itemize}
\item Many open questions remain for massive particles with spins during inflation. In this paper, we have followed the dS-invariant construction for the free spin-$s$ fields in Ref.~\cite{Lee:2016vti}. Meanwhile, another description with broken boost symmetry is proposed in Ref.~\cite{Bordin:2018pca}. Recently, using a spin-1 field as a concrete example, it has been shown that these two theories correspond to different corners of a more general EFT and microcausality becomes remarkably constraining in this generalized spinning theory \cite{Cheung:2026wrz}.
Therefore, it would be interesting to see how different formulations of spins in inflation can lead to new predictions in tensor non-Gaussianities. Another question concerns the recent progress on spinning correlators in dS, such as the geometric description \cite{Baumann:2024ttn,Arundine:2026fbr,Arundine:2026fba} and the constraints on partially massless fields \cite{Baumann:2017jvh,Baumann:2025tkm}. It remains to be investigated whether these formal developments are applicable to phenomenological studies of tensor non-Gaussianities.
In the end, once we turn on interactions between the higher-spin fields and the graviton, the EFT description is still ambiguous, as noted in Footnote~\ref{ft:problem_EFToI}. In this work, we have adopted a practical approach to ensure the soft limits of the resulting bispectra are well behaved. We leave a deeper investigation based on fundamental principles for future work.

\item As a simplifying assumption, we have focused on the weakly coupled theories and restricted our analysis to diagrams with one linear mixing vertex. It would be natural to extend it to double and triple exchanges, and include the strong linear mixing between  the graviton and spinning particles. While the sizes of the tensor PNGs are expected to be larger, we also wonder whether new phenomenology would arise in these more complicated processes.

\item Finally, it would be very interesting to use the shapes derived in this paper in a dedicated analysis of the CMB data. The observational search for tensor non-Gaussianities is much less developed and at the moment mainly relies on several oversimplified templates. Our results here provide a menu of new possibilities.
Some of them with large signals, such as the $\langle\zeta\zeta\gamma\rangle$ bispectrum, can already be implemented in the data analysis pipelines of the Simons Observatory and other (on-going or upcoming) B-mode experiments.

\end{itemize}

\vskip8pt
\paragraph{Acknowledgements}

We would like to thank Yi-Fu Cai, Trevor Cheung, Gordon Lee, Hayden Lee, Xiao-Han Ma, Misao Sasaki, David Stefanyszyn, Takahiro Tanaka, Yi Wang, Zhong-Zhi Xianyu, Zi-Yan Yuwen, and Yuhang Zhu for helpful discussions.
While the bootstrap construction was carried out by the authors, ChatGPT was used to check some of the computations, write code to generate the plots, and help with the writing. The authors are fully responsible for all the content of the paper.
The work of CDP is supported by the Scuola Normale Superiore and by the ERC (NOTIMEFORCOSMO, 101126304; views and opinions expressed are, however, those of the author only).
XCH is supported by the 111 Project (No.~B23042) and China Scholarship
Council (CSC) under the International Cooperation Training
Program for Innovative Talents.
DGW is supported by GRF projects 16306425 and 16308926 from the Research Grants Council of Hong Kong, and Stephen Hawking Centre for Theoretical Cosmology in Cambridge.

\newpage
\appendix

\section{Boundary conditions and singularities of the generalized scalar seeds}\label{app:seed_endpoints}\label{App:MoreonMixed}
In this appendix, we derive the asymptotic behavior of the mixed propagators introduced in Sec.~\ref{sec:mixedprops}, as well as the boundary conditions and singularities of the generalized scalar seeds discussed in Sec.~\ref{sec:generalizedseeds}. Our derivation largely follows Ref.~\cite{Pimentel:2022fsc}, using the mixed propagators defined in~\eqref{mix-buildingblock}.

\subsection{Mixed propagators}
Suppressing the sound-speed arguments of the two integrals below for brevity, we write the mixed propagator \eqref{mix-buildingblock} as\footnote{Unlike Eq.~(4.2) of Ref.~\cite{Pimentel:2022fsc}, we do not include the erroneous factor $(-1)^n$ in front of the second term. This affects the boundary conditions for odd $n$ but not the differential equation.}
\begin{equation}\label{eq:Kn_decomp}
\hat\cG_{+}^{(n)}(k\eta; c_3,c_\sigma)
= -\frac{ic_3^2c_\sigma^n k^{2+n}}{2H^2}
\Big[
\sigma_k(\eta)D^{(n)*}(\eta)
+\sigma_k^*(\eta)\big(\tilde D^{(n)}(\eta)-D^{(n)}(0)\big)
\Big]~,
\end{equation}
with
\begin{equation}
D^{(n)}(\eta; c_3,c_\sigma)
\equiv
\int_{-\infty}^{\eta}d\eta'\,
\frac{\sigma_k(\eta')e^{-ic_3k\eta'}}{(-\eta')^{2-n}}~,
\quad
\tilde D^{(n)}(\eta; c_3,c_\sigma)
\equiv
\int_{\eta}^{0}d\eta'\,
\frac{\sigma_k(\eta')e^{ic_3k\eta'}}{(-\eta')^{2-n}}~.
\end{equation}

\paragraph{Late-time behavior}

As $\eta\to0$, $\tilde D^{(n)}(\eta)$ drops out; evaluating the remaining integral via Eq.~(A.5) of Ref.~\cite{Pimentel:2022fsc} under the replacements $k\to c_\sigma k$ and $c_s\to\tilde c_s$ yields
\begin{equation}\label{eq:curlyKkto0}
\hat\cG_{+}^{(n)}(k\eta; c_3,c_\sigma)
\sim
\sum_{\pm}A_{\pm}^{(n)}
\left(\frac{-c_\sigma k\eta}{2}\right)^{\frac32\pm i\mu}
\qquad (k\eta\to0)~,
\end{equation}
where
\begin{equation}\label{eq:seed_Apm}
A_{\pm}^{(n)}
=
\frac{(\mp i)^n\tilde c_s^2\sqrt{\pi}}
{2^{n+1}\sinh(\pi\mu)}
\Xi_n(\mu,\tilde c_s)
\frac{e^{\frac{\pi\mu}{2}\mp\frac{i\pi}{4}}
\big(1\mp i(-1)^n e^{-\pi\mu}\big)}
{\Gamma(1\pm i\mu)}~.
\end{equation}

\paragraph{Early-time behavior}

When $c_3\ne c_\sigma$, the endpoint contributions at $\eta'=\eta$ lead to\footnote{The second term of \eqref{Knc3csigma1-early}, though missing from Eq.~(A.15) of Ref.~\cite{Pimentel:2022fsc}, is dictated by the source term in~\eqref{eq:diffeq_of_mixed_p}: it is subleading at $n=0$, competes with the first term at $n=1$, and takes over for $n\geq2$.}
\begin{equation}\label{Knc3csigma1-early}
\begin{aligned}
\hat\cG_{+}^{(n)}
\simeq
-\frac{\tilde c_s^2}{8}\left(\frac{i}{2}\right)^{n-1}
\big[
\Xi_n(\mu,\tilde c_s)
-\Xi_n(\mu,-\tilde c_s)
\big]
(-c_\sigma k\eta)e^{ic_\sigma k\eta}
-\frac{\tilde c_s^2}{2(1-\tilde c_s^2)}
(-c_\sigma k\eta)^n e^{ic_3k\eta} ~.
\end{aligned}
\end{equation}
 In the equal-speed case $c_3=c_\sigma$, the early-time behavior reduces to the counterpart of Eq.~(A.16) of Ref.~\cite{Pimentel:2022fsc},
\begin{align}\label{Knc3csigma2-early}
\hat\cG_{+}^{(n)}(k\eta;c_\sigma,c_\sigma)
\sim
\begin{cases}
\displaystyle \frac{i}{4}c_\sigma k\eta\log(-2k\eta)e^{ic_\sigma k\eta}~,
& n=0~,\\[8pt]
\displaystyle -\frac{i}{4n}(-c_\sigma k\eta)^{n+1}e^{ic_\sigma k\eta}~,
& n\geq1~.
\end{cases}
\end{align}

\subsection{Generalized scalar seeds}

The late-time limit~\eqref{eq:curlyKkto0} sets the squeezed-limit boundary condition for~\eqref{eq:ggseed}, while the two frequencies in~\eqref{Knc3csigma1-early} control the partial- and total-energy singularities.

\paragraph{Squeezed limit}

Substituting~\eqref{eq:curlyKkto0} into~\eqref{eq:ggseed} leads to
\begin{equation}\label{eq:seed_soft_match}
\hat{\cal I}^{(n)}
\sim
\sum_{\pm}\frac{A_\pm^{(n)}}{2}
\Gamma\left(\frac12\pm i\mu\right)
\left[
e^{-\frac{i\pi}{4}\pm\frac{\pi\mu}{2}}
-(-1)^n e^{\frac{i\pi}{4}\mp\frac{\pi\mu}{2}}
\right]
\left(\frac{u}{2}\right)^{\frac12\pm i\mu}~.
\end{equation}
Matching this expansion against the homogeneous solution~\eqref{homo-n} fixes the coefficients $C_\pm^{(n)}$ in~\eqref{eq:CnBn}, with the factor $(-1)^n$ determining the relative phase for odd $n$.

\paragraph{Folded limit}

To extract the $\log(1-u)$ coefficient of the particular solution directly from~\eqref{eq:seed_legendre}, we multiply by $\mathcal P_\nu(z)$ and integrate by parts:
\begin{equation}\label{eq:seed_integral}
\begin{aligned}
\lim_{u\to1}(u-1)\partial_u\hat{\cal S}^{(n)}=-\frac{\tilde\alpha_n}{2}
\int_1^\infty\frac{\mathcal P_\nu(z)}
{(z+\tilde c_s)^{n+1}}\,dz=-\frac{\tilde\alpha_n}{2^{n+1}n!}
\Xi_n(\mu,\tilde c_s)~.
\end{aligned}
\end{equation}
At $n=0$, this integral satisfies the Legendre equation in $\tilde c_s$; picking the branch regular at $\tilde c_s=1$ yields the $n=0$ expression above, and differentiating via $\Xi_n(\mu,x)=(-2)^n\partial_x^n\Xi_0(\mu,x)$ extends it to arbitrary $n$. Consequently,
\begin{equation}
\hat{\cal H}^{(n)}
\sim-\hat{\cal S}^{(n)}
\sim
\frac{\tilde\alpha_n}{2^{n+1}n!}
\Xi_n(\mu,\tilde c_s)\log(1-u)
\qquad (u\to1)~,
\end{equation}
ensuring that the full seed remains regular at $u=1$ as required for the Bunch--Davies state.

\paragraph{Partial-energy singularity}

When $\tilde c_s\neq 1$, the partial energy vanishes at $u=-1$.
Analytically continuing through the upper half-plane attaches the
corresponding phases to the powers $u^{1/2\pm i\mu}$ in the homogeneous
solution, while the particular solution continues via
\begin{equation*}
\hat{\cal S}^{(n)}(-u;\tilde c_s)
=(-1)^{n+1}\hat{\cal S}^{(n)}(u;-\tilde c_s)~.
\end{equation*}
For $0<\tilde c_s<1$, the total-energy pole lies at $u=-1/\tilde c_s<-1$, past the partial-energy point; for $\tilde c_s>1$, however, the continuation runs into the branch point of $\Xi_n(\mu,-\tilde c_s)$. Continuing through the upper half-plane yields
\begin{equation}\label{eq:seed_cut}
\hat{\cal I}^{(n)}
\sim
\frac{\tilde\alpha_n}{2^{n+1}n!}
\Big\{
(-1)^n\big[
\Xi_n(\mu,-\tilde c_s)
-\Xi_n(\mu,\tilde c_s)
\big]
+i\cosh(\pi\mu)\Xi_n(\mu,\tilde c_s)
\Big\}
\log(1+u)~.
\end{equation}

\paragraph{Total-energy singularity}

For $\tilde c_s\ne1$, the total-energy singularity comes from the second term in~\eqref{Knc3csigma1-early}, which oscillates at frequency $c_3k_3$. Differentiating~\eqref{eq:ggseed} twice in $E_T$ at fixed $k_3$ and sound speeds, we find
\begin{equation}
\begin{aligned}
\frac{\partial^2\hat{\cal I}^{(n)}}{\partial E_T^2}
\sim
-\frac{\tilde c_s^2(c_\sigma k_3)^{n-1}}
{2(\tilde c_s^2-1)}
\int_{-\infty}^{0}d\eta\,(-\eta)^n
\left[e^{iE_T\eta}-(-1)^n e^{-iE_T\eta}\right]=
\frac{i^{1-n}\tilde c_s^2 n!}
{\tilde c_s^2-1}
\frac{(c_\sigma k_3)^{n-1}}{E_T^{n+1}}~.
\end{aligned}
\end{equation}
Integrating twice and keeping the leading non-analytic piece then gives
\begin{equation}
\hat{\cal I}^{(n)}\supset
\frac{\tilde c_s^2}{\tilde c_s^2-1}
\begin{cases}
\displaystyle
i\,\frac{E_T}{c_\sigma k_3}
\log\left(\frac{E_T}{c_\sigma k_3}\right)~, & n=0~,\\[7pt]
\displaystyle
-\log\left(\frac{E_T}{c_\sigma k_3}\right)~, & n=1~,\\[5pt]
\displaystyle
(-i)^{n-1}\Gamma(n-1)
\left(\frac{c_\sigma k_3}{E_T}\right)^{n-1}~, & n\geq2~.
\end{cases}
\end{equation}
With $E_T/(c_\sigma k_3)=(1+\tilde c_s u)/u$, these expressions match the total-energy singularities in~\eqref{eq:lim-tcsI0}--\eqref{eq:lim-tcsIn}.

\section{Stückelberg mechanism}\label{app:Stuckelberg}

Here we perform the transformation of the quantities appearing in the unitary gauge action, in order to derive the interactions of Section~\ref{sec:couplings}.

In unitary gauge, the inflaton is uniform on constant-$t$ hypersurfaces.
Restoring the Goldstone mode simply amounts to describing these same
slices in a coordinate system where the inflaton fluctuates
\cite{Cheung:2007st,Noumi:2012vr,Piazza:2013coa,Cabass:2022jda}.
Quantities in this coordinate system are denoted with a tilde, and we
work to second order in $\pi$ and $\gamma_{ij}$.

The future-directed unit normal to the constant-inflaton slices is
\begin{equation}\label{eq:orthonormalv}
    n_\mu=-\frac{\partial_\mu t}
    {\sqrt{-g^{\alpha\beta}\partial_\alpha t\,\partial_\beta t}}
    =-\frac{\delta_\mu^0}{\sqrt{-g^{00}}} \, ,
\end{equation}
with the second equality holding in unitary gauge. From $n_\mu$ we
construct the induced metric and extrinsic curvature,
\begin{equation}
    h_{\mu\nu}=g_{\mu\nu}+n_\mu n_\nu \, , \qquad
    K_{\mu\nu}=h_\mu{}^\rho\nabla_\rho n_\nu \, ,
\end{equation}
where $K_{\mu\nu}$ is symmetric because $n_\mu$ is hypersurface
orthogonal. Following~\cite{Cheung:2007st}, we parameterize the
perturbations around de Sitter space as
\begin{align}
    \delta g^{00} &= g^{00}+1 \, , \label{eq:deltag00}\\
    \delta K_{\mu\nu} &= K_{\mu\nu}-Hh_{\mu\nu} \, , \label{eq:deltaK}\\
    \delta R_{\mu\nu\rho\sigma} &=
    R_{\mu\nu\rho\sigma}-2H^2h_{\mu[\rho}h_{\sigma]\nu}
    -4H^2\delta^0_{[\mu}h_{\nu][\rho}\delta^0_{\sigma]} \, ,
    \label{eq:deltaR}
\end{align}
neglecting slow-roll corrections and normalizing each antisymmetrization
with a factor of $1/2$. The Ricci perturbation is defined by
$\delta R_{\mu\nu}=g^{\rho\sigma}\delta R_{\rho\mu\sigma\nu}$, and
traces of $\delta R_{\mu\nu}$ and $\delta K_{\mu\nu}$ are taken with
$g^{\mu\nu}$.

\paragraph{Restoring the time coordinate.}
We introduce the Goldstone field $\pi$ via the inverse coordinate
transformation
\begin{equation}\label{eq:stueck_time}
    t=\tilde t+\pi(\tilde t,\tilde{\bf x}) \, , \qquad
    x^i=\tilde x^i \, .
\end{equation}
In the decoupling limit, only tensor modes are retained in the metric,
\begin{equation}\label{eq:tilded_metric}
    ds^2=-\rd\tilde t^{\,2}
    +a^2(\tilde t)(e^\gamma)_{ij}\rd\tilde x^i\rd\tilde x^j \, ,
    \qquad \tilde\partial_i\gamma_{ij}=0 \, , \qquad \gamma_{ii}=0 \, .
\end{equation}
Dots denote $\tilde t$-derivatives, $a$ and $H$ are always evaluated at
$\tilde t$, and repeated lower spatial indices are summed with
$\delta^{ij}$. Expanding the inverse spatial metric and the volume
element gives
\begin{equation}\label{eq:stueck_metric_upper}
    \tilde g^{ij}=a^{-2}(e^{-\gamma})_{ij}
    \simeq a^{-2}\left(\delta_{ij}-\gamma_{ij}
    +\frac12\gamma_{ik}\gamma_{kj}\right) \, , \qquad
    \sqrt{-\tilde g}=a^3 \, ,
\end{equation}
where $\sqrt{-\tilde g}=a^3$ is exact since $\det e^\gamma=1$, and the
symbol $\simeq$ indicates equality up to cubic and higher orders in the
light fields. Any explicit function of time in the action shifts
according to
\begin{equation}\label{eq:stueck_time_function}
    F(t)=F(\tilde t+\pi)
    \simeq F(\tilde t)+\dot F(\tilde t)\pi
    +\frac12\ddot F(\tilde t)\pi^2 \, ,
\end{equation}
whose last two terms are dropped when the coefficient varies slowly.

\paragraph{Time indices and covariant derivatives.}
Under the coordinate change~\eqref{eq:stueck_time}, every free upper $0$
index is contracted with the gradient of the original time coordinate.
Defining
\begin{equation}\label{eq:stueck_clock_data}
    \tilde v_\mu\equiv\tilde\partial_\mu t
    =\delta_\mu^0+\tilde\partial_\mu\pi \, , \qquad
    \tilde X\equiv-\tilde g^{\mu\nu}\tilde v_\mu\tilde v_\nu
    =(1+\dot\pi)^2-\tilde g^{ij}\tilde\partial_i\pi\,\tilde\partial_j\pi \, ,
\end{equation}
the perturbation~\eqref{eq:deltag00} becomes
\begin{equation}\label{eq:stueck_deltag00}
    \widetilde{\delta g}^{00}
    =1+\tilde g^{\mu\nu}\tilde v_\mu\tilde v_\nu
    =1-\tilde X
    \simeq-2\dot\pi-\dot\pi^2+\frac{(\tilde\partial_i\pi)^2}{a^2} \, .
\end{equation}
Notice that $\widetilde{\delta g}^{00}$ does not vanish even though
$\tilde g^{00}=-1$ in~\eqref{eq:tilded_metric}, simply because the two
time slicings do not coincide.

When derivatives are present, care must be taken with where the upper
$0$ index sits, as this dictates what the derivative acts upon:
\begin{equation}\label{eq:stueck_free_upper_zero_derivative}
\begin{aligned}
    \nabla^0\sigma^{\mu\nu}
    &\ \longrightarrow\ \tilde v^\rho\tilde\nabla_\rho
    \tilde\sigma^{\mu\nu} \, , \qquad
    \nabla_\mu\sigma^{\mu0}
    \ \longrightarrow\ \tilde v_\nu\tilde\nabla_\mu
    \tilde\sigma^{\mu\nu} \, ,\\
    \partial_\mu g^{00}
    &\ \longrightarrow\ -\tilde\partial_\mu\tilde X \, .
\end{aligned}
\end{equation}
In the divergence, $\tilde v_\nu$ is contracted only after taking the
covariant derivative, whereas in $\partial_\mu g^{00}$ the derivative
acts on the full contraction defining $g^{00}$.

The Levi-Civita connection in $\tilde\nabla_\mu$ is determined solely by
the metric~\eqref{eq:tilded_metric}, with nonvanishing Christoffel
symbols
\begin{equation}\label{eq:stueck_christoffel_tilded_exact}
\begin{aligned}
    \tilde\Gamma^0_{ij}
    &=\frac12\dot{\tilde g}_{ij} \, , \qquad
    \tilde\Gamma^i_{0j}=\tilde\Gamma^i_{j0}
    =\frac12\tilde g^{ik}\dot{\tilde g}_{kj} \, ,\\
    \tilde\Gamma^k_{ij}
    &=\frac12\tilde g^{k\ell}
    \left(\tilde\partial_i\tilde g_{j\ell}
    +\tilde\partial_j\tilde g_{i\ell}
    -\tilde\partial_\ell\tilde g_{ij}\right) .
\end{aligned}
\end{equation}
Accordingly, perturbations of the connection depend only on
$\gamma_{ij}$; the Goldstone mode $\pi$ enters solely through the choice
of slicing and through projections along $\tilde v_\mu$.

\paragraph{Geometry of the inflationary slices.}
Using~\eqref{eq:stueck_clock_data}, the unit normal
$\tilde n_\mu=-\tilde v_\mu/\sqrt{\tilde X}$ expands to
\begin{equation}\label{eq:stueck_normal_lower}
\begin{aligned}
    \tilde n_0&\simeq-1-\frac{(\tilde\partial_k\pi)^2}{2a^2} \, ,
    &\tilde n_i&\simeq-(1-\dot\pi)\tilde\partial_i\pi \, ,\\
    \tilde n^0&=-\tilde n_0 \, ,
    &\tilde n^i&\simeq-\frac{1}{a^2}
    \left[(1-\dot\pi)\tilde\partial_i\pi
    -\gamma_{ij}\tilde\partial_j\pi\right] .
\end{aligned}
\end{equation}
As expected, a homogeneous shift $\pi(\tilde t)$ merely relabels the
clock time between slices without tilting the normal. Once $\pi$ varies
in space, the induced metric
$\tilde h_{\mu\nu}=\tilde g_{\mu\nu}+\tilde n_\mu\tilde n_\nu$ acquires
the components
\begin{equation}\label{eq:stueck_induced_lower}
    \tilde h_{00}\simeq\frac{(\tilde\partial_k\pi)^2}{a^2} \, ,
    \qquad \tilde h_{0i}\simeq(1-\dot\pi)\tilde\partial_i\pi \, ,
    \qquad \tilde h_{ij}\simeq\tilde g_{ij}
    +\tilde\partial_i\pi\,\tilde\partial_j\pi \, .
\end{equation}

While the linear perturbation of the extrinsic curvature is purely
spatial, at second order the spatial components also receive a
contribution from the time projection of $\tilde\nabla_\mu\tilde n_\nu$.
Writing
\begin{equation}\label{eq:stueck_spatial_projection}
    \tilde K_{ij}=\tilde\nabla_i\tilde n_j
    +\tilde n_i\tilde n^\rho\tilde\nabla_\rho\tilde n_j \, ,
    \qquad
    \tilde n^\rho\tilde\nabla_\rho\tilde n_j
    =-\frac12\tilde h_j{}^\rho\tilde\partial_\rho\log\tilde X \, ,
\end{equation}
where the second identity comes from commuting derivatives acting on the
scalar $t$ (and reduces at linear order to $-\tilde\partial_j\dot\pi$),
we combine both terms and subtract $H\tilde h_{ij}$ to arrive at
\begin{equation}\label{eq:stueck_deltaK_ij}
\begin{aligned}
    \widetilde{\delta K}_{ij}\simeq{}&
    -(1-\dot\pi)\tilde\partial_i\tilde\partial_j\pi
    +\tilde\partial_i\dot\pi\,\tilde\partial_j\pi
    +\tilde\partial_j\dot\pi\,\tilde\partial_i\pi\\
    &-H\tilde\partial_i\pi\,\tilde\partial_j\pi
    +\frac H2\delta_{ij}(\tilde\partial_k\pi)^2\\
    &+\frac12\tilde\partial_k\pi
    \left(\tilde\partial_i\gamma_{jk}+\tilde\partial_j\gamma_{ik}
    -\tilde\partial_k\gamma_{ij}\right)\\
    &+\frac{a^2}{2}\left[
    \dot\gamma_{ij}+\frac12
    \left(\dot\gamma_{ik}\gamma_{kj}
    +\gamma_{ik}\dot\gamma_{kj}\right)\right] .
\end{aligned}
\end{equation}
The remaining temporal components follow immediately from orthogonality
to $\tilde n^\mu$,
\begin{equation}
    \widetilde{\delta K}_{0i}\simeq
    \left(\frac12\dot\gamma_{ij}
    -\frac{1}{a^2}\tilde\partial_i\tilde\partial_j\pi\right)
    \tilde\partial_j\pi \, , \qquad
    \widetilde{\delta K}_{00}\simeq0 \, .
\end{equation}
As for the trace, it is more convenient to evaluate it directly from the
divergence of $\tilde n^\mu$ using~\eqref{eq:stueck_metric_upper}
and~\eqref{eq:stueck_normal_lower},
\begin{equation}\label{eq:stueck_deltaK_trace}
\begin{aligned}
    \widetilde{\delta K}
    &=a^{-3}\tilde\partial_\mu(a^3\tilde n^\mu)-3H\\
    &\simeq\frac{1}{a^2}\left[
    -(1-\dot\pi)\tilde\partial^2\pi
    +2\tilde\partial_i\pi\,\tilde\partial_i\dot\pi
    +\frac H2(\tilde\partial_i\pi)^2
    +\gamma_{ij}\tilde\partial_i\tilde\partial_j\pi\right] ,
\end{aligned}
\end{equation}
with $\tilde\partial^2=\delta^{ij}\tilde\partial_i\tilde\partial_j$. For
pure tensor perturbations, the trace vanishes to all orders because
$\tilde n^\mu=(1,{\bf 0})$ and $\sqrt{-\tilde g}$ does not depend on
$\gamma_{ij}$.

\paragraph{Curvature tensors.}
Although the four-dimensional Riemann tensor of~\eqref{eq:tilded_metric}
depends only on the metric, the background subtraction
in~\eqref{eq:deltaR} is tied to the inflationary slicing. Restoring
$\pi$ in this subtraction yields
\begin{equation}\label{eq:stueck_deltaRiemann_exact}
    \widetilde{\delta R}_{\mu\nu\rho\sigma}
    =\tilde R_{\mu\nu\rho\sigma}
    -2H^2\tilde h_{\mu[\rho}\tilde h_{\sigma]\nu}
    -4H^2\tilde v_{[\mu}\tilde h_{\nu][\rho}\tilde v_{\sigma]} \, ,
\end{equation}
where the last term involves the unnormalized gradient $\tilde v_\mu$.
Substituting $\tilde v_\mu=-\sqrt{\tilde X}\,\tilde n_\mu$ along with
$\tilde h_{\mu\nu}=\tilde g_{\mu\nu}+\tilde n_\mu\tilde n_\nu$ brings
this to the form
\begin{equation}\label{eq:stueck_curvature_split}
\begin{aligned}
    \widetilde{\delta R}_{\mu\nu\rho\sigma}
    ={}&\tilde R_{\mu\nu\rho\sigma}
    -2H^2\tilde g_{\mu[\rho}\tilde g_{\sigma]\nu}\\
    &+4H^2\widetilde{\delta g}^{00}
    \tilde n_{[\mu}\tilde h_{\nu][\rho}\tilde n_{\sigma]} \, ,
\end{aligned}
\end{equation}
which cleanly separates the pure-tensor piece (present at $\pi=0$) from
the contribution induced by the time shift.

To evaluate the pure-tensor terms from the
connection~\eqref{eq:stueck_christoffel_tilded_exact}, let
$^{(3)}\tilde\nabla_i$ and $^{(3)}\tilde R_{ijkl}$ denote the covariant
derivative and Riemann tensor of the spatial metric $\tilde g_{ij}$ on a
fixed-$\tilde t$ slice. The independent components of
$\tilde R_{\mu\nu\rho\sigma}$ read
\begin{equation}\label{eq:stueck_Riemann_components}
\begin{aligned}
    \tilde R_{i0j0}&=-\tilde\partial_0\tilde\Gamma^0_{ij}
    +\tilde\Gamma^0_{ik}\tilde\Gamma^k_{0j} \, ,\\
    \tilde R_{0ijk}&={}^{(3)}\tilde\nabla_k\tilde\Gamma^0_{ij}
    -{}^{(3)}\tilde\nabla_j\tilde\Gamma^0_{ik} \, ,\\
    \tilde R_{ijkl}&={}^{(3)}\tilde R_{ijkl}
    +\tilde\Gamma^0_{ik}\tilde\Gamma^0_{jl}
    -\tilde\Gamma^0_{il}\tilde\Gamma^0_{jk} \, ,
\end{aligned}
\end{equation}
where $\tilde\Gamma^0_{ij}=\dot{\tilde g}_{ij}/2$ is simply the
extrinsic curvature of a constant-$\tilde t$ slice (coinciding with
$\tilde K_{ij}$ when $\pi=0$).

In~\eqref{eq:stueck_curvature_split}, the second line begins at linear
order for the $i0j0$ component, at quadratic order for $0ijk$, and only
at cubic order for $ijkl$. Expanding to second order therefore gives
\begin{align}
    \widetilde{\delta R}_{i0j0}
    &\simeq\tilde R_{i0j0}+H^2\tilde g_{ij}
    -H^2\widetilde{\delta g}^{00}\tilde g_{ij} \, ,
    \label{eq:stueck_deltaR_i0j0_tilded}\\
    \widetilde{\delta R}_{0ijk}
    &\simeq\tilde R_{0ijk}
    -2a^2H^2\dot\pi
    \left(\delta_{ij}\tilde\partial_k\pi
    -\delta_{ik}\tilde\partial_j\pi\right) \, ,
    \label{eq:stueck_deltaR_0ijk_tilded}\\
    \widetilde{\delta R}_{ijkl}
    &\simeq\tilde R_{ijkl}
    -H^2(\tilde g_{ik}\tilde g_{jl}-\tilde g_{il}\tilde g_{jk}) \, .
    \label{eq:stueck_deltaR_ijkl_tilded}
\end{align}
Note that in~\eqref{eq:stueck_deltaR_i0j0_tilded}, multiplying
$\widetilde{\delta g}^{00}$ by the linear metric perturbation produces
the mixed term $2a^2H^2\dot\pi\,\gamma_{ij}$.

Finally, any free upper $0$ index on the curvature tensor in a
unitary-gauge operator must still be projected with $\tilde v^\mu$
via~\eqref{eq:stueck_clock_data}; for example,
\begin{equation}
\begin{aligned}
    \delta R_\mu{}^0{}_\nu{}^0
    &\ \longrightarrow\
    \tilde v^\alpha\tilde v^\beta\widetilde{\delta R}_{\mu\alpha\nu\beta} \, ,\\
    \tilde v^\alpha\tilde v^\beta\widetilde{\delta R}_{i\alpha j\beta}
    &\simeq(1+2\dot\pi)\widetilde{\delta R}_{i0j0}
    -\frac{\tilde\partial_k\pi}{a^2}
    \left(\tilde R_{ikj0}^{(1)}+\tilde R_{i0jk}^{(1)}\right) ,
\end{aligned}
\end{equation}
with the superscript $(1)$ denoting the linear part. Simply raising the
coordinate indices of $\widetilde{\delta R}_{i0j0}$ would miss the last
two terms.

\paragraph{Ricci tensor and scalar.}
Taking traces of~\eqref{eq:stueck_curvature_split} with
$\tilde h_\mu{}^\mu=3$ and $\tilde h_{\mu\nu}\tilde n^\nu=0$, we obtain
\begin{align}
    \widetilde{\delta R}_{\mu\nu}
    &=\tilde R_{\mu\nu}-3H^2\tilde g_{\mu\nu}
    +H^2\widetilde{\delta g}^{00}
    (\tilde h_{\mu\nu}-3\tilde n_\mu\tilde n_\nu) \, ,
    \label{eq:stueck_deltaRicci_exact}\\
    \widetilde{\delta R}
    &=\tilde R-12H^2+6H^2\widetilde{\delta g}^{00} \, .
    \label{eq:stueck_deltaRscalar_exact}
\end{align}
Since $\tilde\Gamma^i_{0i}=3H$ and $\tilde\Gamma^k_{ik}=0$ for the
metric~\eqref{eq:tilded_metric}, contracting~\eqref{eq:stueck_Riemann_components}
gives
\begin{equation}
\begin{aligned}
    \tilde R_{00}&=-\tilde\Gamma^i_{0j}\tilde\Gamma^j_{0i} \, ,
    \qquad
    \tilde R_{0i}={}^{(3)}\tilde\nabla_j\tilde\Gamma^j_{0i} \, ,\\
    \tilde R_{ij}&={}^{(3)}\tilde R_{ij}
    +\tilde\partial_0\tilde\Gamma^0_{ij}
    +3H\tilde\Gamma^0_{ij}
    -2\tilde\Gamma^0_{ik}\tilde\Gamma^k_{0j} \, ,\\
    {}^{(3)}\tilde R_{ij}
    &=\tilde\partial_k\tilde\Gamma^k_{ij}
    -\tilde\Gamma^k_{i\ell}\tilde\Gamma^\ell_{jk} \, ,
\end{aligned}
\end{equation}
which implies $\tilde g^{ij}\tilde R_{ij}={}^{(3)}\tilde R+9H^2$.
Because $\det\tilde g_{ij}$ is spatially uniform, we have
$\tilde g^{ij}\tilde\Gamma^k_{ij}=-\tilde\partial_i\tilde g^{ik}$,
allowing us to expand the two terms of $^{(3)}\tilde R_{ij}$ separately
as
\begin{equation}
\begin{aligned}
    \tilde g^{ij}\tilde\partial_k\tilde\Gamma^k_{ij}
    &\simeq\frac{1}{2a^2}\left[
    \tilde\partial_k\gamma_{i\ell}\,\tilde\partial_i\gamma_{k\ell}
    -(\tilde\partial_k\gamma_{ij})^2\right] \, ,\\
    \tilde g^{ij}\tilde\Gamma^k_{i\ell}\tilde\Gamma^\ell_{jk}
    &\simeq\frac{1}{4a^2}\left[
    2\tilde\partial_k\gamma_{i\ell}\,\tilde\partial_i\gamma_{k\ell}
    -(\tilde\partial_k\gamma_{ij})^2\right] .
\end{aligned}
\end{equation}
The first terms cancel pointwise without any integration by parts,
leaving
\begin{equation}
    {}^{(3)}\tilde R\simeq
    -\frac{1}{4a^2}(\tilde\partial_k\gamma_{ij})^2
    \, , \qquad
    \tilde R_{00}+3H^2\simeq-\frac14(\dot\gamma_{ij})^2 \, .
\end{equation}
Substituting these expressions into~\eqref{eq:stueck_deltaRscalar_exact}
yields
\begin{equation}\label{eq:stueck_scalar_tilded}
    \widetilde{\delta R}\simeq
    \frac14(\dot\gamma_{ij})^2
    -\frac{1}{4a^2}(\tilde\partial_k\gamma_{ij})^2
    -6H^2\left[2\dot\pi+\dot\pi^2
    -\frac{1}{a^2}(\tilde\partial_i\pi)^2\right] .
\end{equation}
At quadratic order, the scalar and tensor contributions decouple
completely: the mixed term present
in~\eqref{eq:stueck_deltaR_i0j0_tilded} cancels out of the trace, unlike
its counterpart in~\eqref{eq:stueck_deltaK_trace}.

\section{Explicit expressions for the bispectra} \label{app:Bispectra}

In this appendix, we apply the general formula \eqref{eq:bispectrafinal} to the individual interactions derived in Sec.~\ref{sec:couplings} and present explicit expressions for all the bispectra that we study. As in Sec.~\ref{sec:bispectra}, we omit the coupling coefficients and work with the inflaton fluctuation $\phi$, which is related to $\zeta$ via \eqref{eq:pi_zeta_trans}. The momentum $k_3$ is always assigned to the external leg attached to the quadratic mixing vertex. The arguments of the generalized scalar seeds $\hat{\mathcal I}^{(n)}$ are specified for each exchange channel and omitted thereafter for brevity.

\subsection[\texorpdfstring{$\langle \zeta\zeta\gamma \rangle$}{ζζγ}]{\texorpdfstring{$\boldsymbol{\langle \zeta\zeta\gamma \rangle}$}{ζζγ}} \label{subsection:zzg}

\subsubsection{Helicity-2 exchange} \label{subsection:zzg_h2}

\begin{figure}[htbp]
  \centering
  \captionsetup{font=small,labelfont=bf,skip=10pt}
  \captionsetup[subfigure]{
    font=small,labelfont=normalfont,
    justification=centering,singlelinecheck=true,skip=3pt
  }

  \newcommand{\GCzzgHtwoPanel}[2]{\begin{tikzpicture}[
      x=1cm,y=1cm,font=\small,
      inner sep=0pt,outer sep=0pt,
      line cap=round,line join=round,
      scalar/.style={line width=.72pt},
      graviton/.style={
        line width=.72pt,decorate,
        decoration={snake,amplitude=.8pt,segment length=7pt}
      }
    ]
      \path[use as bounding box] (-3.8,-2.92) rectangle (3.8,.42);
      \coordinate (L) at (-1.40,-1.68);
      \coordinate (R) at ( 1.40,-1.68);

      \draw[gray,line width=1.35pt] (-2.60,0) -- (2.60,0);
      \draw[scalar] (-2.08,0) -- (L);
      \draw[scalar] (-0.72,0) -- (L);
      \draw[graviton] (R) -- (2.08,0);

      \node[above=3pt] at (-2.08,0) {$\phi$};
      \node[above=3pt] at (-0.72,0) {$\phi$};
      \node[above=3pt] at ( 2.08,0) {$\gamma$};
      \path (-2.08,0) -- (L) node[midway,left=3.5pt] {$c_s$};
      \path (-0.72,0) -- (L) node[midway,right=3.5pt] {$c_s$};
      \path ( 2.08,0) -- (R) node[midway,right=3.5pt] {$c_t=1$};

      \draw[line width=.72pt,dash pattern=on 4pt off 2.7pt]
        (L) .. controls (-.60,-2.65) and (.60,-2.65) .. (R);
      \node[above=3pt] at (0,-2.4075) {$\sigma$};
      \node[below=3pt] at (0,-2.4075) {$c_\sigma$};

      \fill (L) circle[radius=1.05pt];
      \fill (R) circle[radius=1.05pt];
      \node[anchor=north east]
        at ([xshift=2.4pt,yshift=-4pt]L) {$#1$};
      \node[anchor=north west]
        at ([xshift=-2.4pt,yshift=-4pt]R) {$#2$};
    \end{tikzpicture}}

  \begin{subfigure}[t]{.485\linewidth}
    \centering
    \GCzzgHtwoPanel
      {\dot\phi\,\partial_i\partial_j\phi\,\sigma_{ij}}
      {\dot\gamma_{ij}\sigma_{ij}}
    \caption{$s=2$, interaction $\Lambda_2$}
    \label{fig:zzg_h2_s2_A}
  \end{subfigure}\hfill
  \begin{subfigure}[t]{.485\linewidth}
    \centering
    \GCzzgHtwoPanel
      {\phi\,\partial_i\partial_j\phi\,\sigma_{ij}}
      {\dot\gamma_{ij}\sigma_{ij}}
    \caption{$s=2$, interaction $\tilde{\xi}_2$}
    \label{fig:zzg_h2_s2_B}
  \end{subfigure}

  \par\vspace{14pt}

  \begin{subfigure}[t]{.485\linewidth}
    \centering
    \GCzzgHtwoPanel
      {\phi\,\partial_I\phi\,\hat\sigma_I}
      {\dot\gamma_{ij}\sigma_{ij0\cdots0}}
    \caption{Even $s\geq4$}
    \label{fig:zzg_h2_s_even}
  \end{subfigure}\hfill
  \begin{subfigure}[t]{.485\linewidth}
    \centering
    \GCzzgHtwoPanel
      {\dot\phi\,\partial_I\phi\,\hat\sigma_I}
      {\dot\gamma_{ij}\sigma_{ij0\cdots0}}
    \caption{Odd $s\geq3$}
    \label{fig:zzg_h2_s_odd}
  \end{subfigure}

  \caption{Diagrams for $\langle\phi\phi\gamma\rangle$ from helicity-$2$
    exchange of a massive spin-$s$ field $\sigma$.
    Panels (a) and (b) show the spin-$2$ interactions with $\Lambda_2$ and $\tilde{\xi}_2$.
    Panels (c) and (d) show the lowest-derivative cubic vertices
    for $s>2$, corresponding to $\Xi_s$ for even $s\geq4$
    and $\Lambda_s$ for odd $s\geq3$, respectively.
    The $\Lambda_s$ interaction also exists for even $s\geq4$,
    with one more derivative than the $\Xi_s$ interaction.
    Here $I=i_1\cdots i_s$ collects the spatial indices of $\sigma$,
    and coupling coefficients are omitted.}
  \label{fig:zzg_h2}
\end{figure}
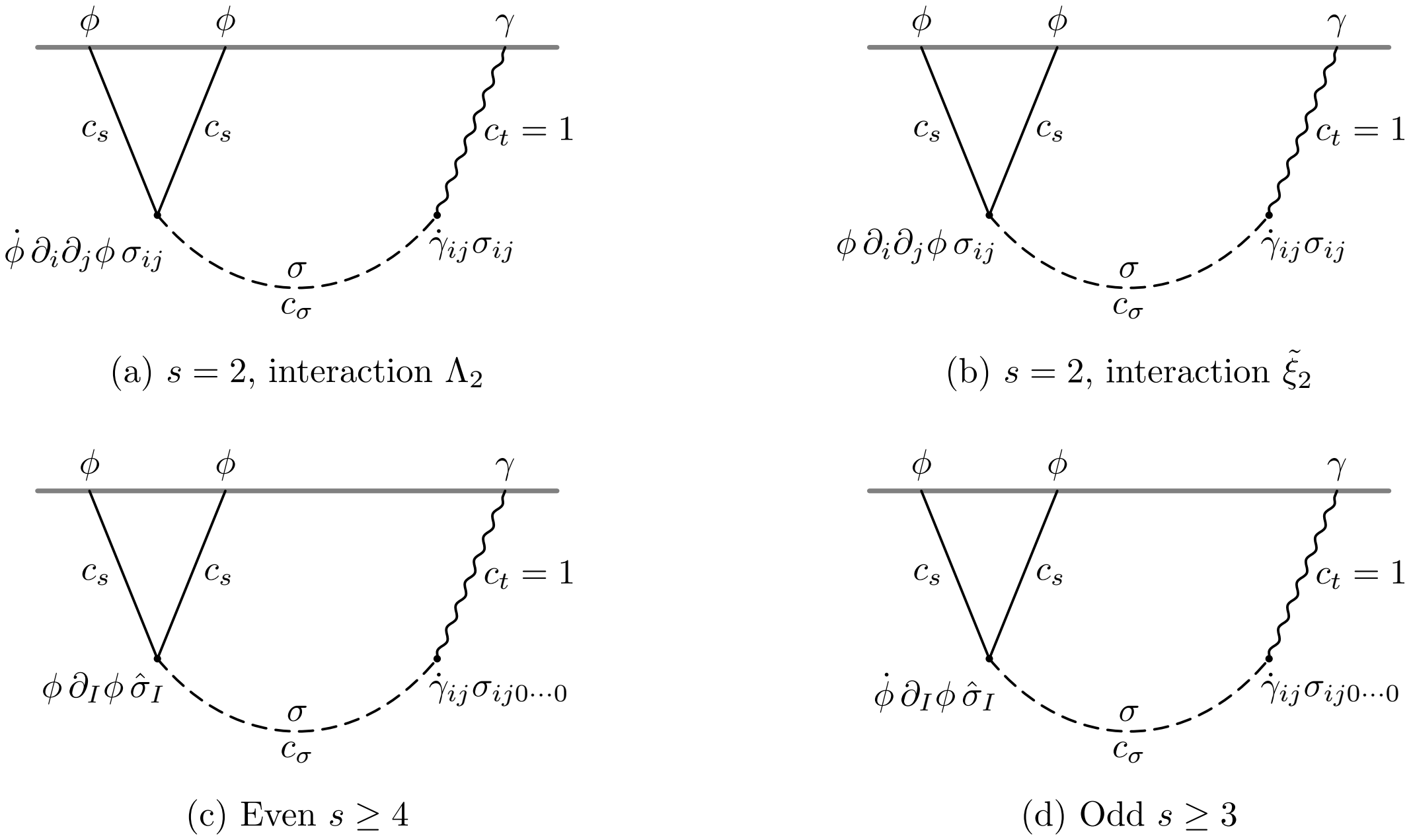

The diagrams for helicity-2 exchange ($s\geq2$) are shown in Fig.~\ref{fig:zzg_h2}. The scalar seeds take the form
\begin{eqnarray}
    \hat{\cal I}^{(n)}(u,\tilde{c}_s)=\hat{\cal I}^{(n)}\big(c_\sigma k_3/(c_sk_{12}),c_\sigma^{-1}\big)\,.
\end{eqnarray}

\paragraph{Spin 2}

From~\eqref{eq:couplings_s2}, there are two leading cubic interactions involving two inflatons and one massive spin-$2$ field,
with independent cubic coefficients $\tilde{\xi}_2$ and $\Lambda_2$.
Applying \eqref{eq:bispectrafinal} to the latter, shown in Figure~\ref{fig:zzg_h2_s2_A}, gives
\begin{eqnarray}\label{eq:zzg_h2_s2a}
    \langle \phi_{{\bf k}_1} \phi_{{\bf k}_2} \gamma_{{\bf k}_3}^{\pm2}\rangle '= -\frac{i H^4 c_\sigma}{4\Mpl^2 c_s^6 k_1 k_2 k_3^2} \, {\cal E}^{\pm2}(\hat{\bf k}_2\cdot\hat{\bf k}_3)\,\!(1-k_2\partial_{k_2})\partial_{k_1}^2  \hat{\cal I}^{(0)}+\text{perms.}
\end{eqnarray}
For the former, shown in Figure~\ref{fig:zzg_h2_s2_B}, we obtain
\begin{eqnarray}\label{eq:zzg_h2_s2b}
    \langle \phi_{{\bf k}_1} \phi_{{\bf k}_2} \gamma_{{\bf k}_3}^{\pm2}\rangle '= -\frac{i H^3 c_\sigma}{4\Mpl^2 c_s^6 k_1^3 k_2 k_3^2} \, {\cal E}^{\pm2}(\hat{\bf k}_2\cdot\hat{\bf k}_3)\,\!(1-k_1\partial_{k_1})(1-k_2\partial_{k_2}) \, \hat{\cal I}^{(0)}+\text{perms.}
\end{eqnarray}
Both interactions have the polarization structure $\mathcal{E}^{\pm2}$ defined in~\eqref{eq:def_bigEps}.

\paragraph[Spin $s>2$]{Spin \texorpdfstring{$\boldsymbol{s>2}$}{s>2}}

The relevant cubic interactions for $s>2$ are shown in Fig.~\ref{fig:zzg_h2_s_even} and Fig.~\ref{fig:zzg_h2_s_odd}. For even $s$, we obtain
\begin{align}\label{eq:zzg_h2_s>2even}
    \langle \phi_{{\bf k}_1} \phi_{{\bf k}_2}
    \gamma_{{\bf k}_3}^{\pm2}\rangle '
    = & \, \frac{iH^{s+1}\left|N_{s,2}\right|^2 c_\sigma^{s-1}}
            {3\Mpl^2 c_s^6 k_1^3 k_2^{3-s} k_3^{5-s}}\,
       {\cal E}^{\pm2}(\hat{\bf k}_2\cdot\hat{\bf k}_3)\,\hat{P}_s^2(\hat{\bf k}_2\cdot\hat{\bf k}_3) \mathcal{W}_{12}^{(0,0)}\mathcal{D}_{13}^{(s,2,s)}\,
       k_3\hat{\cal I}^{(s-2)} \nn \\
       & +\,\text{perms.} \, ,
\end{align}
and for odd $s$ we obtain
\begin{align}\label{eq:zzg_h2_s>2odd}
    \langle \phi_{{\bf k}_1} \phi_{{\bf k}_2}
    \gamma_{{\bf k}_3}^{\pm2}\rangle '
    = & \, \frac{iH^{s+2}\left|N_{s,2}\right|^2 c_\sigma^{s-1}}
            {3\Mpl^2 c_s^5 k_1^2 k_2^{3-s} k_3^{5-s}}\,
       {\cal E}^{\pm2}(\hat{\bf k}_2\cdot\hat{\bf k}_3)\,\hat{P}_s^2(\hat{\bf k}_2\cdot\hat{\bf k}_3) \mathcal{W}_{12}^{(1,0)}\mathcal{D}_{13}^{(s,2,s+1)}\,
       k_3\hat{\cal I}^{(s-2)} \nn \\
       & +\,\text{perms.} \, ,
\end{align}
where the polarization structures are now given by~\eqref{eq:eps_contr_q}.

\subsubsection{Helicity-0 exchange} \label{subsection:zzg_h0}

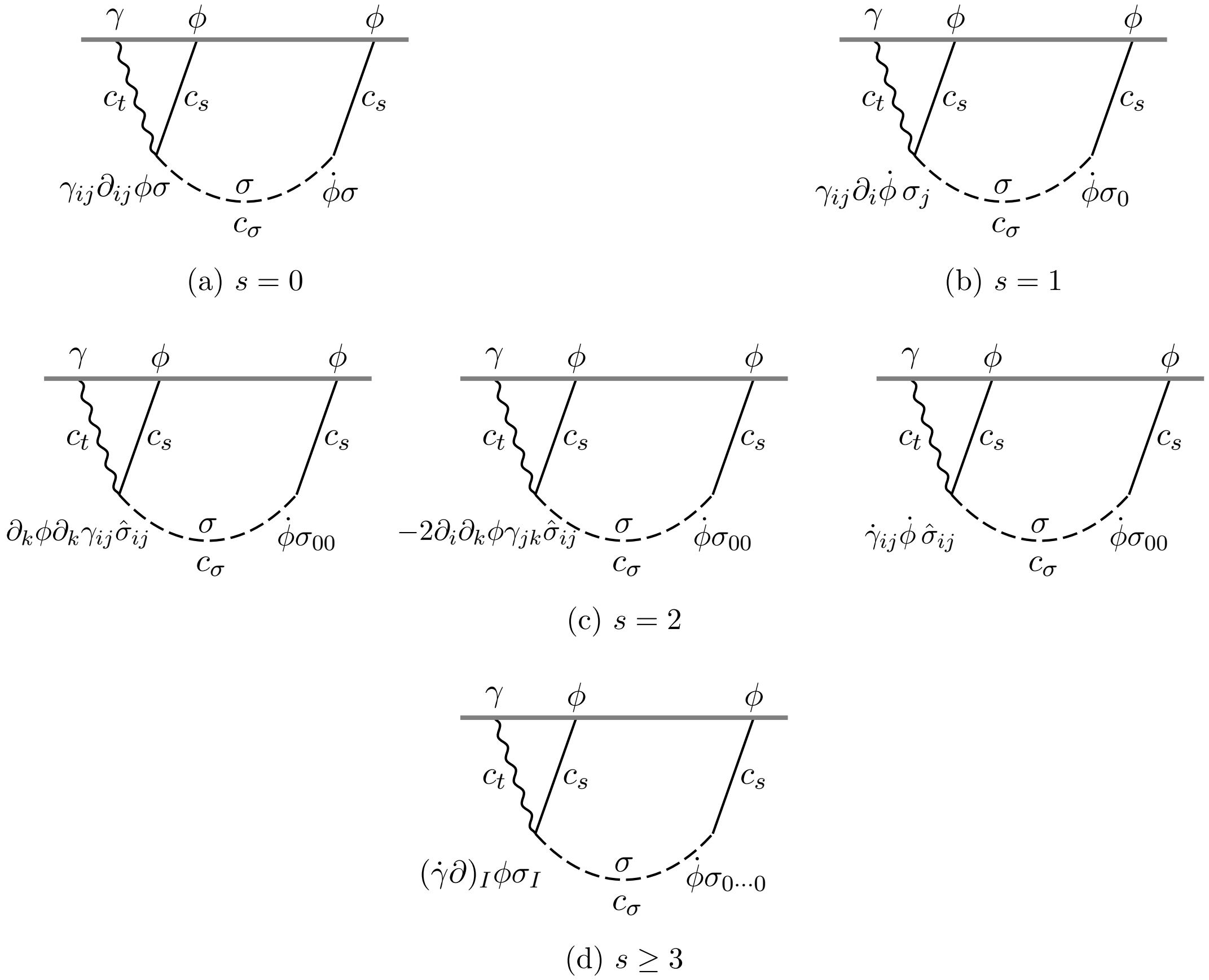
\begin{figure}[htbp]
    \centering

    \begin{subfigure}[b]{0.45\textwidth}
        \centering
        \begin{tikzpicture}[scale=0.8]
            \path[use as bounding box] (-3.65,-3.00) rectangle (3.65,0.60);
            \node at ( 1.9, 0.3) {$\phi$};
            \node at (-0.7, 0.3) {$\phi$};
            \node at (-1.9, 0.3) {$\gamma$};
            \node at (0,-2.15){$\sigma$};
            \node at (0.05,-2.75){$c_\sigma$};

            \draw[thick] ( 1.3,-1.7) -- ( 1.9,0);
            \draw[decorate,decoration={snake,amplitude=1pt,segment length=8pt},black,thick] (-1.9,0) -- (-1.3,-1.7);
            \draw[thick] (-0.7,0) -- (-1.3,-1.7);
            \draw[thick, dash pattern=on 5pt off 2pt] (-1.3,-1.7) .. controls (-0.5,-2.6) and (0.50,-2.6) .. (1.3,-1.7);

            \node at (-1.9,-0.9){$c_t$};
            \node at (-0.7,-0.9){$c_s$};
            \node at ( 1.9,-0.9){$c_s$};
            \node[scale=0.95] at (-1.9,-2.2) {$\gamma_{ij}\partial_{ij}\phi\sigma$};
            \node[scale=0.95] at ( 1.4,-2.2) {$\dot\phi\sigma$};

            \draw[line width=1.5pt,gray] (-2.4,0) -- (2.4,0);
        \end{tikzpicture}
        \caption{$s=0$}
        \label{fig:zzg_h0_s0}
    \end{subfigure}
    \hfill
    \begin{subfigure}[b]{0.45\textwidth}
        \centering
        \begin{tikzpicture}[scale=0.8]
            \path[use as bounding box] (-3.65,-3.00) rectangle (3.65,0.60);
            \node at ( 1.9, 0.3) {$\phi$};
            \node at (-0.7, 0.3) {$\phi$};
            \node at (-1.9, 0.3) {$\gamma$};
            \node at (0,-2.15){$\sigma$};
            \node at (0.05,-2.75){$c_\sigma$};

            \draw[thick] ( 1.3,-1.7) -- ( 1.9,0);
            \draw[decorate,decoration={snake,amplitude=1pt,segment length=8pt},black,thick] (-1.9,0) -- (-1.3,-1.7);
            \draw[thick] (-0.7,0) -- (-1.3,-1.7);
            \draw[thick, dash pattern=on 5pt off 2pt] (-1.3,-1.7) .. controls (-0.5,-2.6) and (0.50,-2.6) .. (1.3,-1.7);

            \node at (-1.9,-0.9){$c_t$};
            \node at (-0.7,-0.9){$c_s$};
            \node at ( 1.9,-0.9){$c_s$};
            \node[scale=0.95] at (-1.9,-2.2) {$ \gamma_{ij}\partial_i\dot\phi\,\sigma_j$};
            \node[scale=0.95] at ( 1.5,-2.2) {$\dot\phi\sigma_0$};

            \draw[line width=1.5pt,gray] (-2.4,0) -- (2.4,0);
        \end{tikzpicture}
        \caption{$s=1$}
        \label{fig:zzg_h0_s1}
    \end{subfigure}

    \par\vspace{1.0em}

    \begin{subfigure}[b]{\textwidth}
        \centering
        \begin{tikzpicture}[scale=0.8]
            \path[use as bounding box] (-9.6,-3.00) rectangle (9.6,0.60);

            \begin{scope}[shift={(-6.1,0)}]
                \node at ( 1.9, 0.3) {$\phi$};
                \node at (-0.7, 0.3) {$\phi$};
                \node at (-1.9, 0.3) {$\gamma$};
                \node at (0,-2.15){$\sigma$};
                \node at (0.05,-2.75){$c_\sigma$};

                \draw[thick] ( 1.3,-1.7) -- ( 1.9,0);
                \draw[decorate,decoration={snake,amplitude=1pt,segment length=8pt},black,thick] (-1.9,0) -- (-1.3,-1.7);
                \draw[thick] (-0.7,0) -- (-1.3,-1.7);
                \draw[thick, dash pattern=on 5pt off 2pt] (-1.3,-1.7) .. controls (-0.5,-2.6) and (0.50,-2.6) .. (1.3,-1.7);

                \node at (-1.9,-0.9){$c_t$};
                \node at (-0.7,-0.9){$c_s$};
                \node at ( 1.9,-0.9){$c_s$};
                \node[scale=0.88] at (-1.9,-2.28) {$\partial_k\phi\partial_k\gamma_{ij}\hat\sigma_{ij}$};
                \node[scale=0.92] at ( 1.45,-2.28) {$\dot\phi\sigma_{00}$};

                \draw[line width=1.5pt,gray] (-2.4,0) -- (2.4,0);
            \end{scope}

            \begin{scope}[shift={(0,0)}]
                \node at ( 1.9, 0.3) {$\phi$};
                \node at (-0.7, 0.3) {$\phi$};
                \node at (-1.9, 0.3) {$\gamma$};
                \node at (0,-2.15){$\sigma$};
                \node at (0.05,-2.75){$c_\sigma$};

                \draw[thick] ( 1.3,-1.7) -- ( 1.9,0);
                \draw[decorate,decoration={snake,amplitude=1pt,segment length=8pt},black,thick] (-1.9,0) -- (-1.3,-1.7);
                \draw[thick] (-0.7,0) -- (-1.3,-1.7);
                \draw[thick, dash pattern=on 5pt off 2pt] (-1.3,-1.7) .. controls (-0.5,-2.6) and (0.50,-2.6) .. (1.3,-1.7);

                \node at (-1.9,-0.9){$c_t$};
                \node at (-0.7,-0.9){$c_s$};
                \node at ( 1.9,-0.9){$c_s$};
                \node[scale=0.88] at (-2,-2.28) {$-2\partial_i\partial_k\phi\gamma_{jk}\hat\sigma_{ij}$};
                \node[scale=0.92] at ( 1.45,-2.28) {$\dot\phi\sigma_{00}$};

                \draw[line width=1.5pt,gray] (-2.4,0) -- (2.4,0);
            \end{scope}

            \begin{scope}[shift={(6.1,0)}]
                \node at ( 1.9, 0.3) {$\phi$};
                \node at (-0.7, 0.3) {$\phi$};
                \node at (-1.9, 0.3) {$\gamma$};
                \node at (0,-2.15){$\sigma$};
                \node at (0.05,-2.75){$c_\sigma$};

                \draw[thick] ( 1.3,-1.7) -- ( 1.9,0);
                \draw[decorate,decoration={snake,amplitude=1pt,segment length=8pt},black,thick] (-1.9,0) -- (-1.3,-1.7);
                \draw[thick] (-0.7,0) -- (-1.3,-1.7);
                \draw[thick, dash pattern=on 5pt off 2pt] (-1.3,-1.7) .. controls (-0.5,-2.6) and (0.50,-2.6) .. (1.3,-1.7);

                \node at (-1.9,-0.9){$c_t$};
                \node at (-0.7,-0.9){$c_s$};
                \node at ( 1.9,-0.9){$c_s$};
                \node[scale=0.88] at (-1.9,-2.28) {$\dot\gamma_{ij}\dot\phi\,\hat\sigma_{ij}$};
                \node[scale=0.92] at ( 1.45,-2.28) {$\dot\phi\sigma_{00}$};

                \draw[line width=1.5pt,gray] (-2.4,0) -- (2.4,0);
            \end{scope}
        \end{tikzpicture}
        \caption{$s=2$}
        \label{fig:zzg_h0_s2}
    \end{subfigure}

    \par\vspace{1.0em}

    \begin{subfigure}[b]{0.45\textwidth}
        \centering
        \begin{tikzpicture}[scale=0.8]
            \path[use as bounding box] (-3.65,-3.00) rectangle (3.65,0.60);
            \node at ( 1.9, 0.3) {$\phi$};
            \node at (-0.7, 0.3) {$\phi$};
            \node at (-1.9, 0.3) {$\gamma$};
            \node at (0,-2.15){$\sigma$};
            \node at (0.05,-2.75){$c_\sigma$};

            \draw[thick] ( 1.3,-1.7) -- ( 1.9,0);
            \draw[decorate,decoration={snake,amplitude=1pt,segment length=8pt},black,thick] (-1.9,0) -- (-1.3,-1.7);
            \draw[thick] (-0.7,0) -- (-1.3,-1.7);
            \draw[thick, dash pattern=on 5pt off 2pt] (-1.3,-1.7) .. controls (-0.5,-2.6) and (0.50,-2.6) .. (1.3,-1.7);

            \node at (-1.9,-0.9){$c_t$};
            \node at (-0.7,-0.9){$c_s$};
            \node at ( 1.9,-0.9){$c_s$};
            \node[scale=0.95] at (-2.1,-2.3) {$ (\dot\gamma\partial)_{I}\phi\sigma_{I}$};
            \node[scale=0.95] at ( 1.5,-2.3) {$\dot\phi\sigma_{0\cdots0}$};

            \draw[line width=1.5pt,gray] (-2.4,0) -- (2.4,0);
        \end{tikzpicture}
        \caption{$s\geq3$}
        \label{fig:zzg_h0_sgeq4}
    \end{subfigure}

    \caption{Diagrams for $\langle\phi\phi\gamma\rangle$ bispectra from helicity-0 exchange. The coupling terms are indicated below each vertex. For $s=2$, the three diagrams correspond to the two $\xi'_2$-type $\phi\gamma\sigma$ structures and the $\tau_2$-type $\phi\gamma\sigma$ structure in \eqref{eq:couplings_s2}. The index $I$ denotes the collection of all the spatial indices $i_1\cdots i_s$ of the massive spinning particle.}
    \label{fig:zzg_h0}
\end{figure}

The diagrams for helicity-0 exchange are shown in Fig.~\ref{fig:zzg_h0}. The scalar seeds take the form
\begin{eqnarray}
    \hat{\cal I}^{(n)}(u,\tilde{c}_s)=\hat{\cal I}^{(n)}\big(c_\sigma k_3/(k_{1}+c_sk_2),c_s/c_\sigma\big)\,.
\end{eqnarray}

\paragraph{Spin 0}
The diagram in Fig.~\ref{fig:zzg_h0_s0} gives
\begin{align}
     \langle\gamma_{{\bf k}_1}^{\pm2} \phi_{{\bf k}_2} \phi_{{\bf k}_3} \rangle '
&= -\frac{iH^3c_\sigma}{4 \Mpl^2 c_{s}^{6}  k_{1}^{3} k_{2} k_{3}^{2}}{\cal E}^{\pm2}(\hat{\bf k}_1\cdot\hat{\bf k}_2)
\, \mathcal{W}_{12}^{(0,0)} \, \hat{\mathcal{I}}^{(0)}+ \text{perms.}
\end{align}

\paragraph{Spin 1}
The diagram in Fig.~\ref{fig:zzg_h0_s1} gives
\begin{align}
     \langle\gamma_{{\bf k}_1}^{\pm2} \phi_{{\bf k}_2} \phi_{{\bf k}_3} \rangle '
&= - \frac{H^3 |N_{1,0}|^2{c_\sigma}}{4 \Mpl^2 c_{s}^{5}  k_{1}^3 k_2^2 k_{3}^{}}{\cal E}^{\pm2}(\hat{\bf k}_1\cdot\hat{\bf k}_3) \,
\mathcal{W}_{12}^{(0,1)} \, (k_{3}\partial_{k_{3}}-1) \hat{\mathcal{I}}^{(1)}+ \text{perms.}\,,
\end{align}
where we have used $\epsilon^0_i(\hat{\bf k}_3)=\hat{\bf k}_3$ together with the transverse condition of $\epsilon_{ij}^{\pm2}$.

\paragraph{Spin 2}
The three diagrams in Fig.~\ref{fig:zzg_h0_s2} give, respectively,
\begin{align}
     \langle \gamma_{{\bf k}_1}^{\pm2} \phi_{{\bf k}_2} \phi_{{\bf k}_3} \rangle ' & = i
 \frac{3H^3\left| N_{2,0} \right|^2c_\sigma}{8\Mpl^2 c_s^{6}k_{1}^{2} k_{2}^{2}k_3} \big( \hat{\bf k}_1\cdot\hat{\bf k}_2 \big) {\cal E}^{\pm2}(\hat{\bf k}_1\cdot\hat{\bf k}_3)
 (1 - k_{1}\partial_{k_{1}}) (1 - k_{2}\partial_{k_{2}}) \nn \\
 & \hspace{3cm} \times \Bigg[\left(  \partial_{k_3}-\frac{2}{k_3}\right)^2 - \frac{c_\sigma^2}{3}  \partial_{k_{1}}^2 \Bigg] k_3 \, \hat{\cal I}^{(2)} + \text{perms.}\,, \label{eq:zzg_h0_s2_left} \\
    \langle \gamma_{\bf k_1}^{\pm2}\phi_{\bf k_2}\phi_{\bf k_3}\rangle'
    & = \frac{iH^3|N_{2,0}|^2c_\sigma}{4M_{\rm pl}^2c_s^6k_1^3k_2^2}
    \left(3 \big( \hat{\bf k}_2\cdot\hat{\bf k}_3 \big) + \frac{k_3}{k_2}\right)
    {\cal E}^{\pm2}(\hat{\bf k}_1\cdot\hat{\bf k}_3)
    (1-k_1\partial_{k_1})(1-k_2\partial_{k_2}) \nonumber\\
    & \hspace{3cm} \times
    \left[\left(\partial_{k_3}-\frac{2}{k_3}\right)^2
    -\frac{c_\sigma^2}{3}\partial_{k_1}^2\right]
    k_3 \, \hat{{\cal I}}^{(2)}+\text{perms.}\,, \\
     \langle \gamma_{{\bf k}_1}^{\pm2} \phi_{{\bf k}_2} \phi_{{\bf k}_3} \rangle ' & = i
    \frac{3H^3\left| N_{2,0} \right|^2c_\sigma}{8\Mpl^2 c_s^{5}k_{1}^{2} k_{2}^{2}k_3} {\cal E}^{\pm2}(\hat{\bf k}_1\cdot\hat{\bf k}_3)(k_{1}\partial_{k_{1}}) (k_{2}\partial_{k_{2}}) \nn \\
    & \hspace{3cm} \times \Bigg[\left(  \partial_{k_3}-\frac{2}{k_3}\right)^2 - \frac{c_\sigma^2}{3}  \partial_{k_{1}}^2 \Bigg] k_3 \, \hat{\cal I}^{(2)} + \text{perms.}\,, \label{eq:zzg_h0_s2_right}
\end{align}
where we have used $\epsilon_{ij}^{0}(\hat{\bf k})=\frac{3}{2}\big(\hat{k}_i\hat{k}_j-\frac{1}{3}\delta_{ij}\big)$, and converted the  $\partial_{k_2}$ in the weight-shifting operator into $c_s\partial_{k_1}$ so as to cancel the apparent $\partial_{k_1}^{-1}$ in the spin-raising operator.

\paragraph[Spin $s\ge 3$]{Spin \texorpdfstring{$\boldsymbol{s\ge 3}$}{s>=3}}
The diagram in Fig.~\ref{fig:zzg_h0_sgeq4} gives
\begin{equation} \label{eq:zzg_h0_s4}
\begin{aligned}
   \langle  \gamma_{{\bf k}_1}^{\lambda_1} \phi_{{\bf k}_2} \phi_{{\bf k}_3}\rangle '=  i  \frac{(-c_\sigma)^{s+1}H^{s} \left| N_{s,0} \right|^2 }{4\Mpl^2 c_s^6 k_1^2k_2^{5-s}k_3^{3-s}} & \,
   \epsilon_{i_1i_2}^{\lambda_1} (\hat{\bf k}_1) \hat{k}_2^{i_3} \cdots \hat{k}_2^{i_s}\epsilon^0_{i_1\cdots i_s}(\hat{\bf k}_3) \\
   & \times \mathcal{W}_{12}^{(1,0)}  {\cal D}^{(s,0,s-1)}_{13} k_3 \, \hat{\cal I}^{(s)} + \text{perms.}
\end{aligned}
\end{equation}

\subsection[\texorpdfstring{$\langle \zeta\gamma\gamma \rangle$}{ζγγ}]{\texorpdfstring{$\boldsymbol{\langle \zeta\gamma\gamma \rangle}$}{ζγγ}} \label{subsection:zgg}

\subsubsection{Helicity-2 exchange} \label{subsection:zgg_h2}

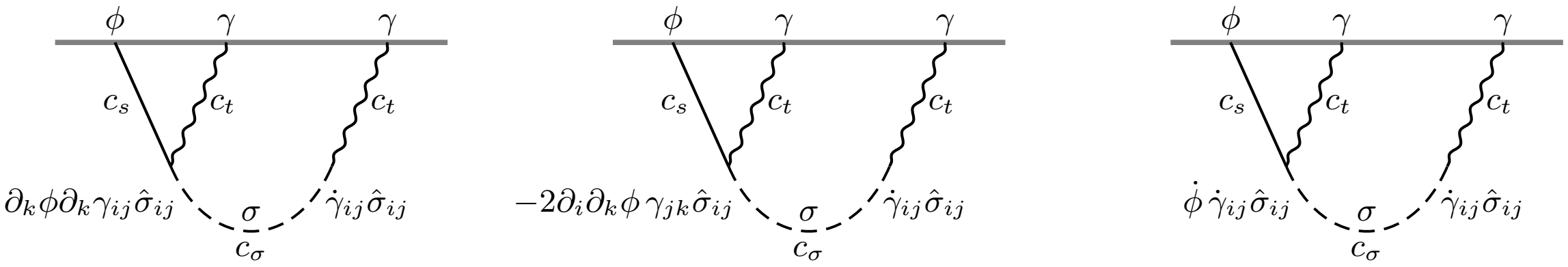
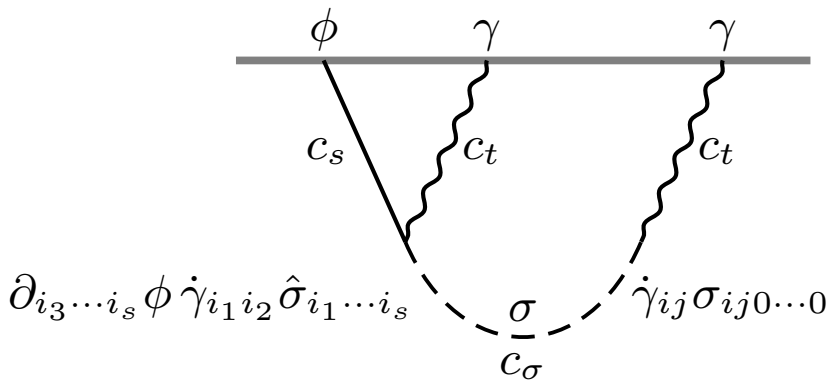
\begin{figure}[htbp]
  \centering
  \captionsetup[subfigure]{justification=centering,skip=2pt}

  \newcommand{\GCpanel}[2]{\begin{tikzpicture}[
      x=1cm,y=1cm,font=\footnotesize,
      inner sep=0pt,outer sep=0pt,
      S/.style={line width=.78pt},
      T/.style={S,decorate,
        decoration={snake,amplitude=.85pt,segment length=7.1pt}}]
      \coordinate (L) at (-.78,-1.20);
      \coordinate (R) at ( .78,-1.20);
      \draw[gray,line width=1.45pt] (-1.9,0) -- (1.9,0);

      \foreach \field/\speed/\leg/\xx/\vertex/\side in {
        \phi/c_s/S/-1.32/L/left,
        \gamma/c_t/T/-.24/L/right,
        \gamma/c_t/T/1.32/R/right}{\draw[\leg] (\xx,0) -- (\vertex);
        \node[above=2pt] at (\xx,0) {$\field$};
        \path (\xx,0) -- (\vertex)
          node[midway,\side=3pt] {$\speed$};
      }

      \draw[line width=.72pt,dash pattern=on 4.4pt off 2.6pt]
        (L) .. controls (-.42,-2.04) and (.42,-2.04) .. (R);
      \node[above=3pt] at (0,-1.83) {$\sigma$};
      \node[below=3pt] at (0,-1.83) {$c_\sigma$};

      \node[anchor=north east] at ([xshift=1.8pt,yshift=-4pt]L)
        {$\begin{array}{@{}r@{}}#1\end{array}$};
      \node[anchor=north west] at ([xshift=-1.8pt,yshift=-4pt]R)
        {$\begin{array}{@{}l@{}}#2\end{array}$};

      \pgfresetboundingbox
      \path[use as bounding box] (-2.60,-2.55) rectangle (2.60,.40);
    \end{tikzpicture}}
  \newcommand{\ZGGSpinTwoMix}{\dot\gamma_{ij}\hat\sigma_{ij}}

  \begin{subfigure}{\linewidth}
    \centering
    \GCpanel
      {\partial_k\phi\partial_k\gamma_{ij}\hat\sigma_{ij}}
      {\ZGGSpinTwoMix}\hspace{.20cm}\GCpanel
      {-2\partial_i\partial_k\phi \, \gamma_{jk}\hat\sigma_{ij}}
      {\ZGGSpinTwoMix}\hspace{.20cm}\GCpanel
      {\dot\phi\,\dot\gamma_{ij}\hat\sigma_{ij}}
      {\ZGGSpinTwoMix}
    \caption{$s=2$}
    \label{fig:zgg_h2_s2}
  \end{subfigure}\par

  \vspace{4pt}\par

  \begin{subfigure}{\linewidth}
    \centering
    \GCpanel
      {\partial_{i_3\cdots i_s}\phi\,\dot\gamma_{i_1i_2}\hat\sigma_{i_1\cdots i_s}}
      {\dot\gamma_{ij}\sigma_{ij0\cdots0}}
    \caption{$s\geq3$}
    \label{fig:zgg_h2_sgeq4}
  \end{subfigure}\par

  \caption{Diagrams for helicity-$2$ exchange in
    $\langle\phi\gamma\gamma\rangle$.
    For $s=2$, the first two cubic vertices are the two structures
    proportional to $\xi'_2$, and the third is proportional to $\tau_2$.}
  \label{fig:zgg_h2}
\end{figure}

The diagrams for helicity-2 exchange ($s\geq2$) are shown in Fig.~\ref{fig:zgg_h2}. The scalar seeds take the form
\begin{eqnarray}
    \hat{\cal I}^{(n)}(u,\tilde{c}_s)=\hat{\cal I}^{(n)}\big(c_\sigma k_3/(c_sk_{1}+k_2),c_\sigma^{-1}\big)\,.
\end{eqnarray}

\paragraph{Spin 2}
The three diagrams in Fig.~\ref{fig:zgg_h2_s2} give, respectively,
\begin{align}
    \langle \phi_{{\bf k}_1} \gamma_{{\bf k}_2}^{\lambda_2} \gamma_{{\bf k}_3}^{\lambda_3}\rangle '
    & =\dfrac{-iH^3c_\sigma(\hat{\bf k}_1 \cdot \hat{\bf k}_2)}{4\Mpl^4 c_s^{3} k_1^{2} k_2^{2} k_3^{2}}  \epsilon^{\lambda_2}_{ij}(\hat{\bf k}_2)\epsilon^{\lambda_3}_{ij}(\hat{\bf k}_3)(1-k_1\partial_{k_1})(1-k_2\partial_{k_2})\,\hat{\cal I}^{(0)} + \text{perms.} \, , \label{zgg_spin2_h2_left} \\
    \langle \phi_{{\bf k}_1} \gamma_{{\bf k}_2}^{\lambda_2} \gamma_{{\bf k}_3}^{\lambda_3} \rangle'
    &= \frac{iH^3c_\sigma}{2\Mpl^4c_s^3k_1^{}k_2^3k_3^2} \,
    \hat{k}_{1}^{i}\hat{k}_{1}^{k}\, \epsilon_{jk}^{\lambda_2}(\hat{\bf k}_2)\, \epsilon_{ij}^{\lambda_3}(\hat{\bf k}_3)
    (1-k_1\partial_{k_1})(1-k_2\partial_{k_2}) \,
    \hat{\cal I}^{(0)} +\text{perms.} \, , \label{zgg_spin2_h2_mid} \\
    \langle \phi_{{\bf k}_1} \gamma_{{\bf k}_2}^{\lambda_2} \gamma_{{\bf k}_3}^{\lambda_3}\rangle '
    & = \frac{-iH^3c_\sigma}{4\Mpl^4 c_s^{2} k_1^{2} k_2^{2} k_3^2}\epsilon^{\lambda_2}_{ij}(\hat{\bf k}_2)\epsilon^{\lambda_3}_{ij}(\hat{\bf k}_3)(k_1\partial_{k_1})(k_2\partial_{k_2})\,\hat{\cal I}^{(0)} + \text{perms}. \label{zgg_spin2_h2_right}
\end{align}

\paragraph[Spin $s\ge 3$]{Spin \texorpdfstring{$\boldsymbol{s\ge 3}$}{s>=3}}
The diagram in Fig.~\ref{fig:zgg_h2_sgeq4} gives
\begin{equation} \label{eq:zgg_h2_spins}
\begin{aligned}
    \langle \phi_{{\bf k}_1} \gamma_{{\bf k}_2}^{\lambda_2} \gamma_{{\bf k}_3}^{\lambda_3}\rangle '
     =  i(-1)^{s-1}\frac{ H^{s} \left|N_{s,2}\right|^2 c_\sigma^{s-1}}{\Mpl^4 c_s^3 k_1^{5-s}k_2^2k_3^{5-s}} & \hat{k}_1^{i_3} \cdots \hat{k}_1^{i_s} \, \epsilon_{i_1i_2}^{\lambda_2} (\hat{\bf k}_2)  \epsilon_{i_1\cdots i_s}^{\lambda_3}(\hat{\bf k}_3) \\
     & \times \mathcal{W}_{12}^{(0,1)} {\cal D}^{(s,2,s-1)}_{13}k_3 \, \hat{\cal I}^{(s-2)} + \text{perms.}
\end{aligned}
\end{equation}

\subsubsection{Helicity-0 exchange} \label{subsection:zgg_h0}

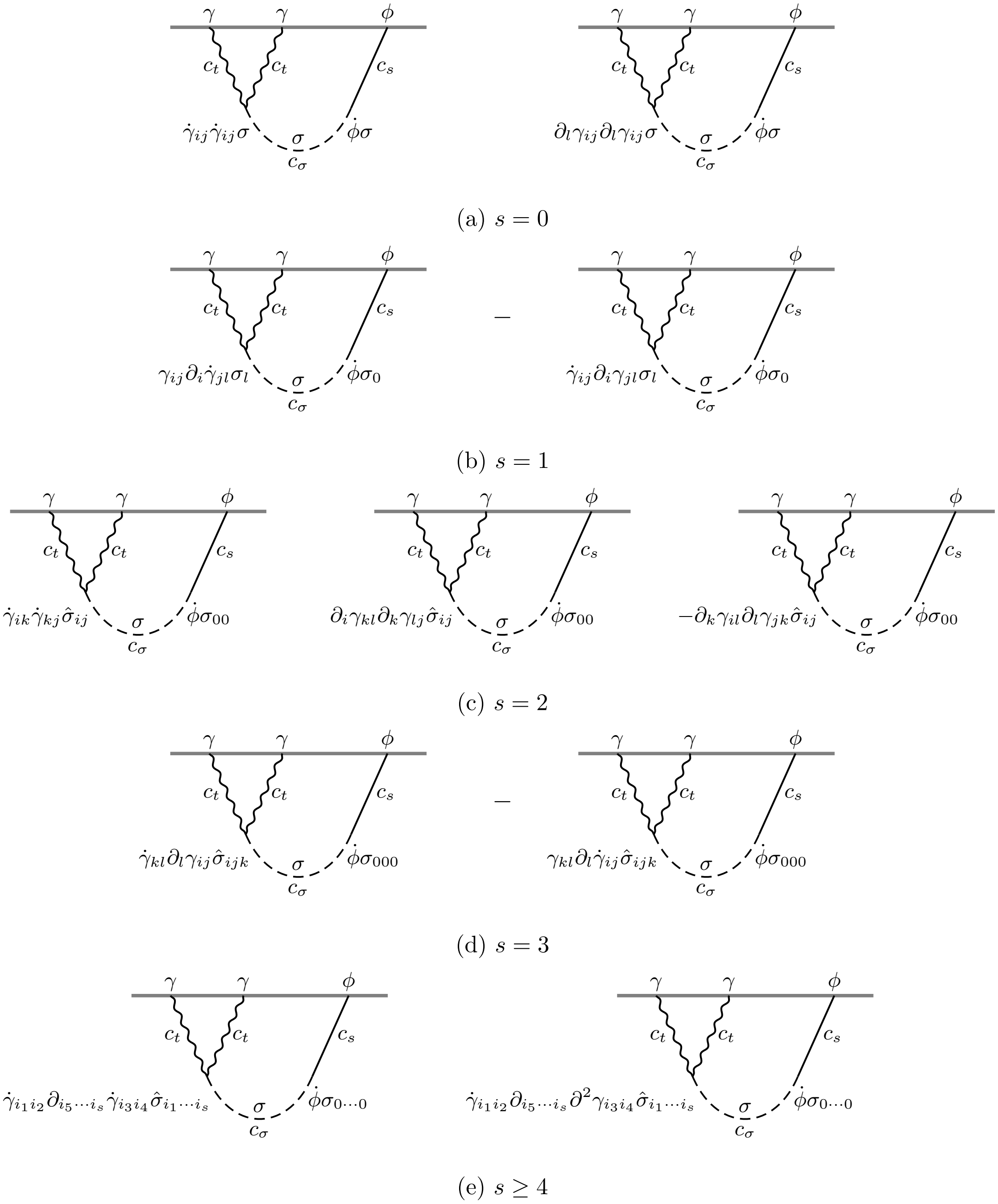
\begin{figure}[htbp]
  \centering
  \captionsetup[subfigure]{justification=centering,skip=2pt}

  \newcommand{\GCpanel}[2]{\begin{tikzpicture}[
      x=1cm,y=1cm,font=\footnotesize,
      inner sep=0pt,outer sep=0pt,
      S/.style={line width=.78pt},
      T/.style={S,decorate,
        decoration={snake,amplitude=.85pt,segment length=7.1pt}}]
      \coordinate (L) at (-.78,-1.20);
      \coordinate (R) at ( .78,-1.20);
      \draw[gray,line width=1.45pt] (-1.9,0) -- (1.9,0);

      \foreach \field/\speed/\leg/\xx/\vertex/\side in {
        \gamma/c_t/T/-1.32/L/left,
        \gamma/c_t/T/-.24/L/right,
        \phi/c_s/S/1.32/R/right}{\draw[\leg] (\xx,0) -- (\vertex);
        \node[above=2pt] at (\xx,0) {$\field$};
        \path (\xx,0) -- (\vertex)
          node[midway,\side=3pt] {$\speed$};
      }

      \draw[line width=.72pt,dash pattern=on 4.4pt off 2.6pt]
        (L) .. controls (-.42,-2.04) and (.42,-2.04) .. (R);
      \node[above=3pt] at (0,-1.83) {$\sigma$};
      \node[below=3pt] at (0,-1.83) {$c_\sigma$};

      \node[anchor=north east] at ([xshift=1.8pt,yshift=-4pt]L)
        {$\begin{array}{@{}r@{}}#1\end{array}$};
      \node[anchor=north west] at ([xshift=-1.8pt,yshift=-4pt]R)
        {$\begin{array}{@{}l@{}}#2\end{array}$};

      \pgfresetboundingbox
      \path[use as bounding box] (-2.60,-2.55) rectangle (2.60,.40);
    \end{tikzpicture}}
  \newcommand{\GCminus}[1]{\makebox[#1]{\raisebox{1.74cm}[0pt][0pt]{$-$}}}

  \begin{subfigure}{\linewidth}
    \centering
    \GCpanel
      {\dot\gamma_{ij}\dot\gamma_{ij}\sigma}
      {\dot\phi\sigma}\hspace{.85cm}\GCpanel
      {\partial_l\gamma_{ij}\partial_l\gamma_{ij}\sigma}
      {\dot\phi\sigma}
    \caption{$s=0$}
    \label{fig:zgg_h0_s0}
  \end{subfigure}\par

  \vspace{2pt}\par

  \begin{subfigure}{\linewidth}
    \centering
    \GCpanel
      {\gamma_{ij}\partial_i\dot\gamma_{jl}\sigma_l}
      {\dot\phi\sigma_0}\GCminus{.85cm}\GCpanel
      {\dot\gamma_{ij}\partial_i\gamma_{jl}\sigma_l}
      {\dot\phi\sigma_0}
    \caption{$s=1$}
    \label{fig:zgg_h0_s1}
  \end{subfigure}\par

  \vspace{2pt}\par

  \begin{subfigure}{\linewidth}
    \centering
    \GCpanel
      {\dot\gamma_{ik}\dot\gamma_{kj}\hat\sigma_{ij}}
      {\dot\phi\sigma_{00}}\hspace{.20cm}\GCpanel
      {\partial_i\gamma_{kl}\partial_k\gamma_{lj}\hat\sigma_{ij}}
      {\dot\phi\sigma_{00}}\hspace{.20cm}\GCpanel
      {-\partial_k\gamma_{il}\partial_l\gamma_{jk}\hat\sigma_{ij}}
      {\dot\phi\sigma_{00}}
    \caption{$s=2$}
    \label{fig:zgg_h0_s2}
  \end{subfigure}\par

  \vspace{2pt}\par

  \begin{subfigure}{\linewidth}
    \centering
    \GCpanel
      {\dot\gamma_{kl}\partial_l\gamma_{ij}\hat\sigma_{ijk}}
      {\dot\phi\sigma_{000}}\GCminus{.85cm}\GCpanel
      {\gamma_{kl}\partial_l\dot\gamma_{ij}\hat\sigma_{ijk}}
      {\dot\phi\sigma_{000}}
    \caption{$s=3$}
    \label{fig:zgg_h0_s3}
  \end{subfigure}\par

  \vspace{2pt}\par

  \begin{subfigure}{\linewidth}
    \centering
    \GCpanel
      {\dot\gamma_{i_1i_2}\partial_{i_5\cdots i_s}\dot\gamma_{i_3i_4}\hat\sigma_{i_1\cdots i_s}}
      {\dot\phi\sigma_{0\cdots0}}\hspace{2cm}\GCpanel
      {\dot\gamma_{i_1i_2}\partial_{i_5\cdots i_s}\partial^2\gamma_{i_3i_4}\hat\sigma_{i_1\cdots i_s}}
      {\dot\phi\sigma_{0\cdots0}}
    \caption{$s\geq4$}
    \label{fig:zgg_h0_sgeq4}
  \end{subfigure}\par

  \caption{Diagrams for helicity-$0$ exchange in
    $\langle\phi\gamma\gamma\rangle$.
    For $s=2$ the cubic vertices carry $\kappa_2$, $\chi_2$, and $\chi_2$,
    respectively, with the relative sign shown.
    For $s\geq4$ the left vertex carries $\widetilde\Xi_s^{\,3-s}$
    and the right vertex carries $\kappa_s$.
    }
  \label{fig:zgg_h0}
\end{figure}

The diagrams for helicity-0 exchange are shown in Fig.~\ref{fig:zgg_h0}. The scalar seeds take the form
\begin{eqnarray}
    \hat{\cal I}^{(n)}(u,\tilde{c}_s)=\hat{\cal I}^{(n)}\big(c_\sigma k_3/k_{12},c_s/c_\sigma\big)\,.
\end{eqnarray}

\paragraph{Spin 0}
For $s=0$, boost breaking allows the two diagrams in Fig.\,\ref{fig:zgg_h0_s0} to have independent coupling coefficients.
The {\it left} and {\it right} diagrams respectively give
\begin{eqnarray}
    \langle  \gamma_{{\bf k}_1}^{\lambda_1} \gamma_{{\bf k}_2}^{\lambda_2} \phi_{{\bf k}_3}\rangle '
&=& -
\frac{iH^3c_{\sigma}}{4 \Mpl^4 c_{s}^{3} k_{1}^{2} k_{2}^{2}  k_{3}^2}{\epsilon_{ij}^{\lambda_1}(\hat{\bf k}_{1})}{\epsilon_{ij}^{\lambda_2}(\hat{\bf k}_{2})} \mathcal{W}_{12}^{(1,1)} \hat{\mathcal{I}}^{(0)} + \text{perms.}\,,\\
\langle  \gamma_{{\bf k}_1}^{\lambda_1} \gamma_{{\bf k}_2}^{\lambda_2}\phi_{{\bf k}_3}\rangle '
&=& -\frac{iH^3c_{\sigma} (\hat{\bf k}_{1}\!\cdot\!\hat{\bf k}_{2})}{4 \Mpl^4 c_{s}^{3} k_{1}^{2} k_{2}^2  k_{3}^2}{\epsilon_{ij}^{\lambda_1}(\hat{\bf k}_{1})}{\epsilon_{ij}^{\lambda_2}(\hat{\bf k}_{2})} \mathcal{W}_{12}^{(0,0)} \hat{\mathcal{I}}^{(0)}
  + \,\text{perms.}
\end{eqnarray}

\paragraph{Spin 1}
For $s=1$, the leading contribution arises from two diagrams (Fig.\,\ref{fig:zgg_h0_s1}) with different cubic structures generated by the same EFT term and thus sharing a common coupling coefficient. The total bispectrum, however, vanishes:
\begin{align}
    \langle  \gamma_{{\bf k}_1}^{\lambda_1} \gamma_{{\bf k}_2}^{\lambda_2} \phi_{{\bf k}_3}\rangle ' = & \, \frac{H^3 \left| N_{1,0} \right|^2 c_\sigma}{4 \Mpl^4 c_{s}^{3} k_{1}^2 k_2^2 k_{3}} \, {\epsilon_{ij}^{\lambda_1}(\hat{\bf k}_{1})}{\epsilon_{jl}^{\lambda_2}(\hat{\bf k}_{2})}\hat{k}_3^{i} \hat{k}_3^l
    \left( \frac{1}{k_2} \mathcal{W}_{12}^{(1,0)} - \frac{1}{k_1} \mathcal{W}_{12}^{(0,1)} \right) \left( k_{3} \partial_{k_{3}} - 1 \right)\hat{\mathcal{I}}^{(1)} \nn \\
    & + \text{perms.} = 0 \, , \label{eq:zgg_h0_s1}
\end{align}
which follows from adding up the permutation $1\leftrightarrow 2$, under which the first line is antisymmetric. We conclude that there is no $\langle\gamma\gamma\zeta\rangle$ bispectrum from spin-1 exchange for this particular interaction.\footnote{In principle, one could return to the analysis of Section~\ref{sec:couplings} and look for a higher-dimensional operator that produces a nonvanishing bispectrum. However, such an interaction would generically be even more suppressed than the one considered here, which is already very small according to the analysis in Table~\ref{tab:fNLzgg-h0}. We therefore do not pursue this possibility here. \label{ft:hd_op}}

\paragraph{Spin 2}
The left diagram in Fig.~\ref{fig:zgg_h0_s2} corresponds to the $\kappa_2$ interaction and gives
\begin{equation}
\begin{aligned}
    \langle  \gamma_{{\bf k}_1}^{\lambda_1} \gamma_{{\bf k}_2}^{\lambda_2} \phi_{{\bf k}_3}\rangle '
    = & \,\, i\frac{H^{3}\left| N_{2,0} \right|^2c_\sigma}{4 \Mpl^4 c_s^{3}k_{1}^{2} k_{2}^{2}k_3}
    {\epsilon_{i k}^{\lambda_1}(\hat{\bf k}_{1})}{\epsilon_{k j}^{\lambda_2}(\hat{\bf k}_{2})}\epsilon^0_{ij}(\hat{\bf k}_3) \\
    & \times (k_{1}\partial_{k_{1}})(k_{2}\partial_{k_{2}}) \Bigg[ \left(  \partial_{k_3}\!-\!\frac{2}{k_{3}}\right)^2 \!-\! \frac{c_{\sigma}^{2}}{3}  \partial_{k_{1}}^2 \Bigg]k_3\hat{\cal I}^{(2)} + \text{perms.} \, . \\
\end{aligned}
\end{equation}
The middle and right diagrams correspond to the $\chi_2$ interaction, and give
\begin{equation} \label{eq:zgg-h0-chi2}
\begin{aligned}
    \langle \gamma_{{\bf k}_1}^{\lambda_1} \gamma_{{\bf k}_2}^{\lambda_2} \phi_{{\bf k}_3} \rangle' = & \,\,
    i \frac{H^{3} \left|N_{2,0}\right|^{2} c_{\sigma}} {4\Mpl^{4}c_s^{3}k_1^{2}k_2^{2}k_3} \left( \hat{k}_{1}^{i}\hat{k}_{2}^{k} \,
    \epsilon_{kl}^{\lambda_1}(\hat{\bf k}_1) \epsilon_{lj}^{\lambda_2}(\hat{\bf k}_2) - \hat{k}_1^k \hat{k}_2^l \,
    \epsilon_{il}^{\lambda_1}(\hat{\bf k}_1)
    \epsilon_{jk}^{\lambda_2}(\hat{\bf k}_2)
 \right) \epsilon_{ij}^{0}(\hat{\bf k}_3) \\
    & \times (1-k_1\partial_{k_1}) (1-k_2\partial_{k_2})
    \Bigg[ \left( \partial_{k_3}-\frac{2}{k_3} \right)^{2} -\frac{c_{\sigma}^{2}}{3}\partial_{k_1}^{2} \Bigg] k_3 \, \hat{\cal I}^{(2)} +\text{perms.} \, .
\end{aligned}
\end{equation}
As in the spin-2 helicity-0 calculation in Sec.~\ref{subsection:zzg}, we have used $\partial_{k_2}\to \partial_{k_1}$ in the weight-shifting operator to cancel the apparent $\partial_{k_1}^{-1}$.

\paragraph{Spin 3}
For $s=3$, the two diagrams shown in Fig.\,\ref{fig:zgg_h0_s3} contribute to the bispectrum and share a common coupling coefficient. Just like in the spin-1 case, the total bispectrum vanishes upon adding up the $1\leftrightarrow 2$ permutation of the external gravitons,${}^{\ref{ft:hd_op}}$
\begin{equation} \label{eq:zgg_h0_s3}
\begin{aligned}
    \langle  \gamma_{{\bf k}_1}^{\lambda_1} \gamma_{{\bf k}_2}^{\lambda_2} \phi_{{\bf k}_3}\rangle ' = \, & \frac{ H^3 \left| N_{3,0} \right|^2c_\sigma k_3}{4 \Mpl^4 c_{s}^{3}  k_1^2 k_2^2} \, {\epsilon_{ij}^{\lambda_1}(\hat{\bf k}_{1})}{\epsilon_{kl}^{\lambda_2}(\hat{\bf k}_{2})}\hat{k}_3^{l} {\epsilon_{ijk}^{0}(\hat{\bf k}_{3})} \left( \frac{1}{k_1} {\cal W}_{12}^{(0,1)} - \frac{1}{k_2} {\cal W}_{12}^{(1,0)} \right) \\
     & \times
      \Bigg[ \left( \partial_{k_{3}} \!- \!\frac{2}{k_{3}} \right)^{3} \!-\! \frac{3}{5}\left( \partial_{k_{3}} \!-\! \frac{2}{k_{3}} \right)c_{\sigma}^{2}   {\partial^2_{k_1}} \Bigg] k_3 \, \hat{\cal I}^{(3)}+\text{perms.} = 0 \, .
\end{aligned}
\end{equation}

\paragraph[Spin $s\ge 4$]{Spin \texorpdfstring{$\boldsymbol{s\ge 4}$}{s>=4}}
The bispectrum corresponding to the left diagram in Fig.~\ref{fig:zgg_h0_sgeq4}, which is the leading interaction for even spin, is
\begin{equation}
\begin{aligned}
    \langle  \gamma_{{\bf k}_1}^{\lambda_1} \gamma_{{\bf k}_2}^{\lambda_2} \phi_{{\bf k}_3}\rangle '
    & = -i \frac{ (-c_\sigma)^{s+1}H^{s-1}|N_{s,0}|^2 }{ 4M_{\mathrm{Pl}}^{4}c_s^3 k_1^2k_2^{6-s}k_3^{3-s} }
    \epsilon^{\lambda_1}_{i_1i_2}(\hat{\bf k}_1)
    \epsilon^{\lambda_2}_{i_3i_4}(\hat{\bf k}_2)
    \hat{k}_2^{i_5}\cdots\hat{k}_2^{i_s}
    \epsilon^0_{i_1\cdots i_s}(\hat{\bf k}_3) \\
    & \qquad\qquad\qquad\qquad\qquad\qquad\qquad\qquad \times \mathcal{W}_{12}^{(1,1)} \mathcal{D}_{13}^{(s,0,s-2)} k_3\widehat{\mathcal{I}}^{(s)} +\mathrm{perms.} \label{eq:Xitilde-ggvarphi}
\end{aligned}
\end{equation}
For odd spin, the leading interaction is the one in the right diagram of Fig.~\ref{fig:zgg_h0_sgeq4}, which gives
\begin{equation}
\begin{aligned}
   \langle \gamma_{{\bf k}_1}^{\lambda_1} \gamma_{{\bf k}_2}^{\lambda_2} \phi_{{\bf k}_3}\rangle ' & =  i  \frac{(-c_\sigma)^{s+1}H^{s} \left| N_{s,0} \right|^2 }{4\Mpl^4 c_s^3 k_1^{2} k_2^{5-s} k_3^{3-s}} \epsilon_{i_1i_2}^{\lambda_1} (\hat{\bf k}_1) \epsilon_{i_3i_4}^{\lambda_2}(\hat{\bf k}_2)\hat{k}_2^{i_5} \cdots \hat{k}_2^{i_s}\epsilon^0_{i_1\cdots i_s}(\hat{\bf k}_3) \\
   & \qquad\qquad\qquad\qquad\qquad\qquad\qquad\qquad \times \mathcal{W}_{12}^{(1,0)} {\cal D}^{(s,0,s-1)}_{13}k_3\hat{\cal I}^{(s)} + \text{perms.}
\end{aligned}
\end{equation}

\subsection[\texorpdfstring{$\langle \gamma\gamma\gamma \rangle$}{γγγ}]{\texorpdfstring{$\boldsymbol{\langle \gamma\gamma\gamma \rangle}$}{γγγ}} \label{subsection:ggg}
\begin{figure}[htbp]
  \centering
  \captionsetup[subfigure]{justification=centering,skip=2pt}

  \newcommand{\GCpanel}[2]{\begin{tikzpicture}[
      x=1cm,y=1cm,font=\footnotesize,
      inner sep=0pt,outer sep=0pt,
      S/.style={line width=.78pt},
      T/.style={S,decorate,
        decoration={snake,amplitude=.85pt,segment length=7.1pt}}]
      \coordinate (L) at (-.78,-1.20);
      \coordinate (R) at ( .78,-1.20);
      \draw[gray,line width=1.45pt] (-1.9,0) -- (1.9,0);

      \foreach \field/\speed/\leg/\xx/\vertex/\side in {
        \gamma/c_t/T/-1.32/L/left,
        \gamma/c_t/T/-.24/L/right,
        \gamma/c_t/T/1.32/R/right}{\draw[\leg] (\xx,0) -- (\vertex);
        \node[above=2pt] at (\xx,0) {$\field$};
        \path (\xx,0) -- (\vertex)
          node[midway,\side=3pt] {$\speed$};
      }

      \draw[line width=.72pt,dash pattern=on 4.4pt off 2.6pt]
        (L) .. controls (-.42,-2.04) and (.42,-2.04) .. (R);
      \node[above=3pt] at (0,-1.83) {$\sigma$};
      \node[below=3pt] at (0,-1.83) {$c_\sigma$};

      \node[anchor=north east] at ([xshift=1.8pt,yshift=-4pt]L)
        {$\begin{array}{@{}r@{}}#1\end{array}$};
      \node[anchor=north west] at ([xshift=-1.8pt,yshift=-4pt]R)
        {$\begin{array}{@{}l@{}}#2\end{array}$};

      \pgfresetboundingbox
      \path[use as bounding box] (-2.60,-2.55) rectangle (2.60,.40);
    \end{tikzpicture}}
  \newcommand{\GCminus}[1]{\makebox[#1]{\raisebox{1.74cm}[0pt][0pt]{$-$}}}
  \newcommand{\GCmix}{\dot\gamma_{ij}\hat\sigma_{ij}}
  \newcommand{\GCmixHigh}{\dot\gamma_{ij}\sigma_{ij0\cdots0}}

  \begin{subfigure}{\linewidth}
    \centering
    \GCpanel
      {\dot\gamma_{ik}\dot\gamma_{kj}\hat\sigma_{ij}}
      {\GCmix}\hspace{.20cm}\GCpanel
      {\partial_i\gamma_{kl}\partial_k\gamma_{lj}\hat\sigma_{ij}}
      {\GCmix}\GCminus{.20cm}\GCpanel
      {\partial_k\gamma_{il}\partial_l\gamma_{jk}\hat\sigma_{ij}}
      {\GCmix}
    \caption{$s=2$}
    \label{fig:ggg_h2_s2}
  \end{subfigure}\par

  \vspace{4pt}\par

  \begin{subfigure}{\linewidth}
    \centering
    \GCpanel
      {\dot\gamma_{kl}\partial_l\gamma_{ij}\hat\sigma_{ijk}}
      {\dot\gamma_{ij}\sigma_{ij0}}\GCminus{.85cm}\GCpanel
      {\gamma_{kl}\partial_l\dot\gamma_{ij}\hat\sigma_{ijk}}
      {\dot\gamma_{ij}\sigma_{ij0}}
    \caption{$s=3$}
    \label{fig:ggg_h2_s3}
  \end{subfigure}\par

  \vspace{4pt}\par

  \begin{subfigure}{\linewidth}
    \centering
    \GCpanel
      {\dot\gamma_{i_1i_2}\partial_{i_5\cdots i_s}\dot\gamma_{i_3i_4}\hat\sigma_{i_1\cdots i_s}}
      {\GCmixHigh}\hspace{2cm}\GCpanel
      {\dot\gamma_{i_1i_2}\partial_{i_5\cdots i_s}\partial^2\gamma_{i_3i_4}\hat\sigma_{i_1\cdots i_s}}
      {\GCmixHigh}
    \caption{$s\geq4$}
    \label{fig:ggg_h2_sgeq4}
  \end{subfigure}\par

  \caption{Helicity-$2$ exchange in $\langle\gamma\gamma\gamma\rangle$.
    In (a), the first diagram is proportional to $\kappa_2$ and the
    difference of the last two to $\chi_2$. In (b), $\kappa_3$ multiplies
    the difference shown. In (c), the left and right vertices carry
    $\widetilde\Xi_s^{\,3-s}$ and $\kappa_s$, respectively.}
  \label{fig:ggg_h2}
\end{figure}
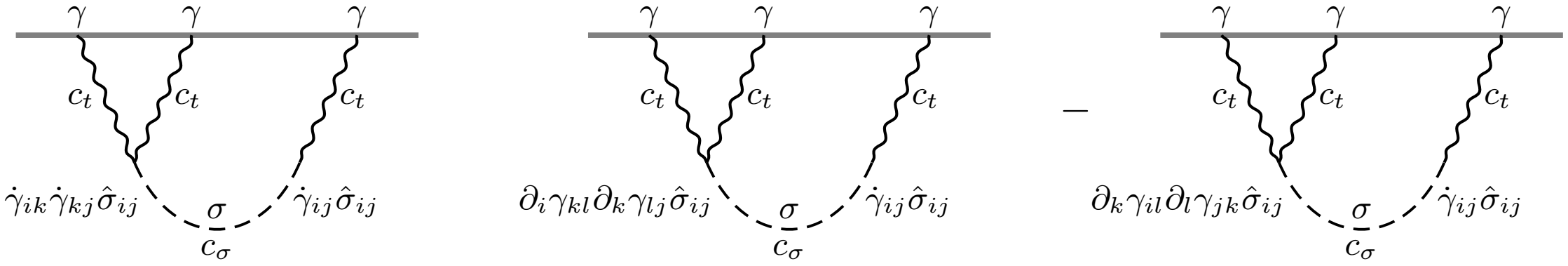
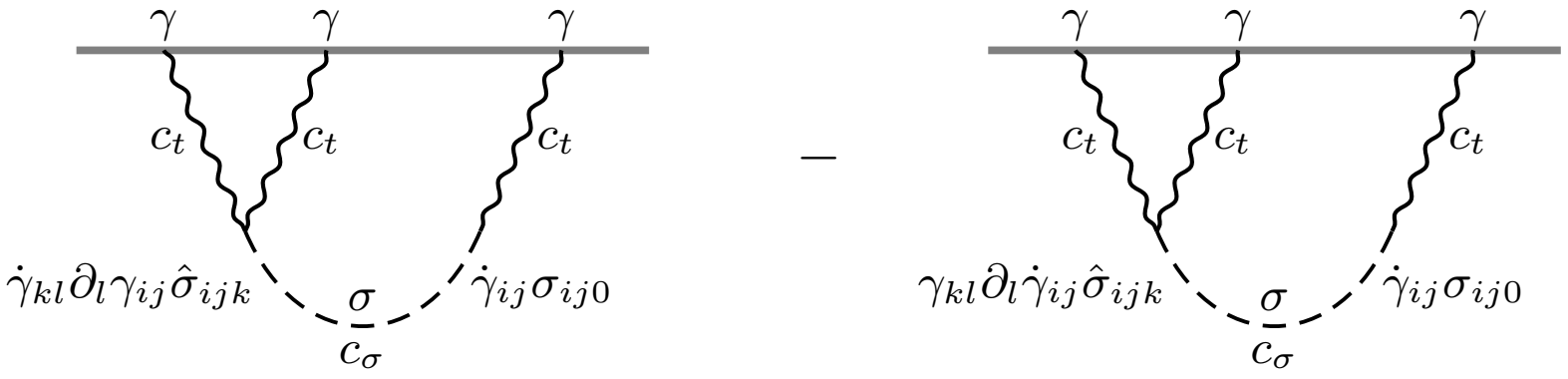
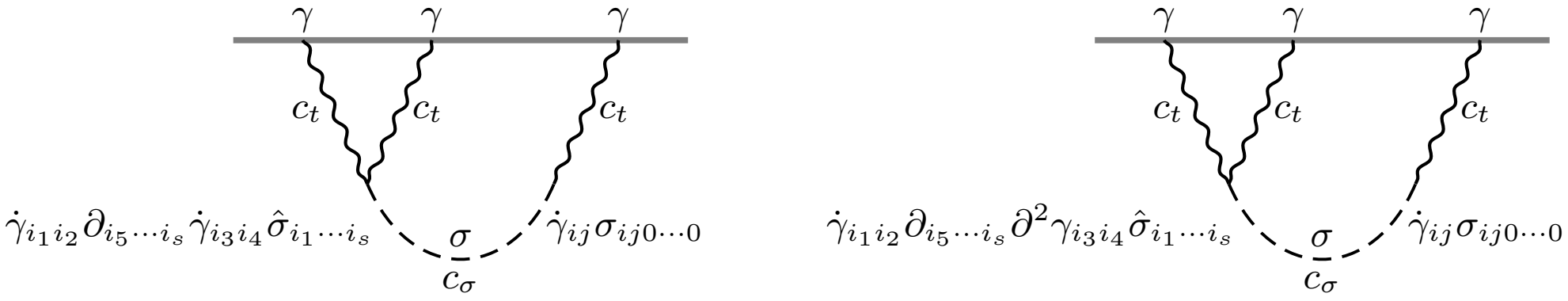

Only helicity-2 exchange contributes to this bispectrum (Fig.~\ref{fig:ggg_h2}). The scalar seeds take the form
\begin{eqnarray}
    \hat{\cal I}^{(n)}(u,\tilde{c}_s)=\hat{\cal I}^{(n)}\big(c_\sigma k_3/k_{12},c_\sigma^{-1}\big)\,.
\end{eqnarray}

\paragraph{Spin 2}
The contributions of the $\kappa_2$ and $\chi_2$ interactions in \eqref{eq:couplings_s2} are, respectively,
\begin{equation}
    \langle \gamma_{{\bf k}_1}^{\lambda_1} \gamma_{{\bf k}_2}^{\lambda_2} \gamma_{{\bf k}_3}^{\lambda_3}\rangle ' =
    \frac{-iH^3 c_{\sigma}}{4 M_{\rm pl}^6 k_1^2 k_2^2 k_3^2}
\epsilon_{ij}^{\lambda_1}(\hat{\bf k}_1)
\epsilon_{jk}^{\lambda_2}(\hat{\bf k}_2)
\epsilon_{ik}^{\lambda_3}(\hat{\bf k}_3)(k_1\partial_{k_1})(k_2\partial_{k_2})\hat{\mathcal{I}}^{(0)} + \text{perms.} \, , \label{gggspin2_left_up}
\end{equation}
and
\begin{equation}
\begin{aligned}
\langle \gamma_{{\bf k}_1}^{\lambda_1} \gamma_{{\bf k}_2}^{\lambda_2} \gamma_{{\bf k}_3}^{\lambda_3}\rangle ' & =
\frac{iH^3 c_{\sigma}}{4 M_{\rm pl}^6 k_1^2 k_2^2 k_3^2} \left(
\hat{k}_{1}^{k}\hat{k}_{2}^{l}
\epsilon_{il}^{\lambda_1}(\hat{\mathbf{k}}_1)
\epsilon_{jk}^{\lambda_2}(\hat{\mathbf{k}}_2)
-
\hat{k}_{1}^{i}\hat{k}_{2}^{k}
\epsilon_{kl}^{\lambda_1}(\hat{\mathbf{k}}_1)
\epsilon_{lj}^{\lambda_2}(\hat{\mathbf{k}}_2)
 \right) \epsilon_{ij}^{\lambda_3}(\hat{\mathbf{k}}_3) \\
& \hspace{3cm} \times (1-k_1\partial_{k_1})(1-k_2\partial_{k_2})\hat{\mathcal{I}}^{(0)} + \text{perms.} \label{gggspin2_right}
\end{aligned}
\end{equation}

\paragraph{Spin 3} For $s=3$, shown in Fig.\,\ref{fig:ggg_h2_s3}, the result is
\begin{equation}
\begin{aligned}
    \langle \gamma_{{\bf k}_1}^{\lambda_1} \gamma_{{\bf k}_2}^{\lambda_2} \gamma_{{\bf k}_3}^{\lambda_3}\rangle ' = & \,
    \frac{H^3 |N_{3,2}|^2c_\sigma}{ M_{\rm pl}^6 k_1^2 k_2^2 k_3} \,
    \epsilon_{kl}^{\lambda_1}(\hat{\bf k}_1) \,
    \epsilon_{ij}^{\lambda_2}(\hat{\bf k}_2) \,
    \hat k_3^{l} \, \epsilon_{ijk}^{\lambda_3}(\hat{\bf k}_3) \, \left( \frac{1}{k_1} \mathcal{W}_{12}^{(0,1)} - \frac{1}{k_2} \mathcal{W}_{12}^{(1,0)} \right) \\
    & \qquad\qquad \times \frac{3}{5}\big( k_{3}\partial_{k_{3}}\!-\!3 \big) \, \hat{\cal I}^{(1)} + \text{perms.}
\end{aligned}
\end{equation}

\paragraph[Spin $s\ge 4$]{Spin \texorpdfstring{$\boldsymbol{s\ge 4}$}{s>=4}}
The bispectra for the two cubic interactions in \eqref{eq:spin-s-cubic-general} are
\begin{align}
\langle \gamma_{\mathbf{k}_1}^{\lambda_1} \gamma_{\mathbf{k}_2}^{\lambda_2} \gamma_{\mathbf{k}_3}^{\lambda_3} \rangle'
& = -i \frac{ (-c_\sigma)^{s-1}H^{s-1}|N_{s,2}|^2 }{ M_{\mathrm{Pl}}^{6} k_1^2k_2^{6-s}k_3^{5-s} } \,
\epsilon^{\lambda_1}_{i_1i_2}(\hat{\bf k}_1)
\epsilon^{\lambda_2}_{i_3i_4}(\hat{\bf k}_2)
\hat{k}_2^{i_5}\cdots\hat{k}_2^{i_s}
\epsilon^{\lambda_3}_{i_1\cdots i_s}(\hat{\bf k}_3) \nn \\
& \hspace{4.5cm} \times \mathcal{W}_{12}^{(1,1)}
\mathcal{D}_{13}^{(s,2,s-2)}
k_3\widehat{\mathcal{I}}^{(s-2)}
+ \mathrm{perms.} \, , \label{eq:Xitilde-ggg} \\
    \langle \gamma_{{\bf k}_1}^{\lambda_1} \gamma_{{\bf k}_2}^{\lambda_2} \gamma_{{\bf k}_3}^{\lambda_3}\rangle '
    & = i\frac{(-c_\sigma)^{s-1} H^{s} \left| N_{s,2} \right|^2 }{\Mpl^{6} k_{1}^{2} k_{2}^{5-s}k_{3}^{5-s}} \, \epsilon_{i_1 i_2}^{\lambda_1}(\hat{\bf k}_1)
    \epsilon_{i_3 i_4}^{\lambda_2}(\hat{\bf k}_2)\hat{k}_2^{i_5}\cdots \hat{k}_2^{i_s} \epsilon_{i_1\cdots i_s}^{\lambda_3}(\hat{\bf k}_3) \nn \\
    & \hspace{4.5cm} \times \mathcal{W}_{12}^{(1,0)} {\cal D}^{(s,2,s-1)}_{13}k_3\hat{\cal I}^{(s-2)} + \text{perms.}
\end{align}

\subsection{Polarization structures in the squeezed limit}\label{app:soft_pol}

Here we collect the explicit expressions for the polarization structures appearing in the squeezed limit of $\langle\zeta\gamma\gamma\rangle$ with helicity-0 exchange and $\langle\gamma\gamma\gamma\rangle$.
We choose one transverse axis normal to the momentum triangle for each
external graviton, so that the polarization contractions are real.
We take $k_3/k_2\to0$ at fixed $\hat{\bf k}_1\cdot\hat{\bf k}_3$.

\paragraph{Soft scalar}
For $\kappa_0$, $\chi_0$, $\kappa_2$ and $\widetilde{\Xi}_s$,
the angular factor in~\eqref{eq:soft_zgg_h0_cos} is
\begin{align}
\label{eq:zgg_h0_T}
{\cal T}_s^{\lambda_1\lambda_2}
&\equiv
\lim_{k_3\to0}
\begin{cases}
\left(\dfrac{k_2}{k_3}\right)^{2-\lambda_1\lambda_2/2}
\epsilon_{ij}^{\lambda_1}(\hat{\bf k}_1)
\epsilon_{ij}^{\lambda_2}(\hat{\bf k}_2),
& s=0,\\[8pt]
\left(\dfrac{k_2}{k_3}\right)^{1-\lambda_1\lambda_2/4}
\epsilon_{ik}^{\lambda_1}(\hat{\bf k}_1)
\epsilon_{kj}^{\lambda_2}(\hat{\bf k}_2)
\epsilon_{ij}^{0}(\hat{\bf k}_3),
& s=2,\\[8pt]
\hat{k}_1^{i_5}\cdots\hat{k}_1^{i_s}
\epsilon_{i_1i_2}^{\lambda_1}(\hat{\bf k}_1)
\epsilon_{i_3i_4}^{\lambda_2}(\hat{\bf k}_2)
\epsilon_{i_1\cdots i_s}^{0}(\hat{\bf k}_3),
& \text{even }s\geq4.
\end{cases}
\end{align}
For $\chi_2$, $\mathcal T_2^{\lambda_1\lambda_2}=\mathcal V_2^{\lambda_1\lambda_2}$, where
\begin{align}
{\cal V}_2^{\lambda_1\lambda_2}
&\equiv
\lim_{k_3\to0}
\left[
\hat{k}_3^i\hat{k}_3^j
\epsilon_{ik}^{\lambda_1}(\hat{\bf k}_1)
\epsilon_{kj}^{\lambda_2}(\hat{\bf k}_2)
-
2{\cal E}_2^{\lambda_1}(\hat{\bf k}_1\cdot\hat{\bf k}_3)
{\cal E}_2^{\lambda_2}(\hat{\bf k}_2\cdot\hat{\bf k}_3)
\right].
\end{align}
For odd $s\geq5$, expanding both permutations to first order in $k_3/k_2$
gives the two angular factors in~\eqref{eq:soft_zgg_h0_odd},
\begin{align}
\label{eq:zgg_h0_R}
{\cal R}_s^{\lambda_1\lambda_2}
&\equiv
\lim_{k_3\to0}
\left[
\frac{(2s+1)(s-4)}{4}\hat{k}_3^{i_5}
+\frac{2s-3}{4}
(\hat{\bf k}_1\cdot\hat{\bf k}_3)\hat{k}_1^{i_5}
\right]\hat{k}_1^{i_6}\cdots\hat{k}_1^{i_s}
\epsilon_{i_1i_2}^{\lambda_1}(\hat{\bf k}_1)
\epsilon_{i_3i_4}^{\lambda_2}(\hat{\bf k}_2)
\epsilon_{i_1\cdots i_s}^{0}(\hat{\bf k}_3),
\\[6pt]
\label{eq:zgg_h0_Q}
{\cal Q}_s^{\lambda_1\lambda_2}
&\equiv
\lim_{k_3\to0}
\left[
(s-4)\hat{k}_3^{i_5}
+(\hat{\bf k}_1\cdot\hat{\bf k}_3)\hat{k}_1^{i_5}
\right]
\hat{k}_1^{i_6}\cdots\hat{k}_1^{i_s}
\epsilon_{i_1i_2}^{\lambda_1}(\hat{\bf k}_1)
\epsilon_{i_3i_4}^{\lambda_2}(\hat{\bf k}_2)
\epsilon_{i_1\cdots i_s}^{0}(\hat{\bf k}_3).
\end{align}

\paragraph{Soft graviton}
The angular factor in~\eqref{eq:soft_ggg_2356} is
\begin{align}
{\cal W}^{\lambda_1\lambda_2\lambda_3}
\equiv
{\cal E}_2^{\lambda_3}(\hat{\bf k}_1\cdot\hat{\bf k}_3)
\begin{cases}
1,
& \lambda_1=\lambda_2,\\[4pt]
\left(\hat{\bf k}_1\cdot\hat{\bf k}_3
-\dfrac{\lambda_1\lambda_3}{4}\right)^2,
& \lambda_1=-\lambda_2.
\end{cases}
\end{align}
For $\kappa_2$ and $\chi_2$, the same factor appears in~\eqref{eq:soft_ggg_14_cos},
$\mathcal T_2^{\lambda_1\lambda_2\lambda_3}=\mathcal W^{\lambda_1\lambda_2\lambda_3}$.
For $\kappa_3$, we find
\begin{equation}
{\cal T}_3^{\lambda_1\lambda_2\lambda_3}
=(\hat{\bf k}_1\cdot\hat{\bf k}_3)^{3/2+\lambda_1\lambda_2/8} \,
{\cal W}^{\lambda_1\lambda_2\lambda_3}\,.
\end{equation}

\section{\texorpdfstring{$\langle\zeta\zeta\gamma\rangle$}{ζζγ} for odd spins}
\label{app:oddzzg}

We consider the odd $s\geq 3$ exchange bispectrum~\eqref{eq:zzg_h2_s>2odd} in the limit $k_3\ll k_1\simeq k_2$. Since $s$ is odd, the leading terms from the two permutations cancel. We must therefore expand both the polarization structures and their momentum-dependent coefficients to first order in $k_3/k_2$.

As in~\eqref{eq:oddzzg_shape}, we suppress the argument $\hat{\bf k}_2\cdot\hat{\bf k}_3$ of the angular functions. Momentum conservation gives
\begin{equation}
\begin{aligned}
\frac{k_1}{k_2}
&\simeq 1+\frac{k_3}{k_2}(\hat{\bf k}_2\cdot\hat{\bf k}_3)\,,\\
\hat{\bf k}_1\cdot\hat{\bf k}_3
&\simeq -\hat{\bf k}_2\cdot\hat{\bf k}_3
-\frac{k_3}{k_2}\left[1-(\hat{\bf k}_2\cdot\hat{\bf k}_3)^2\right].
\end{aligned}
\end{equation}
By transversality, $\mathcal E^\lambda(\hat{\bf k}_1\cdot\hat{\bf k}_3)=(k_2/k_1)^2\mathcal E^\lambda$. Using~\eqref{eq:eps_contr_q} and the recurrence relation for the associated Legendre polynomials, we find
\begin{equation}\label{eq:odd_pol}
{\cal E}^\lambda(\hat{\bf k}_1\cdot\hat{\bf k}_3)
\hat P_s^2(\hat{\bf k}_1\cdot\hat{\bf k}_3)
\simeq-{\cal E}^\lambda\left\{\hat P_s^2+
\frac{k_3}{k_2}\left[(s+2)\hat P_{s-1}^2
-s(\hat{\bf k}_2\cdot\hat{\bf k}_3)\hat P_s^2\right]\right\}.
\end{equation}

\paragraph{Non-analytic contribution}
Consider the $u^{1/2+i\mu}$ branch of~\eqref{homo-n}. The leading term in $\mathcal D_{13}^{(s,2,s+1)}$ comes from $m=s-2$, giving
\begin{equation}\label{eq:odd_der}
    \mathcal D_{13}^{(s,2,s+1)}(k_3 u^{1/2+i\mu})
    \propto\frac{k_3^{7/2-s+i\mu}}{k_{12}^{s-1/2+i\mu}}\,.
\end{equation}
Applying $\mathcal W_{12}^{(1,0)}$ and including the prefactors in~\eqref{eq:zzg_h2_s>2odd}, we find that this branch contributes to the shape function a term proportional to
\begin{equation}\label{eq:odd_pair}
\frac{k_3^{1/2+i\mu}}{k_{12}^{s+1/2+i\mu}}
\left\{k_1 k_2^{s-1}\left[1+(s+1/2+i\mu)\frac{k_2}{k_{12}}\right]
{\cal E}^\lambda\hat P_s^2+({\bf k}_1\leftrightarrow{\bf k}_2)\right\}.
\end{equation}
The variation of the common power of $k_{12}$ multiplies a vanishing zeroth-order sum. The ratio of the momentum-dependent coefficients inside the braces, however, gives
\begin{equation}
\left(\frac{k_1}{k_2}\right)^{s-2}
\frac{k_{12}+(s+1/2+i\mu)k_1}{k_{12}+(s+1/2+i\mu)k_2}
\simeq 1+\left(s-1-\frac{2}{s+5/2+i\mu}\right)
\frac{k_3}{k_2}(\hat{\bf k}_2\cdot\hat{\bf k}_3)\,.
\end{equation}
Combining this with~\eqref{eq:odd_pol} gives the angular dependence
\begin{equation}\label{eq:odd_result}
(s+2)\hat P_{s-1}^2-
\left(1+\frac{2}{s+5/2+i\mu}\right)
(\hat{\bf k}_2\cdot\hat{\bf k}_3)\hat P_s^2
=\hat R_s+i\hat Q_s\,,
\end{equation}
where we used~\eqref{eq:oddzzg_angles}. In particular, $\hat Q_s$ arises from the action of the momentum derivatives on the oscillatory part of the seed.

Restoring the coefficients in~\eqref{eq:CnBn} and~\eqref{eq:odd_der}, we find that the factor multiplying~\eqref{eq:odd_result} is, up to a real normalization,
\begin{equation}
\left(\frac{k_3}{k_2}\right)^{3/2}
\left(\frac{c_\sigma k_3}{4c_s k_2}\right)^{i\mu}
\left(1+\frac{i}{\sinh\pi\mu}\right)
\frac{\Gamma(s+1/2+i\mu)}{\Gamma(1/2-s+i\mu)}
\frac{\Gamma(-3/2+i\mu)}{\Gamma(1+i\mu)}(s+5/2+i\mu)\,.
\end{equation}
Since $\Gamma(s+1/2+i\mu)/\Gamma(1/2-s+i\mu)$ is real, using $\Gamma(1+i\mu)=i\mu\Gamma(i\mu)$ gives the odd-spin phase in~\eqref{eq:oddzzg_phase}. Adding the conjugate branch then yields~\eqref{eq:oddzzg_shape}.

\paragraph{Analytic contribution}
For $s=3$, the series~\eqref{series-ntcs} starts at $u^2$, and the $m=1$ term in $\mathcal D_{13}^{(3,2,4)}$ gives a contribution proportional to $k_3^2/k_{12}^4$ before applying $\mathcal W_{12}^{(1,0)}$. For odd $s\geq5$, the identity
$(\partial_{k_3}-4/k_3)^m=k_3^4\partial_{k_3}^m k_3^{-4}$
shows that the $m=s-2$ term annihilates both $k_3u^{s-1}$ and $k_3u^s$. The first surviving terms come from $k_3u^{s+1}$ with $m=s-2$ and $k_3u^{s-1}$ with $m=s-4$. Both are proportional to $k_3^4/k_{12}^{2s}$ after applying the spin-raising operator.

Acting with $\mathcal W_{12}^{(1,0)}$ therefore replaces $s+1/2+i\mu$ inside the braces in~\eqref{eq:odd_pair} by $5$ for $s=3$ and by $2s+1$ for odd $s\geq5$. Expanding the two permutations as above, we find for the analytic part of the shape function
\begin{equation}
S^\lambda\sim{\cal E}^\lambda
\begin{cases}
\displaystyle
\left(\frac{k_3}{k_2}\right)^3
\left[5\hat P_2^2-\frac{9}{7}(\hat{\bf k}_2\cdot\hat{\bf k}_3)\hat P_3^2\right],
& s=3\,,\\[10pt]
\displaystyle
\left(\frac{k_3}{k_2}\right)^{s+2}
\left[(s+2)\hat P_{s-1}^2-\frac{2s+5}{2s+3}
(\hat{\bf k}_2\cdot\hat{\bf k}_3)\hat P_s^2\right],
& \text{odd }s\geq5\,.
\end{cases}
\end{equation}
For generic angles, this contribution is subleading to the oscillatory signal in~\eqref{eq:oddzzg_shape} in the strict squeezed limit.

\providecommand{\href}[2]{#2}\begingroup\raggedright\endgroup

\end{document}